\documentclass[12pt]{article}
\usepackage{titletoc}
\usepackage[T1]{fontenc}
\usepackage{amsmath}
\usepackage{amssymb}
\usepackage{amsthm}
\usepackage{mathtools}

\usepackage{graphicx}

\usepackage{booktabs}
\usepackage{threeparttable}
\usepackage{adjustbox}
\usepackage{soul}
\usepackage{caption}
\usepackage{subcaption}

\usepackage{enumitem}

\usepackage[
    left=1in,
    right=1in,
    top=1in,
    bottom=1in
]{geometry}

\usepackage{setspace}

\usepackage{float}
\usepackage{ragged2e}

\usepackage{xcolor}

\usepackage[
    colorlinks=true,
    linkcolor=blue,
    citecolor=blue,
    urlcolor=blue
]{hyperref}

\usepackage[
    capitalize,
    nameinlink
]{cleveref}

\usepackage{natbib}

\theoremstyle{plain}

\newtheorem{lemma}{Lemma}[section]
\newtheorem{proposition}{Proposition}[section]
\newtheorem{corollary}{Corollary}[section]
\newtheorem{assumption}{Assumption}[section]

\theoremstyle{definition}

\newtheorem{definition}{Definition}[section]

\theoremstyle{remark}

\newtheorem{remark}{Remark}[section]

\usepackage{xr}
 \title{Quantile Mixture Models: Theory and Applications \thanks{An earlier version of this draft circulated as ``Quantile Mixture Models: Estimation and Inference''. We would like to thank Alberto Abadie, Isaiah Andrews, Jaroslav Borovička, Bruno Ferman, Marcelo Fernandes, Emmanuel Guerre, Ricardo Masini, Eduardo Mendes, Anna Mikusheva, Marcelo Moreira, Stephen Morris, Whitney Newey, Christopher Palmer, Vitor Possebom, Raul Riva, Thomas Sargent, Paul Schneider, Marcos Sonnervig, Elie Tamer, Robert Townsend, Guilherme Vianna, Jaume Vives, Coady Wing, Henry Zhang, and seminar participants at MIT, FGV-EESP, FEA-USP, Insper, FGV-EPGE, the 2023 Meeting of the Brazilian Econometric Society, the 2024 Latin American Meeting of the Econometric Society, the 2025 Bristol Econometric Study Group Conference, the 2025 APPAM Fall Meeting, 2026 Rio-SP Econometrics Workshop and 2026 SuRF conference for their useful comments and suggestions. OpenAI ChatGPT was used to assist with mathematics and code preparation. This includes checking the consistency and exposition of proofs, and generating figures from estimation output in the empirical applications. The authors carefully reviewed all suggestions incorporated into the manuscript. Any errors are our sole responsibility. Alvarez gratefully acknowledges financial support from Fapesp grants 2022/16691-1 and 2025/08891-9.}}

\author{Luis A. F. Alvarez\thanks{Department of Economics, University of São Paulo. \textit{E-mail address:} \href{mailto:luis.alvarez@usp.br}{luis.alvarez@usp.br}. }
\and Victor M. Orestes\thanks{ Department of Finance, The Wharton School. \textit{E-mail address:} \href{mailto: orestes@wharton.upenn.edu}{orestes@wharton.upenn.edu}.}  }

\begin{document}

\maketitle

%%%%%%%%%%%%%%%%%%%%%%%%%%%%%%%%%%%%%%%%%%%%%%%%%%%%%%%%%%%%%%%%%%%%%%%%%%%%%%

\begin{abstract}

\vspace{1em}
 \noindent 
 This paper introduces estimation and inference tools for mixtures of quantile functions that themselves are quantile functions, in short, quantile mixtures. We begin by showing that these objects naturally appear as the solution to a myriad of economic problems, ranging from financial economics to causal inference applications. We then introduce an estimator of mixture weights based on L-moments, a robust alternative to standard moments. In our context, the proposed estimator takes a particularly convenient computational form, being the solution of a quadratic program with convex constraints. We consider a statistical distribution theory for the proposed estimator that allows the number of mixed components to be large relative to sample size, and provide inference tools that explicitly account for biases due to ridge regularization and limited expressivity of the quantiles being mixed. We illustrate our proposed methods in three empirical applications, where we (i) conduct portfolio management while remaining robust to misspecification of the model adopted for asset return dependence; (ii) estimate and validate an ambiguity-averse consumption based asset pricing model; and (iii) assess the effects of a barrage rupture in Brumadinho, Brazil, on the distribution of wages of the affected municipality.
 \vspace{1em}



\end{abstract}
\newpage

\onehalfspacing

\section{Introduction}
\label{introduction}

Mixtures of probability distributions provide a natural framework for modeling unobserved heterogeneity and have motivated an extensive research program in Statistics and Econometrics \citep[see][for surveys]{Compiani2016, Koenker2026}. This paper develops an econometric theory of \emph{quantile mixtures}, which represent aggregation at common ranks across distributions and have received comparatively little attention in Econometrics, despite having a wide range of economic applications.  They are used in causal inference to construct a counterfactual quantile for a treated population from the observed quantiles of untreated populations, as in the distributional synthetic controls of \citet{Gunsilius2023}.\footnote{\citet{Gunsilius2023} chooses nonnegative weights on the quantile functions of untreated populations to match the treated population's pre-treatment quantile function. He provides conditions under which these weights identify its counterfactual distribution after treatment. The idea of constructing a representative unit by averaging quantiles goes back to \citet{vincent1912function} \citep[see also][]{ratcliff1979group,genest1992vincentization}. Mixing CDFs in this context is equivalent to pooling observations across individuals, so differences in levels can generate substantial dispersion even when outcomes vary little within individuals. For example, consider two distributions $N(a,\sigma^2)$ and $N(b,\sigma^2)$. With equal weights, their quantile average is $N((a+b)/2,\sigma^2)$, whereas their CDF mixture has variance $\sigma^2+(a-b)^2/4$. A similar issue arises in forecast aggregation, where pooling can produce an overly dispersed forecast even when differences across forecasters stem solely from estimation error \citep{lichtendahl2013better}.} In this paper, we further establish that quantile mixtures arise naturally in the solution of robust decision-making problems under multiple risks, by helping researchers identify decision rules that entail pay-offs less sensitive to misspecification of risk-dependence structure.  As the examples we discuss throughout the paper aim to make clear, quantile mixtures are useful modeling tools precisely in settings where estimation and inference raise econometric challenges, requiring methods that accommodate many estimated mixture components, regularization, and imperfect fit. Our main contribution is to develop estimation and inference methods that address these features and allow the number of components to be large relative to the sample size.

Formally, let $(\Theta,\Sigma)$ be a measurable space, $\{Q_\theta:\theta\in\Theta\}$ a family of quantile functions, and $Q^*$ a target quantile function. Define $\mathcal M$ as a subset of the collection of signed measures on $(\Theta,\Sigma)$ for which Lebesgue integration of $Q_\theta(u)$ with respect to each $\mu \in \mathcal{M}$ is well-defined, for every  $u \in [0,1]$, and produces a valid quantile function $ Q_\mu(u)
:=
\int_\Theta Q_\theta(u) \mu(d\theta)$, $u \in [0,1]$. x We consider estimation and inference tools on the mixture weight $\mu_0$, defined as:
\begin{equation}
\label{eq_model_intro}
\begin{aligned}
\mu_0
\in
\mathop{\mathrm{argmin}}_{\mu\in\mathcal M}
\int_0^1
\left(Q^*(u)-Q_\mu(u)\right)^2du \, . \\ 
\end{aligned}
\end{equation}

The choice of $\mathcal M$ is context-specific and usually incorporates the restrictions and regularization implied by the application. If $Q^*=Q_\mu$ for some $\mu\in\mathcal M$, then $\mu_0$ provides an exact quantile-mixture representation. Otherwise, $\mu_0$ is the closest admissible mixture, and our inferential methods account for the resulting specification error rather than requiring it to vanish. 

In portfolio allocation, for instance, $Q^*$ may represent the return quantiles of the portfolio the investor would choose if she trusted her baseline model of dependence across asset returns, and $Q_\mu$ those of a portfolio with weights $\mu$ under maximal positive dependence. Beyond the usual portfolio constraints, $\mathcal{M}$ bounds departures from the baseline holdings,  with strength governed by the decision maker’s confidence in the baseline model. Moving $Q_\mu$ closer to $Q^*$ guards against adverse dependence but can be costly when the baseline model is correctly specified. The constraint may therefore bind at the optimum, and the best admissible mixture may satisfy $Q_{\mu_0} \neq Q^*$. In Section~\ref{examples}, we illustrate how, in this and most of the other applications we consider, the number of mixture components can be large relative to the sample size, and some degree of regularization is required, either for statistical or economic-theory-driven reasons. Earlier work has considered only estimators for finite-dimensional, unconstrained quantile mixtures \citep{Karvanen2006,Gourieroux2009,peng2026mixture}, thus making it unsuitable for the applications we have in mind.

We introduce a full set of tools for estimation and inference in quantile mixtures. We propose to estimate mixture weights through a sieve-like version of the generalized method of L-moments estimator (GMLM) of \cite{alvarez2025inferencemodelparameterslmoments}. Introduced by \cite{Hosking1990}, L-moments are robust alternatives to standard moments that characterize distributions with finite first moment. In our setting, the proposed estimator amounts to finding mixture weights that minimize a quadratic distance between sample L-moments of the target and their ``theoretical counterpart'' given by the mixture representation. In this setting, overidentifying restrictions are naturally accomodated by the choice of moment-weighting matrix defining the quadratic distance, and the ``optimal'' (variance-minimizing) distance can be easily computed. Moreover, when mixture weights are constrained to belong to a convex set, the GMLM estimator amounts to solving a quadratic program with convex constraints, which can be performed efficiently in standard statistical software. 

 Our statistical toolkit explicitly accommodates inference with a large number of mixture components and accounts for both regularization and specification biases resulting from mixture models not perfectly reproducing a given target. We show how to conduct inference based on the GMLM by constructing a distributional approximation to fluctuations of the estimator around the target mixture weights based on the concept of \textit{strong approximation}. Strong approximations have been increasingly used to conduct inference in nonstandard or semi- and nonparametric settings \citep[see][for a non-exhaustive list of recent examples]{Chernozhukov2014b,Belloni2015,Armstrong2017,Chen2018,Belloni2019,Cattaneo2020,Fang2023,Chernozhukov2023b,cattaneo2026uniformestimationinferencenonparametric,singh2026kernelridgeregressioninference}. We show how existing strong approximation results to quantile estimators can be combined with \emph{anti-concentration inequalities} \citep{Nazarov2003,Chernozhukov2017Note,Gotze2019} to devise an inferential approximation that holds even when the number of components being mixed is large.\footnote{In the Supplemental Appendix, we also discuss how to obtain strong approximations for different types of quantile estimators that share a multiplicatively separable structure in their influence function.} Our results explicitly allows for the possibility that the class of quantiles being mixed is estimated using auxiliary data -- an important feature in our leading applications --, and we provide sufficient conditions under which basis estimation error may be ignored when conducting inference.\footnote{Specifically, ignoring basis estimation error requires that population weights be sufficiently ``diluted'', in the sense of having a small Euclidean norm. Such types of dilution conditions are common in the analysis of regression settings with measurement error in covariates and a large number of ``basis functions'', e.g. in the literature that studies the properties of synthetic control methods under the assumption of an underlying factor model for untreated potential outcomes \citep{Ferman2021,Arkhangelsky2021,hirshberg2021squareserrorvariables}.}
 
 Using our distributional approximation, we introduce uniform confidence regions for mixture weights and linear combinations thereof that explicitly take into account biases due to regularization and imperfect approximation. Specifically, we show how to construct uniform confidence bands for mixture weights that correct for regularization biases under a mixture model that is able to perfectly reproduce a given target, and show how to test for imperfect approximation using a J-test of overidentifying restrictions, whose validity in large mixture models we establish using our strong approximation results. We also uncover an interesting efficiency-robustness tradeoff: whereas the variance-minimizing choice of moment-weighting matrix is sensitive to regularization and approximation biases, the inefficient identity moment-weighting scheme is robust to both, provided that the number of moments used in estimation is large.\footnote{Under identity weights, we also show how one may further improve finite-sample inference by correcting critical values to take approximation biases into account, in a similar spirit to recent work on bias-aware inference in nonparametric regression \citep{Armstrong2020,Schennach2020,Armstrong2022,Armstrong2023}.} We further extend our inference method to a setting where the researcher imposes regularization through the ball constraint that defines the population parameter, rather than directly fixing the regularization penalty that defines the target.\footnote{To construct confidence regions in the ball-constraint setup, we consider inversion of the approach of \citet{Berger1994} to hypothesis testing under nuisance parameters. This approach requires researchers specify an auxiliary confidence region for the unknown population Lagrange multiplier associated with the ball constraint. In the Supplemental Appendix, we provide an asymptotically valid confidence region for this multiplier, and discuss how the resulting inference method is tightly connected to a numerical bootstrap \citep{Hong2020}. } Finally, we establish conditions under which inference on linear combinations of the mixture weights may be conducted using normal critical values, a direct byproduct of which is an inference method on counterfactual quantiles for the distributional synthetic control method of \citet{Gunsilius2023}.
 While we derive our results in the context of quantile mixture models, we believe that our approach to bias-aware inference in the presence of approximation biases may be useful in other sieve estimation problems, and that our construction of confidence sets when regularization is imposed through choice set constraints rather than ``dual penalties'' may be more broadly applicable.

Our first application illustrates how quantile mixtures arise in decision problems under ambiguity about dependence, how a version of \eqref{eq_model_intro} provides a tractable approximation to the decision maker's problem, with explicit worst-case guarantees, and how our econometric method estimates its solution under a reference model for the joint distribution of risks that is estimated from the data and possibly misspecified. We consider a long-only investor who, as in the literature on dependence ambiguity, takes each asset’s marginal return distribution as given and is uncertain about how returns commove.\footnote{For ease of exposition, we impose a no short-selling assumption in the main text, but it is easy to adapt our environment to relax that (see Remark \ref{remark_no}). What is important is that the aggregate is a linear combination of components, as is naturally the case for portfolio returns.} In this setting, the worst-case scenario for risk diversification, in which all asset returns are perfectly positively dependent, is represented by a quantile mixture with weights equal to the portfolio shares. We show that this quantile mixture enters the investor's portfolio choice when she follows the maxmin approach of \cite{gilboa1989maxmin} and has limited confidence in the diversification implied by her reference model. We capture this limited confidence through a Huber-type contamination set \citep{huber1964robust}: the investor believes that, with probability $(1-\varepsilon)$, asset returns are drawn from her reference specification, and, with probability $\varepsilon$, returns may be drawn from on any joint distribution with the same marginals, but arbitrary dependence structure. For any preference relation over the distribution of portfolio returns that respects second-order stochastic dominance, we establish that the maxmin investor evaluates a candidate portfolio as if its return distribution placed weight $1-\varepsilon$ on its distribution under the reference model and weight $\varepsilon$ on the distribution represented by its quantile mixture.\footnote{The assumption of fixed marginals is used in the theory literature to isolate ambiguity about the dependence structure, for which \cite{epstein2019ambiguous} provide experimental evidence (see, for instance, \cite{carroll2017robustness}, \cite{jiang2022portfolio}, \cite{10.1093/restud/rdag117}). In particular, \cite{jiang2022portfolio} model it through a set of correlation matrices in a mean-variance setting, with the objective of explaining portfolio concentration and inertia. Our model instead allows dependence beyond correlation, is governed by a single parameter that does not vanish with sample size, and delivers a worst-case dependence structure that is the same for any long-only portfolio and any concave utility function.}

An additional contribution is to construct a tractable surrogate in the form of \eqref{eq_model_intro} for this problem and establish an explicit lower bound on the maxmin expected utility attained by its solution. The investor chooses the quantile mixture that best reproduces the return quantiles of the portfolio she would hold if she had full confidence in her reference model, subject to her portfolio weights remaining in a ball around those holdings. The radius that maximizes the bound depends on $\varepsilon$ and is independent of risk aversion, capturing her degree of confidence in the reference model. Going further, we use the influence-function approach of \cite{Ichimura2022} to show that the same arguments apply to nonlinear criteria such as mean--expected shortfall, up to a first-order approximation for small $\varepsilon$. When the reference model is itself estimated from return data, our econometric method can be applied to make a portfolio choice more robust to misspecification of dependence. By estimating the portfolio shares for different degrees of ambiguity, an investor can use past returns to select the adjustment to her reference holdings that brings realized risk closest to a given target. We illustrate this idea with an investor who maximizes expected returns subject to an expected shortfall constraint, taking a Gaussian DCC-GARCH model \citep{engle2002dynamic}, whose innovations impose symmetric dependence despite the stronger downside comovement documented in US equities, for the 49 Fama--French industry portfolios as the reference specification and re-solving the problem every five trading days between January 2000 and May 2025. For an expected shortfall target of 2.5\%, the portfolio chosen under the reference model misses the risk-return tradeoff, with realized expected shortfall roughly twice the nominal target. A probability-of-misspecification $\varepsilon$ selected in real time by a rolling-window backtest (0.6\% on average) lowers it to 2.8\%, with lower average returns (5.1\% against 13.3\% per year) but an essentially unchanged Sharpe ratio (0.83 against 0.81). The adjustment is due equally to changes in the composition of risky assets and in the share of the portfolio invested in the risk-free asset. 

Our second application illustrates how quantile mixtures arise in a \emph{dynamic} decision problem under dependence ambiguity aversion, and how they can serve as an input to structural estimation.  We introduce the Huber-type ambiguity on dependence structure discussed in the previous application in the textbook consumption-based asset pricing model \citep[e.g.][]{Hansen1983}. We show that the resulting maxmin problem is time consistent and admits a recursive formulation, and that, by the same logic as in the first application, the worst case is attained when asset returns and income growth are perfectly positively dependent. This provides an extension of dependence ambiguity from static \cite[e.g.][]{epstein2019ambiguous} to dynamic settings, which we believe is a contribution of independent interest. Indeed, our formulation yields a model in which adverse scenarios receive a higher pricing weight without a preference for early resolution of uncertainty (as in \cite{epsteinZin}), that is not nested in multiplier preferences \citep{hansen2001robust}, and in which, unlike in \cite{ju2012ambiguity}, the adverse scenario is selected endogenously rather than taken as a primitive (see Supplemental Appendix \ref{Dynamic_Comparision} for a detailed comparison with existing models). 

From the solution of the dynamic model we derive a closed-form pricing restriction, which holds in a log-linear approximation and exactly under lognormality (in the reference model), for portfolios whose returns are lognormal in the adverse scenario. Their expected excess return reflects the usual covariance with consumption growth and, in addition, their volatility in the adverse scenario, with weights attached to the latter reflecting a combination of the probability-of-misspecification $\varepsilon$ and the marginal utility of consumption in the adverse event. Even though portfolios of this kind are not directly observable, constructing them is a problem of the form of \eqref{eq_model_intro}.  We illustrate this using 165 stocks and 205 quarterly observations. In a deliberately parsimonious specification, an adverse scenario with estimated probability $\varepsilon = 3.2\%$ receives a weight of 19.2\% in the stochastic discount factor, and the implied coefficient of relative risk aversion falls from 181.45 to 9.00, close to the value obtained under a calibrated rare-disaster benchmark 7.31 of \cite{barro2006rare}  (with external disaster data), but with milder and more frequent consumption drops in the adverse state than what would be implied by the rare-disaster benchmark. 

Our last application illustrates how our inferential tools can be used in causal inference, in the setting of the Distributional Synthetic Controls of \cite{Gunsilius2023}, where they allow us to construct confidence region for counterfactual quantiles, and to assess the plausibility of the research design. We also show that the estimator's finite-sample properties can be further improved by optimally weighting the over-identifying restrictions and selecting an appropriate tuning parameter for the regularization. We illustrate these results in an empirical exercise examining the distributional effects of a large-scale environmental disaster, the 2019 Brumadinho dam rupture in  Brazil, on the local wage distribution. The simple plug-in analog of the population version of the original method, which does not optimally weight the over-identifying restrictions, produces substantially wider confidence intervals and a worse pre-treatment fit, as measured by both the J-statistic and by checking for ``pre-trends'' using holdout data, than the optimally weighted version. Using the optimally weighted version of our estimator, we find statistical evidence that the disaster generated substantial and heterogeneous effects across the wage distribution and over time. We first observe the replacement of middle-paying jobs by low-wage employment in 2019, but by 2021 the observed distribution first-order stochastically dominates its counterfactual, indicating an overall increase in wages.

\paragraph{Structure of the paper} The remainder of the paper is organized as follows. Section \ref{examples} formally defines quantile mixture models and illustrates how these naturally appear in a range of economic problems. Section \ref{estimator} introduces our generalized L-moment estimation method for mixture weights, whereas Section \ref{statistical_theory} discusses our distributional theory and the resulting inference methods. Section \ref{applications} illustrates our estimation and inference methods in three empirical applications that bring the examples in Section \ref{examples} to the data. Finally, Section \ref{conclusion} concludes. Proofs of the main results in the paper, as well as additional theoretical results and further details on the empirical applications are available in the \hyperref[supplemental_appendix]{Supplemental Appendix}.

\paragraph{Notation}
If $x$ is an $s \times 1$ vector, $\lVert x \rVert_p$ denotes the $L_p$ norm on $\mathbb{R}^s$, where $p \in [1,\infty]$. We reserve $\lVert s \rVert$ for the $L_2$ norm, i.e. we take $\lVert s \rVert\coloneqq \lVert s \rVert_2$. For a $k \times s$ matrix $A$, $\lVert A \rVert_p$ denotes the operator norm  induced by the $L_p$ norm on $\mathbb{R}_s$ and  $\mathbb{R}^k$, i.e. $\lVert A \rVert_p \coloneqq \sup_{x \in \mathbb{R}^s: \lVert x \rVert_p \leq 1}\lVert A x\rVert_p$. Similarly to the vector-case, the symbol $\lVert A \rVert$ is reserved for the spectral norm, i.e. we take $\lVert A \rVert\coloneqq \lVert A \rVert_2$. For a Lebesgue-integrable function $f: [a,b] \mapsto \mathbb{R}$ and some interval $[c,d] \subseteq [a,b]$, we define $\lVert f \rVert_{L^2[c,d]} := \sqrt{\int_{c}^d f(x)^2 dx}$.
\section{Definition and Examples}
\label{examples}
This section formally defines quantile mixture models and provides several examples to illustrate their applicability.
\subsection{Definition}
\label{sec_def_quant}
In this section, we define a quantile mixture model. We begin by recalling the definition of a quantile function.

\begin{definition}
A function $Q: [0,1] \mapsto \mathbb{R} \cup \{-\infty, \infty\}$ is a \emph{quantile function} if it is nondecreasing and continuous on the left.
\end{definition}

As is well known, given a distribution function $F : \mathbb{R} \mapsto [0,1]$, the \emph{generalized inverse}

$$Q_F(u) \coloneqq \inf \{ x \in \mathbb{R} : F(x) \geq u \} \, , \quad u \in [0,1] \, .$$
defines a quantile function. We are now ready to define a quantile mixture. 

\begin{definition}
    Given a family of \textit{quantile functions} $\{Q_\theta: \theta \in \Theta\}$ indexed by a measurable space $(\Theta, \Sigma)$, and a signed measure $\mu$ on $(\Theta, \Sigma)$, the map:

    $$Q_\mu(u) \coloneqq \int Q_\theta(u) \mu(d\theta) \, , u \in [0,1] \, ,$$
    defines a \emph{quantile mixture} if $Q_\mu(u)$ exists as an extended real number for every $u \in [0,1]$ and the resulting $Q_\mu$ is a quantile function.
\end{definition}

A quantile mixture combines a family of quantile functions through a signed measure $\mu$. Notice that our definition imposes that the resulting mixture is itself a quantile function, which is a desirable feature in our main applications. We also remark that, if $\mu$ is a \emph{measure}, then any well-defined $Q_\mu$ is necessarily a quantile mixture.

\begin{definition}
    A quantile mixture model is a pair $(\mathcal{G}, \mathcal{M})$, where $\mathcal{G}$ is a family of quantile functions indexed by a measurable space $(\Theta, \Sigma)$, and $\mathcal{M}$ is a subset of $$\{\mu \text{ is a signed measure on } (\Theta, \Sigma) : Q_\mu \text{ is a quantile function} \} \, .$$ 
\end{definition}

A quantile mixture model is defined by a family $\mathcal{M}$ of candidate measures such that every $\mu \in \mathcal{M}$ yields a valid quantile mixture $Q_\mu$. In the following subsections, we provide examples of families $\mathcal{G}$ and $\mathcal{M}$ that arise naturally in some economic problems.

\subsection{Maxmin portfolio optimization}
\label{maxmin_portfolio}

Consider an investor with access to $J$ assets over which to distribute her initial wealth $\ell > 0$. We denote by $\boldsymbol{X}$ a random vector taking values in $\mathbb{R}^J$ and such that each entry $\boldsymbol{X}_j$ denotes the return of the $j$-th asset. We assume that the investor knows the marginal probability law of each asset return, $\mathbb{P}_j$, but is ambiguous about the dependence structure between assets. Specifically, we assume that the researcher posits a reference specification $P^0$ for the (joint) distribution of  $\boldsymbol{X}$, but wishes to remain robust against misspecification of such structure. For a given $\epsilon \in [0,1]$, she thus considers an enlarged set of alternative probability measures 

$$\mathcal{H}_\epsilon = \{(1-\epsilon)P^0 + \epsilon H: H \in \mathcal{P}(\mathbb{R}^J), H\circ \pi_j^{-1} = \mathbb{P}_j, j=1\ldots J  \}\, ,$$
where $\mathcal{P}(\mathbb{R}^J)$ is the set of probability measures on $(\mathbb{R}^J, \mathcal{B}(\mathbb{R}^J))$, and $\pi_j$ is the projection map onto the $j$-th coordinate. The set $\mathcal{H}_\epsilon$ captures a subset of deviations from the reference specification $P^0$ such that, with probability $\epsilon$, returns are drawn from an alternative distribution $H$. This distribution shares the same marginals with $P^0$, but may specify an alternative dependence structure.  This formalizes an ambiguity set capturing the idea that, in ``extreme'' scenarios, it may be easier to recover the return distribution than the dependence structure (\cite{epstein2019ambiguous}, \cite{Cheung2013}).

We assume that the investor has a concave utility function over final wealth given by $v$, and is a max-min expected utility maximizer. Specifically, she chooses portfolio weights $w^*_\epsilon$ so as to solve:

$$w^*_\epsilon \in \operatorname{argmax}_{w\in \Delta^{J-1}} \inf_{P \in \mathcal{H}_\epsilon}\int v(\ell (w \cdot x)) P(d x) \, ,$$
where $\Delta^{J-1}$ is the unit simplex.T he nonnegativity constraint rules out short sales, though it is not difficult to modify the setup to allow these (see Remark \ref{remark_no} below).

In the lemma below, we provide a characterization for the inner infimum.

\begin{lemma}
\label{lemma_portfolio_inf}
    Suppose that the marginals $\mathbb{P}_j$ have finite first moment. We then have that the inner infimum is achieved at $P^*_\epsilon = (1-\epsilon) P^0 + \epsilon P^C $, where the $P^C$ is the joint distribution given by:
    $$P^C(A) = \int_0^1 \mathbf{1}\{(Q_1(u), \ldots ,Q_J(u))\in A\} du\, ,\quad  A \in \mathcal{B}(\mathbb{R}^d) \, ,$$
    with $Q_j$ denoting the quantile function of $\boldsymbol{X}_j$.
    \begin{proof}
        See Supplemental Appendix \ref{proof_portfolio_inf}.
    \end{proof}
\end{lemma}

The above lemma shows that the infimum in the maxmin optimization is attained in a setting where the researcher posits that, with probability $\epsilon$, returns are drawn from a distribution that exhibits perfect positive dependence among coordinates. Intuitively, this captures a worst-case scenario where all uncertainty comes from aggregate shocks, with no room for idiosyncratic risk.

Using Lemma \ref{lemma_portfolio_inf}, one may rewrite the optimization program as maximizing:

\begin{equation}
\label{solved_minimax}
 \mathcal{V}(w) \coloneqq  (1-\epsilon) \int v(\ell (w\cdot x)) P^0(dx) + \epsilon \int v(\ell(w\cdot x)) P^C(dx).
\end{equation}
Program \eqref{solved_minimax} may be difficult to optimize in practice. We thus consider bounding $\mathcal{V}(w)$ from below, in order to find surrogate programs that may be easier to solve, and still provide nontrivial risk guarantees. Let $C_0 = \int v(\ell (w_0^* \cdot x)) P^0(dx)$ be the value attained under the program without ambiguity, where $w_0^*$ denotes the optimal choice of portfolio weights in the absence of ambiguity. We consider the following lower bound to $\mathcal{V}(w)$:
{\small
\begin{equation}
\label{lower_minimax}
\mathcal{V}(w) \geq  (1-\epsilon) C_0 +  (1-\epsilon) \left( \int v(l (w \cdot x)) {P}^0(dx) - \frac{(1-2\epsilon)}{(1-\epsilon)}C_0 \right) - \epsilon \delta \sqrt{\int_0^1(Q^*(u) - w \cdot \boldsymbol{Q}(u))^2du} \, , 
\end{equation}
}where $Q^*$ is the quantile function of $w^*_0 \cdot X$ under $P^0$; $\boldsymbol{Q}(u) = (Q_1(u),Q_2(u),\ldots, Q_J(u))'$; and $\delta_0$ is a curvature parameter defined as:

$$\delta  := l\sup_{w \in \Delta^{J-1}}\sqrt{\int_0^1 v^+(w\cdot x)^2 P^0(dx)\lor \int_0^1 v^+(w\cdot x)^2 P^C(dx)}\,,$$ with $v^+$ denoting the right-derivative of $v$.

Maximizing the lower bound in \eqref{lower_minimax} as a surrogate to solving the more difficult optimization problem \eqref{solved_minimax} has a rather a intuitive interpretation. Indeed, when $\epsilon < 1/2$, the program is equivalent to finding weights that are able to best reproduce, in the $L^2[0,1]$-norm, the quantile function $Q^*$ of the optimal portfolio $w^*_0$ under the reference specification $P^0$ \emph{in the worst-case scenario $P^C$ for the dependence structure}, subject to the constraint that the expected utility of adopting such weights in the reference case $P^0$ is at least a fraction  $\frac{1-2\epsilon}{1-\epsilon}$ of the maximum pay-off $C_0$ under $P^0$. The Lagrange multiplier of this constraint is governed by $\frac{(1-\epsilon)}{\delta \epsilon}$. As $\epsilon \downarrow 0$, more weight is attached to guaranteeing an increasing fraction of $C_0$ under the reference specification $P^0$, and less weight is attached to reproducing $Q^*$ in the worst-case scenario.

Since evaluating the constraint in the optimization may be difficult in practice, we consider the alternative optimization program:
\begin{equation}
    \label{qmm_portfolio}
\min_{w \in \Delta^{J-1}: \sqrt{(w-w_0^*)'\mathbb{E}_0[XX'](w-w_0^*)}\leq \phi} \int_0^1 (Q^*(u)- w\cdot \boldsymbol{Q}(u))^2 du, 
\end{equation}
for a given radius $\phi>0$, with $\mathbb{E}_0$ denoting expectations under $P^0$. Program \eqref{qmm_portfolio} is a convex optimization program with a quadratic constraint, which is rather tractable computationally. Moreover, it is not difficult to see that, since $v$ is concave:
$$ \sqrt{(w-w_0^*)'\mathbb{E}_0[XX'](w-w_0^*)} \leq \phi \implies \left|\int v(l (w \cdot x)) {P}_0(dx) - C_0\right| \leq \delta {\phi}\, .$$

As a consequence, we are able to provide guarantees on the minimum risk $V(\omega)$ by carefully specifying the constant $\phi$. Indeed, denoting by $\tilde{w}_\phi$ a solution to \eqref{qmm_portfolio}, we obtain from \eqref{lower_minimax} that:
\begin{equation}
    \label{eq_qmm_bound}
\mathcal{V}(\tilde{w}_\phi) \geq C_0 -\delta (1-\epsilon) {\phi} - \epsilon \delta \sqrt{\int_0^1(Q^*(u) - \tilde{w}_\phi \cdot \boldsymbol{Q}(u))^2du} \, ,
\end{equation}
which provides us with a method to tune $\phi$ as a function of $\epsilon$ so as to maximize the lower bound, thus yielding a $\phi^*$ that should satisfy:

\begin{equation} \label{eq_phi_eps}
\frac{(1-\epsilon)}{\epsilon}=-\frac{d }{d\phi }\sqrt{\int_0^1(Q^*(u) - \tilde{w}_\phi \cdot \boldsymbol{Q}(u))^2du}\Bigg|_{\phi=\phi^*}\, .    
\end{equation}

Importantly, the optimal choice of $\phi$ is invariant to the value of $\delta$ in our formulation, thus providing risk guarantees for any concave preference over wealth such that the corresponding curvature parameter $\delta$ is finite. In addition, if $\delta$ is known, then formulation \eqref{eq_qmm_bound} enables researchers to lower bound the risk $\mathcal{V}(\tilde{w}_{\phi^*})$ of adopting $\tilde{w}_{\phi^*}$ under ambiguity, relative to the optimal value of the program in the absence of ambiguity $C_0$.

From the perspective of quantile mixtures, program \eqref{qmm_portfolio} amounts to finding a quantile mixture approximation to $Q^*$, where $\mathcal{Q} = \{ Q_j: j=1,\ldots, J\}$ and $\mathcal{M}_\phi = \{w \in \Delta^{J-1}: \sqrt{(w-w_0^*)'\mathbb{E}_0[XX'](w-w_0^*)}<\phi \} $.

\begin{remark}[Relaxing the no-short selling constraint]
\label{remark_no}
While program \eqref{qmm_portfolio} was derived under the assumption of nonnegative weights -- which in principle excludes the possibility of short positions on some of the assets -- it is easy to adapt our environment to allow for short sells. For example, suppose that it is possible to hold a negative position, up to some fraction $c$ of wealth, in the first asset. To accommodate this in our setting, one can add a new asset to the problem, $\tilde{X}_{J+1}$, which is equal to $-X_1$. One then includes the constraints that $c\geq w_{J+1}\geq 0$ and $w_{1} w_{J+1}=0$ to the problem, and modifies the budget constraint to $\sum_{j=1}^J w_j - w_{J+1} = 1$. All the derivations proceed as in the case presented in the main text.\footnote{Importantly, observe that the quantile function of asset $J+1$ can be written as $Q_{J+1}(u) = - Q_{1}(1-u)$. Consequently, for short sells, one considers a setting where uncertainty is perfectly negatively associated with long positions.}
\end{remark}

\begin{remark}[More general functionals] 
Even though we derived our maxmin formulation under the assumption that agents are expected utility maximizers, it is not difficult to extend our approach to preferences that may be represented as nonlinear functionals of the distribution of asset returns $w \cdot X$, provided that these preserve second-order stochastic dominance.\footnote{In Econometrics, these functionals are sometimes referred to as $D_2$-functionals (e.g. \citet{Fan2010} and \citet{Stoye2010}). }  This may be interesting in its right, as it allows us to accommodate preferences over expected shortfall.  In this case, our formulation should be seen as providing control over a linear approximation to the risk measure, which is approximately correct as $\epsilon \to 0$. See Supplemental Appendix \ref{supp_maxmin} for details.
    
\end{remark}

\subsection{Consumption-based asset-pricing under tail-risk} \label{CCAPM_section}

We consider a variation of the textbook consumption-based asset pricing model \citep{Hansen1983}, where we allow for ambiguity with respect to the distribution of asset returns. Consider a representative agent with CCRA preferences, $U(c) = \frac{c^{1-\gamma}- 1}{1-\gamma}$, over per-period consumption $c$  and discount factor $\beta \in (0,1)$. The agent is subject to a real income stochastic process $\{Y_\tau\}_{\tau \in \mathbb{N}}$, and can allocate resources to $J$ assets, whose prices, $P_{j,\tau}$, evolve stochastically over time. We assume that income growth, $R_{y,\tau} = \frac{Y_\tau}{Y_{\tau-1}}$, and asset returns, $R_{j,\tau} = \frac{P_{j,\tau}}{P_{j,\tau-1}}$, $j=1,\ldots, J$, evolve independently over time. Similarly to the previous section, there is ambiguity in the sense that, at each period $\tau \in \mathbb{N}$, with probability $\epsilon$, income growth and asset returns are drawn from a distribution $H^t$ whose marginals coincide with the agent's reference specification, $P^0_\tau$, but with a possibly different dependence structure. With the remaining probability $(1-\epsilon)$, income growth and asset returns are drawn from the reference specification $P^0_\tau$.

Fix an initial period $t \in \mathbb{N}$. We assume that the agent is a maxmin expected utility maximizer, in the following sense. Let $W_t$ denote the initial wealth of the agent at $t$. Denote by  $\boldsymbol{q}_\tau$ a $J\times 1$ vector with the $j$-th entry denoting the amount of consumption invested in asset $j$ by period $\tau \in \mathbb{N}$; and $\boldsymbol{1}$ is a $J \times 1$ vector of ones. For  $\tau \in \mathbb{N}$,  let $\mathcal{I}_\tau$ denote the information set at period $\tau$, which consists of the $\sigma$-algebra generated by the random variables representing asset returns and consumption growth in the first $\tau$ periods.  We can write the problem faced by an investor at period $t$ as choosing the $\mathcal{H}_t$-measurable set of asset holdings at $t$, $q^*_t$, such that, for some sequence of future holdings $(\tilde{q}_\tau)_{\tau > t}$, $(q^*_t,(\tilde{q}_\tau)_{\tau > t}) $ is the maximizer of:

\begin{equation}
    \label{eq_sup}
\sup_{ (\boldsymbol{q}_\tau)_{\tau\geq t} \in \prod_{\tau=t}^\infty \mathcal{M}_+^{{J}}(\mathcal{I}_{\tau}) } \inf_{P \in \mathcal{H}_{\epsilon|t}^\otimes } \int \left(\sum_{\tau=t}^\infty \beta^{\tau-t} u(C_\tau) \right) dP\, ,
\end{equation}
subject to the constraints that:
$$ C_t = W_t + Y_t -  \boldsymbol{q}_t \cdot \boldsymbol{1}  $$
and, for $\tau > t$:

$$C_{\tau}  = \boldsymbol{q}_{\tau - 1} \cdot \boldsymbol{R}_\tau^a + Y_{\tau - 1} R_{y,\tau} - \boldsymbol{q}_\tau \cdot \boldsymbol{1} \, ,$$
with $\boldsymbol{R}_\tau^a$ denoting the random vector that stacks the returns of the $J$ assets at period $\tau$, and $\mathcal{M}_+^{{J}}(\mathcal{I}_\tau)$ denoting the set of  $\mathcal{H}_\tau$-measurable random vectors taking values on $\mathbb{R}^J_+$. In our problem the ambiguity set $\mathcal{H}_{\epsilon|t}^\otimes$ is the set of product measures:
$$\mathcal{H}_{\epsilon|t}^\otimes = \{ \otimes_{s \in \mathbb{N}\setminus\{1,2,\ldots, t\}}P_s: P_s \in \mathcal{H}_\epsilon^s, \,  \forall s\geq t+1\}\, ,$$
where, for every $s \geq t+1$:
$$ \mathcal{H}_\epsilon^s = \{(1-\epsilon)P^0_s + \epsilon H: H \in \mathcal{P}(\mathbb{R}^{J+1}), H\circ \pi_j^{-1} = \mathbb{P}_{j,s}, j=1\ldots J +1  \}\, ,$$
with $\mathbb{P}_{j,s}$ denoting the marginal law of asset return $j$ at period $s$ , for $j \leq J$, and income growth, for $j=J+1$. This formulation captures the fact that there is not any ambiguity concerning serial independence of returns and their marginal distributions at each period, though there is ambiguity concerning their contemporaneous dependence.

In Supplemental Appendix \ref{app_optimality_principle_ambiguity}, we show the value defined by \eqref{eq_sup} satisfies an optimality principle,\footnote{Observe that our formulation of the problem faced by the agent at the start of a period explicitly accommodates the possibility of time-inconsistency induced by ambiguity, though we then show in the Supplemental Appendix that this is not the case.} which then allows us, by adopting a similar reasoning to the previous section, to show that the infimum is attained at the infinite product of the measures $(1-\epsilon)P^0_s+\epsilon P^C_s$ over the joint distribution of asset returns and consumption growth, where $P^C_s$ denotes the comonotone dependence structure of asset returns and income growth at a given period $s$, as in Lemma \ref{lemma_portfolio_inf}. This allows us to apply standard optimization arguments to show that asset returns held in equilibrium satisfy the Euler equation: 

\begin{equation}
\label{eq_foc_pricing}
  \int R_{c,t+1}^{-\gamma} R_{j,t+1} [(1-\epsilon)dP^0_{t+1} + \epsilon dP^C_{t+1}] = \frac{1}{\beta}\, , 
\end{equation}
with $R_{c,t+1}$ denoting the random variable representing consumption growth.

Next, we impose two assumptions concerning consumption growth and the reference model $P_0$:

\begin{assumption}[Consumption policy function]
\label{ass_policy}
The optimal policy functions on consumption is such that: 

$$R_{c,t+1} = g_{t+1}(\boldsymbol{R}^a_{t+1}, R_{y,t+1})\, ,$$
for a nondecreasing and continuous function $g_{t+1}: \mathbb{R}^{J+1} \mapsto \mathbb{R}$.
\end{assumption}

\begin{assumption}
\label{ass_econometrician_knowledge}
    The econometrician knows the covariance structure of $(\log(R_{c,t+1}), \log(\boldsymbol{R}^a_{t+1}))$ under $P^0_{t+1}$. She knows the marginal distributions of asset returns $\boldsymbol{R}^a_{t+1}$, and that the marginal distribution of $\log(R_{c,t+1})$ under $P^C_{t+1}$ belongs to a known location-scale family $\mathcal{F}$.
\end{assumption}

Assumption \ref{ass_policy} constrains consumption growth to be a monotone function of asset returns and income growth. This assumption may be rationalized under additional assumptions on the economic environment, which, following a long tradition in the Asset Pricing literature, we remain agnostic about. Observe that, if this Assumption holds for every possible $t$, then, under our stated assumptions on asset returns and income growth, it follows that log-consumption is an I(1) process, a feature which is known not to be rejected on the data.

Assumption \ref{ass_econometrician_knowledge} states that the econometrician knows the covariance structure between log-consumption growth and log-asset returns under $P^0_{t+1}$, as well as the marginal distribution of asset returns under $P^0_{t+1}$ (and, as a consequence, under $P^C_{t+1}$ as well). She also knows that the distribution of $\log(R_{c,t+1})$ under the comonotone specification $P^C_{t+1}$ for asset returns and income growth belongs to a known location-scale family $\mathcal{F}$. Importantly, the researcher need know neither the mean nor the variance of  $\log(R_{c,t+1})$  in the extreme scenario given by $P^C_{t+1}$. 

Let $\boldsymbol{Q}_{t+1}(u)$ be a $J\times 1$ vector stacking the quantile functions of the $J$ assets returns at period $t+1$.  The next proposition shows that if there exists a vector of weights $\boldsymbol{w} \in \Delta^{J-1}$ such that the random variable $\log(\boldsymbol{w} \cdot \boldsymbol{Q}_t(U))$, $U \sim U[0,1]$, belongs to $\mathcal{F}$, then it is possible to use the returns of this portfolio to recover information on $\gamma$:

\begin{proposition}
\label{prop_asset_pricing}
    Suppose that Assumptions \ref{ass_policy} and \ref{ass_econometrician_knowledge} hold, that there exists, among the assets held in equilibrium, a risk-free asset with return $R_{f,t+1}$ known at $t$; and that there exists a portfolio $\boldsymbol{w} \in \Delta^{J-1}$ loading only on assets held in equilibrium such that $u \mapsto \log(\boldsymbol{w}  \cdot \boldsymbol{Q}_{t+1}(u))$ is a quantile function generated by a distribution function $F^*$ in the family $\mathcal{F}$. It then follows that, in a log-linear approximation:
    $$\frac{\boldsymbol{w} \cdot\int  \boldsymbol{R}^a_{t+1} dP^0_{t+1}}{R^f_{t+1}} \approx \frac{1}{\left(k_{1-\epsilon}\exp(-\gamma \operatorname{cov}_0(\log(R_{c,t+1}), \log(\boldsymbol{w}\cdot \boldsymbol{R}^a_{t+1} )) )+ k_\epsilon \exp( -\gamma \sigma_{F^*} \tilde{\sigma}_c) \right)}\, ,
 $$
    where $\operatorname{cov}_0(\log(R_{c,t+1}), \log(\boldsymbol{w}\cdot \boldsymbol{R}^a_{t+1}))$ denotes the covariance structure under the reference specification $P^0_{t+1}$; $\sigma_F^*$ is the standard deviation of  $F^*$,  $\tilde{\sigma}_c$ is the standard deviation of log-consumption growth under $P^C_{t+1}$, and $k_\epsilon + k_{1-\epsilon}=1$, with:

\begin{equation}
\label{eq_asset_pricing_equation}
   \kappa_\epsilon \coloneqq \frac{  \epsilon \int  \left(R_{c,t+1} \right)^{-\gamma} dP^C_{t+1}}{  (1-\epsilon) \int  \left(R_{c,t+1}\right)^{-\gamma} dP^0_{t+1} + \epsilon\int  \left(R_{c,t+1}\right)^{-\gamma} dP^C_{t+1}}\, .
\end{equation}

Moreover, the log-linear approximation is exact if $R_{c,t+1}$ and $\boldsymbol{w}\cdot \boldsymbol{R}^{a}_{t+1}$ are jointly lognormally distributed under $P^0_{t+1}$ and if $\mathcal{F}$ is the family of normal distributions on $\mathbb{R}$.

   \begin{proof}
       See Supplemental Appendix \ref{proof_asset_pricing}.
   \end{proof}
\end{proposition}

Proposition \ref{prop_asset_pricing} shows that, if one finds portfolio weights $\boldsymbol{w}$ such that the quantile mixture $\boldsymbol{w} \cdot \boldsymbol{Q}_t$ belongs to the class $\{\exp \circ  \  Q_F: F \in \mathcal{F}\}$, then it is possible to find a formula to price the excess return of this portfolio under the reference specification. As we show in our empirical application in Section \ref{sec_ambiguity_risk_aversion}, it is possible to use the above formula in order to estimate $(\gamma, \tilde{\sigma}_c, \kappa_\epsilon)$.  Importantly, our pricing formula implies that, if the variance of log-consumption in the comonotone copula ($\tilde \sigma_c^2$) is higher than the variance in the base model, then allowing for $\kappa_\epsilon > 0$ when backing $\gamma$ from the data should result in a smaller estimate of the risk-aversion parameter than in standard approaches that set $\kappa_\epsilon = 0$. 

\begin{remark}[Comparison with existing models in the literature]
Supplemental Appendix \ref{Dynamic_Comparision} provides a detailed comparison of our model with existing asset pricing approaches available in the literature that aim to rationalize the equity premium puzzle or incorporate ambiguity in the analysis. We begin by showing that the agent in our model does not exhibit the preference for early resolution of uncertainty found in models with \cite{epsteinZin} preferences. Next, we show  that our specification is not nested in other recursive models of ambiguity aversion in the literature. Indeed, since the mixture $(1-\varepsilon) P^0 + \varepsilon P^C$ is not, in general, absolutely continuous with respect to $P_0$,\footnote{Indeed, except in ``rank-defficient'' baseline models $P^0$, the support of $P^C$ is contained in a lower-dimensional manifold than where $P^0$ is supported, in which case one is able to find an event $A$ such that $P^0(A)=0$ and $P^C(A) > 0$.} an agent with multiplier preferences like those in \cite{hansen2001robust} would never choose as if the worst-case distribution were this mixture. Finally, although the mechanism is similar to that in \cite{ju2012ambiguity}, meaning the agent increases the pricing weight of adverse scenarios, $P_C$ is endogenously selected through adversarial minimization, thus is not taken to be a primitive. 
\end{remark}

\subsection{Distributional synthetic controls}

Consider a population of $J+1$ units. Let $Q_{j,t}$ denote the quantile function of the distribution of an outcome of interest in unit $j$ at period $t$. For example, $Q_{j,t}$ may denote the quantile function of the wage distribution in state $j$ at year $t$, with $(J+1)$ being the number of states in the country of analysis. Suppose that a policy is implemented at state $j=0$ beginning at period $t^*$. \cite{Gunsilius2023} provides conditions under which, if there exists a set of weights $(w_j^*)_{j=1}^J$ such that:
\begin{equation}
\label{eq_dsc_match}
    Q_{0,t^*-1} = \sum_{j=1}^J w_j^* Q_{j,t^*-1} \, ,
\end{equation}
then the quantity,

$$\tilde{Q}_{0t} \coloneqq \sum_{j=1}^J w_j^* Q_{jt}, \quad t \geq t^* \, , $$
yields a valid counterfactual for the quantile function at $j=0$ in the absence of treatment. Such \emph{distributional synthetic controls} (DSCs) may be used to assess the effect of policies on the entire distribution of an outcome of interest. Notice that, under the assumptions of \cite{Gunsilius2023}, the counterfactual quantile function belongs to a quantile mixture model. 

\subsection{Tail approximation}
\label{tail_approximation}

Our final application consists in situations where one wishes to learn patterns of a given quantile function $Q$ over an interval $[\underline{u},\overline{u}]$ in order to construct reliable estimates of $Q$ at extreme quantiles. These types of exercises are popular in Value-at-Risk estimation \citep{Wang2012,Wang2013}. While past work has discussed the use of \emph{finite-dimensional} quantile mixtures for tail estimation \citep{Karvanen2006,Gourieroux2009,peng2026mixture}, Supplemental Appendix \ref{app_tail} illustrates through examples that, by considering \emph{infinite-dimensional} classes $\mathcal{G}$ of mixed quantile functions, one is able to approximate any ``smooth'' quantile function $Q$ arbitrarily well by a quantile mixture in the $L^p$ norm, in sub-intervals of $[0,1]$. We provide approximation results for both unconstrained (possibly signed) classes of mixing measures $\mathcal{M}$, as well as for a scenario where $\mathcal{M}$ is constrained to be a proper measure. This showcases that quantile mixtures may offer a powerful tool in approximation problems, especially when one wishes to flexibly learn features from central quantiles and then extrapolate these. It also highlights the importance of the statistical theory to be developed in the following sections: for flexible approximation, quantile mixtures models with ``complex'' $\mathcal{G}$ are often required, which implies that estimation should allow for the number of mixed components to be large relative to sampling uncertainty, in which case some degree of regularization is often desirable.

\section{Proposed estimator}
\label{estimator}

In this section, we introduce an estimation procedure for quantile mixture models. Specifically, given a sample estimator $\hat{Q}_n$ of a target quantile function $Q$, we propose to estimate mixture weights by matching a set of ``moments'' of $\hat{Q}_n$ through ``moments'' of a mixture of a set of basis functions. Specifically, we propose to solve:

{\small
\begin{equation}
\label{eq_estimator}
    \begin{aligned}
        \hat{\theta}_n \in \operatorname{arg inf}_{\theta \in \Theta_p}\left(\int_{\underline{u}_n}^{\overline{u}_n} (\hat{Q}_n(u) - \theta'\boldsymbol{J}_{p,n}(u))\boldsymbol{P}_L(u) du\right)'W_{L,n}\left(\int_{\underline{u}_n}^{\overline{u}_n} (\hat{Q}_n(u) - \theta'\boldsymbol{J}_{p,n}(u))\boldsymbol{P}_L(u) du\right) \, ,
    \end{aligned}
\end{equation} }

\noindent where $\boldsymbol{J}_{p,n}(u) = (J_{1,n}(u), J_{2,n}(u), \ldots J_{p,n}(u))'$ is a vector of $p$ quantile functions; $\Theta_p$ is a convex subset of $\mathbb{R}^p$; $\boldsymbol{P}_L(u) = (P_{1}(u), P_{2}(u), \ldots, P_{L}(u))'$ is a vector of $L$ quantile weighting functions, with $\{P_l\}_{l \in \mathbb{N}}$ forming an orthonormal basis on $L^2[0,1]$; $W_{L,n}$ is an $L \times L$ symmetric positive semidefinite weighting matrix; and $ 0 \leq \underline{u}_n < \overline{u}_n \leq 1$ are trimming constants. Although most of our results go through with an arbitrary orthonormal sequence $\{P_l\}_{l \in \mathbb{N}}$ on $L^2[0,1]$, in what follows, we shall consider the particular choice of $P_l = \sqrt{2l -1 }P^*_{l-1}$, where $ P^*_l$ denotes the $l$-th shifted Legendre polynomial on $[0,1]$, and the factor $\sqrt{2l-1}$ is included so $P_l$ has unit $L_2[0,1]$ norm.  

Estimator \eqref{eq_estimator} is a sieve-like version of the generalized method of L-moments (GMLM) estimator in \cite{alvarez2025inferencemodelparameterslmoments}. Introduced by \cite{Hosking1990}, the $r$-th L-moment of a distribution function $F$ is defined as $\lambda_r \coloneqq \int_0^1 Q_F(u) P^*_{r-1}(u) du$, with $P^*_{l}$ being the $l$-th shifted Legendre polynomial on $[0,1]$.  L-moments provide robust alternatives to standard moments; they also characterize any distribution function with finite first moment. In a correctly specified parametric model for $Q$, \cite{alvarez2025inferencemodelparameterslmoments} show that, under some conditions, an optimally-weighted GMLM estimator is asymptotically efficient as the sample size and the number of L-moments used in estimation ($L$) diverge. Moreover, by properly choosing $L$ as a function of the sample size, they show that it is possible to improve (in a mean-squared error sense) over maximum likelihood estimation in finite samples.\footnote{\citet{alvarez2025inferencemodelparameterslmoments} suggest one select $L$ by minimizing an estimate of a higher-order MSE expansion of a target estimand (see \citet{alvarez2024learningeffectssubsidiesbundled} for an alternative approach based on auxiliary data). They do point out, however, that, in simulations, the MSE of the resulting estimator is often quite robust to ``coarse'' (not fine tuning the) choices of $L$, and good performance can often be achieved by setting $L$ sufficiently large. In this paper, we do not focus on a method to tune $L$, and will generally set it as large as we can (given computational constraints) in particular applications.}$^{,}$\footnote{This approach to estimation has also been shown to produce efficient estimators in semiparametric models of treatment effects \citep[see][]{alvarez2024learningeffectssubsidiesbundled}.}

In light of its attractive statistical properties, we propose to use a GMLM approach in the estimation of quantile mixture models. Notice that, in our context, the estimator is rather intuitive: it amounts to finding mixture weights that minimize a weighted distance between the target's first $L$ sample L-moments and the mixture's implied L-moments. Moreover, we note that, in our setting, such an approach is highly advantageous from a computational point of view. Indeed, \eqref{eq_estimator} is a quadratic program with convex constraints, which can be solved efficiently. Possible choices of $\Theta_p$ include:
\begin{enumerate}
    \item \textbf{unconstrained mixtures:} $\Theta_p = \mathbb{R}^p$ ;
    \item \textbf{ridge regularization:} $\Theta_p = B_{(\mathbb{R}^p,\lVert \cdot \rVert_2)}(0, M)$ ;
    \item \textbf{lasso regularization:} $\Theta_p = B_{(\mathbb{R}^p,\lVert \cdot \rVert_1)}(0, M)$ ;
    \item \textbf{nonnegative weights:} $\Theta_p = \mathbb{R}^p_+$;  and
    \item \textbf{simplex weights:} $\Theta_p = \Delta^{p-1}$.
\end{enumerate}

In our setup, the quantile ``series'' functions $\boldsymbol{J}_{p,n}$ can be either nonstochastic, as in usual series estimation, or stochastic, as in distributional-synthetic-control-type applications. The weighting matrix $W_{L,n}$ is possibly estimated -- we discuss possible choices of weights later on. Finally, we allow for the possibility of trimming, by specifying constants $0 \leq \underline{u}_n < \overline{u}_n \leq 1$, as this may be useful in applications with heavy-tailed data and in some extrapolation exercises.

In the next sections, we provide a valid inferential theory on the estimands $\theta_{0,n}$ of $\hat{\theta}_n$, and functionals thereof,
in an asymptotic sequence where $n$ and (possibly) $p$ and $L$ diverge. To allow for divergence of both $p$ and $L$ as $n$ increases, we index these quantities to $n$, but keep this dependence in the notation omitted for conciseness. Our theory is purposefully generic, in order to accommodate the different types of applications we have in mind. Conceptually, we rely on strong approximations of the quantile function $\hat{Q}_n$ to a Gaussian process in order to approximate the distribution function of $\hat{\theta}_n$ with the distribution of a minimiser of \eqref{eq_estimator} where $\hat{Q}_n$ is replaced by a Gaussian random variable. Strong approximations of the empirical quantiles of a scalar sample with common marginal distribution have been derived in the iid setting by \cite{Csorgo1978}, and extended to the stationary mixing setting by \cite{Fotopoulos1994} and \cite{Yoshihara1995}. In Supplemental Appendix \ref{app_strong_yurinski}, we show that such approximations also hold for parametric and semiparametric (conditional) quantile estimators. These extensions are important, as they allow us to cover risk management applications where portfolio optimization is based on semiparametric models for the conditional distribution of asset returns.

\section{Statistical theory}
\label{statistical_theory}

In what follows, unless stated otherwise, all random variables are defined in the same probability space $(S, \mathcal{S}, \mathbb{P})$.

\subsection{Preliminaries}

We begin by clarifying the choice of regularization adopted in the inferential theory, the notion of uncertainty in the regularization parameter, and precisely defining our target estimand.

\subsubsection{Adopted regularization}
 We shall focus on a setting where $\Theta_n = \{w \in \mathbb{R}^p : (w-w_0)' A (w-w_0) \leq M_n\}$, for a center point $w_0 \in \mathbb{R}^p$, positive definite matrix $ A \in \mathbb{R}^{p \times p}$ and radius $M_n>0$. In this case, by duality, there exists a multiplier $\lambda_n > 0$ such that the estimator takes the form.

\begin{equation}
\label{eq_estimator_dual}
    \hat \theta_{\lambda,n} =  (\hat{\boldsymbol{J}}'\hat{W}_{L,n}\hat{\boldsymbol{J}} +\lambda_n  A)^{-1}(\hat{\boldsymbol{J}}'\hat{W}_{L,n}\boldsymbol{q}_n + \lambda_n {A}w_0)\, ,
\end{equation}
where $$\hat{\boldsymbol{J}} = \begin{bmatrix} \int_{\underline{u}_n}^{\overline{u}_n} J_{1,n}(u) \mathbf{P}^L(u) du  & \int_{\underline{u}_n}^{\overline{u}_n} J_{2,n}(u) \mathbf{P}^L(u) du & \ldots \int_{\underline{u}_n}^{\overline{u}_n} J_{p,n}(u) \mathbf{P}^L(u) du \end{bmatrix}\, ,$$ is the $L \times p$ matrix collecting the L-moments of the basis functions, and 
$$\boldsymbol{q}_n = \int_{\underline{u}_n}^{\overline{u}_n} \hat Q_n(u)\boldsymbol{P}^L(u) du$$ is the vector of empirical L-moments of $\hat Q_n$.

\subsubsection{Notion of uncertainty in the regularization parameter} In Sections \ref{sec_approximation} and \ref{sec_inference}, we focus on a setting where the researcher knows the Lagrange multiplier $\lambda_n$ of the ball restriction that defines her target population estimand. This implies that the resulting GMLM estimator based on such multiplier exhibits stochastic (over repeated samples) radius.  In Section \ref{section_stochastic_penalty}, we discuss how our results extend to inference along an asymptotic sequence where the researcher knows the radius $M$ that defines the population estimand -- and as a consequence, the estimator based on such $M$ exhibits a random (over repeated samples) multiplier $\lambda$ for a discussion on how our results extend to an asymptotic sequence where $M$ is nonstochastic, and thus the multiplier $\lambda$ is random.

\subsubsection{Definition of estimand} Formally, our target estimand is given by the oracle:

\begin{equation}
\label{eq_estimand}
    \theta_{0,n} \in \operatorname{arg inf}_{\theta \in \Theta_n^*} \lVert Q(\cdot) - \theta'\boldsymbol{J}_{n,p}^*(\cdot)\rVert_{L^2[\underline{u}_n,\overline{u}_n]} \, ,
\end{equation}
where $\boldsymbol{J}^*_{n,p}$ is the population analog of $\boldsymbol{J}_{n,p}$. {The parameter space $\Theta^*_n$ is given by the sphere $ \{w \in \mathbb{R}^p : (w-w_0)' A (w-w_0) \leq M(\lambda_n)\}$ where $M(\lambda_n)$ is the radius corresponding to a multiplier of $\lambda_n \geq 0$ in the dual formulation of \eqref{eq_estimand}.  } For the cases where basis are non-stochastic, $\boldsymbol{J}^*_{n,p} = \boldsymbol{J}_{n,p}$, but, more generally, there may be estimation error in the basis functions.

\subsubsection{Restrictions on target quantiles and weighting matrices}  
We consider the following high-level assumptions on estimation error of the target quantiles and the moment-weighting matrix and the adopted quantile basis functions.

\begin{assumption}[Existence of tight Gaussian Approximation]
\label{ass_gauss}
    There exists a sequence of zero-mean Gaussian processes, $B_{0,n}$, $n \in \mathbb{N}$, defined on $(S, \mathcal{S}, \mathbb{P})$ and indexed by $[0,1]$, such that, as $n \to \infty$:

    \begin{equation}   
    \sup_{u \in [\underline{u}_n,\overline{u}_n]}| \sqrt{n}(\hat{Q}_n(u) - Q(u)) - B_{0,n}(u)|  = O_{\mathbb{P}}(r_n) \, .
    \end{equation}
   with $r_n \to 0$. Moreover, this sequence of Gaussian processes is tight in $L^2_{[\underline{u}_n,\overline{u}_n]}$, in the sense that:

     $$\lVert B_{0,n} \rVert_{L^2_{[\underline{u}_n,\overline{u}_n]}} = O_{\mathbb{P}}(1)\, .$$
\end{assumption}

As briefly mentioned in the previous section, \cite{Csorgo1978} derived strong approximation results in the case where $\hat{Q}_n$ are empirical quantiles from a random sample with quantile function $Q$. In this case, under the assumptions of their Theorem 6, one may take $0= \underline{u}_n < \overline{u}_n=1$ and have $r_n = n^{-1/2} \log(n)^\alpha$ for some $\alpha > 0$.\footnote{The authors also have weaker results for trimming constants $\underline{u}_n$ and $\overline{u}_n$ that converge, respectively, to $0$ and $1$ at a rate. These may be used in the sample-size-dependent trimming case. } In this case, the Gaussian processes $B_{0,n}$ are zero-mean with common covariance kernel $\Gamma_0(i,j) = Q'(i)Q'(j)(i \land j  - ij)$, which shows the sequence is tight in  $L^2_{[\underline{u}_n,\overline{u}_n]}$. Supplemental Appendix \ref{app_strong_yurinski} shows how similar rates can be derived for parametric and semiparametric quantile estimators.

We also need to control the possible estimation error of the weighting matrix $W_{n,L}$.

\begin{assumption}[Estimation error of weighting matrices]
\label{ass_matrix}
    There exists a sequence of nonstochastic positive definite (pd) matrices $\Omega_{n,L}$, $n \in \mathbb{N}$, such that, as $n \to \infty$, $\lVert \Omega_{n,L}^{-1/2} (W_{n,L} - \Omega_{n,L} )\Omega_{n,L}^{-1/2}\rVert = O_{\mathbb{P}}(s_n)$, with $s_n \to 0$.
\end{assumption}

Assumption \ref{ass_matrix} is trivially satisfied for an identity-weighting scheme, in which case $W_{n,L}=\Omega_{n,L}=\mathbb{I}_{n,L}$ and thus and $s_n = 0$. More generally, Assumption \ref{ass_matrix} requires that the weighting matrices $W_{n,L}$, once suitably rescaled by the scale of their population analog $\Omega_{n,L}$, consistently estimate this quantity at rate $s_n$ in the spectral norm.

\subsection{Distributional approximation}
\label{sec_approximation}

\subsubsection{Proposed distributional approximation} We will be interested in approximating the  distribution of $\sqrt{n} \left(\hat \theta_{\lambda,n} - \theta_{0,n}\right)$. For that, we observe that:

\begin{equation}
    \label{eq_empirical}
\sqrt{n} \left(\hat \theta_{\lambda,n} - \theta_{0,n}\right) = (\hat{\boldsymbol{J}}'\hat{W}_{L,n}\hat{\boldsymbol{J}} +\lambda  A)^{-1}(\hat{\boldsymbol{J}}'\hat{W}_{L,n}\sqrt{n}(\boldsymbol{q}_n-\boldsymbol{q}_0) +\sqrt{n}\hat{\boldsymbol{J}}'\hat{W}_{L,n} \hat{\boldsymbol{e}_n}  + \sqrt{n}\lambda {A}[w_0 - \theta_{0,n}])\, , 
\end{equation}
where $\hat{\boldsymbol{e}_n}$ denotes the ``empirical approximation bias'' term:

$$\hat{\boldsymbol{e}_n} = \int_{\underline{u}_n}^{\overline{u}_n}(Q(u) - \boldsymbol{J}_{p,n}(u)'\theta_{0,n})\boldsymbol{P}^L(u)du\, ,$$
with the label ``empirical'' stemming from the fact that the error of approximating the true L-moments via the basis functions is computed using the possibly estimated $\boldsymbol{J}_{p,n}$. The vector $\boldsymbol{q}_0$ denotes the population L-moments:

$$\boldsymbol{q}_0 = \int_{\underline{u}_n}^{\overline{u}_n}  Q(u)\boldsymbol{P}^L(u) du$$

In light of representation \eqref{eq_empirical} and Assumptions \ref{ass_gauss} and \ref{ass_matrix}, we consider the following distributional approximation.

\begin{equation}
\label{eq_distributional}
    \sqrt{n} \left( \theta_{\lambda,n}^* - \theta_{0,n}\right) =({\boldsymbol{J}}^{*'}\Omega_{L,n}{\boldsymbol{J}}^* +\lambda  A)^{-1}({\boldsymbol{J}}^{*'}\Omega_{L,n}\boldsymbol{b}_n +\sqrt{n}{\boldsymbol{J}}^{*'}\Omega_{L,n} {\boldsymbol{e}_n}  + \sqrt{n}\lambda {A}[w_0 - \theta_{0,n}])
\end{equation}
where $${\boldsymbol{J}^*} = \begin{bmatrix} \int_{\underline{u}_n}^{\overline{u}_n} J_{1,n}^*(u) \mathbf{P}^L(u) du  & \int_{\underline{u}_n}^{\overline{u}_n} J_{2,n}^*(u) \mathbf{P}^L(u) du & \ldots \int_{\underline{u}_n}^{\overline{u}_n} J_{p,n}^*(u) \mathbf{P}^L(u) du \end{bmatrix}\, ,$$
and $\boldsymbol{e}_n$ is the population approximation error:

$${\boldsymbol{e}_n} = \int_{\underline{u}_n}^{\overline{u}_n}(Q(u) - \boldsymbol{J}_{p,n}^*(u)'\theta_{0,n})\boldsymbol{P}^L(u)du\, .$$

On a fundamental level, \eqref{eq_distributional} provides a distributional approximation where uncertainty is essentially driven by estimation of $\hat Q$, but not of the basis functions and weighting matrices $\hat{W}_{L,n}$.

\subsubsection{Restrictions on basis functions}
Since \eqref{eq_distributional} expresses a distributional approximation that abstracts away from estimation error in the basis, one must impose restrictions that ensure such error will be negligible in large samples. We outline this assumption below.

\begin{assumption}[Restriction on the basis functions]
    \label{ass_basis_restrictions}
    Define the following objects:

    \begin{enumerate}[label=\roman*)]
        \item Basis spectral radius: $$ \overline{\rho_n}:=\lambda_{\max}\left(\int_{\underline{u}_n}^{\overline{u}_n} \boldsymbol{J}^*_{p,n}(u) \boldsymbol{J}^*_{p,n}(u) ' du \right) $$

    \item Rescaled basis estimation error:
    $$ \lambda_{\operatorname{max}}( (\boldsymbol{J}^{*'}\Omega_{n,L}\boldsymbol{J}^{*})^{-1/2}[\hat{\boldsymbol{J}}-\boldsymbol{J}^*]' \Omega_{n} [\hat{\boldsymbol{J}}-\boldsymbol{J}^*] (\boldsymbol{J}^{*'}\Omega_{n,L}\boldsymbol{J}^{*})^{-1/2}) = O_{\mathbb{P}}(\nu_n) \, ,$$

\end{enumerate}

   We assume that $\limsup_{n \to \infty} \overline{\rho_n} < \infty$ and $\nu_n \to 0$.
\end{assumption}

Assumption \ref{ass_basis_restrictions} imposes two conditions on the  behaviour of the quantile basis functions adopted in estimation. The first restriction requires that the largest eigenvalue of the $p \times p$ symmetric matrix storing the $L^2$ inner product of each basis quantile function. We view this as a mild restriction. For example, (a) is satisfied by  polynomial basis functions, i.e. $\boldsymbol{J}_{n,p}(u) = (1, u, \ldots, u^{p-1})$, where results on the Hilbert matrix \citep{Taussky1949} reveal that $\overline{\rho_n} = \pi(1+O(1/\log(p))) = O(1) $. 

The second restriction constrains estimation error, in a weighted metric, to vanish as $n \to \infty$. This restriction will typically impose restrictions on the number of basis functions $p$. To see this, consider an identity weighting scheme that $\Omega_n = \mathbb{I}_{L\times L}$, and suppose that the basis functions are estimated with multiplicative error, meaning that ${J}_{j,n}(u) = \tau_{j,n} {J}_{j,n}^*(u)$ for $j=1,\ldots, p$. In this case, if basis are normalized, in the sense that $\boldsymbol{J}'\boldsymbol{J} =\mathbb{I}_{p\times p}$, then it is immediate that:

$$\lambda_{\operatorname{max}}( (\boldsymbol{J}^{*'}\Omega_{n,L}\boldsymbol{J}^{*})^{-1/2}[\hat{\boldsymbol{J}}-\boldsymbol{J}^*]' \Omega_{n} [\hat{\boldsymbol{J}}-\boldsymbol{J}^*] (\boldsymbol{J}^{*'}\Omega_{n,L}\boldsymbol{J}^{*})^{-1/2}) = \max_{j=1,\ldots, p}(\tau_{j,n} -1)^2\, , $$
which implies that $\nu_n$ may be inferred from the tail behavior of the $\tau_{j,n}$. For example, if we have that $\log(\tau_{j,n}) \sim N(\mu_{j,n}, \sigma^2_{j,n}) $ such that $\mathbb{E}[\tau_{j,n}]=1$, then, if $\log(p) \max_{j=1,\ldots,n}\sigma_{j,n}^2\to 0$, a simple argument establishes that:\footnote{Since $\mathbb{E}[\tau_{j,n}]=1$, lognormality
implies $\mu_{j,n}=-\sigma_{j,n}^2/2$. Let
$\bar{\sigma}_n^2=\max_{j=1,\ldots,p}\sigma_{j,n}^2$.
By Lemma 2.2.2 of \citet{Vaart2023}, $\max_{j=1,\ldots,p}|\log(\tau_{j,n})|
=O_{\mathbb{P}}(\bar{\sigma}_n\sqrt{\log p}
+\bar{\sigma}_n^2)$, regardless of the dependence
structure across basis functions. Since
$|e^x-1|\leq |x|e^{|x|}$, it follows that
$\max_{j=1,\ldots,p}(\tau_{j,n}-1)^2
=O_{\mathbb{P}}(\bar{\sigma}_n^2\log p)$,
provided that $\bar{\sigma}_n^2\log p\to0$.}

$$\max_{j=1,\ldots, p}(\tau_{j,n} -1)^2= O_{\mathbb{P}}(\log(p) \max_{j=1,\ldots,n}\sigma_{j,n}^2)\, ,$$
which shows that the assumption is satisfied if worst=case basis estimation precision decays faster than $\log(p)$.

\subsubsection{Choice of weighting matrices}

In addition to the identity weighting scheme, $W_{n,L} = \Omega_{n,L} = \mathbb{I}_{L\times L}$, we will be interested in the properties of our estimator under variance-minimizing choice of weights. Observe that the Gaussian approximating process \eqref{eq_distributional} has a variance covariance matrix given by:

\begin{equation}
    \label{eq_vcov}
\boldsymbol{\Pi}_n^* = ({\boldsymbol{J}}^{*'}\Omega_{L,n}{\boldsymbol{J}}^* +\lambda  A)^{-1} {\boldsymbol{J}}^{*'}\Omega_{L,n}\mathbb{V}[b_n] \Omega_{L,n} {\boldsymbol{J}}^{*'}({\boldsymbol{J}}^{*'}\Omega_{L,n}{\boldsymbol{J}}^* +\lambda  A)^{-1}\, .
\end{equation}

This implies that the variance-minimizing choice of weights is given by:
\begin{equation}
\label{optimal_weights}
    \Omega_{n,L} = \mathbb{V}[\boldsymbol{b}_n]^{-1}\, .
\end{equation}

The format of $\Omega_{n,L}$ will depend on the covariance kernel of the Gaussian process $\boldsymbol{b}_n$, which in its turn depends on the adopted estimator $\hat{Q}_n$. For the case of empirical quantiles of a random sample from a distribution $F$ satisfying the conditions of \cite{Csorgo1978}, one has that:

\begin{equation}
\label{eq_brownian_bridge}
 \mathbb{V}[\boldsymbol{b}_n]_{i,j} = \int_{\underline{u}_n}^{\overline{u}_n} \int_{\underline{u}_n}^{\overline{u}_n} Q'(u) (u\land v - uv) Q'(v) du dv\, .   
\end{equation}
where $Q'(\cdot) = \frac{1}{f(Q(\cdot))}$ is the quantile derivative or density of $Q$, with $f$ denoting the density of $F$. $\mathbb{V}[\boldsymbol{b}_n]$ can therefore be estimated in a first-step by plugging in a nonparametric estimator of $Q'$. Under suitable regularity conditions, the resulting weighting estimator $\hat{W}_{n,L} = \widehat{V[\boldsymbol{b}_n]}$ should satisfy Assumption \ref{ass_matrix} with $s_n = n^{-\phi}$ for some $\phi > 0$.\footnote{See Lemma \ref{lem:relative-covariance} in the Supplemental Appendix for an approach that can be used to establish such rate.}

\subsubsection{Main distributional results} The following results provides a decomposition of the rate of approximation of $\sqrt{n} \left( \hat \theta_{\lambda,n} - \theta_{0,n}\right) $ by  $\sqrt{n} \left( \theta_{\lambda,n}^* - \theta_{0,n}\right) $ in terms of the stochastic order of the underlying random variables. These results further rely on Nazarov's inequality \citep{Nazarov2003,Chernozhukov2017Note} to establish sufficient conditions under which the approximation of $\sqrt{n} \left( \hat \theta_{\lambda,n} - \theta_{0,n}\right)$ by  $\sqrt{n} \left( \theta_{\lambda,n}^* - \theta_{0,n}\right) $ translates into valid approximation of the probability of events $\mathbb{P}[\sqrt{n} \left( \hat \theta_{\lambda,n} - \theta_{0,n}\right) \in B]$ by  $\mathbb{P}[\sqrt{n} \left( \theta_{\lambda,n}^* - \theta_{0,n}\right) \in B]$, uniformly over $B$ in the class of hyperrectangles $\mathcal{R}_p := \{\prod_{i=1}^p [a_i,b_i]: -\infty \leq a_i \leq b_i \leq \infty\}$. As we discuss in detail in the following sections, uniform control in the class of hyperrectangles will be an important tool in devising uniform confidence regions for the weights $\theta_{\lambda_n,n}$.

In what follows, we denote the smallest and largest eigenvalues of the regularization matrix $A$ by, respectively, $\underline{a}_n < \overline{a}_n$. For a covariance matrix $\Sigma$, we further denote by $\operatorname{diag}(\Sigma)$ the diagonal matrix whose diagonal coincides with $\Sigma$.

\paragraph{Identity weighting scheme} Our first main result establishes a rate of distributional approximation to the GMLM estimator \eqref{eq_estimator} computed under an identity weighting scheme.

\begin{proposition}[GMLM under identity weighting scheme]
\label{prop_gmlm_identity}
Consider the GMLM estimator computed under an identity weighting scheme $(W_{L,n} = \Omega_{L,n} = \mathbb{I}_{L\times L})$, with $L \geq p$ chosen such that $\boldsymbol{J}^*$ has full column rank. Suppose that Assumptions \ref{ass_gauss} and \ref{ass_basis_restrictions} hold. We then have that:

$$\lVert \operatorname{diag}(\boldsymbol{\Pi}^*_n)^{-1/2} \sqrt{n}\left(\hat{\theta}_{\lambda_n,n}-\theta^*_{\lambda_n,n}\right)\rVert_\infty = O_{\mathbb{P}}\left(R_n^I(\lambda_n)\right)\, ,$$
and 
$$\lVert (\boldsymbol{\Pi}^*_n)^{-1/2} \sqrt{n}\left(\hat{\theta}_{\lambda_n,n}-\theta^*_{\lambda_n,n}\right)\rVert_2 = O_{\mathbb{P}}\left(R_n^I(\lambda_n)\right)\, ,$$
where $R_n^I(\lambda_n)$ is the rate function.

$$R_n^I(\lambda_n)=  \underbrace{\left(\sqrt{\frac{1}{\underline{\varrho_n}}}r_n\right)}_{=\text{target approximation error}} \lor \underbrace{\left( \sqrt{\frac{n\zeta_{2,n}}{\underline{\varrho_n}}}\right)}_{=\text{ approximation bias  error}} \lor \underbrace{\left(\sqrt{\frac{\nu_n}{\underline{\varrho_n}}}\left(1\lor \sqrt{n\ell_{n,2}} \lor \left[\sqrt{\frac{\lambda_n n}{\underline{a}_n}} \overline{a}_n \lVert w_0 - \theta_{0,n}\rVert \right]\right)\right)}_{=\text{basis estimation error}} $$
where the following quantities are defined by:
\begin{enumerate}
    \item Basis $L^2$-approximation errror: 
    $\ell_{n,2} = \int_{\underline{u}_n}^{\overline{u}_n}|Q(u)-\theta_{0,n}'\boldsymbol{J}^*_{p,n}(u)|^2 du$
    \item Basis $L^2$-weighted estimation error: 
    $\int_{\underline{u}_n}^{\overline{u}_n} [(\boldsymbol{J}_{p,n}(u)-{\boldsymbol{J}}_{p,n}^*(u))'\theta_{0,n}]^2 du = O_{\mathbb{P}}\left(\zeta_{n,2}\right)$.
    \item Projected covariance minimum eigenvalue: $\underline{\varrho_n}: = \lambda_{\min}\left((\boldsymbol{J}^{*'}\boldsymbol{J}^{*})^{-1/2}\boldsymbol{J}^{*'}\mathbb{V}[\boldsymbol{b}_n]\boldsymbol{J}^{*}(\boldsymbol{J}^{*'}\boldsymbol{J}^{*})^{-1/2}\right)$.
\end{enumerate}

Moreover, if:

$$\sqrt{\log(p)}R_n^I(\lambda_n) \to 0$$
one has that
$$\lim_{n \to 0}\sup_{B \in \mathcal{R}_p}|\mathbb{P}[\sqrt{n} ( \hat \theta_{\lambda,n} - \theta_{0,n}) \in B] -\mathbb{P}[\sqrt{n} \left( \theta_{\lambda,n}^* - \theta_{0,n}\right) \in B]| = 0\, .$$
\end{proposition}
\begin{proof}
    See Supplemental Appendix \ref{proof_gmlm_identity}.
\end{proof}

The above proposition provides a decomposition of the quality of the stochastic approximation of $\sqrt{n} \left( \hat \theta_{\lambda,n} - \theta_{0,n}\right) $ by  $\sqrt{n} \left( \theta_{\lambda,n}^* - \theta_{0,n}\right) $  in terms of the estimation error of both the target quantile ($r_n$) and the quantile basis functions ($\nu_n$ and $\zeta_{2,n}$), the expressivity of the basis, as captured by the ``approximating bias'' $\ell_{2,n}$, and the the degree of noncolinearity of the (standardized) variance of the projection $\boldsymbol{J}^{*'}\boldsymbol{b}_n$, as captures by the smallest eigenvalue $\underline{\varrho}_n$. The proposition further establishes that, if the rate of strong approximation $R^I_n(\lambda_n)$ decays to zero faster than $\sqrt{\log(p)}$, then the stochastic approximation translates into a valid distributional approximation of the probability of events pertaining to $\sqrt{n} \left( \hat \theta_{\lambda,n} - \theta_{0,n}\right) $ by the probability of events pertaining to $\sqrt{n} \left( \theta_{\lambda,n}^* - \theta_{0,n}\right) $, uniformly in the class of hyperrectangles.

To understand the restrictions imposed by the rate requirement $\sqrt{\log(p)}R_n^I(\lambda_n) \to 0$ on the relative growth of $p$, $n$ and estimation error of the basis functions, it is instructive to compute the quantities $\underline{\varrho_n}$, $\ell_{n,2}$ and $\zeta_{n,2}$ in examples. The next lemma computes $\underline{\varrho_n}$ in the case of polynomial population basis, i.e. $\boldsymbol{J}^*_{p,n}(u) = (1,u,u^2,\ldots, u^{p-1})$, and an estimated target $\hat{Q}$ that consists of empirical quantiles of a random sample.

\begin{lemma}
    \label{lemma_bridge_poly} Suppose that $\mathbb{V}[\boldsymbol{b}_n]$ is given by \eqref{eq_brownian_bridge}, with $0=\underline{u}_n<1=\overline{u}_n$ for each $n$, and $Q'$ being such that $\inf_{u \in (0,1)}Q'(u) > 0$ and $\limsup_{n \to \infty} \sup_{u \in (0,1)}|Q''(u)| < \infty$. If $\operatorname{span}(\boldsymbol{J}^*_{1,n},\ldots, \boldsymbol{J}^*_{p,n}) = \operatorname{span}(1,u,u^2\ldots, u^{p-1})$, then, for some $C > 0$ have that $\liminf_{n \to \infty}\frac{\varrho_n}{p^4} \geq C$. If in addition,  $\sup_{u \in (0,1)}Q'(u) < \infty$ then, for some $D > 0$, $\limsup_{n \to \infty}\frac{\varrho_n}{p^4} \leq  D$.
    
\end{lemma}
\begin{proof}
    See Appendix \ref{proof_lemma_bridge_poly}.
\end{proof}

Lemma  \ref{lemma_bridge_poly} establishes that, in the polynomial case, the decay of $\underline{\varrho}_n$ can be bounded below by the decay of $1/p^4$. The second part of the Lemma further establishes that, in the case where the distribution that generates the quantile function $Q$ has a density bounded away from zero over its support, this rate cannot be improved.

An immediate consequence of Lemma \ref{lemma_bridge_poly} is that, in the polynomial case, in the absence of estimation error in the basis functions ($\nu_n= 0$ and $\zeta_{2,n}=0$), and when the target is estimated through empirical quantiles of a random sample satisfying the conditions of \citet{Csorgo1978}, the rate function $R_n^I(\lambda_n)$ subsumes to:

$$R_n^I(\lambda_n) =\frac{\log(n)^{\alpha} p^2}{\sqrt{n}}\, ,$$
for some $\alpha > 0$. Consequently, a sufficient condition for asymptotic validity of the distributional approximation in the class of hyperrectangles is given by:
$$\frac{\log(n)^{2\alpha}{\log(p)} p^4}{n} \to 0,\, $$
thus constraining the growth of the number of basis relatively to sample size.

The introduction of basis estimation error imposes further restrictions on the relative growth of sample sizes and the basis functions. First, it introduces the additional rate component $\sqrt{\frac{n\zeta_{2,n}}{\underline{\varrho_n}}}$, which stems from our proposed approximation of the ``bias'' term $(\boldsymbol{q}_0 - \hat{\boldsymbol{J}}\theta_{0,n})$ in $\sqrt{n}(\hat{\theta}_{\lambda_n,n} - \theta_{0,n})$ by $(\boldsymbol{q}_0 - {\boldsymbol{J}}^*\theta_{0,n})$ in $\sqrt{n}({\theta}_{\lambda_n,n}^* - \theta_{0,n})$. The quantity $\zeta_{n,2}$ captures a weighted estimation error, whereby noise in each basis function is multiplied by the corresponding entry of the oracle $\theta_{0,n}$. In the case of multiplicative basis estimation error, a simple argument establishes that:

$$ \mathbb{E}\left[\int_{\underline{u}_n}^{\overline{u}_n} [(\boldsymbol{J}_{p,n}(u)-{\boldsymbol{J}}_{p,n}^*(u))'\theta_{0,n}]^2 du\right]\leq \overline{\rho}_n \lVert\theta_{0,n} \rVert^2_2 \max_{j=1,\ldots, p}\mathbb{V}[\tau_{j,n}] \, ,$$

Consequently, if precision in estimation error is proportional to the auxiliary sample size $n_j$ used in estimating each basis function, uniformly over $j$, one may thus take $\zeta_{2,n} =   \frac{\lVert\theta_{0,n} \rVert^2_2 
}{\min_{j=1\,\ldots p} n_j}$.\footnote{We can also the same rate in other error structures. For example, if the basis functions are estimated as the empirical quantiles from $p$ independent random samples, each with $n_j$ observations, of $p$ distributions with continuous Lebesgue density such that, for some $\delta > 0$, the distributions have uniformly-bounded $\delta$ moment, then Proposition 1 of \citet{Mason1984} and Markov's inequality allow us to similarly establish that $\zeta_{2,n} =   \lVert\theta_{0,n} \rVert^2_2 \min_{j=1\,\ldots p} n_j$.} In this case, the rate requirement $\frac{\log(p)}{\underline{\varrho_n}} n \zeta_{2,n} \to 0$ implied by the condition $\sqrt{\log(p)}R_n^I(\lambda_n) \to 0$ subsumes to:

$$\frac{\log(p)}{\underline{\varrho}_n}\lVert \theta_{0,n}\rVert^2 \frac{n}{\min_{j=1,\ldots, p}n_j}\to 0\, ,$$

This condition is satisfied if the auxiliary sample used in estimation of the basis functions is much larger than the sample used in estimation of the target $Q$, or, alternatively, if  $n_j \approx n$ for each $j$, when oracle weights are sufficiently \emph{diluted}, in such a way that $\frac{\log(p)}{\underline{\varrho}_n}\lVert \theta_{0,n}\rVert^2 \approx 0$. Such types of ``weight-dilution'' conditions are to be expected in regression settings with measurement error in the covariates and a large number of regressors, an example of which is the analysis of synthetic control methods \citep{Ferman2021,Arkhangelsky2021,hirshberg2021squareserrorvariables}.

Basis estimation further introduces the rate component $$\sqrt{\frac{\nu_n}{\underline{\varrho_n}}}\left(1\lor \sqrt{n\ell_{n,2}} \lor \left[\sqrt{\frac{\lambda_n n}{\underline{a}_n}} \overline{a}_n\lVert w_0 - \theta_{0,n}\rVert \right]\right)\, ,$$ which captures the effect of ignoring basis estimation error when approximating the Gram matrix $(\hat{\boldsymbol{J}}^{'}\hat{\boldsymbol{J}})$ by  $(\boldsymbol{J}^{*'}\boldsymbol{J}^*)$. This component depends on the $L_2$-approximation error of the target $Q$ by the mixture representation $\theta_{0,n}'\boldsymbol{J}_{p,n}$, captured by $\ell_{n,2}$. The rate of $\ell_{n,2}$  hinges crucially on three choices: the adopted sequence of (population) basis functions; the degree of regularization $\lambda_n$; and the imposed shape or smoothness restrictions on $Q$. As an example, if we consider a setting without regularization ($\lambda_n = 0$), $\boldsymbol{J}^*_{n,p} = (1,\ldots, u^{p-1})$, and if one assumes that the target quantile $Q$ admits a derivative $Q'$ such that, for some $M > 0$, $\int_0^{1-\delta} (Q'(u+\delta) - Q'(u))^2 du \leq M \delta^2$ for every $\delta \geq 0$,\footnote{In other words, $Q'$ belongs to a Lipschitz space in $L_2$ (see Section 2.9 of \citet{Devore1993} for a definition).} then Example \ref{example_poly} in Supplemental Appendix \ref{app_tail} implies that ${\ell_{n,2}} = O(p^{-4})$. In this case, the rate requirement  $\sqrt{\log(p)\frac{\nu_n}{\underline{\varrho_n}}}\left(1\lor \sqrt{n\ell_{n,2}} \lor \left[\sqrt{\frac{\lambda_n n}{\underline{r}_n}} \overline{a}_n\lVert w_0 - \theta_{0,n}\rVert \right]\right) \to 0$ subsumes to

$$ \nu_n [(n \log(p))\lor (\log(p)p^4)] \to 0\, ,$$
thus imposing that standardized basis estimation error $\nu_n$ decay sufficiently fast.

\paragraph{Optimal weighting scheme} Our second main result concerns the GMLM estimator under a weighting scheme given by a feasible analog of \eqref{eq_brownian_bridge}. As the following result shows, in this case, we are able to substantially weaken the rate requirements for a distributional approximation.

\begin{proposition}
\label{prop_gmlm_optimal}
    Suppose that Assumptions \ref{ass_gauss} and \ref{ass_basis_restrictions} hold, and that $\mathbb{V}[\boldsymbol{b}_n]$ is given by \eqref{eq_brownian_bridge}, with $0=\underline{u}_n< \overline{u}_n =1$, $\inf_{u \in (0,1)}Q'(u) > 0$ and $ \sup_{u \in (0,1)}|Q''(u)| < \infty$. Consider the GMLM estimator with  $L \geq p$ chosen such that $\nu_n$ is well-defined, and a weighting scheme given by $W_{L,n} = \widehat{\mathbb{V}[\boldsymbol{b}_n]}^{-1}$, where $ \widehat{\mathbb{V}[\boldsymbol{b}_n]}$ is a feasible estimator of \eqref{eq_brownian_bridge} that satisfies Assumption \ref{ass_matrix} (with $\Omega_{L,n} = \mathbb{V}[\boldsymbol{b}_n]^{-1}$). Suppose that $\lambda_n$ is chosen such that \eqref{eq_vcov} is well-defined. We then have that:

    $$\lVert \operatorname{diag}(\boldsymbol{\Pi}^*_n)^{-1/2} \sqrt{n}\left(\hat{\theta}_{\lambda_n,n}-\theta^*_{\lambda_n,n}\right)\rVert_\infty = O_{\mathbb{P}}\left(R_n^0(\lambda_n)\right)\, ,$$
and 
$$\lVert (\boldsymbol{\Pi}^*_n)^{-1/2} \sqrt{n}\left(\hat{\theta}_{\lambda_n,n}-\theta^*_{\lambda_n,n}\right)\rVert_2 = O_{\mathbb{P}}\left(R_n^O(\lambda_n)\right)\, ,$$
where $R_n^O(\lambda_n)$ is the rate function.

\begin{equation}
    \begin{aligned}R_n^O(\lambda_n)=   \underbrace{\left(L\sqrt{\log(L)}r_n\right)}_{=\text{target approximation error}} \lor \underbrace{\left(L\sqrt{\log(L){n\zeta_{n,\infty}}}\right)}_{=\text{ approximation bias  error}} \lor \\ \underbrace{\left((\sqrt{\nu_n} \lor s_n)\left(\sqrt{\log(L)}\lor (L\sqrt{\log(L) n\ell_{n,\infty}}) \lor \left[\sqrt{\frac{\lambda_n n}{\underline{a}_n}} \overline{a}_n\lVert w_0 - \theta_{0,n}\rVert \right]\right)\right)}_{=\text{basis and weight estimation error}}
    \end{aligned}
\end{equation}
 
where the following quantities are defined by:
\begin{enumerate}
    \item Basis $L^\infty$-approximation errror: 
    ${\ell_{n,\infty}} = \sup_{u \in [\underline{u}_n,\overline{u}]}|Q(u)-\theta_{0,n}'\boldsymbol{J}^*_{p,n}(u)|^2$
    \item Basis $L^\infty$-weighted estimation error: 
    $ \sup_{u \in [\underline{u}_n,\overline{u}_n]}|(\boldsymbol{J}_{p,n}(u)-{\boldsymbol{J}}_{p,n}^*(u))'\theta_{0,n}|^2  = O_{\mathbb{P}}\left({\zeta_{n,\infty}}\right)$.

\end{enumerate}

Moreover, if:

$$\sqrt{\log(p)}R_n^I(\lambda_n) \to 0$$
one has that
$$\lim_{n \to 0}\sup_{B \in \mathcal{R}_p}|\mathbb{P}[\sqrt{n} ( \hat \theta_{\lambda,n} - \theta_{0,n}) \in B] -\mathbb{P}[\sqrt{n} \left( \theta_{\lambda,n}^* - \theta_{0,n}\right) \in B]| = 0\, .$$
\end{proposition}
\begin{proof}
    See Supplemental Appendix \ref{proof_gmlm_optimal}.
\end{proof}

In the optimally-weighted setting, Proposition \ref{prop_gmlm_optimal} may be used to establish substantially less stringent rates for a uniformly valid distributional approximation than Proposition \ref{prop_gmlm_identity}. To see this, observe that, in a setting with neither basis nor weighting matrix estimation error, the rate requirement for approximation in the class of hyperrectangles becomes (up to logs):

$$L r_n \to 0\, .$$

If the target is estimated as the empirical quantiles of a random sample from a population distribution satisfying the \citet{Csorgo1978} assumptions, and a fixed number of degrees of freedom are used in estimation, the rate requirement collapses to:

$$\frac{p}{n^2} \to 0\, .$$

More generally, if we now allow the weighting scheme to be estimated with error, with $s_n = n^{-\psi}$ for some $\psi > 0$, the rate is:

$$\frac{p}{\sqrt{n}}\lor \left({n^{-\psi}}\left[\left(p\sqrt{n \ell_{n\infty}}\right)\lor\left[\sqrt{\frac{\lambda_n n}{\underline{a}_n}}\overline{a}_n \lVert w_0 - \theta_{0,n}\rVert \right]\right]\right) \to 0\, ,$$
with dependence on both the basis approximation error and the degree of regularization now appearing in the rate. In this setting, if one considers polynomial basis functions, and assumes the quantile density $Q'$ is Lipschitz continuous, Example \ref{example_poly} in Supplemental Appendix \ref{app_tail} establishes that the uniform rate of approximation is $\ell_{n,\infty} = O(p^4)$. If $\lambda_n = 0$, the rate requirement then collapses to:

$$ \frac{p}{\sqrt{n}} \lor \frac{n^{1/2 - \psi}}{p} \to 0\, ,$$
in which case, having, up to logs, $p \sim n^{\tau}$ for some $\tau \in ({1/2}-\psi,1/2)$ is sufficient for validity.

\begin{remark}[Surrogate rate-optimal choice of regularization parameter] \label{remark_rate_optimal} The preceding discussion on weight-dilution suggests that, in settings where the penalty $\lambda_n$ is not driven by economic theory, a principled data-driven method to tune the regularization parameter would be to choose it so as to maximize the surrogate rate of convergence of the distributional approximation,\footnote{We adopt the labeling ``surrogate rate function'' because our theory does not establish that $R^I_n(\lambda_n)$ or $R^O_n(\lambda_n)$ are the sharpest rates of convergence of the distributional approximation available under our posited assumptions, but that these are solely upper bounds on the rate.} i.e. one choose $\lambda_n$ that minimizes $R^I_n(\cdot)$ or $R^O_n(\cdot)$, taking explicitly into account that different choices of $\lambda_n$ change the population target $\theta_{0,n}$. In this case, minimization of the surrogate rate function trades-off that a higher value of $\lambda$ may decrease $\lVert w_0 - \theta_{0,n} \rVert$ by shrinking the estimand towards $w_0$ -- while also possibly reducing $\zeta_{n,2}$/$\zeta_{n,\infty}$ through a weight dilution effect (if $w_0$ is diluted) --, with the fact that a higher $\lambda$ also worsens approximation error $\ell_{n,2}/\ell_{n,2}$ (by reducing the radius defining \eqref{eq_estimand}) and increases basis/weight estimation error directly through dependence of the rate on $\sqrt{\lambda}$.\footnote{The dependence of the rate on $\sqrt{\lambda}$ captures the idea that, in the presence of basis or weight estimation error, a higher penalty shrinks the estimator with incorrect weights towards $w_0$.} 
\end{remark}

\begin{remark}[Ridgeless regression]
\label{remark_ridgeless}
   If, for a given $n$, one takes $\lambda$ arbitrarily close to zero, then one recovers an L-moment version of a ridgeless estimator, which has been recently considered for mean regression in settings with a large number of predictors due to its attractive computational and risk properties  \citep{Hastie2022,han2026distribution}. Since our theory accommodates drifting sequences of regularization parameters and does not place lower bounds on the penalty, it naturally accommodates inference in the ridgeless L-moment estimator. Moreover, we observe that, in the presence of basis and weight estimation error, ridgeless estimation is locally surrogate-optimal. Indeed, since $\frac{d}{d\lambda} \sqrt{\lambda}$ diverges to $\infty$ as $\lambda$ approaches zero, whereas the $\frac{d}{d \lambda} \theta_{0,n}(\lambda) = -(\boldsymbol{J}^{*'}\Omega_{n,L} \boldsymbol{J}^{*} + \lambda C)^{-1} C \theta_{0,n}(\lambda)$ is bounded as $\lambda \downarrow 0$, one concludes that $\lambda \downarrow 0$ is optimal among those choices of penalties in a neighborhood of zero.
\end{remark}

\begin{remark}[Rate-optimality in rank-defficient designs] While the argument in Remark \ref{remark_ridgeless} establishes local rate optimality of the ridgeless penalty, observe that, if $\boldsymbol{J}^*$ does not have full rank, the rate functions $R^I_n$ and $R^O_n$ are generally ill-defined, for their expressions hinge on $(\boldsymbol{J}^{*'}\Omega_{n,L}\boldsymbol{J}^*)$ having an inverse. Consequently, the rate optimality argument in Remark \ref{remark_ridgeless} will generally only apply to designs where $\hat{\boldsymbol{J}}$ may be rank-defficient, but not $\boldsymbol{J}^*$.

\noindent If, however, there is no basis estimation error, we argue that it is still possible to establish surrogate-rate optimality of penalty choices, even in rank-defficient designs. Consider, first, the optimal-weighting setting. In this case, we observe that $R^O_n$ is still well-defined under rank-defficient designs if there is no basis estimation error. In fact, in the absence of basis estimation error, the rate becomes independent of $\lambda$, and a ridgeless penalty is thus rate-optimal.

\noindent As for the identity-weighting scheme, it is possible to establish local-rate optimality by relying on an alternative surrogate. Indeed, if one repeats the argument in the proof of Proposition \ref{prop_gmlm_identity} with Lemma \ref{lemma_regularization_inv} in the Supplemental Appendix in place of Lemma \ref{lem:standard_op}, one arrives at the surrogate rate:

$$\tilde{R}^I_n(\lambda_n)= \sqrt{\frac{ \overline{a}_n r_n^2}{ \underline{a}_n ((4m^+_n) \lor {\lambda_n}) \min_{j=1,\ldots p}(\boldsymbol{\Pi}^*_{n})_{j,j}}} \, ,$$
    where $m^+_n$ is the smallest strictly positive eigenvalue of $\boldsymbol{J}^{*'}\Omega_{n,L} \boldsymbol{J}^{*}$. Consequently, if an increase in the penalty $\lambda$ decreases the diagonal entries of $\boldsymbol{\Pi}^*_{n}$ locally around $0$, the ridgeless penalty is locally optimal.

\end{remark}

\begin{remark}[Choosing $(\underline{u}_n,\overline{u}_n)$] Following \citet{alvarez2025inferencemodelparameterslmoments}, a natural data-driven procedure to tune the trimming constants $(\underline{u}_n,\overline{u}_n)$ would be to choose this quantity so as to minimizes the variance of a linear combination $\delta'\hat{\theta}_{\lambda_n,n}$ of interest, as measured by a feasible estimate of the variance of the distributional approximation $\delta'\boldsymbol{\Pi}^*_n \delta$.
    
\end{remark}

\subsection{Uniform inference procedure} \label{sec_inference}

Section \ref{sec_approximation} established a set of approximation results for the sampling distribution of our proposed estimator in terms of multivariate Gaussian random vectors. Specifically, denoting by $\boldsymbol{F}_{\hat{\theta}_{\lambda_n,n}}$ the push-through measure induced by $\hat{\theta}_{\lambda_n,n}$ on $(\mathbb{R}^p, \mathcal{B}(\mathbb{R}^p))$,  we have provided conditions such that:

\begin{equation}
    \label{eq_kolmogorov_err}
    \lim_{n \to \infty} \sup_{A \in \mathcal{R}_p}|\boldsymbol{F}_{\hat{\theta}_{\lambda_n,n}}(A) - \mathcal{N}_p(A|\theta_{0,n}+\boldsymbol{B}_n^*/\sqrt{n}, \boldsymbol{\Pi}_n^*/n)| = 0\, ,
\end{equation}
where $\mathcal{N}_p(\cdot|\mu, \Sigma)$ denotes a $p$-dimensional multivariate Gaussian measure with mean vector $\mu$ and covariance matrix $\Sigma$. In our theory, recall that $\boldsymbol{\Pi}_n^*$ corresponds to the ``sandwich'' covariance matrix:

$$\boldsymbol{\Pi}_n^* =   ({\boldsymbol{J}}^{*'}\Omega_{L,n}{\boldsymbol{J}}^* +\lambda_n  A)^{-1}({\boldsymbol{J}}^{*'}\Omega_{L,n}\mathbb{V}[\boldsymbol{b}_n]\Omega_{L,n} {\boldsymbol{J}}^{*})({\boldsymbol{J}}^{*'}\Omega_{L,n}{\boldsymbol{J}}^* +\lambda_n  A)^{-1}\, ,$$
whereas $\boldsymbol{B}^*_n$ consists of the ``bias'' term:

$$\boldsymbol{B}^*_n =  ({\boldsymbol{J}}^{*'}\Omega_{L,n}{\boldsymbol{J}}^* +\lambda  A)^{-1}(\sqrt{n}{\boldsymbol{J}}^{*'}\Omega_{L,n} {\boldsymbol{e}_n}  + \sqrt{n}\lambda {A}[w_0 - \theta_{0,n}])\, ,$$
which consists of both the error due to approximation of the basis function, as well as the ``regularization bias'' induced by the ridge penalty. 

One limitation of using \eqref{eq_kolmogorov_err} is that both the variance and bias terms are unknown, and must therefore be estimated. The estimation of the variance is relatively straightforward, and we shall consider the following ``plug-in'' estimator:
\begin{align*}
    \tilde{\boldsymbol{\Pi}}_n = (\hat{\boldsymbol{J}}^{'}W_{L,n}\hat{\boldsymbol{J}}+\lambda_n  A)^{-1}(\hat{\boldsymbol{J}}^{'}W_{L,n}\widehat{\mathbb{V}[\boldsymbol{b}_n]}W_{L,n} \hat{\boldsymbol{J}})(\hat{\boldsymbol{J}}^{'}W_{L,n}\hat{\boldsymbol{J}}+\lambda_n  A)^{-1} \, ,
\end{align*}
where $\widehat{\mathbb{V}[\boldsymbol{b}_n]}$ is an estimator of the covariance matrix of the approximating Gaussian process. Under mild assumptions, one can establish that $  \lVert (\boldsymbol{\Pi}^*_n)^{-1/2} [\tilde{\boldsymbol{\Pi}}_n  - \boldsymbol{\Pi}^*_n ]\operatorname{diag}(\boldsymbol{\Pi}^*_n)^{-1/2}\rVert_2 = o_{\mathbb{P}}(1)$.

In contrast to variance estimation, accounting for the bias component in the distributional approximation is often more difficult, as it typically imparts additional uncertainty on the sampling distribution of an estimator, thus usually requiring further corrections \citep{calonico2014robust,calonico2018,cavaliere2024,cavaliere2026improvedinferencenonparametricregression}. We shall provide solutions to this difficulty in two scenarios for the bias. 

\subsubsection{Bias correction under vanishing approximation bias}
In the absence of approximation bias, it turns out that bias correction under the null hypothesis has an analytic expression in our setting. The following proposition establishes this fact, and will be crucial in our proposed construction of uniform confidence bands to ${\theta}_{0,n}$ in this regime. 

\begin{proposition}
\label{proposition_comparison}
  Suppose that Assumptions \ref{ass_gauss}, \ref{ass_matrix} and \ref{ass_basis_restrictions} hold, that \eqref{eq_kolmogorov_err} holds and that the variance estimator, once rescaled by the true covariance matrix, is consistent in the spectral norm, with convergence rate faster than $\log(p)\log\log(p)$, i.e. $ \log(p) \log\log(p) \lVert (\boldsymbol{\Pi}^*_n)^{-1/2} [\tilde{\boldsymbol{\Pi}}_n  - \boldsymbol{\Pi}^*_n ](\boldsymbol{\Pi}^*_n)^{-1/2}\rVert_2  = o_{\mathbb{P}}(1)$. Assume that the following rate condition holds:
  \begin{itemize}
      \item[i] if the identity weighting scheme in Proposition \ref{prop_gmlm_identity} is adopted, then: $\sqrt{\frac{\nu_n  \lambda_n}{\underline{\rho}_n\underline{a}_n}} \overline{a}_n\lVert w_0 - \theta_{0,n}\rVert \to 0$; if the optimal weighting scheme considered in Proposition \ref{prop_gmlm_optimal} is adopted then: $(\sqrt{\nu}_n \lor s_n)\sqrt{\frac{\lambda_n}{\underline{a}_n}} \overline{a}_n\lVert w_0 - \theta_{0,n}\rVert \to 0$;
  \end{itemize}
  and that approximation bias is asymptotically negligible, in the sense that:
  \begin{itemize}
      \item[ii]  if the identity weighting scheme in Proposition \ref{prop_gmlm_identity} is adopted, then: $\sqrt{\frac{n \ell_{n,2}}{\underline{\rho}_n}}\to 0$; if the optimal weighting scheme considered in Proposition \ref{prop_gmlm_optimal} is adopted then: $L\sqrt{ \log(L) n \ell_{n,\infty}}\to 0$.
  \end{itemize}

Consider a sequence of null hypotheses $H_{0,n} : \theta_{0,n} = \Lambda_n$, $n \in \mathbb{N}$. We then have that, under such sequence of nulls:

\begin{equation}
  \sup_{A \in \mathcal{R}_p}|\boldsymbol{F}_{\hat{\theta}_{\lambda_n,n}}(A) - \mathcal{N}_p(A|\Lambda_n+\tilde{\boldsymbol{B}}_n(\Lambda_n)/\sqrt{n}, \tilde{\boldsymbol{\Pi}}_n/n)| = o_{\mathbb{P}}(1)\, ,
\end{equation}
where $\tilde{\boldsymbol{B}}_n(\Lambda_n)$ is the null-imposed bias estimate:

$$\tilde{\boldsymbol{B}}_n(\Lambda_n)  = (\hat{\boldsymbol{J}}'\hat{W}_{L,n}\hat{\boldsymbol{J}} +\lambda_n  A)^{-1}(\sqrt{n}\lambda_n {A}[w_0 - \Lambda_n])$$
    
\end{proposition}
\begin{proof}
    See Supplemental Appendix \ref{proof_proposition_comparison}.
\end{proof}

Proposition \ref{proposition_comparison} extends the comparison inequality of  \citet[Theorem 2.2]{Lopes2026} to uncentred Gaussian processes, thus establishing that a Gaussian distribution computed under a plug-in variance estimator consistently estimates the sampling distribution of $\hat{\theta}_{0,n}$ under the sequence of nulls $H_0: {\theta}_{0,n} = \Lambda_n $, uniformly over the class of hyper-rectangles, provided that regularization bias is taken into account. The proposition relies on two sets of rate restrictions, the first of which ensures consistent bias-estimation under the null, whereas the second set of conditions ensure that we can safely ignore the approximation bias in the choice of basis functions.

In light of the above proposition, we introduce the following construction. Fix $\alpha \in (0,1)$, and define the set:
\begin{equation}
\label{eq_ic_uncorrected}
\mathcal{I}_{1-\alpha} = \left[\hat{\theta}_{0,n} -  \frac{1}{\sqrt{n}}\operatorname{diag}(\tilde{\boldsymbol{\Pi}}_n)^{1/2}  Z_\infty^{-1}(1-\alpha|\hat{\boldsymbol{C}} ), \hat{\theta}_{0,n} +  \frac{1}{\sqrt{n}}\operatorname{diag}(\tilde{\boldsymbol{\Pi}}_n)^{1/2}  Z_\infty^{-1}(1-\alpha|\hat{\boldsymbol{C}} )\right]
\end{equation}
where $\hat{\boldsymbol{C}} = \operatorname{diag}(\tilde{\boldsymbol{\Pi}}_n)^{-1/2}  \tilde{\boldsymbol{\Pi}}_n \operatorname{diag}(\tilde{\boldsymbol{\Pi}}_n)^{-1/2}$ is the estimated correlation matrix, and $Z_\infty^{-1}(1-\alpha|\hat{\boldsymbol{C}} )$ is the $(1-\alpha)$-quantile of $\max_{j=1,\ldots, p} |\boldsymbol{Z}_j|$, with $\boldsymbol{Z}\sim \mathcal{N}(0, \hat{\boldsymbol{C}})$. Intuitively $\mathcal{I}_{1-\alpha}$ is an asymptotically valid $(1-\alpha)$-confidence interval for $\theta_{0,n} + \boldsymbol{B}^*_n(\theta_{0,n})$, i.e. to a ``biased'' parameter. Proposition \ref{proposition_comparison} implies that a simple bias correction is sufficient to correct  $\mathcal{I}_{1-\alpha}$ and establish asymptotic coverage for $\theta_0$. Indeed, define the linear map $\hat{T}_n(\Lambda) : \mathbb{R}^{p}\mapsto \mathbb{R}^p$ as $\hat{T}_n(\Lambda) = \Lambda + \tilde{\boldsymbol{B}}_n(\Lambda)$. Proposition \ref{proposition_comparison} implies that the region:

$$\mathcal{C}^*_{1-\alpha} =  \hat{T}_n^{-1}(\mathcal{I}_{1-\alpha})\, ,$$
is an asymptotically valid confidence region for $\theta_{0,n}$. 

One difficulty with this construction is that application of the inverse map $\hat{T}_n$ will often result in confidence regions that are not hyperrectangles, which severely difficults visualization \citep{Montiel2019}. In this case, it is desirable to consider the smallest interval $\mathcal{I}^*_{1-\alpha}$ that contains $\mathcal{C}^*_{1-\alpha}$, i.e., we take $\mathcal{I}^*_{1-\alpha} = \prod_{i=1}^p [a_i^*, b_i^*]$, where:

\begin{align}
    a_i^* = \inf_{\Lambda \in \mathbb{R}^p: \hat{T}_n(\Lambda) \in \mathcal{I}_{1-\alpha}}  \Lambda_i\, ,\\
      b_i^* = \sup_{\Lambda \in \mathbb{R}^p: \hat{T}_n(\Lambda) \in \mathcal{I}_{1-\alpha}}  \Lambda_i\, .
\end{align}

The lower and upper-endpoints can be easily computed using linear programming.

\subsubsection{Inference under nonvanishing approximation biases}
The approach in the preceding section only holds when the error of approximating the population target through  a linear combination of the basis functions with weights in $\Theta^*_n$ vanishes at a rate faster than $\sqrt{n}$. This restriction closely resembles the undersmoothing condition typically adopted for inference in series regression \citep{Newey1997,Chen2007,Belloni2015,Chen2015}, which allows researchers to ignore approximating bias when conducting inference by suitably employing a ``large'' (relative to sample size $n$) number of basis functions $p$. However, in three out of four of our leading applications of quantile mixture models discussed in Section \ref{examples}, researchers cannot simply increase the number of basis functions, as these are fixed beforehand by the problem under consideration and often have a clear economic interpretation.\footnote{The natural exception is the problem of quantile approximation, in which the set of potential basis functions is typically infinite-dimensional and a finite number must be selected for estimation.} 

To remedy the above difficulty, we provide two complementary tools. Firstly, we show that it is possible to devise a J-test of the null of vanishing approximation bias. Secondly, we show that, if identity weights $\hat{W}_{L,n} = \Omega_{L,n} = \mathbb{I}_{L \times L}$ are adopted, then \emph{both} regularization and approximation biases can be ignored when conducting inference, provided that the number of L-moments $L$ adopted in estimation diverges sufficiently fast. The latter result uncovers an efficiency-robustness trade-off in GMLM estimation: whereas, in the absence of approximation biases, which can be seen as a form of mis-specification, the optimal weighting scheme may be used for inference; in the presence of mis-specification, otherwise inefficient (under correct specification) weighting schemes are preferable, for, in such case, different weighting schemes target different estimands \citep{andrews2025purpose}. 

\paragraph{Testing the null of vanishing approximation bias:} We first show that it is possible to test the null hypothesis of a vanishing approximation bias. Specifically, consider the optimal weighting scheme,\footnote{We discuss specification setting under identity weights in Remark } as in Proposition \ref{prop_gmlm_optimal}, and suppose we are interested in a sequence of null hypotheses corresponding to vanishing approximation bias, i.e. we seek to test that $H_0 : (Q(\cdot) - \boldsymbol{J}^*_{n,p}(\cdot)'\theta_{0,n}) = \boldsymbol{a}_n(\cdot)$, where $L\sqrt{n} \sup_{u \in [0,1]} |a_n(u)| = o(1)$ up to logarithmic factors. We propose to detect violations of such null by considering the J-statistic.
\begin{equation}
    \label{eq_j_ridgeless}
    \small \hat{J}_{n} = n \left(\int_{\underline{u}_n}^{\overline{u}_n} (\hat{Q}_n(u) - \hat{\theta}_{\lambda_n,n} '\boldsymbol{J}_{p,n}(u) )\boldsymbol{P}_L(u) du \right)'\widehat{\mathbb{V}[\boldsymbol{b}_n]}^{-1} \left(\int_{\underline{u}_n}^{\overline{u}_n} (\hat{Q}_n(u) - \hat{\theta}_{\lambda_n,n}'\boldsymbol{J}_{p,n}(u))\boldsymbol{P}_L(u) du\right) \, ,
\end{equation}
 The proposition below establishes conditions under which the distribution of \eqref{eq_j_ridgeless} under the null may be approximated by a chi-squared distribution with a suitably chosen degrees of freedom. For simplicity, we focus on the case where there is no estimation error in the choice of weights, i.e. $\Omega_{L,n} = \hat{W}_{L,n}$ though we observe that the proof can naturally be extended to accommodate estimation error in the weighting scheme.

 \begin{proposition}
   \label{proposition_j_test_main}  
Consider the generalized L-moment estimator with optimal weights, as in the setting of Proposition \ref{prop_gmlm_optimal}. Suppose that, in addition to the assumptions in the statement of Proposition \ref{prop_gmlm_optimal}, one assumes that:

\begin{enumerate}[label=\alph*)]
\item (Rate restriction) $R^O_{n}(\lambda_n) \to 0$.
\item (Asymptotically ridgeless penalty): $ \sqrt{n\lambda \overline{a}_n}\lVert w_0 - \theta_{0,n}\rVert \to 0$. 
\item (Existence of degrees of freedom in the test) Let   $\mathbb{R}^*_n= \mathbb{I}_{L \times L}-{\Omega_{n,L}}^{1/2}{\boldsymbol{J}}^{*} ({\boldsymbol{J}}^{*'}\Omega_{n,L}{\boldsymbol{J}}^* + \lambda A)^{-1}{\boldsymbol{J}}^{*'}{\Omega_{n,L}}^{1/2}$ denote the population regularized residual maker, and put $\tau_n^2 = \operatorname{trace}(\mathbb{R}^{*2}_n)$. We assume that $\liminf_{n \to \infty} \tau_n > 0$

\end{enumerate}

     We then have that, under a sequence of nulls $H_0 : (Q(\cdot) - \boldsymbol{J}^*_{n,p}(\cdot)'\theta_{0,n}) = \boldsymbol{a}_n(\cdot)$, where $L \sqrt{\log(L)n} \sup_{u \in [0,1]} |a_n(u)| = o(1)$:

     $$\sup_{c \in \mathbb{R}}|\mathbb{P}[\hat{\boldsymbol{J}}_{n} \leq c] -G_n(c)|=o(1)\, ,$$
     where, $G_n$ is the distribution of $\lVert \mathbb{R}^*_n Z\rVert_2^2 $, $Z \sim \mathcal{N}(0, \mathbb{I}_{L\times L})$. Moreover, in the special case of an exact ridgeless penalty ($\lambda_n \approx 0$), $G_n$ corresponds to a chi-squared distribution with $\tau_n^2$ degrees of freedom. 
\end{proposition}
\begin{proof}
    See Supplemental Appendix \ref{proof_prop_j_test_main}.
\end{proof}

Proposition \ref{proposition_j_test_main} establishes the asymptotic validity of a J-test for inference on the approximation bias in the environment of Proposition \ref{prop_gmlm_optimal}, under three restrictions. Condition (a)  imposes that the strong approximation introduced in \ref{prop_gmlm_optimal} is valid, in the sense that $\lVert\sqrt{n}(\hat{\theta}_{\lambda_n}-\theta^*_{\lambda_n,n}) \rVert = O_{\mathbb{P}}(R^O_n(\lambda_n)) =o_{\mathbb{P}}(1)$. Condition (b) requires that $L$ is chosen in such a way with respect to $p$ such  that there is always at least one overidentifying restriction in the J-test ($\tau_n > 0$). Condition (c) requires that the ridge penalty asymptotically vanishes. Notice that this is stronger than what is required to ensure that $R^O_n(\lambda_n)\to 0$. This restriction is needed to ensure that the reference distribution $G_n$ under the null does not depend on $\theta_{0,n}$, which is unknown and estimated at the rate $\sqrt{n}$.\footnote{In other words, if $G_n$ were to depend on $\theta_{0,n}$, a plug-in decision rule that replaces the unfeasible decision rule to reject the null when $\hat{J}_n$ exceeds a tail quantile of $G_n$ with then feasible analog that rejects the null when $\hat{J}_n$ exceeds a plug-in estimate of such quantile would generally fail to achieve size control. This is the case because estimation of $\theta_{0,n}$ is of the order of the sampling uncertainty in $\hat{J}_n$, and therefore uncertainty on estimation of $\hat{G}_n$ would have to be taken into account in a (size-controlling) decision rule. In contrast, per our assumptions,  $\tau_n$ can be estimated at a rate faster than $\sqrt{n}$, and therefore inference can be based on a plug-in decision rule based on a feasbile estimate of $G_n$.} Finally, observe that, when an exact ridgeless penalty is used for a given $n$, $\mathbb{R}^*_n$ is a proper residual maker, and $\tau_n$ may be taken as the rank of this matrix.

\paragraph{Robust inference under an identity weighting scheme:} Next, we show that, for the case where the $L$-moment estimator is computed under an identity weighting scheme $(\Omega_{L,n}=\mathbb{I}_{L \times L})$, if $L$ diverges sufficiently fast relative to $n$, then we can ignore \emph{both} the regularization and approximation bias components in the distributional approximation, and conduct inference solely through the interval \eqref{eq_ic_uncorrected}. Intuitively, this happens because, when $L$ diverges sufficiently fast under identity weights, approximation and regularization biases ``cancel out''. 

The following corollary establishes the validity of ignoring biases under the aforementioned setting. For simplicity, we focus on the case where $w_0=0$ and $A=\mathbb{I}_{p \times p}$, although the proof can be naturally extended to the general case.

\begin{corollary}
\label{cor_ignore_bias}
 Consider the generalized L-moment estimator with identity weights, $w_0=0$ and $A=\mathbb{I}_{p \times p}$. Let $\check{\underline{\rho}}_n =\lambda_{\min}\left(\int_{\underline{u}_n}^{\overline{u}_n} \boldsymbol{J}^*_{p,n}(u) \boldsymbol{J}^*_{p,n}(u) ' du \right)$ and, suppose that the distributional approximation \eqref{eq_kolmogorov_err} holds, with. If $L$ diverges to infinity sufficiently fast relative to $p$ as $n \to \infty$, in such a way that $$\limsup_{n \to \infty} \frac{ n}{\lambda_{\min}(\boldsymbol{\Pi}^*_n)(\check{\underline{\rho}}_n +\lambda_n)}\sup_{\theta\in\mathbb{R}^p: \lVert \theta \rVert^2 \leq \frac{\int_{\underline{u}_n}^{\overline{u}_n} Q(u)^2 du}{{\lambda_n}} }
\sum_{r>L}
\left[
\int_{\underline{u}_n}^{\overline{u}_n}
\{Q(u)-J(u)'\theta\}P_r(u)\,du
\right]^2 = 0\, ,$$
 then it also holds that:

 \begin{equation}
    \label{eq_kolmogorov_vanish}
    \lim_{n \to \infty} \sup_{A \in \mathcal{R}_p}|\boldsymbol{F}_{\hat{\theta}_{\lambda_n,n}}(A) - \mathcal{N}_p(A|\theta_{0,n}, \boldsymbol{\Pi}_n^*/n)| = 0\, .
\end{equation}
\end{corollary}

\begin{proof}
    See Supplemental Appendix \ref{proof_cor_ignore_bias}.
\end{proof}

The intuition for the above result is as follows. Let $\theta^L_{0,n} = (\boldsymbol{J}^{*'}\boldsymbol{J}^*+\lambda_n \mathbb{I}_{p\times p})^{-1}\boldsymbol{J}^{*'}\boldsymbol{q}_0$ denote the population analog of the L-moment estimator. It is not difficult to see that, in large samples, $\hat{\theta}_{\lambda_n,n}$ fluctuates around $\theta^L_{0,n}$: consequently, there is no bias term in the distributional approximation to $\sqrt{n}(\hat{\theta}_{\lambda_n,n}-\theta^L_{0,n})$. Since  $\sqrt{n}(\hat{\theta}_{\lambda_n,n}-\theta_{0,n}) =\sqrt{n}(\hat{\theta}_{\lambda_n,n}-\theta^L_{0,n}) + \sqrt{n}(\theta_{0,n}^L-\theta_{0,n})$, it suffices to ensure that $\sqrt{n}(\theta_{0,n}^L-\theta_{0,n})\approx 0$ for bias to be ignorable. It turns out, however that, under identity weights, $\lim_{R \to \infty}\sqrt{n}\lVert \theta^R_{0,n} - \theta_{0,n}\rVert = 0$ with $(n,p)$ fixed, even in the presence of approximation bias (Lemma \ref{lem:bound_diff_objectives} in the Supplemental Appendix). The condition in the statement of the theorem then requires that $L$ diverges sufficiently fast so that $\sqrt{n}\lVert \theta^L_{0,n} - \theta_{0,n}\rVert \to 0$ remains true even as we allow $(n,p)$ to diverge as well.

We view the requirement for $L$ to diverge as mild, for two reasons. First, our distributional approximation for the identically-weighted L-moment estimator (Proposition \ref{prop_gmlm_identity}) does not place an upper bound on the growth rate of $L$. Secondly, Lemma \ref{lem:bound_diff_objectives} in the Supplemental Appendix establishes that, for fixed $(p,n)$:
$$\limsup_{R \to \infty} \sup_{\theta\in\mathbb{R}^p: \lVert \theta \rVert^2 \leq \frac{\int_{\underline{u}_n}^{\overline{u}_n} Q(u)^2 du}{{\lambda_n}} }
\sum_{r>R}
\left[
\int_{\underline{u}_n}^{\overline{u}_n}
\{Q(u)-J(u)'\theta\}P_r(u)\,du
\right]^2 = 0\, .$$

As a consequence, choosing a sufficiently large $L$ should be enough to ensure the decay condition.

\begin{remark}[Robustness of J-test under the identity weighting scheme]
    The J-test discussed in Proposition \ref{proposition_j_test_main} of the preceding subsection assumes a (asymptotic) ridgeless penalty sequence, because this entails a distribution function of the test statistic under the null that does not depend on $\theta_{0,n}$. If, in contrast, a nonvanishing penalty were used, one would have that the distribution of ${\boldsymbol{J}}_n$ under the null would generally depend on the value of $\theta_{0,n}$, and sampling uncertainty on estimation of $\theta_{0,n}$ would have to be taken into account when constructing a feasible test that relies on an estimate of this distribution. In Appendix \ref{app_bias_aware}, we do show, however, that, under the identity weighting scheme, one can ignore the regularization bias in the critical values of the J-test when conducting specification testing, similarly to the result in Corollary \ref{cor_ignore_bias} for inference on $\theta_{\lambda_n,n}$. The test in the Appendix can also be used to test other nulls on approximation bias.
\end{remark}

\begin{remark}[On alternative weighting matrices]
    One question that arises is whether the same robustness result would hold if one replaces the identity weighting scheme with an arbitrary set of weights $\Omega_{L,n}$. The answer, unfortunately, is negative. While, under vanishing approximation biases, different weighting schemes target the same estimand \citep[see][Supplemental Appendix C, for a proof in the GMLM context]{alvarez2025inferencemodelparameterslmoments}, and the choice of weights can thus be made on efficiency grounds; in the presence of nonnegligible approximation biases (``misspecification''), different weighting schemes target different estimands \citep{andrews2025purpose}. In this case, the choice of identity weights in the L-moment estimator is the one that precisely targets the estimand \eqref{eq_estimand}, thus allowing us to ignore biases if $L$ diverges sufficiently fast.
\end{remark}

\begin{remark}[Bias-aware inference]
    Under the condition that $L$ diverges sufficiently fast so that $\sqrt{n}\lVert \theta^L_{0,n} - \theta_{0,n}\rVert \to 0$, it is possible to improve coverage by testing for the presence of approximation bias using a J-test and then correcting inference for \emph{both} approximation and regularization biases. See Supplemental Appendix \ref{app_bias_aware} for a proposed construction, which borrows insights  from the recent literature on ``bias-aware'' inference in nonparametric regression \citep[e.g.,][]{Armstrong2020,Schennach2020,Armstrong2022,Armstrong2023} and an idea originally due to \citet{Berger1994}.
\end{remark}

\subsubsection{Inference on linear functionals}
\label{inference_linear}
It is immediate to extend the inferential theory introduced in the preceding pages to devise a method to conduct inference on linear combinations $\gamma_n ' \theta_{0,n}$, where we assume that $\gamma_n$ is a sequence of vectors in $\mathbb{R}^p$ estimated as $\hat{\gamma}_n$ using a sample independent from $\hat{\theta}_{\lambda_n,n}$. Such theory can be used to accommodate, for example, inference on post-treatment counterfactuals in DSC applications. The following proposition summarizes the high-level conditions required for the validity of inference based in Gaussian critical values in this case.

\begin{proposition}
\label{prop_inference_linear}
Consider estimation of the linear combination
$\gamma_n'\theta_{0,n}$ by
$\hat\gamma_n'\hat\theta_{\lambda_n,n}$.
Recall that the distributional approximation satisfies
\[
\sqrt n
(\theta_{\lambda_n,n}^*-\theta_{0,n})
\sim N(\boldsymbol B_n^*,\boldsymbol{\Pi}_n^*).
\]
Suppose that:

\begin{enumerate}
\item[(a)]
\[
\left\|
(\boldsymbol{\Pi}_n^*)^{-1/2}
\sqrt n
(\hat\theta_{\lambda_n,n}-\theta_{\lambda_n,n}^*)
\right\|_2
=o_{\mathbb P}(1).
\]

\item[(b)] For positive sequences $r_n$ and $\sigma_n$
such that $r_n\to\infty$,
\[
\frac{
r_n(\theta_{0,n}+\boldsymbol B_n^*/\sqrt n)'
(\hat\gamma_n-\gamma_n)
}{
\sigma_n
}
\overset{d}{\longrightarrow}N(0,1).
\]

\item[(c)] For each $n$,
$\theta_{\lambda_n,n}^*$ is independent of
$\hat\gamma_n$.

\item[(d)]
\[
\frac{
(\hat\gamma_n-\gamma_n)'
\boldsymbol{\Pi}_n^*
(\hat\gamma_n-\gamma_n)
}{
\gamma_n'\boldsymbol{\Pi}_n^*\gamma_n
+\frac{n}{r_n^2}\sigma_n^2
}
=o_{\mathbb P}(1).
\]
\end{enumerate}

Then
\[
(r_n\land\sqrt n)
\frac{
\hat\gamma_n'\hat\theta_{\lambda_n,n}
-\gamma_n'\theta_{0,n}
-\gamma_n'\boldsymbol B_n^*/\sqrt n
}{
\sqrt{
\frac{n\land r_n^2}{n}
\gamma_n'\boldsymbol{\Pi}_n^*\gamma_n
+
\frac{n\land r_n^2}{r_n^2}\sigma_n^2
}
}
\overset{d}{\longrightarrow}N(0,1).
\]

\end{proposition}

\begin{proof}
    See Supplemental Appendix \ref{proof_prop_inference_linear}.
\end{proof}

The above proposition establishes the validity of inference on
linear combinations of the weights $\theta_{0,n}$ under four
sets of conditions. Condition (a) is a high-level restriction
positing that we are able to establish a strong approximation
of $\sqrt n(\hat\theta_{\lambda_n,n}-\theta_{0,n})$ by
$\sqrt n(\theta_{\lambda_n,n}^*-\theta_{0,n})$ in the metric
induced by the inverse of the covariance matrix of the
approximating process. Propositions \ref{prop_gmlm_identity} (and \ref{prop_gmlm_optimal}) establish that $R^I_n(\lambda_n) \to 0$ ($R^O_n(\lambda_n) \to 0$ ) are sufficient conditions for validity of 

Condition (b) assumes that weak convergence to a Gaussian
limit of a linear combination of $(\hat\gamma_n-\gamma_n)$
using $\theta_{0,n}$ (plus bias) as weights holds, once this
quantity is suitably rescaled. It can be established through
linearization arguments on the estimation error
$(\hat\gamma_n-\gamma_n)$. In Appendix \ref{example_linear}, we show how (b) can be established in DSC applications, where interest lies in a counterfactual $q$-quantile obtained through a mixture representation, in which case $\hat\gamma_n=J_{p,t^*+h}(q)$ denotes the vector
of empirical $q$-quantiles of the $p$ control units at
post-treatment period $t^*+h$, with
$\gamma_n=J^*_{p,t^*+h}(q)$ denoting their population counterpart. We show that, through a linearization argument, one may decompose $$r_n(\theta_{0,n}+\boldsymbol B_n^*/\sqrt n)'
(\hat\gamma_n-\gamma_n) =
 r_n(\theta_{0,n}+\boldsymbol B_n^*/\sqrt n)'S_n(q) + 
 r_n(\theta_{0,n}+\boldsymbol B_n^*/\sqrt n)'R_n(q) \, ,$$ where $r_n(\theta_{0,n}+\boldsymbol B_n^*/\sqrt n)'
(\hat\gamma_n-\gamma_n)'S_n(q)$ is an average of independent random variables which can be shown to satisfy a central limit theorem for triangular arrays, whereas $r_n(\theta_{0,n}+\boldsymbol B_n^*/\sqrt n)'
(\hat\gamma_n-\gamma_n)'S_n(q) R_n(q)$ is a linearization errror term which  can be shown to vanish by relying on an argument due to  \citet{Reiss1989}.

Condition (c) assumes independence between the approximating
process and the auxiliary data used in the estimation of the
linear combination $\gamma_n$. It can be established under
restrictions on the relation between $\hat Q_n$ and
$\hat\gamma_n$, coupled with knowledge of the specific strong
approximation construction guaranteeing Assumption 4.1.
For example, if $\hat Q_n$ and $\hat\gamma_n$ are independent,
and the approximation of $\sqrt n(\hat Q_n-Q)$ is taken to be
the construction of \citet{Csorgo1978},
the auxiliary randomness required in the construction of the
approximating process may be taken to be independent of
$\hat\gamma_n$, so that $\boldsymbol b_n$ (and thus
$\theta_{\lambda_n,n}^*$) is independent of
$\hat\gamma_n$.

Finally, condition (d) limits estimation error in
$\hat\gamma_n$, as measured in the metric induced by
$\boldsymbol{\Pi}_n^*$, relative to the combined sampling
uncertainty stemming from estimation of both $\theta_{0,n}$
and $\gamma_n$. In DSC applications, primitive restrictions
ensuring that this condition holds can be derived using the
same linearization argument as in the verification of
condition (b) (See Supplemental Appendix \ref{example_linear}).

\begin{remark}[Uniform inference in DSC applications]
    While we have discussed inference on the counterfactual quantiles in DSC applications for a given quantile level $q$, it is relatively straightforward to extend our results to allow for uniform inference along the counterfactual quantile curve. In this case, the additional steps required consist in, first, verifying weak convergence of the stochastic process $q \mapsto r_n (\theta_{0,n}+\boldsymbol B_n^*/\sqrt n)'S_n(q)$,  in $L^\infty(\mathcal{I})$, with $\mathcal{I}$ a closed interval contained in $(0,1)$, where now $S_n(q)$ denotes the linearization at a given $q$-quantile. Secondly, one must now control the linearization error $R_n(q)$ uniformly over $q \in \mathcal{I}$, which can be done using Theorem 6.3.1 of \citet{Reiss1989}.
\end{remark}

\begin{remark}[Sufficient conditions for ignoring estimation
error on the weights]
The result in Proposition~\ref{prop_inference_linear}
establishes that, if the sampling uncertainty and the bias
stemming from estimation of $\theta_{0,n}$ are negligible
relative to the sampling uncertainty stemming from estimation
of $\gamma_n$, then the researcher may ignore the former
when conducting inference. Specifically, suppose that the
conditions of the proposition hold and that
\[
\frac{r_n^2}{n}
\frac{\gamma_n'\boldsymbol{\Pi}_n^*\gamma_n}{\sigma_n^2}
\longrightarrow0,
\qquad
\frac{r_n}{\sqrt n}
\frac{|\gamma_n'\boldsymbol B_n^*|}{\sigma_n}
\longrightarrow0.
\]
Then
\[
\frac{
r_n(\hat\gamma_n'\hat\theta_{\lambda_n,n}
-\gamma_n'\theta_{0,n})
}{
\sigma_n
}
\overset{d}{\longrightarrow}N(0,1).
\]
In this case, when conducting inference on
$\gamma_n'\theta_{0,n}$, one may only account for
sampling uncertainty in the estimation of $\gamma_n$. This condition is likely to be satisfied when $\sqrt{n}$ is much larger than $r_n$.
\end{remark}

\subsection{Inference under stochastic penalty asymptotics}
\label{section_stochastic_penalty}
 The inferential theory discussed throughout Section \ref{statistical_theory} assumes that the target estimand \eqref{eq_estimand} is defined by a sequence of known deterministic multipliers $(\lambda_n)_{n\in \mathbb{N}}$. If, in contrast, the estimand is defined by a sequence of known deterministic radii $(M_n)_{n \in \mathbb{N}}$, then the GMLM estimator \eqref{eq_estimator} that leverages such radii in the optimization will exhibit stochastic (over repeated samples) Lagrange multipliers. In Supplemental Appendix \ref{app_stochastic_penalty}, we show that our inferential theory can be naturally extended to those settings, once one couples our confidence set construction with a confidence interval for the multiplier $\lambda_{n}(M_n)$ associated with the radius $M_n$ \emph{in the population problem} in an approach due to \citet{Berger1994}. The Supplemental Appendix establishes how an approximately valid confidence interval for $\lambda_{n}(M_n)$ may be constructed. Moreover, we show that our suggested construction is closely related to the numerical bootstrap \citep{Hong2020}, a recent approach to inference that has been shown to work well in constrained optimization settings.

\section{Applications}
\label{applications}
In this section, we consider three applications of our proposed method. The first two applications focus on the computational and statistical usefulness of our GMLM approach, whereas the final application showcases our approach to inference in a DSC setting. 
\subsection{Robust risk management}

In this application, we empirically evaluate how taking into account the possibility of misspecification in the dependence structure of assets affects portfolio allocation, realized return and risk metrics. To do so, we apply the framework of Section \ref{maxmin_portfolio} to the problem of maximizing expected return of a portfolio subject to expected shortfall constraints, comparing the outcomes when we vary the degree of misspecification $\varepsilon$. 

For this application, we use daily returns on the 49 value-weighted Fama--French industry portfolios, together with the return on the risk-free asset. We take as our reference model for the joint distribution of risky asset returns a DCC--GARCH(1,1) Gaussian specification following \citet{engle2002dynamic}. The marginal dynamics of each asset return are given by  
\[
R_{jt} = \mu_j + \phi_j R_{j,t-1} + \sigma_{j,t} z_{jt}, \qquad 
z_{jt} \sim N(0,1),
\]
\[
\sigma_{j,t}^2 = \omega_j + \alpha_j (\sigma_{j,t} z_{jt})^2 + \beta_j \sigma_{j,t-1}^2,
\]
where $\{\mu_j, \phi_j, \omega_j, \alpha_j, \beta_j\}_{j=1}^J$ are asset-specific parameters. The conditional correlation matrix of asset returns, $\rho_t$, evolves according to  
\[
\rho_t = \mathrm{diag}(Q_t)^{-1/2} Q_t \, \mathrm{diag}(Q_t)^{-1/2}, \qquad 
Q_t = (1 - a - b)\,\bar{Q} + a\,(z_{t-1} z_{t-1}^\top) + b\,Q_{t-1},
\]
with $a,b > 0$ denoting the parameters that govern the persistence and sensitivity of the correlation dynamics. 

For the empirical implementation, we estimate the model on a rolling window of 2000 trading days, updating the estimation every 5 days. Following the standard two-step DCC–GARCH procedure, we first fit univariate GARCH(1,1) models for each asset by quasi–maximum likelihood. We then set $\bar{Q}$ equal to the sample correlation matrix of the standardized residuals and apply the DCC recursion to obtain the time-varying conditional covariance matrix.

Based on these forecasts, we compute the optimal portfolio weights under the baseline model, $w_{0,t}$, using the predicted mean returns for the subsequent five trading days and the simulated forecast of the expected shortfall :
\begin{equation}
\label{QMM_ES_BASELINE}
\begin{aligned}
w_{0,t} &= \arg\max_{w : \sum w = 1; \|w_i\| \leq b} \; w^{\prime} \hat{R}_{t+1} \\
\text{s.t.} \quad & \widehat{\text{ES}_\alpha}_{t+1}\!\left(w^{\prime} R_{t+1}\right) \leq \bar{\tau},
\end{aligned}
\end{equation}
where $\hat{R}_{t+1}$ denotes the vector of predicted five-day ahead cumulative returns, and $\widehat{\text{ES}}_{t+1}(\cdot)$ denotes the model-based forecast of the expected shortfall at the confidence level $\alpha$, and $\bar{\tau}$ is the restriction. Given $\varepsilon \in [0,1]$,   $w_{\varepsilon,t}$ is the solution to: 

\begin{equation}
 \label{QMM_PC}
    \begin{aligned}    
w_{\varepsilon,t} =  \arg\min_{w \in \mathbb{R}^{2J}:  \sum_{j}w_j=1, w \in \mathcal{C}}\left\lVert {\int^{1}_{0}} (\hat{Q}^*_{t+5}(u) - w'{\hat{Q}_{t+5}(u)}){\boldsymbol{P}_L}^*(u) du\right\rVert^2_{\hat{\Omega}_{L,n}}
\\
\text{s.t. } (w - w_{0,t})' \widehat{\mathbb{E}_0}[R_{t+5}R'_{t+5}] (w - w_{0,t}) \le \phi(\varepsilon)
    \end{aligned}
\end{equation}
where, for a $L \times L$ psd matrix $A$,  $\lVert x \rVert_A = \sqrt{x'Ax}$. In this formulation, $\boldsymbol{P}^*_L$ is the vector with the first $L=200$ unit-normalized shifted Legendre polynomials, $\hat{Q}^*_{t+5}(u)$ represents the estimated $u$-th quantile of portfolio's $w_{0,t}$ conditional return distribution under the reference model, while the $j$-th element of $\widehat{\boldsymbol{Q}}(u)$ corresponds to the $u$-th quantile of the conditionally predicted return of asset $j$ (minus the return of asset $j-J$ if $j>J$), and $ \widehat{\mathbb{E}_0}[R_{t+5}R'_{t+5}]$ is the model-implied one week-ahead (conditional) second-moment matrix. The radius  $\phi(\varepsilon)$ is defined analogously to \eqref{QMM_PC}, using the dual representation of \eqref{QMM_PC} and the envelope theorem to back out a penalty $\lambda^*_{t+1}$ consistent with $\epsilon$. The weighting matrix $\hat{\Omega}_{L,n}$ is given by a feasible estimator of the optimal weights in \eqref{optimal_weights}, with the quantile density $Q_{t+5}^{*'}$ replaced by a nonparametric estimate obtained from simulated data from the forecast distribution. The constraint set $\mathcal{C}$ is defined to accommodate short sells, as discussed in Remark \ref{remark_no}. Details on the numerical implementation are provided in Supplemental Appendix \ref{app_numerical_portfolio_choice}.

\subsubsection{Results}

\begin{figure}[h]  
        \centering
        \includegraphics[width=1\textwidth]{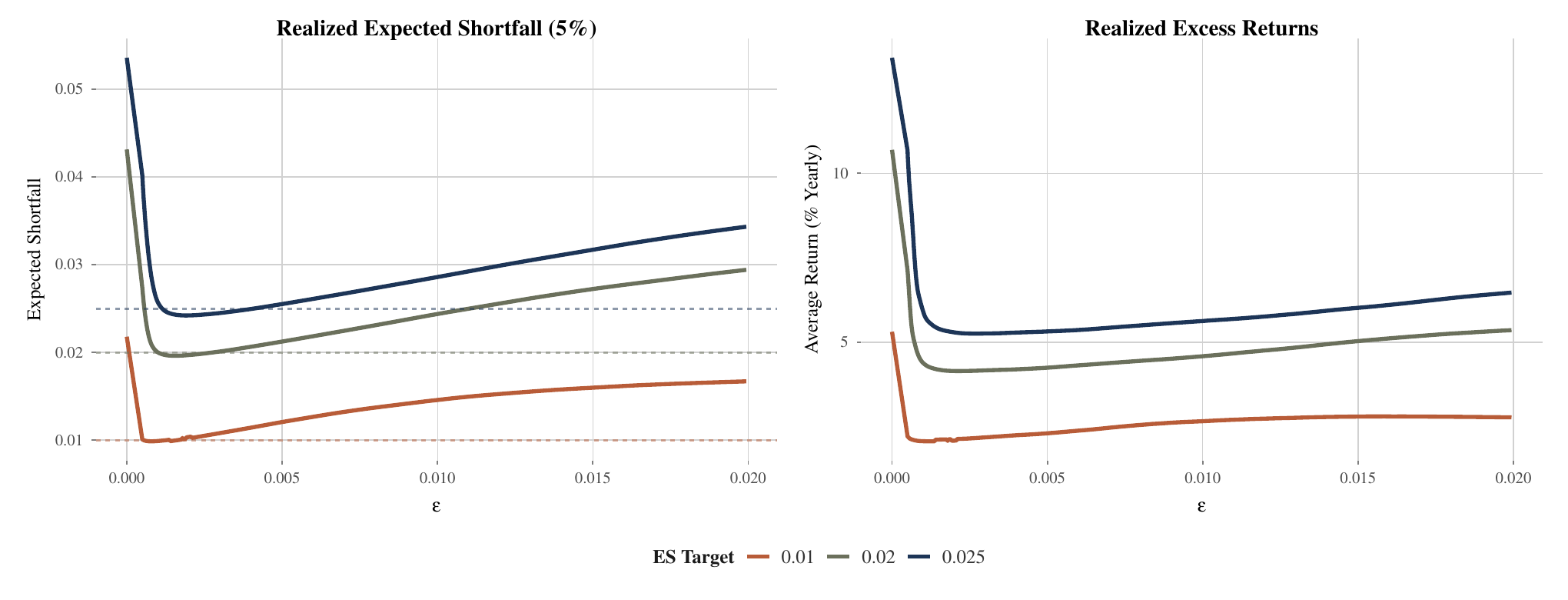}
  \caption{Realized Expected Shortfall and Excess Returns (01/2000 -- 05/2025).}  \label{fig:ES_app_1} 
  
  \vspace{-1em}
            \begin{center}
                \footnotesize 
\justifying \singlespacing
\noindent\textit{Notes}: Realized 5\% expected shortfall (left panel) and realized average yearly excess returns (right panel) as functions of the ambiguity parameter~$\varepsilon$ for three expected-shortfall targets $\bar{\tau} \in \{-0.01, -0.02, -0.025\}$. Portfolios are obtained as solutions to problem~\eqref{QMM_PC}, rebalanced every five trading days, and estimated using a rolling window of the past 2{,}000 trading days. We look at results from January 2000 through May 2025. The asset universe consists of the 49 Fama--French industry portfolios and the risk-free asset.
            \end{center}

\end{figure}

Figure~\ref{fig:ES_app_1} compares average realized portfolio returns with their corresponding realized unconditional expected shortfall ($\alpha = 5\%$) as the model-uncertainty parameter $\varepsilon$ varies, for three tolerance levels $\bar{\tau} \in \{-0.01, -0.02, -0.025\}$. The figure shows that the baseline (non-robust) specification substantially underestimates tail risk and, consequently, misrepresents the true risk--return trade-off: it selects portfolios with higher expected returns but with realized expected shortfall nearly twice the nominal target. The empirical results demonstrate that it is possible to attain the intended risk level by introducing a modest degree of model misspecification and solving the robust portfolio optimization problem using our methodology. In our application, this alignment between realized and targeted expected shortfall is achieved for values of $\varepsilon$ between $0.05\%$ and $0.4\%$, depending on the nominal risk tolerance.\footnote{A formal conditional expected shortfall test based on the ES backtesting procedure of \cite{du2017backtesting} confirms the same pattern; see Figure \ref{fig_es_backtest} in the Supplemental Appendix. The null of correct conditional ES control is rejected for the baseline model, but not for the robust specification.}

To understand the source of this reduction, we compare the optimal portfolios delivered by the robust and baseline specifications. The robust solution both increases the effective share invested in the risk-free asset and alters the composition and leverage of the risky component. For example, for the target level of $0.025$, roughly half of the reduction in expected shortfall relative to the baseline arises from the higher allocation to the risk-free asset, and the other half from the reweighting within the risky portfolio (see Figure \ref{fig_decomp} in the Supplemental Appendix). Looking at portfolio returns during the Global Financial Crisis and the COVID-19 crisis further shows that the robust portfolio control losses substantially more effectively than the baseline (Figure \ref{fig:ret_crisis} in the Supplemental Appendix).

Finally, we show that the ex-post strategy, which selects $\varepsilon$ to minimize, over the full sample, the deviation between realized and target expected shortfall-, is essentially implementable using only real-time data. Table~\ref{tab:PortfolioChoiceResults} shows that the ex-post portfolios achieve risk–return profiles that are closely matched by a feasible rolling-window procedure. In this procedure, $\varepsilon$ is set at each rebalancing using only the previous 2{,}000 trading days, and the resulting portfolios deliver nearly identical parameter values, realized expected shortfalls, and Sharpe ratios to those of the ex-post benchmark. Briefly, relative to the non-robust $\varepsilon = 0$ benchmark, data-driven robustness captures the risk-return tradeoff, attaining the ES targets substantially more reliably while preserving, and often improving the Sharpe ratio.

% Convert expected shortfall to yearly
% Add to the plots
% Plot 1 - Realized Returns, Realized Shortfall - ok
% Plot 2 - Decomposition of where the reduction is coming from, change in portfolio allocation - in progress ( re running panel )
% Plot 3 - Return in crisis   - appendix
% Table 1 - Strategy to implement  
% Appendix, ES backtest and sharpe ratio - ok 

\subsection{Consumption-based asset pricing under model misspecification}
\label{sec_ambiguity_risk_aversion}

In this application, we illustrate how our method can be incorporated into structural estimation by revisiting the classic equity premium puzzle. Specifically, we estimate risk aversion using equity returns data within the variant of the textbook consumption-based asset pricing model that allows for ambiguity about the joint distribution of asset returns described in Section \ref{CCAPM_section}. 

For this application, we use monthly CRSP stock-level returns from 1948:Q2 to 1999:Q2 (205 quarters). Observations with missing returns and zero delisting returns are excluded. To ensure a balanced panel, we retain only securities with non-missing observations for every month in the sample period, leaving our sample with 165 unique securities.\footnote{We impose this restriction because our construction holds portfolio weights constant and estimates each asset's quantile function from its return history. The restriction reflects that select firms listed for more than five decades are not representative of the universe of traded stocks, and their average returns likely overstate those available to investors in real time. This selection is common to all specifications, and so does not mechanically favor one  over another, but the levels of the estimates, and of risk aversion in particular, should be read with this caveat in mind.} Monthly returns are then compounded within each calendar quarter to obtain quarterly returns.We proxy for the market portfolio with a constant-weight, long-only portfolio of these stocks, with weights chosen to track the S\&P 500 total-return index.\footnote{We choose this over the more standard value-weighted average of the returns on the stocks in our panel for simplicity. Holding weights constant makes the market proxy a fixed combination of the same assets, just like our test portfolios, so that the pricing restriction in Proposition \ref{prop_asset_pricing} applies to it directly. The returns on our market proxy have a correlation of 0.988 with those of the S\&P 500 index and a similar standard deviation (7.3\%, against 7.6\% for the index). Details are provided in Supplemental Appendix \ref{app_CCAPM_prelim}} The risk-free rate is obtained from the Fama–French data library and converted to quarterly frequency to construct excess returns for both individual stocks and the market portfolio. All variables are deflated using quarterly inflation from the BEA NIPA Table T20304 (Nondurable Goods). We use quarterly real consumption of nondurable goods and services from the BEA National Income and Product Accounts (NIPA) to measure aggregate consumption growth. Inflation is computed as the log growth rate of the nondurable goods price index.

Our objective is to estimate the risk aversion parameter $\gamma$ using the pricing implication in Proposition~\ref{prop_asset_pricing}. For that, we must specify a class $\mathcal{F}$ to which the distribution of log-consumption growth under comonotonicity of asset returns and consumption growth is known to hold. We take a simple approach and assume that $\mathcal{F}$ is the class of normal distributions on $\mathbb{R}$. The key empirical step then consists of constructing portfolios whose returns are lognormally distributed under the comonotone (worst-case) specification.  Let $\mathcal{G} \subset \mathbb{R} \times \mathbb{R}_{+}$ denote a finite grid of parameter values $(\mu,\sigma)$. For each $(\mu,\sigma) \in \mathcal{G}$, define the target quantile function
\[
Q^{\mathrm{LN}}_{\mu,\sigma}(u)
:=
\exp\!\big(\mu + \sigma \Phi^{-1}(u)\big),
\qquad u \in (0,1),
\]
which corresponds to the quantile function of a lognormal distribution whose logarithm is $N(\mu,\sigma^2)$. Let $\widehat{\boldsymbol{Q}}(u) = (\widehat{Q}_1(u),\ldots,\widehat{Q}_J(u))'$ denote the empirical quantile functions of the returns of $J$ assets. For each grid point $(\mu,\sigma)$, we obtain portfolio weights by solving
\begin{equation} \label{eq:lognormal_projection}
\begin{aligned}
\widehat{w}(\mu,\sigma)
&\in 
\arg\min_{w \in \Delta^{J-1}}
\left\lVert
\int_{0}^{1}
(Q^{\mathrm{LN}}_{\mu,\sigma}(u)
-
w'\widehat{\boldsymbol{Q}}(u))\boldsymbol{P}^*_L(u) du
\right\rVert^2_{\Omega_{L}(\mu,\sigma)}
\,du + \lambda \|w\|_2 ^2 \\
\end{aligned}
\end{equation}
where  $\lambda>0$ is a regularization parameter, and we set $L=500$. Here, $\Omega_{L}(\mu,\sigma)$ is the ``model-implied'' optimal weighting matrix computed under the assumption that the target is $\operatorname{Lognormal}(\mu,\sigma)$. Then, for each fixed volatility parameter $\sigma$, we select the drift parameter $\mu$ that minimizes the  error,
\[
\widehat{\mu}(\sigma)
\in
\arg\min_{\mu : (\mu,\sigma)\in\mathcal{G}}
\left\lVert
\int_{0}^{1}
(Q^{\mathrm{LN}}_{\mu,\sigma}(u)
-
\hat{w}(\sigma,\mu)'\widehat{\boldsymbol{Q}}(u))\boldsymbol{P}^*_L(u) du
\right\rVert^2_{\Omega_{L}(\mu,\sigma)}
\]
This yields, for each $\sigma$, a portfolio $\widehat{w}(\widehat{\mu}(\sigma),\sigma)$ whose comonotone return distribution is closest, within the grid, to a lognormal distribution with volatility $\sigma$. We select the regularization $\lambda$ to ensure weight-dilution: specifically, we choose a $\lambda$ that results in a set of portfolios $(\hat{w}(\sigma))_{\sigma: \sigma \in \pi_1(\mathcal{G})}$ whose Herfindahl index coincides with the dispersion observed in the market portfolio (see Supplemental Appendix \ref{CCAPM_est_inf} ).\footnote{In principle, one could have chosen $\lambda$ so as to maximize the rate of distributional approximation of the estimator $\hat{w}(\sigma)$ that targets $Q^{\mathrm{LN}}_{\hat{\mu}(\sigma),\sigma}(u)$, as suggested in Remark \ref{remark_rate_optimal}, though this would require knowing the rate of strong approximation of $Q^{\mathrm{LN}}_{\hat{\mu}(\sigma),\sigma}(u)$ to a Gaussian process, which in its turn depends on properties of the cross-section of asset returns. We have experimented with different choices of $\lambda$, including a ridgeless benchmark that is known to be optimal under some conditions (Remark \ref{remark_ridgeless}), and have observed that results are mostly invariant to it.}

We assume that consumption growth is serially independent and identically distributed and lognormal under both the reference and comonotone measures. Formally,
\[
\left\{\log R_{tc}\right\}_{t\geq 1}
\overset{\mathrm{i.i.d.}}{\sim}
\mathcal{N}\!\left(\mu_c,\sigma_c^2\right)
\quad\text{under }P_0,
\qquad
\left\{\log R_{tc}\right\}_{t\geq 1}
\overset{\mathrm{i.i.d.}}{\sim}
\mathcal{N}\!\left(\widetilde{\mu}_c,\widetilde{\sigma}_c^2\right)
\quad\text{under }P^C.
\]

Proposition \ref{prop_asset_pricing} then implies that the equilibrium expected returns of portfolios that admit a log-normal distribution under $P^C$ are characterized by their covariance structure with log-consumption growth, their log-variance under $P^C$ and the structural parameter vector
\[
\theta \equiv
\left(\epsilon,\gamma,\mu_c,\sigma_c,\widetilde{\mu}_{c},\widetilde{\sigma}_{c}\right)
\in [0,1]\times\mathbb{R}_{+}\times\mathbb{R}\times\mathbb{R}_{++},
\]
where $\epsilon$ is the ambiguity parameter, $\gamma$ is the coefficient of relative risk aversion, and $(\widetilde{\mu}_{c},\widetilde{\sigma}_{c})$ denote, respectively, the mean and standard deviation of log consumption growth under the comonotone specification. 
In Supplemental Appendix \ref{CCAPM_ident}, we establish that, under the maintained hypothesis that asset returns admit a one-factor representation with log consumption growth as the pricing factor under the reference measure $P_0$, these structural parameters are jointly identified. Identification is obtained from (i) the cross-sectional covariance matrix of asset returns, (ii) the portfolios' covariances with log consumption growth, and (iii) the equilibrium pricing restriction in Proposition \ref{prop_asset_pricing}. Supplemental Appendix \ref{CCAPM_est_inf} then shows how these parameters may be estimated using a minimum-distance estimator and inference be performed using the delta method.

We benchmark our results against the rare disaster specification. First, we impose $\varepsilon=0$, thereby eliminating ambiguity. Second, we consider the standard CCAPM, setting $\varepsilon=0$ and choosing $\gamma$ to satisfy the restriction implied by the market portfolio. Third, we consider a rare-disaster specification in which both $\varepsilon$ and the worst-case consumption moments are calibrated to match the cross-country mean and standard deviation of contractions in per capita GDP during the disaster episodes documented by \cite{barro2006rare}. Supplemental Appendix \ref{CCAPM_rob} provides further details on the construction and implementation of these alternative specifications.

\subsubsection{Results}

Table \ref{main_results_CCAPM_table} reports the structural estimates and pricing performance of the alternative specifications of the consumption-based asset-pricing model. The main specification assigns a relatively small probability to the comonotone state, with $\widehat{\varepsilon}=3.21\%$, but delivers a substantially smaller estimate of risk aversion than specifications that rule out ambiguity. The estimated coefficient of relative risk aversion is $\widehat{\gamma}=9.00$, with a standard error of $4.60$. In contrast, imposing $\varepsilon=0$ while retaining the same portfolio-based identification strategy yields $\widehat{\gamma}=181.45$, and the standard CCAPM, in which $\gamma$ is chosen to price the market portfolio, yields $\widehat{\gamma}=210.68$.

Importantly, the small estimate of $\varepsilon$ masks a substantially larger role for ambiguity in asset prices. While $\widehat{\varepsilon}=3.21\%$, the implied SDF weight of the comonotone state is $\widehat{\kappa}=19.2\%$. This reflects the adverse consumption distribution under $P^C$: mean consumption growth is $-9.5\%$, compared with $0.64\%$ under $P^0$, with a standard deviation of $14.27\%$. Consequently, the comonotone state receives disproportionate marginal-utility weight. As anticipated by Proposition \ref{prop_asset_pricing}, this allows the model to rationalize observed premia with substantially less risk aversion than specifications imposing $\kappa=0$.

The pricing performance on different sets of portfolios is also improved by relying on our main specification. The RMSE is $0.31\%$ for the robust portfolios and $0.86\%$ for individual stocks, compared with $0.60\%$ and $1.70\%$ when imposing $\varepsilon=0$, and $0.74\%$ and $1.93\%$ under the standard CCAPM. The comparison between columns~(1) and~(2) is particularly informative, since both specifications use the same test assets and identification strategy. The zero market-pricing errors in columns~(3) and~(4) are mechanical, as these specifications impose the market-portfolio pricing restriction.

\begin{figure}[h] 
    \centering
    \includegraphics[width=0.8\textwidth]{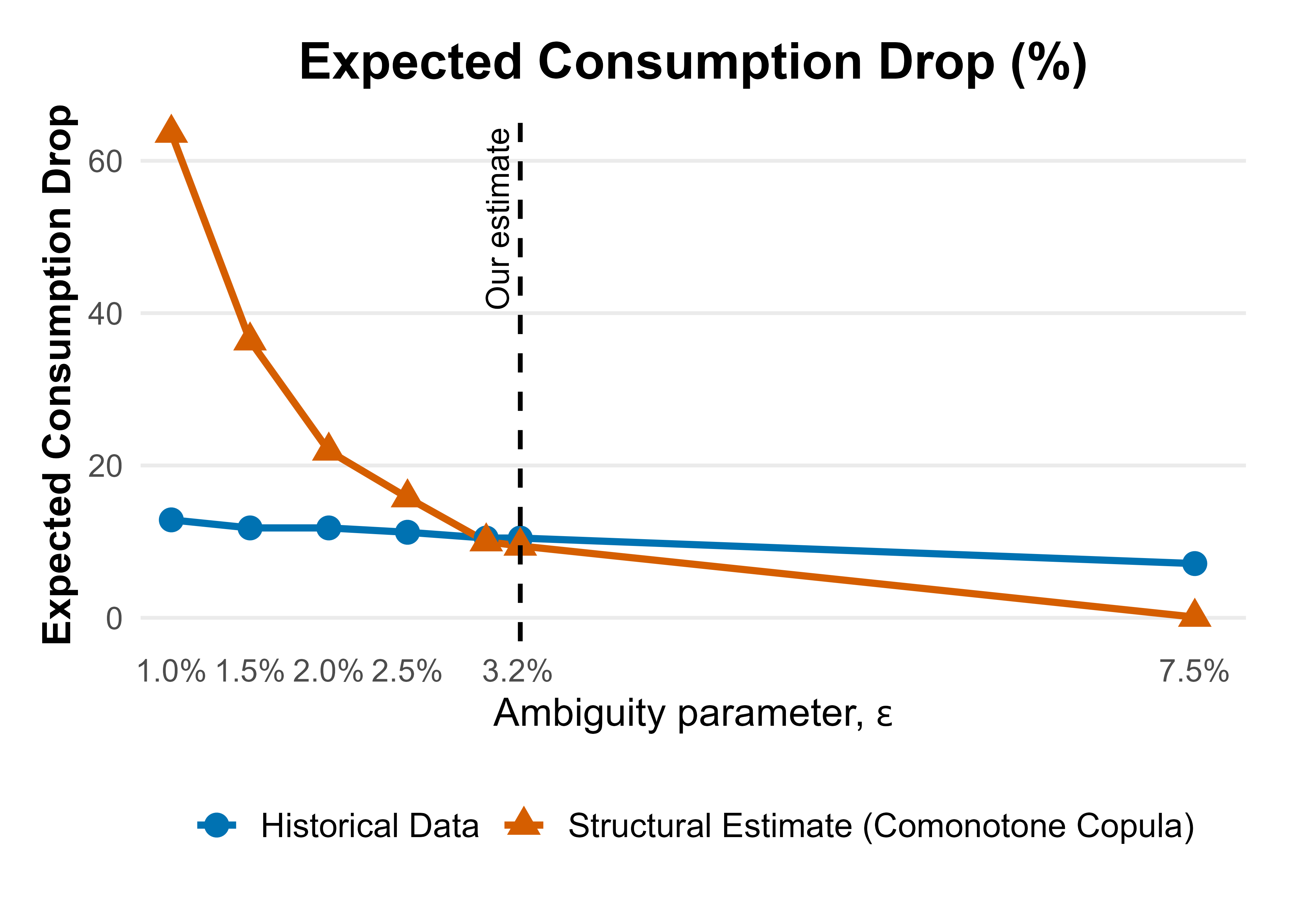}

    \caption{Model-Implied and Historical Consumption Contractions}
    \label{CCAPM_external_validity}
\vspace{-1em}

    \begin{center}
	\justifying
    \footnotesize 
\singlespacing
    \noindent\textit{Notes:}
    The figure compares model-implied and historical consumption
    contractions across values of the ambiguity parameter~$\varepsilon$.
    For each value of~$\varepsilon$, we fix the ambiguity parameter at that
    value, re-estimate the remaining parameters of the main specification (see Supplemental Appendix \ref{CCAPM_ident} and \ref{CCAPM_est_inf}),
    and report the implied expected contraction in consumption growth under
    the comonotone  measure~$P^C$.
    The historical series reports the absolute value of average consumption
    growth among the lowest $\varepsilon$ percent of observations in the
     Macrohistory Database from \cite{jorda2017macrofinancial}, using all available
    observations for real per capita consumption in the US economy (1870-2020, yearly).
    The dashed vertical line marks the baseline estimate,
    $\widehat{\varepsilon}=3.21\%$.
    Consumption contractions are expressed as positive magnitudes in
    percentage points. Given that quarterly consumption series are not available before 1947, we rely on annual data and interpret $\varepsilon$ as the share of periods spent in the adverse state. 
    \end{center}
\end{figure}

The rare-disaster specification provides a useful benchmark. Calibrating $\varepsilon=0.42\%$ and the adverse-state consumption moments to \cite{barro2006rare} yields $\widehat{\gamma}=7.31$, close to our main estimate, but with larger pricing errors.\footnote{In our application, we take the asset return process to be the primitive for simplicity. So we do not attempt to explain excess stock market volatility (relative to dividend volatility) as in \cite{wachter2013can}. If that was the case, we would need to extend the model.} In contrast, our adverse state is disciplined by the covariance and pricing restrictions of the model. Figure \ref{CCAPM_external_validity} provides an external assessment of its magnitude: at $\widehat{\varepsilon}=3.21\%$, the model-implied consumption contraction closely matches its historical counterpart, estimated from annual consumption growth over 1870-2020 using the data from \cite{jorda2017macrofinancial}.

In Table \ref{tab:oos_pricing_performance} of the Supplemental Appendix, we provide evidence that the superior performance of our ambiguity-averse asset pricing model is not mechanically driven by a more flexible parametrization resulting in improved in-sample fit. Using quarterly observations from 1999:Q3 through 2024:Q3, we conduct an out-of-sample validation exercise whereby, holding all parameters and portfolio weights at their in-sample values, we assess the prediction error of different models in the out-of-sample windows. The ambiguity specification attains the lowest pricing errors for the market portfolio and individual stocks, whereas the specifications without ambiguity require risk-aversion coefficients exceeding 180.

We also use data from 1999:Q3 through 2024:Q3 to assess the robustness of our results to the inferential approximation. The inference approach outlined in Supplemental Appendix \ref{CCAPM_est_inf} abstracts away from estimation error in the weights $(\hat{w}(\sigma))_{\sigma}$, only accounting for error in moments of the cross-section of returns. Our results on linear functionals in Section \ref{prop_inference_linear} indicate that such approximation is warranted when portfolio weights and moments of stock returns are estimated at independent samples, with the subsample used to estimate weights being much larger than the one used to evaluate moments of return. In Table \ref{tab:oos_structural_estimates} of the  Supplemental Appendix, we therefore re-estimate the structural parameters on the out-of-sample observations, keeping the portfolio weights at their in-sample estimates, restricted to securities present in both samples and renormalized to sum to one. The resulting estimates, $\gamma$ between 9.6 and 10.9 and $\varepsilon$ between 3.2\% and 5.0\%, are close to the baseline in Table~\ref{main_results_CCAPM_table}. The point estimates imply a deeper mean contraction under the comonotone measure ($-14\%$ versus $-9.5\%$), lower dispersion (5.3\%--8.8\% versus 14.27\%), and a larger comonotone SDF weight ($\kappa$ of 21.7\%--32.3\% versus 19.2\%), although none of these differences is statistically significant.

\subsection{Assessing the impact of the Brumadinho Barrage rupture}

In this application, we empirically evaluate the distributive impact of the Brumadinho disaster—a 2019 collapse of a mining tailings dam in the municipality of Brumadinho, Minas Gerais, that caused extensive loss of life and severe environmental and economic disruption—on the wages of formal-sector workers. The main empirical challenge motivating the use of the distributional synthetic control method is the nature of the shock, which simultaneously affected Brumadinho and multiple neighboring municipalities. The absence of a clear untreated comparison group thus necessitates the construction of a synthetic control unit. The approach outlined in Section \ref{statistical_theory} is particularly well suited to this setting: the large pool of potential control municipalities favors regularization, and valid inference is required to assess effects across the wage distribution and to assess the plausibility of the research design using pre-treatment data withheld from the estimation procedure.

The January 25, 2019 collapse of a mining tailings dam in Brumadinho, Minas Gerais caused 270 deaths, severe environmental contamination, and broad socioeconomic disruption across 26 municipalities, including a halt to mining activity and a sharp decline in local revenues.\footnote{For comprehensive and detailed information regarding affected cities and the reparations, please refer to the \href{https://www.mg.gov.br/pro-brumadinho/pagina/entenda-o-acordo-judicial-de-reparacao-ao-rompimento-em-brumadinho}{official website of the State Government of Minas Gerais}. For the expenditure report on reparations by Vale, please refer to the \href{https://www.vale.com/w/brumadinho-vale-desembolsou-cerca-de-r-27-bilh\%C3\%B5es-para-repara\%C3\%A7\%C3\%A3o-e-descaracteriza\%C3\%A7\%C3\%A3o-de-barragens}{official website of the company}. Both sources are  in Portuguese.} Although extensive reparations and reconstruction efforts—totaling roughly USD 7.6 billion—aimed to mitigate these effects and stimulate recovery, the net impact on labor markets remains ambiguous: the disaster likely reduced employment opportunities in the short run, yet compensation programs, public investments, and subsequent rebuilding activities may have offset or redistributed these losses across workers with different characteristics.

\subsubsection{Data and empirical strategy} \label{sec:brumadinho_strategy}

Our primary outcome of interest is the distribution of average monthly wages for private-sector workers in each municipality. We use the publicly accessible Brazilian employer–employee matched data (RAIS) to construct the empirical quantile function for each municipality–year pair. The RAIS database (Relação Anual de Informações Sociais, or Annual Social Information Report) is a comprehensive dataset maintained by the Brazilian Ministry of Labor and Employment and contains information on formal-sector employment in the country, including both public- and private-sector workers.\footnote{The dataset is collected annually from employers through mandatory reporting requirements. Employers must provide detailed information on their employees, including employment status, occupation, earnings, and other relevant demographic characteristics. In the publicly accessible version, we observe for each municipality the entire wage distribution of formal-sector workers, though individual identifiers are not available.} We use data from 2017–2021; see Supplemental Appendix \ref{brumadinho_data} for additional details on dataset construction.

We set the treatment year to 2019, $t^* = 2019$, and define the donor pool as all other municipalities in the state of Minas Gerais that were not affected by the barrage rupture ($p = 827$). We consider two approaches:

We consider two approaches to computing the synthetic control weight. First, we consider a unit-weight benchmark given by:
\begin{equation}
\label{eq_estimator_dsc1}
    \hat{\theta}_n \in \operatorname*{arg\,inf}_{\theta \in B_{\mathbb{R}^p,1}(0)}
    \left\|
    \left(
    \int_{0}^{1}
    \left(\hat{Q}_{2018}(u) - \theta' \boldsymbol{J}_{2018,p}(u)\right)
    \boldsymbol{P}_L^*(u)\, du
    \right)
    \right\|_{2, \mathbb{I}_L}^2 ,
\end{equation}
where $\hat{Q}_{2018}(\cdot)$ is Brumadinho's empirical average monthly wage quantile function in 2018, and $\boldsymbol{J}_{2018,p}(\cdot)$ denotes the empirical wage quantile functions of the control units. We observe that, if one takes $L=\infty$ in \eqref{eq_estimator_dsc1}, then by Parseval's identity, one recovers an $L^2$-unit ball version of \citeauthor{Gunsilius2023}'s (\citeyear{Gunsilius2023}) estimator, who considers simplex regularization.

In addition to estimator \eqref{eq_estimator_dsc1}, we illustrate the gains of optimally weighting over-identifying restrictions and tuning the regularization parameter by considering a ridge-less estimator \eqref{eq_estimator_dual} that is a version $\tilde{\theta}_n$ of computed using a feasible estimator of the optimal weighting in Remark \ref{optimal_weights}. We consider the ridge-less benchmark for parsimony, though observe it can be optimal in several settings (Remark \ref{remark_ridgeless}).

For $t\neq t^*$, estimates of Brumadinho's counterfactual $u$-quantile of the wage distribution are given by $\hat{Q}_{\text{Counterfactual},t}(u) = \hat{\theta}_n'\boldsymbol{J}_{t,p}(u)$ (or $\tilde{\theta}_n'\boldsymbol{J}_{t,p}(u)$), where $\boldsymbol{J}_{t,p}(u)$ is the vector with the empirical $u$-quantiles of the donor pool at year $t$. We construct 95\% pointwise confidence bands for the counterfactuals as follows. For the weights given by $\tilde{\theta}_n$, we rely on the results in Section \ref{inference_linear} to compute a confidence region that accounts for both estimation of the weights, as well as the donor pool quantile function. For the estimator given by \eqref{eq_estimator_dsc1}, given that the estimator is defined by a fixed radius,  we rely on a \citet{Berger1994} as briefly mentioned in Section \ref{section_stochastic_penalty}. Specifically, denoting by $\mathcal{I}_{0,975}(\lambda)$ a $97.5\%$ confidence region for the counterfactual when the multiplier is fixed at $\lambda$, the resulting confidence region that accounts for a stochastic penalty is given by:

$$\cup_{\lambda \in \mathcal{L}_{0.975}} \mathcal{I}_{0,975}(\lambda)\, ,$$
where $\mathcal{L}_{0.975}$ is a $97.5\%$ confidence region for the Lagrange multiplier of the ball constraint in the population analog of \eqref{eq_estimator_dsc1}, whose construction is detailed in Supplemental Appendix \ref{app_stochastic_penalty}. In all confidence region constructions, we assume the approximation bias that enters the GMLM to be negligible, in tandem with the ``perfect match'' condition \eqref{eq_dsc_match} underlying DSC designs.

\subsubsection{Results}

We evaluate the distributional effects for the years $t \in \{2017, 2019, 2020, 2021\}$. Brumadinho's observed empirical quantiles are shown in solid black lines, while the estimated counterfactuals are shown in blue (identity weights \textit{cum} unit radius) or red (optimally-weighted ridgeless weights). Shaded regions represent the 95\% pointwise confidence intervals of each corresponding estimand. We estimate counterfactuals in levels, but report effects in logs for visualization, with the corresponding confidence regions converted to logs using the delta method.

\begin{figure}[h]
	\centering

	\begin{subfigure}[H]{0.87\textwidth}
		\centering
		\includegraphics[width=\textwidth]{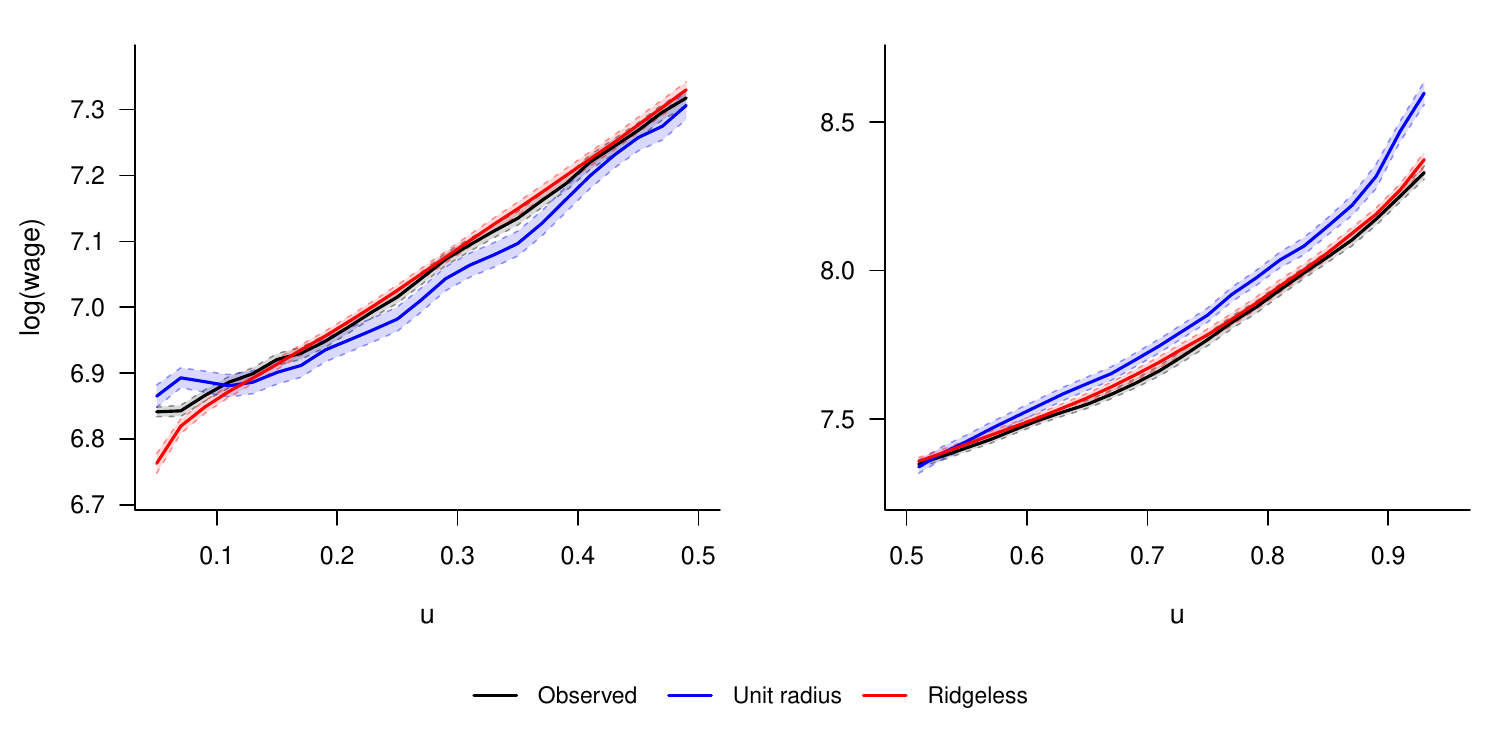} 
		\caption{Validation exercise (2017)}
        \label{fig:validation}
	\end{subfigure}
	\begin{subfigure}[H]{0.87\textwidth}
		\centering
		\includegraphics[width=\textwidth]{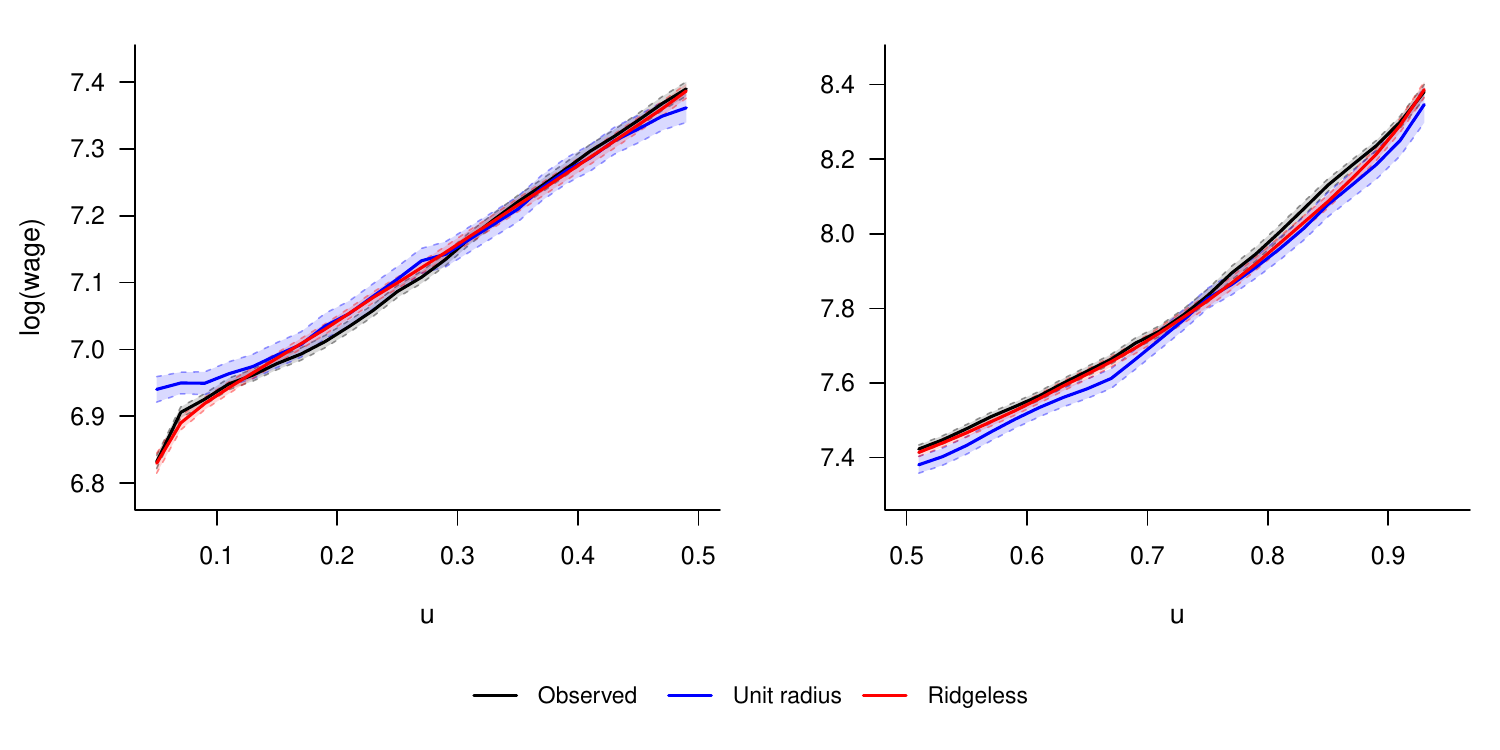} 
		\caption{Treatment effects (2019)}
        \label{fig:treat2019}
	\end{subfigure}

	\caption{Distributional effects of Brumadinho's barrage rupture on log-wages (2017 and 2019) }
\vspace{-2em}
\begin{center}
	\justifying
    \footnotesize 
\singlespacing
    \noindent\textit{Notes:} Each panel reports percentile-wise differences between the observed (black solid line) and counterfactual distributions (blue and red solid lines), along with 95\% confidence regions (shaded areas), summarizing the distributional effects of the rupture across the entire wage distribution. We construct the counterfactual wage distribution for Brumadinho (blue and red solid lines) by applying the distributional synthetic control procedure. The donor units are defined in Section \ref{sec:brumadinho_strategy}. The synthetic control weights are obtained by matching Brumadinho’s empirical wage distribution in the pre-treatment year 2018, using either an identity weighted unit-radius estimator (blue), or an optimally-weighted ridgeless estimator (red). These estimated weights are then applied to the donor municipalities’ post-treatment ( and 2017 pre-treatment in the validation exercise) empirical quantile functions to generate the counterfactual distribution that would have prevailed absent the disaster. 95\%  pointwise confidence regions are constructed for each counterfactual quantile following the procedure described in Section \ref{sec:brumadinho_strategy} and reported as shaded areas. We estimate weights in levels and then convert the resulting counterfactual estimates and confidence regions to the log-scale (confidence intervals in logs are obtained from the delta methods). We also report in dark the observed  (treated)  empirical quantiles  in Brumadinho, along with a 95\% pointwise confidence region constructed using standard asymptotic methods.
	\end{center}
\end{figure}

As a plausibility check on the assumptions underlying the research design, we begin by evaluating how well the weights estimated using the distributions in 2018 replicate the wage distribution of Brumadinho in 2017, in an exercise that shares a similar spirit to checking for pre-trends in differences-in-differences designs  \citep{Roth2023}. Figure \ref{fig:validation}  presents the results of this analysis. We see that the ridgeless estimator is able to much better track the observed distribution of 2017 Brumadinho than the unit radius estimator, which tends to perform poorly. This conclusion is also consistent with the results of implementing the J-test outlined in Supplemental Appendix \ref{app_bias_aware} to test the null hypothesis that there exists a weight $w^* \in B_{\mathbb{R}^p,1}(0)$ such that \eqref{eq_dsc_match} holds: the p-value clearly rejects the null at the 5\% level, thus suggesting that unit ball weights are not able to reproduce the 2018 Brumadinho population quantiles.\footnote{The J-test in the Appendix is computed for a given multiplier $\lambda$. To account for a fixed radius in \eqref{eq_estimator_dsc1}, we thus adopt a \citet{Berger1994} construction. Specifically,  let $\hat{p}_\lambda$ denote the p-value when the multiplier is fixed as $\lambda$. Our p-value is then given by $\hat{p} = \sup_{\lambda \in \mathcal{L}_{0.975}} ( \hat{p}_\lambda  + 0.025)$. We obtain $\hat{p} \approx 0.025 $, thus indicating the supremum in the construction is close to zero.} While the J-test also rejects the null of correct specification in the optimally-weighted estimator -- a fact that is also consistent with the 2017 validation exercise, given that the ridgeless counterfactual performs somewhat poorly at percentiles smaller than 10\% --, we observe that the statistic is an order of magnitude smaller than the one obtained under unit radius. We also notice that the confidence regions obtained from using optimal weights are much tighter than those obtained from identity weights. Consequently, in what follows, we focus on the optimally-weighted ridgeless estimator, since it appears to provide both a better fit as well as reduced confidence regions.\footnote{In Supplemental Appendix \ref{brumadinho_add_results} we also provide a visual check of the ``weight dilution'' condition required for a Gaussian approximation in our setting, by plotting the spatial distribution of estimated weights across the donor pool municipalities. Both methods lead to diluted weights, though the ridgeless estimator weights are more homogeneously distributed across space. }

\begin{figure}[h]
	\centering

	\begin{subfigure}[H]{0.87\textwidth}
		\centering
		\includegraphics[width=\textwidth]{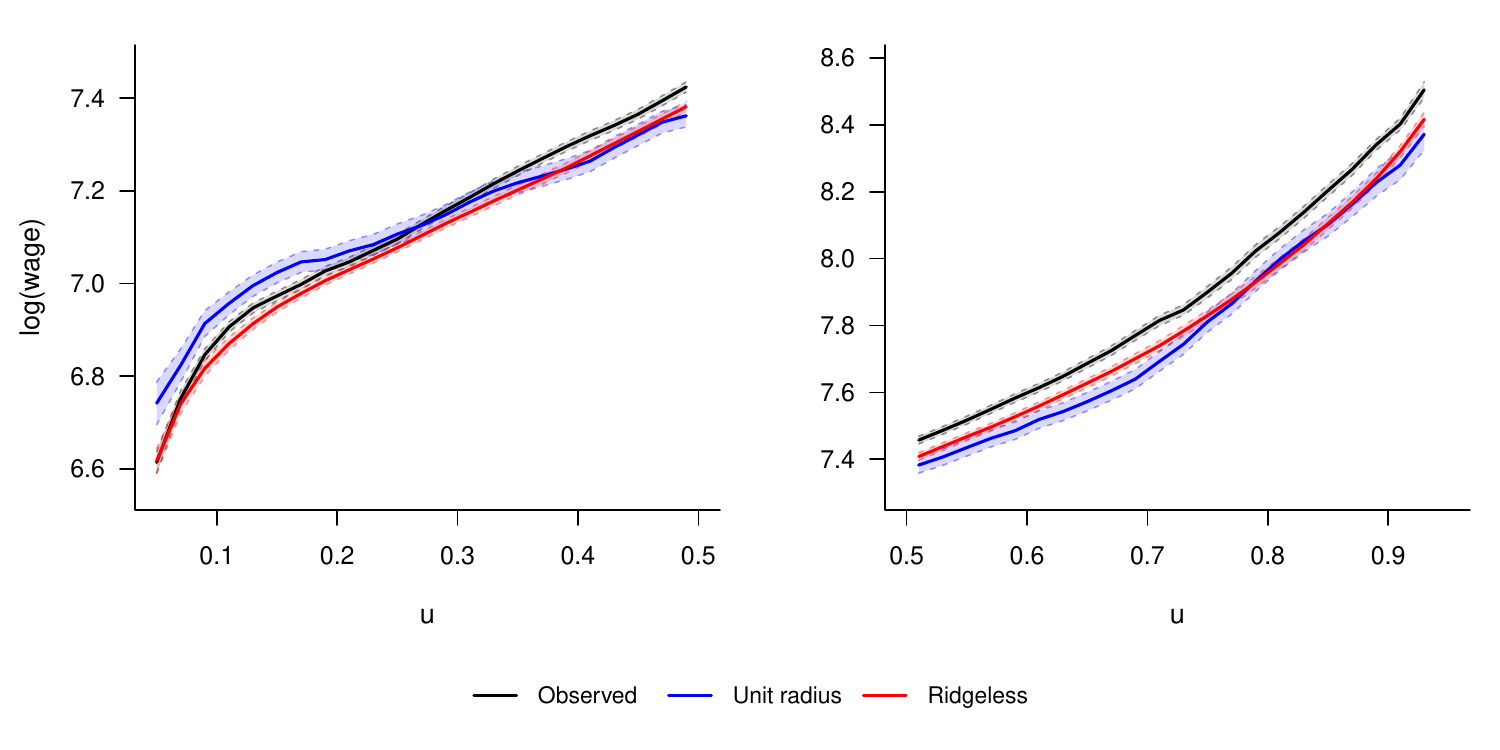} 
		\caption{Treatment effects (2020)}
        \label{fig:treat2020}
	\end{subfigure}
	\begin{subfigure}[H]{0.87\textwidth}
		\centering
		\includegraphics[width=\textwidth]{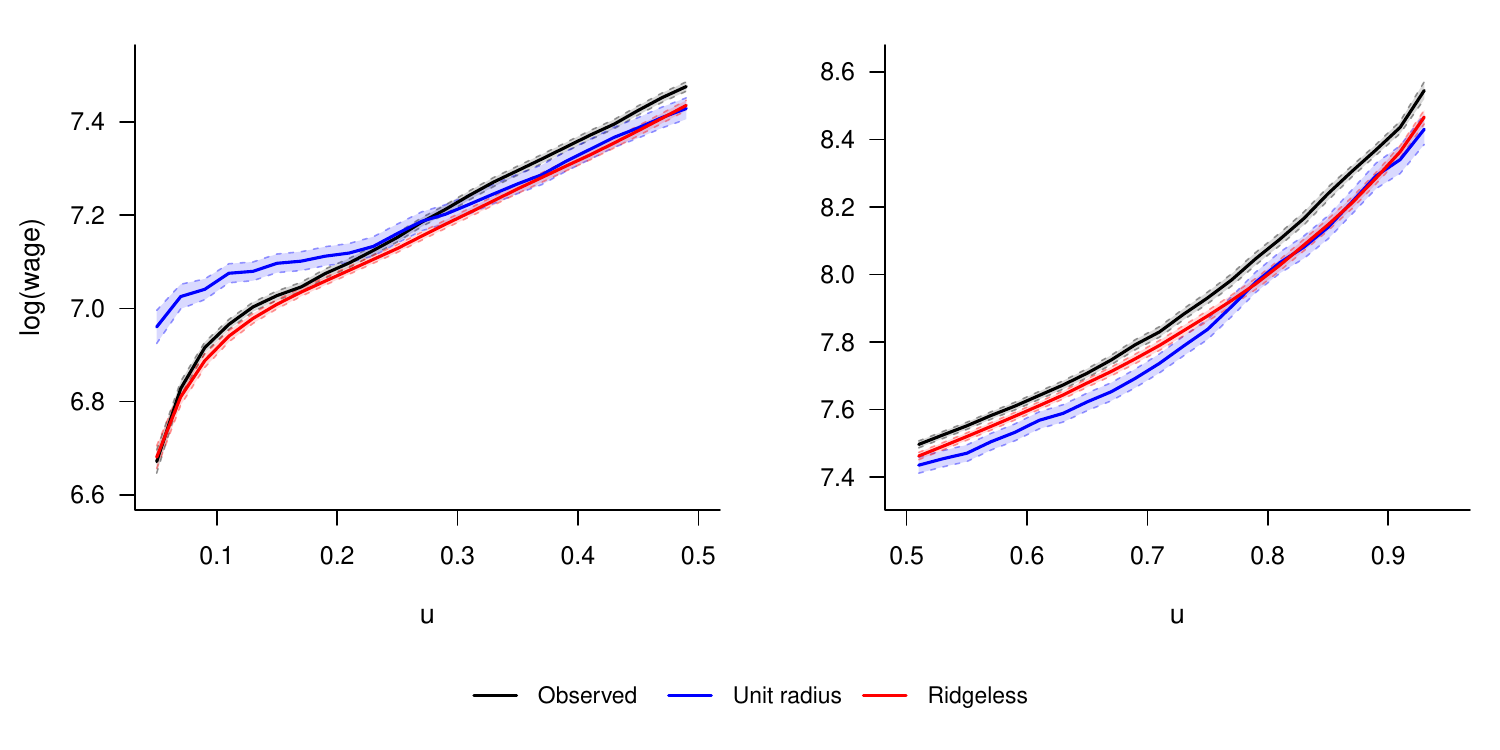} 
		\caption{Treatment effects (2021)}
        \label{fig:treat2021}
	\end{subfigure}

	\caption{Distributional effects of Brumadinho's barrage rupture on log-wages (2020 and 2021) }
    \vspace{-2em}
	%\label{fig:treat_effects}
\begin{center}
	\justifying
    \footnotesize 
\singlespacing
    \noindent\textit{Notes:} Each panel reports percentile-wise differences between the observed (black solid line) and counterfactual distributions (blue and red solid lines), along with 95\% confidence regions (shaded areas), summarizing the distributional effects of the rupture across the entire wage distribution. We construct the counterfactual wage distribution for Brumadinho (blue and red solid lines) by applying the distributional synthetic control procedure. The donor units are defined in Section \ref{sec:brumadinho_strategy}. The synthetic control weights are obtained by matching Brumadinho’s empirical wage distribution in the pre-treatment year 2018, using either an identity weighted unit-radius estimator (blue), or an optimally-weighted ridgeless estimator (red). These estimated weights are then applied to the donor municipalities’ post-treatment empirical quantile functions to generate the counterfactual distribution that would have prevailed absent the disaster. 95\%  pointwise confidence regions are constructed for each counterfactual quantile following the procedure described in Section \ref{sec:brumadinho_strategy} and reported as shaded areas. We estimate weights in levels and then convert the resulting counterfactual estimates and confidence regions to the log-scale (confidence intervals in logs are obtained from the delta methods). We also report in dark the observed  (treated)  empirical quantiles  in Brumadinho, along with a 95\% pointwise confidence region constructed using standard asymptotic methods.
	\end{center}
\end{figure}

Figure \ref{fig:treat2019} reports the distributional treatment effects for 2019. While point estimates of the observed and counterfactual quantile curves intercept and cross -- an indicative of heterogeneity in the distributional response to the shock --, confidence regions often overlap, thus hindering a putative interpretation. A remarkably different pattern then emerges in 2020 and 2021 (Figures \ref{fig:treat2020} and \ref{fig:treat2021}). In these years, the counterfactual quantile curve always remaining significantly below observed quantiles, i.e the observed wage distribution first order stochastically dominates the counterfactual one. 

Overall, our results reveal substantial and heterogeneous distributional effects on wages. In 2019, the fact that the observed quantile curve remains below the counterfactual across percentiles 10--30 and then basically overlaps with it in the range 30-75 is consistent with a \textit{replacement effect}, whereby intermediate-paying wages are replaced by low-payment (below 30th percentile) contracts, though we caution against a definitive assertion given the noisiness of estimates. In contrast, by 2020 and 2021, the pattern more closely resembles strict first-order stochastic dominance, with observed quantiles strictly exceeding the counterfactual across the entire distribution. This shift is consistent with an upward pressure on wages -- possibly resulting from a combination of physical capital destruction and financial reparations being paid to the local government and residents --, particularly among the high-earning Brumadinho’s Vale employees, who may have gained bargaining power in the aftermath of the disaster.\footnote{An alternative explanation for the rise around the median is the emergence of new mid-wage employment opportunities three years after the rupture, potentially reflecting sectoral adjustments induced by the disaster.}

\section{Concluding remarks}
\label{conclusion}
This paper introduced estimation and inference methods for quantile mixtures. We have shown that these objects naturally arise in a wide range of economic problems, ranging from financial to causal inference applications. We have introduced a generalized method-of-moments estimator for mixture weights that takes a particular appealing computational form. We have shown how inference based on the GMLM estimator can be conducted in settings where the number of basis functions is large, with tools that properly account for both regularization and approximation biases. We then considered three empirical applications that illustrate the power of our approach in (i) performing robust portfolio management, (ii) estimating and validating an ambiguity-averse consumption-based asset pricing model, and (iii) assessing the distributional consequences of a large environmental disaster in Brazil.

From the Econometric viewpoint, we believe that the extension of the bias-aware inference methods discussed in Supplemental Appendices \ref{app_stochastic_penalty}  and \ref{app_bias_aware} to more general sieve and constrained estimation problems is a promising venues of future research. Indeed, the construction of confidence regions for approximation biases through J-tests (Supplemental Appendix \ref{app_bias_aware}) and our proposed method to devise a confidence region for a Lagrange multiplier of an estimation problem whose penalty is set in ``primal'' form (Supplemental Appendix \ref{app_stochastic_penalty}) appear to be more broadly applicable than in the quantile mixture setting we have considered herein. We also believe that our approach to quantile mixtures could possibly be adapted to conduct inference in density mixture models, by replacing Legendre polynomials with Hermite polynomials, quantile functions with distribution functions, and strong approximations of quantile processes with those known to hold for distribution functions \citep[see e.g.][Chapter 10.7]{Pollard_2001}. From the perspective of our empirical applications, it would be interesting to understand whether our robust risk management approach could be used to rank portfolios strategies with different risk exposures, by computing the reduction in expected returns required by our methodology to ensure proper risk control.

{\singlespacing
\bibliography{bibliography2025}
\bibliographystyle{chicago}
}

\pagebreak

% table_Portfolio_Choice_results.tex

\begin{table}[H]
\centering
\caption{Realized Performance of Robust and Non-Robust Strategies by Expected–Shortfall Target}
\label{tab:PortfolioChoiceResults}

\begin{tabular}{lcccccc}
\toprule
\multicolumn{7}{c}{\textbf{Panel A: Target Expected Shortfall = 0.025}} \\
\midrule
Strategy & $R - R_f$ & Sharpe Ratio & Mean $\varepsilon$ & Q25 $\varepsilon$ & Q75 $\varepsilon$ & ES$_5$ \\
\midrule
$\varepsilon = 0$     & 13.32\% & 0.81 & 0 & 0 & 0 & 0.0536 \\
\textbf{Rolling Window   }     & \textbf{5.11\% } & \textbf{0.83} & \textbf{0.0059} & 0\textbf{.0011} & \textbf{0.0132 }& \textbf{0.0279} \\
Ex-post               & 5.11\%  & 0.92 & 0.0041 & 0.0041 & 0.0041 & 0.0250 \\
\midrule

\multicolumn{7}{c}{\textbf{Panel B: Target Expected Shortfall = 0.020}} \\
\midrule
Strategy & $R - R_f$ & Sharpe Ratio& Mean $\varepsilon$ & Q25 $\varepsilon$ & Q75 $\varepsilon$ & ES$_5$ \\
\midrule
$\varepsilon = 0$     & 10.61\% & 0.84 & 0 & 0 & 0 & 0.0431 \\
Rolling Window        & \textbf{4.56\%}  & \textbf{0.93} & \textbf{0.0042} & \textbf{0.0006} &\textbf{ 0.0077} & \textbf{0.0222} \\
Ex-post               & 4.01\%  & 0.98 & 0.0027 & 0.0027 & 0.0027 & 0.0200 \\
\midrule

\multicolumn{7}{c}{\textbf{Panel C: Target Expected Shortfall = 0.010}} \\
\midrule
Strategy & $R - R_f$ & Sharpe Ratio& Mean $\varepsilon$ & Q25 $\varepsilon$ & Q75 $\varepsilon$ & ES$_5$ \\
\midrule
$\varepsilon = 0$     &  5.11\% & 0.96 & 0 & 0 & 0 & 0.0218 \\
Rolling Window        & \textbf{2.46\%}  & \textbf{1.20 }& \textbf{0.0064} & \textbf{0.0007} & \textbf{0.0075} & \textbf{0.0116} \\
Ex-post               & 2.52\%  & 1.29 & 0.0005 & 0.0005 & 0.0005 & 0.0100 \\
\bottomrule
\end{tabular}
\vspace{-1em}
\begin{center}
\footnotesize 
\justifying
\singlespacing
\noindent\textit{Notes:} The table reports realized 5\% expected shortfall, realized average yearly excess returns, annualized Sharpe ratios, and the values of the ambiguity-aversion parameter $\varepsilon$ for different strategies and for three expected-shortfall targets $\bar{\tau} \in \{0.01, 0.02, 0.025\}$. The $\varepsilon = 0$ portfolios are obtained as solutions to problem~\eqref{QMM_ES_BASELINE}, rebalanced every five trading days, and estimated using a rolling window of the past 2{,}000 trading days. We examine results from January 2000 through May 2025. The asset universe consists of the 49 Fama–French industry portfolios and the risk-free asset. In the first strategy, the parameter $\varepsilon$ is fixed at 0 at each rebalancing; in the Ex-post strategy, the parameter is chosen to minimize the realized expected shortfall deviation to the target for the entire time-series; and in the rolling-window strategy, the parameter is updated at each rebalancing as the value that minimizes the realized expected shortfall relative to the target over the past 2{,}000 trading days (so using only information available at that point in time).
\end{center}
\end{table}

\begin{table}[h] 
\centering
\caption{Ambiguity CCAPM: Structural Estimates and Pricing Performance}
\label{main_results_CCAPM_table}

\small
\setlength{\tabcolsep}{5pt}
\renewcommand{\arraystretch}{1.05}

\begin{tabular*}{\textwidth}{
    @{\extracolsep{\fill}}
    l
    cccc
    @{}
}
\toprule
& \multicolumn{4}{c}{Model specification} \\
\cmidrule(lr){2-5}
& \textbf{Main}
& No Ambiguity
& Std. CCAPM
& Rare Disaster \\
& \textbf{(1)}
& (2)
& (3)
& (4) \\
\midrule

\multicolumn{5}{@{}l}{\textit{Panel A: Model specification}} \\
\addlinespace[2pt]

Identification
& \textbf{Robust}
& Robust
& Market
& Market \\

Ambiguity Parameter $\varepsilon$
& \textbf{3.21\%}
& 0
& 0
& 0.42\% \\

\addlinespace[6pt]
\multicolumn{5}{@{}l}{\textit{Panel B: Structural estimates}} \\
\addlinespace[2pt]

$\gamma$
& \textbf{9}
& 181.45
& 210.68
& 7.31 \\
& \textbf{(4.6)}
& (67)
& (152.71)
& (0.27) \\[2pt]

$\kappa$
& \textbf{19.2\%}
& 0
& 0
& 17.03\% \\
& \textbf{(0.7)}
& -
& -
& (2.8) \\[2pt]

$\mathbb{E}_0[g^C]$
& \textbf{0.64\%}
& 0.32\%
& 0.32\%
& 0.44\% \\
& \textbf{(0.4)}
& (0.05)
& (0.05)
& (0.05) \\[2pt]

$\mathbb{E}_C[g^C]$
& \textbf{-9.5\%}
& -
& -
& -29\% \\
& \textbf{(2.61)}
& -
& -
& - \\[2pt]

$\tilde{\sigma}_{c}$
& \textbf{14.27\%}
& -
& -
& 19\% \\
& \textbf{(20.8)}
& -
& -
& - \\

\addlinespace[6pt]
\multicolumn{5}{@{}l}{\textit{Panel C: Pricing performance}} \\
\addlinespace[2pt]

RMSE, robust portfolios
& \textbf{0.31\%}
& 0.6\%
& 0.74\%
& 0.5\% \\

RMSE, market portfolio
& \textbf{0.33\%}
& 0.37\%
& 0\%
& 0\% \\

RMSE, stocks
& \textbf{0.86\%}
& 1.7\%
& 1.93\%
& 1\% \\

\bottomrule
\end{tabular*}
\vspace{-2em}

\begin{center}
\footnotesize 
\justifying
\singlespacing
\textit{Notes:}  The table reports structural estimates and pricing errors for alternative
specifications of the consumption-based asset-pricing model. The sample
consists of quarterly observations from 1948:Q2 through 1999:Q2 and a
balanced panel of 165 CRSP stocks. All returns and consumption growth rates
are expressed in real terms. Column (1) reports the  main specification, in which the
structural parameters are identified using the cross-sectional restrictions
provided by the robust test portfolios (see Appendix \ref{CCAPM_ident} and \ref{CCAPM_est_inf}). Column (2) imposes
$\varepsilon=0$ while retaining the same portfolio-based identification
strategy (see Appendix  \ref{CCAPM_rob}). Column (3) reports the standard CCAPM, imposing
$\varepsilon=0$ and choosing $\gamma$ to satisfy the pricing restriction
for the market portfolio. Column (4) reports the rare-disaster
specification, in which $\varepsilon$ and the moments of consumption growth
under the comonotone measure are calibrated to the disaster evidence in
\citet{barro2006rare}, while $\gamma$ is identified from the market-portfolio
restriction (see Appendix \ref{CCAPM_rob} for details on the alternative specifications). The parameter $\gamma$ is the coefficient of relative risk aversion, and
$\varepsilon$ is the quarterly weight assigned to the comonotone
ambiguity state. The variable $g^C$ denotes  consumption growth;
$\mathbb{E}_0[g^C]$ and $\mathbb{E}_C[g^C]$ denote its mean under the
reference measure $P^0$ and the comonotone measure $P^C$, respectively, and
$\widetilde{\sigma}_c$ denotes its standard deviation under $P^C$.
The parameter $\kappa$ is the effective stochastic-discount-factor weight
assigned to the comonotone component,
$$
\kappa
=
\frac{
\varepsilon\,\mathbb{E}_C\!\left[R_c^{-\gamma}\right]
}{
(1-\varepsilon)\mathbb{E}_0\!\left[R_c^{-\gamma}\right]
+
\varepsilon\mathbb{E}_C\!\left[R_c^{-\gamma}\right]
}.
$$

The robust portfolios are the candidate portfolios whose comonotone return
distributions are not rejected as belonging to the lognormal
location-scale family (see Appendix \ref{app_CCAPM_prelim} for robust and market portfolio construction details). Panel C reports root mean squared pricing errors
for these portfolios, the market portfolio, and the 165 individual stocks.
Pricing errors are reported in quarterly percentage points. The
market-portfolio pricing error is zero by construction in columns (3) and
(4). Numbers in parentheses are standard errors. Dashes indicate parameters
that are not estimated or are not applicable. 

\end{center}

\end{table}

\end{document}

\pagestyle{plain}

\maketitle

\label{supplemental_appendix}
\tableofcontents
\appendix

\counterwithin{figure}{section}
\counterwithin{table}{section}
\renewcommand\thefigure{\thesection.\arabic{figure}}
\renewcommand\thetable{\thesection.\arabic{table}}

\section{Appendix to Section \ref{maxmin_portfolio}}
\subsection{Proof of Lemma \ref{lemma_portfolio_inf}}
\label{proof_portfolio_inf}
We begin by proving the following two lemmas:
\begin{lemma}
\label{lemma_sosd}
    Fix $w \in \Delta^{J-1}$. Let $H$ be any law on $\mathbb{R}^d$ whose marginals coincide with the $\mathbb{P}_j$. Consider the following distribution functions on $\mathbb{R}$:

\begin{equation*}
    \begin{aligned}
        H_w(z) = \int \mathbf{1}\{ w \cdot x \in (-\infty, z]\} H(dx) \\
        P_w^C(z) = \int \mathbf{1}\{ w \cdot x \in (-\infty, z]\} P^c(dx)
    \end{aligned}\, , \quad z \in \mathbb{R}.
\end{equation*}

                We then have that $H_w$ second-order stochastically dominates $P_w^C$.

\end{lemma}
\begin{proof}
    Fix $a \in \mathbb{R}$ and define, for $x \in \mathbb{R}^J$, $\phi_a(x) = \min\{w\cdot x-a,0\}$. Observe that $-\phi_a$ is  supermodular in any two of its arguments considered at a time.\footnote{\label{foot_submodular}Indeed, without loss, consider $(x_1,x_2, \boldsymbol{x})\in \mathbb{R}^J$ and $(x_1',x_2', \boldsymbol{x})\in \mathbb{R}^J$, where $x_1'\geq x_1$ and $x_2'\geq x_2$. Since $\psi(z) =-\min\{z-a,0\}= \max\{z-a,0\}$ is a convex function, we have that $\psi(z+\delta)-\psi(z) \leq \psi(z'+\delta)-\psi(z')$ for every $z'\geq z$ and $\delta \geq 0$. But then, by taking $z'=w\cdot (x_1,x_2',\boldsymbol{x}) \geq w\cdot (x_1,x_2,\boldsymbol{x}) = z$ and $\delta = w_1(x_1-x_1') \geq 0$, this allows us to write:
    \begin{align*}
        \psi(w\cdot (x_1',x_2',\boldsymbol{x})) - \psi(w\cdot (x_1,x_2',\boldsymbol{x})) - [\psi(w\cdot (x_1',x_2,\boldsymbol{x})) - \psi(w\cdot (x_1,x_2,\boldsymbol{x}))] = \\
         \psi(w\cdot (x_1,x_2',\boldsymbol{x}) + w_1(x_1'-x_1)) - \psi(w\cdot (x_1,x_2',\boldsymbol{x}))  - [\psi(w\cdot (x_1,x_2,\boldsymbol{x})+w_1(x_1'-x_1)) - \psi(w\cdot (x_1,x_2,\boldsymbol{x}))] = \\
         \psi(z'+\delta) -\psi(z') - [\psi(z+\delta)-\psi(z)]\geq 0\, ,
    \end{align*}
    thus establishing supermodularity at each of its two entries at a time. 
    } Next, we note that, for any law $M$ on $\mathbb{R}^d$ whose marginals coincide with the $\mathbb{P}_j$:
        $$\int |\phi_a(x)| M(dx) \leq |a| + \sum_{j=1}^J \int |x| \mathbb{P}_j(dx) < \infty\, , $$
    which implies, by item (a) of Theorem 5 of \cite{tchen1980inequalities} that, for any $M$ whose marginals coincide with the $\mathbb{P}_j$

    $$\int \phi_a(x)M(dx) \geq \int  \phi_a(x)\underline{P}(dx)\, ,$$
where $\underline{P}$ is the law on $\mathbb{R}^d$ characterized by:

$$\underline{P}\left[ \prod_{j=1}^J (-\infty, s_j] \right] = \min_{j=1,\ldots, J} \mathbb{P}_j(-\infty, s_j]\, ,\quad  (s_j)_j \in \mathbb{R}^J\, .$$

Now, it is not difficult to see that $\underline{P} = P^C$. Indeed, for any $ (s_j)_j \in \mathbb{R}^J$: 

\begin{equation*}
\begin{aligned}    
P_C\left[ \prod_{j=1}^J (-\infty, s_j] \right] = \int_0^1 \mathbf{1}\left\{(Q_1(u), \ldots, Q_J(u)) \in \prod_{j=1}^J (-\infty, s_j]\right\}du = \\
\int_0^1 \prod_{j=1}^J \mathbf{1}\left\{Q_j(u) \leq s_j\right\}du = \int_0^1 \prod_{j=1}^J \mathbf{1}\left\{u \leq \mathbb{P}_j(-\infty, s_j]\right\}  du = \min_{j=1\,\ldots, J} \mathbb{P}_j(-\infty, s_j] \, ,
\end{aligned}
\end{equation*}
and that $\underline{P} = P^C$ then follows from the $\pi$-system lemma \citep{Williams1991}. Next, we observe that, since $\phi_a(x) = -\int_{-\infty}^a \mathbf{1}\{w \cdot x \leq  s\} ds $, straightforward application of Fubini's theorem implies that:

$$\int_{-\infty}^a H_w(s) ds = - \int\phi_a(x) H(dx) \leq  - \int\phi_a(x) P^C(dx) = \int_{-\infty}^a P_w^C(s) ds \, ,$$
and since the choice of $a$ was arbitrary, we conclude that $H_\omega$ dominates $P^C_\omega$ stochastically in second order.
\end{proof}

\begin{lemma}
    Fix $w \in \Delta^{J-1}$. Let $H$ be any law on $\mathbb{R}^d$ whose marginals coincide with the $\mathbb{P}_j$. Let $s: \mathbb{R} \mapsto \mathbb{R}$ be a concave function. We then have that:

    $$\int s(w\cdot z) H(dx) \geq \int s(w\cdot z) P^C(dx) \, .$$
   
\end{lemma}
 \begin{proof}
        By Lemma \ref{lemma_sosd}, $H_w$ dominates $P^C_w$ stochastically in second order. Consequently, $\int s(w\cdot z) H(dx) \geq \int s(w\cdot z) P^C_w(dx)$ for every concave  \emph{and nondecreasing} $s$. Moreover, since the means of $H_w$ and $P^C_w$ coincide, it follows that $\int s(w\cdot z) H(dx) \geq \int s(w\cdot z) P^C(dx)$  for every concave $s$, see e.g. Theorem 3.A.1 of \cite{stochastic_order_book}. 
    \end{proof}
Now, since $v$ is concave, by the above lemma, we have that:

$$\inf_{H \in \mathcal{P}(\mathbb{R}^J): H\circ \pi_j^{-1} = \mathbb{P}_j, j=1,\ldots, J   } \int v(s) H_w(ds)\geq \int v(s) P^C_w(ds)\, .$$

Finally, given that the marginals of $P^C$ coincide with the $\mathbb{P}_j$, we conclude that the above inequality holds as an equality.

\subsection{Maxmin optimization under nonlinear functionals}
\label{supp_maxmin}
 We modify the problem outlined in Section \ref{maxmin_portfolio} to accommodate nonlinear functionals of the distribution of asset returns. Specifically, we consider the problem:

 $$w^*_\epsilon \in \operatorname{argmax}_{w\in \Delta^{J-1}} \inf_{P \in \mathcal{H}_\epsilon}  s(P_w) \, ,$$
 where, $s$ is a functional from the space of distributions on $\mathbb{R}^d$ to the real line, and, for a given measure $P$ on $\mathbb{R}^J
 $, $P_w$ is the measure characterized by, for every $z \in \mathbb{R}$:

 $$P_w(-\infty,z] = \int \mathbf{1}\{ w \cdot x \in (-\infty, z]\} P(d x)\, . $$

 We assume that $s$ is a $D_2$-functional in the sense of \cite{Fan2010}, meaning that, if $G_w$ dominates $H_w$ in second-order stochastic dominance, then:

 $$s(G_w) \geq s(H_w) \, .$$

 If $s$ is a $D_2$-functional, it follows by Lemma \ref{lemma_sosd} in the Appendix of the main text that the infimum is attained at:

 $$\inf_{P \in \mathcal{H}_\epsilon}  s(P_w) = s((1-\epsilon)P^{0}_w + \epsilon P^C_w)$$

Now, let $H_\tau = \tau [(1-\epsilon)P^0_w + \epsilon P^C_w] + (1-\tau) P^0_{w_0^*}\, ,$. We consider the following linear approximation

$$s(H_1) = s(H_0) + \frac{\partial}{\partial \tau} s(H_\tau)\Big|_{\tau=0} (1-0) + \tilde{R}(\epsilon,w)\, ,$$
where $\tilde{R}(\epsilon,w)$ denotes linearization error, which may be both a function of $\epsilon$ and $w$. Next, we observe that we may write:

$$\frac{\partial}{\partial \tau} s(H_\tau)\Big|_{\tau=0} =  \int v(w \cdot x) [\epsilon P^C + (1-\epsilon)P^0](dx)\, ,$$
where $v$ denotes the  efficient influence function associated with nonparametric deviations from the reference distribution $P^0_{w^*_0}$ \citep{Ichimura2022}. By the properties of influence functions, we know that $\int v(w^*_0 \cdot x) P^0(dx) =0$. Consequently, we may write:

$$s((1-\epsilon)P^{0}_w + \epsilon P^C_w) = s(P^0_{w^*_0}) + \epsilon \int [v(w\cdot x) - v(w^*_0 \cdot x)]P^0(dx) + (1-\epsilon) \int_0^1 [v({w}\cdot \boldsymbol{Q}(u))-v(Q^*(u) )] du  + \tilde{R}(\epsilon,w)\, .$$

We can then proceed similarly to the main text, by considering mean-value approximations of the terms inside the integrals, to arrive at the lower bound:

$$s((1-\epsilon)P^{0}_{\tilde{w}_\phi} + \epsilon P^C_{\tilde{w}_\phi}) \geq s(P^0_{w^*_0})  - \delta \left[ (1-\epsilon) {\phi} +\epsilon  \sqrt{\int_0^1(Q^*(u) - \tilde{w}_\phi \cdot \boldsymbol{Q}(u))^2du}  \right] + R(\epsilon, \tilde{w}_\phi)\, , $$
where $\tilde{w}_{\phi}$ is the solution to the quantile mixture approximation program \eqref{qmm_portfolio} in the main text, and $\delta$ is a suitably defined curvature parameter. We thus have that, except for the linearization error, program  \eqref{qmm_portfolio} is able to control minimax risk. In addition, we note that, for the optimal choice of radius $\phi^*(\epsilon)$, defined as the minimizer of $$ \phi^*(\epsilon) \in \operatorname{argmin}_{\phi \geq 0} (1-\epsilon) {\phi} +\epsilon  \sqrt{\int_0^1(Q^*(u) - \tilde{w}_\phi \cdot \boldsymbol{Q}(u))^2du} \, ,$$
it follows that, under smoothness restrictions on the functional $s$, $\lim_{\epsilon \to 0}R(\epsilon, \tilde{w}_{\phi^*(\epsilon)})= R(0, w^*_0)=0$. Consequently, under additional smoothness restrictions on the functional $s$, it is possible to bound the linearization error under the surrogate choice of $\tilde{w}_{\phi^*(\epsilon)}$, for small $\epsilon$.

\section{Appendix to Section \ref{CCAPM_section}}

\subsection{Derivation of first-order condition \eqref{eq_foc_pricing}}
\label{app_optimality_principle_ambiguity}

We consider a stationary version of the problem in the main text, where the reference models $P_{0,t}$ are constant over time. As a consequence, the per-period ambiguity sets $ \mathcal{H}_\epsilon^t$ are also constant over time, and one may suppress dependence of $P_{0,t}$ and $ \mathcal{H}_\epsilon^t$ on $t$. We further observe that, in this setup, $ \mathcal{H}_{\epsilon|t}^\otimes  = \otimes_{i\in \mathbb{N}} \mathcal{H}_\epsilon$ for every $t$, and the ambiguity set $\mathcal{H}_{\epsilon|t}^\otimes$ also does not depend on $t$. This allows us to define, for every $(W_1,Y_1) \in \mathbb{R}^2_+$, the value function
\begin{equation}
\label{eq_sup_app}
\begin{aligned}
    V(W_1,Y_1) = &\sup_{ (\boldsymbol{q}_\tau)_{\tau\geq 1} \in \prod_{\tau=1}^\infty \mathcal{M}_+^{{J}}(\mathcal{I}_{\tau}) } \inf_{P \in \mathcal{H}_\epsilon^\otimes } \int \left(\sum_{\tau=1}^\infty \beta^{\tau-1} u(C_\tau) \right) dP\, ,\\
    \text{s.t.} \quad  &  C_1 = W_1 + Y_1 -  \boldsymbol{q}_1 \cdot \boldsymbol{1} \\
    & C_{\tau}  = \boldsymbol{q}_{\tau - 1} \cdot \boldsymbol{R}_\tau^a + Y_{\tau - 1} R_{y,\tau} - \boldsymbol{q}_\tau \cdot \boldsymbol{1} \, , \quad  \forall \tau > t
\end{aligned}\, ,
\end{equation}
where $\mathcal{I}_1$ is the trivial $\sigma$-algebra.

In order to verify that the first-order condition \eqref{eq_foc_pricing} in the main text is satisfied in an optimal path, we proceed by steps. In what follows, we focus on the case where the risk aversion $\gamma$, $\gamma > 1$, is strictly greater than one, as this ensures utilities are bounded from above, thus allowing us to apply weighted sup-norm arguments from the dynamic programming literature \citep{Bertsekas2022,stachurski2024economic,SargentStachurski2026}. We do note, however, that similar results can be established for $\gamma \leq 1$ by means of other arguments (e.g. \citet{Ma2022}). We begin by noticing the following crucial fact about the value $V$ in \eqref{eq_sup_app}:

\begin{proposition}
\label{prop_bellman}
Suppose that $\gamma > 1$. For each $(w,y)\in \mathbb{R}^2_+$, the value function $V$ satisfies the Bellman equation:

\begin{equation}
    \label{eq_value}
V(w,y) = \sup_{\boldsymbol{q} \in \mathbb{R}^J_+} \left\{ u(w+y-\boldsymbol{q}\cdot \mathbf{1}) + \beta \inf_{P \in \mathcal{H}_\epsilon} \int V(\boldsymbol{q}\cdot \boldsymbol{r}_a , yr_{y}) P(d\boldsymbol{r})\right\} \, .
\end{equation}
    
\end{proposition}

\begin{proof}
    See Appendix \ref{proof_prop_bellman}.
\end{proof}

Proposition \ref{prop_bellman} establishes that the value \eqref{eq_value} satisfies a Bellman equation. This reveals that our maxmin optimization problem does not suffer from time inconsistency, as the agent behaves consistently with her future-self's optimal decisions. The proof of this result is presented in Appendix \ref{proof_prop_bellman}. For simplicity, our proof abstracts from measurability concerns by assuming that a measurable selection of the optimal decision rule always exists. We observe that such conditions can be usually justified by continuity restrictions on continuation pay-offs and compactness of the feasible set correspondence \citep{stokey1989recursive}. Alternatively, we also note that our arguments go through if one replaces optimal decision rules with a sequence of measurable decision rules whose value converges to the suprema in consideration.

Our next result shows that, despite the fact that the utility function
is unbounded below when $\gamma>1$, the value function belongs to a
weighted-sup norm space, provided that expected income growth is not too large. The choice of weight in the definition of the function space captures the rate at which the
value function can diverge as current income approaches zero.

\begin{lemma}
\label{lemma_weighted_space}
Suppose that $\gamma>1$ and let
\[
\kappa(y):=1+y^{1-\gamma},
\qquad y>0.
\]
Suppose, moreover, that $R_y>0$ almost surely and
\begin{equation}
\label{eq:negative_moment_condition}
\beta \mathbb E\left[R_y^{1-\gamma}\right]<1.
\end{equation}
Then the value function $V$ belongs to the $\kappa$-weighted
sup-norm space
\[
\mathcal B_\kappa
:=
\left\{
f:\mathbb R_+^2\to\mathbb R:
\|f\|_\kappa
:=
\sup_{(w,y)\in\mathbb R_+^2}
\frac{|f(w,y)|}{\kappa(y)}
<\infty
\right\}.
\]
In particular, there exists a constant $K<\infty$ such that
\[
|V(w,y)|\leq K\left(1+y^{1-\gamma}\right)
\qquad
\text{for all }(w,y)\in\mathbb R_+^2.
\]
\end{lemma}

\begin{proof}
    See Appendix \ref{proof_lemma_weighted_space}.
\end{proof}

Lemma  \ref{lemma_weighted_space} suggests that, in order to study the properties of $V$, one should define the following operator $T: \mathcal{B}_\kappa \mapsto \mathbb{R}^{\mathbb{R}^2_+}$.

\begin{equation}
    \label{eq_T_oprator}
(Tv)(x) = \sup_{\boldsymbol{q} \in \mathbb{R}^J_+} \left\{ u(x_1+x_2-\boldsymbol{q}\cdot \mathbf{1}) + \beta \inf_{P \in \mathcal{H}_\epsilon} \int v(\boldsymbol{q}\cdot \boldsymbol{r}_a , x_2r_{y}) P(d\boldsymbol{r})\right\} \, , \quad \forall x \in \mathbb{R}^2_+\, .
\end{equation}

The following lemma establishes some crucial properties of this operator.

\begin{lemma}
\label{lemma_operator}
Suppose the conditions in Lemma \ref{lemma_weighted_space} hold.
Define
\[
\alpha
:=
\sup_{y>0}
\frac{\mathbb{E}[\kappa(yR_y)]}{\kappa(y)}
=
\sup_{y>0}
\frac{1+y^{1-\gamma}\mathbb{E}[R_y^{1-\gamma}]}
     {1+y^{1-\gamma}}.
\]
Then
\[
\alpha
=
\max\left\{1,\mathbb{E}[R_y^{1-\gamma}]\right\}
\qquad\text{and}\qquad
\beta\alpha<1.
\]
Moreover:

\begin{enumerate}[label=(\alph*)]
    \item $T$ is a self-map, i.e.
    \[
    T(\mathcal{B}_\kappa)\subseteq\mathcal{B}_\kappa.
    \]

    \item $T$ is a contraction in the $\kappa$-weighted sup norm.
    That is, for every $s,v\in\mathcal{B}_\kappa$,
    \[
    \lVert Tv-Ts\rVert_\kappa
    \leq
    \beta\alpha\lVert v-s\rVert_\kappa.
    \]
\end{enumerate}
\end{lemma}
\begin{proof}
    See Appendix \ref{proof_lemma_operator}.
\end{proof}

Once one couples Proposition \ref{prop_bellman},  Lemma  \ref{lemma_weighted_space} and Lemma \ref{lemma_operator}, one obtains as an immediate consequence a version of the optimality principle to our context.

\begin{corollary}[Maxmin optimality principle]
\label{maxmin_optimality}
    Suppose the conditions in Lemma \ref{lemma_weighted_space} hold. Then the value $V$ in \eqref{eq_value} is the unique fixed point of $T$ in $\mathcal{B}_\kappa$, i.e. $T(V) = V$ and, conversely, if $T(v^*)=v^*$ for some $v^* \in \mathcal{B}_\kappa$, then $v^*=V$.
\end{corollary}

In the context of derivation of the Euler equation \eqref{eq_foc_pricing} in the main text, the optimality principle in Corollary \ref{maxmin_optimality} will be essential, as it allows us to establish results about $V$ by verifying conditions on the operator $T$. A list of important properties about $V$ is given below.

\begin{proposition}
\label{proposition_properties_V}
Suppose the conditions in Lemma \ref{lemma_weighted_space} hold. We then have that: 
    \begin{enumerate}[label=\alph*)]
        \item The value function $V$ is continuous, nondecreasing and concave. 
        \item For each $(w,y)$ such that $w+y > 0$, $V$ is differentiable in $w$, with $\partial_w V(w,y) = u'(c^*(w,y))$, where $c^*(w,y) > 0$ is the unique optimal choice of current consumption under state $(w,y)$. 
        
        \item If the consumption policy function $c^*$ is nondecreasing in $y$, for every $w \in \mathbb{R}$, then, for every $(w,y) \in \mathbb{R}^2_+$, the value function satisfies 
                \begin{equation}
    \label{eq_value_minimized}
V(w,y) = \sup_{\boldsymbol{q} \in \mathbb{R}^J_+} \left\{ u(w+y-\boldsymbol{q}\cdot \mathbf{1}) + \beta \int V(\boldsymbol{q}\cdot \boldsymbol{r}_a , yr_{y}) [(1-\epsilon)P^0+\epsilon P^C](d\boldsymbol{r})\right\} \, ,
\end{equation}
where $P^C$ is the joint distribution of returns and income growth induced by the comonotone copula.
    \end{enumerate}
\end{proposition}
\begin{proof}
    See Appendix \ref{proof_properties_V}.
\end{proof}

Proposition \ref{proposition_properties_V} establishes important properties about the value $V$. Item (a) establishes some expected properties from $V$, namely that it is a continuous, nondecreasing and concave function of the state variables. Item (b) shows that differentiation of the value function with respect to $w$ is possible and that an envelope formula holds in this case. Finally, item (c) shows that, if it is known that the consumption policy function $c^*$ is nondecreasing in current income, then one can establish that the infimum in the definition of the value $V$ in \eqref{eq_value} is attained at the mixture with the comonotone scenario for return dependence. The monotonicity of $c^*$ in $y$ is a high-level condition that can be established from primitive restrictions on the reference model $P^0$. Since we wish to remain agnostic about the specific format of the reference model $P^0$, we follow a large body of literature in asset pricing that rather imposes restrictions directly on optimal choices.

Having established Proposition \ref{proposition_properties_V}, one can now derive \eqref{eq_foc_pricing} using standard optimization arguments. Indeed, by relying on the representation \eqref{eq_value_minimized} in item (c) and its associated first order condition for an interior optimum, as well as the envelope condition in (b), one arrives at the Euler equation \eqref{eq_foc_pricing} that holds for an asset held in equilibrium.

\subsection{Relationship with other recursive models of ambiguity aversion} 
\label{Dynamic_Comparision}

We start by defining $U(w,y) = u^{-1}\left( (1-\beta) V(w,y)\right)$, with $V$ from \eqref{eq_value_minimized}. We can represent 
\[
\begin{aligned}
U(w,y)
&=u^{-1}\left((1-\beta)\sup_{\boldsymbol q\in\mathbb R_+^J}
\left\{
u\left(w+y-\boldsymbol q\cdot\mathbf 1\right)
+\beta\int V\left(\boldsymbol q\cdot\boldsymbol r_a,yr_y\right)
\bigl[(1-\epsilon)P^0+\epsilon P^C\bigr](d\boldsymbol r)
\right\}\right)\\
&=\sup_{\boldsymbol q\in\mathbb R_+^J}
\left[
(1-\beta)\left(w+y-\boldsymbol q\cdot\mathbf 1\right)^{1-\gamma}
+\beta(1-\gamma)\int V\left(\boldsymbol q\cdot\boldsymbol r_a,yr_y\right)
\bigl[(1-\epsilon)P^0+\epsilon P^C\bigr](d\boldsymbol r)
\right]^{\frac{1}{1-\gamma}}\\
&=\sup_{\boldsymbol q\in\mathbb R_+^J}
\left[
(1-\beta)\left(w+y-\boldsymbol q\cdot\mathbf 1\right)^{1-\gamma}
+\beta\,\operatorname{CE}_{\varepsilon}\left[
U\left(\boldsymbol q\cdot\boldsymbol r_a,yr_y\right)
\right]^{1-\gamma}
\right]^{\frac{1}{1-\gamma}},
\end{aligned}
\]
where the second equality follows from the fact that $1-\gamma <0$, and the third equality follows from defining the notion of certainty equivalent in this setting: 
\[
\operatorname{CE}_{\varepsilon}\left(
U\left(\boldsymbol q\cdot\boldsymbol r_a,yr_y\right)
\right)
\equiv
u^{-1}\left( \int u(U\left(\boldsymbol q\cdot\boldsymbol r_a,yr_y\right)) \bigl[(1-\epsilon)P^0+\epsilon P^C\bigr](d\boldsymbol r) \right)
.\]
If instead we would consider an alternative set of preferences, following \cite{epsteinZin}, keeping  CRRA utility specification ($u(c) = \frac{c^{1-\gamma} -1}{1-\gamma}$) and ruling out ambiguity (meaning $\varepsilon = 0$), then $U$ would admit a recursive formulation as:

\[
U^{\textrm{EZ}}(w,y)
=
\sup_{\substack{\boldsymbol q\in\mathbb R_+^J}}
\left[
(1-\beta)\left(w+y-\boldsymbol q\cdot\mathbf1\right)^{1-\rho}
+\beta\left(
\operatorname{CE}_{0}\!\left[
U\left(\boldsymbol q\cdot\boldsymbol  r_a,r_y\right)
\right]
\right)^{1-\rho}
\right]^{\frac{1}{1-\rho}},
\]
where \(1/\rho\) denotes the elasticity of intertemporal substitution. This comparison makes clear that, in our case, the elasticity of intertemporal substitution is tied to the coefficient of relative risk aversion: \(\rho=\gamma\). Thus, the agent does not exhibit a preference for the early resolution of uncertainty, which is the central mechanism underlying Epstein-Zin preferences. This observation should be seen as a corollary of our results, since our primitive formulation in \eqref{eq_sup_app} does not impose  ex ante the recursive representation established in Proposition \ref{maxmin_optimality}, under which the main result from \cite{strzalecki2013temporal} implies the absence of this mechanism.

As discussed in the main text, a corollary of Proposition \ref{prop_asset_pricing} is that this utility specification, when applied to the data, could yield a smaller estimate of the risk aversion parameter, as our empirical application in Section \ref{sec_ambiguity_risk_aversion} confirms. The key mechanism is  the agent to assign a greater weight to the adverse state, as reflected in the comparison between $\varepsilon$ and $\kappa_\varepsilon$ in \eqref{eq_asset_pricing_equation}, because under this adverse scenario, joint negative realizations of income and asset returns would lead to a decrease in consumption (and high marginal utility of consumption). Whereas explanations of the equity premium puzzle such as \cite{bansal2004risks} combine a preference for early resolution of uncertainty with persistent components in consumption growth, we can rationalize a lower estimate of risk aversion even with i.i.d. income growth and asset returns.\footnote{As shown by \cite{kocherlakota1990disentangling}, in a complete-markets exchange economy with i.i.d. consumption growth, Epstein--Zin preferences are observationally equivalent to time-additive CRRA preferences with the same coefficient of relative risk aversion and an adjusted discount factor. On the other hand, the models that tend to explain the equity puzzle based on a persistent consumption process tend to imply a very high timing premium of order of 25-40 \% of lifetime consumption, meaning holding the contingent consumption stream and its probability law fixed, but resolving uncertainty earlier (\cite{epstein2014much}). Given that our specification does not feature a preference for early resolution of  uncertainty, it does not share any of these features.} 

Now, we discuss the connection with multiplier preferences (\cite{hansen2001robust}, \cite{hansen2007recursive}). In these models, nature assigns greater probability to states with low continuation utility, trading off the resulting reduction in utility against a relative-entropy penalty. Since the policy rule determines the agent's exposure to these states, the resulting distortion generally depends on that rule. In our setting, nature cannot worsen the marginal distributions of asset returns or income growth, but it can eliminate diversification by making adverse realizations of the two occur together. Under our assumptions, this dependence structure is least favorable regardless of how the agent distributes her nonnegative holdings across assets: financial wealth is low precisely when income is low. Thus, the comonotone distribution $P_C$ is a dominant choice for nature within the admissible class, without requiring a separate distortion for each portfolio choice. As a consequence, the two specifications are nonnested. In general, $P_C$ (and the mixture) is not absolutely continuous with respect to $P_0$; instead, it assigns positive probability to events that have probability zero under $P_0$. The relative-entropy penalty is therefore infinite, and an agent with multiplier preferences would never behave as if she held these subjective beliefs. Conversely, multiplier preferences allow distortions that generally neither preserve the primitive marginal distributions nor satisfy our Huber-type contamination restriction.\footnote{We note additionally that the usual relative-entropy penalty generates a worst-case distribution that is an exponential tilt of the baseline distribution $P_0$, whereas in our case the worst-case distribution is a linear mixture, $(1-\varepsilon)P_0+\varepsilon P_C$. This has consequences for econometric identification. For instance, under logarithmic utility, multiplier preferences are equivalent to Epstein--Zin preferences with unit intertemporal elasticity of substitution and time-varying risk aversion, due to the log-exponential form of the certainty-equivalent operator (\cite{hansen1995discounted}, \cite{bhandari2025survey}). This equivalence does not hold in our setting because the worst-case distribution does not have this functional form.}

The  mechanism, whereby ambiguity increases the pricing weight of adverse scenarios, is also central to \cite{ju2012ambiguity} , whose model combines recursive smooth ambiguity preferences with learning about hidden growth regimes, increasing the pricing weight of states with low continuation utility ( which nests both multiplier and Epstein and Zin preferences).\footnote{ The mechanism we highlight is also related to \cite{cecchetti2000asset}, \cite{abel2002exploration},  \cite{jouini2008abel}, among others, who study subjective beliefs about the consumption process that differ from its objective distribution. These papers examine whether pessimism, meaning a subjective distribution that is first-order stochastically dominated by the objective distribution, and doubt, meaning a mean-preserving spread in the distribution of consumption growth, can help explain asset-pricing puzzles. In our case, the subjective distribution of consumption is generated endogenously by the optimal consumption policy under a mixture of the reference model and the worst-case dependence structure, in which asset returns and income growth are comonotone.} A good way to understand the contrast with our model is to compare how an agent compute certainty equivalent, in our case:
\[ \operatorname{CE}_{\varepsilon}\left(
U\left(\boldsymbol q\cdot\boldsymbol r_a,yr_y\right)
\right) = \left[ (1-\varepsilon) \operatorname{CE}_{0}\left(
U\left(\boldsymbol q\cdot\boldsymbol r_a,yr_y\right)\right)^{1-\gamma} + \varepsilon \operatorname{CE}_{1}\left(
U\left(\boldsymbol q\cdot\boldsymbol r_a,yr_y\right)\right)^{1-\gamma} \right]^{\frac{1}{1-\gamma}},\]
whereas in \cite{ju2012ambiguity} the expression would be:
\[
\operatorname{CE}^{\textrm{JM}}\left(
U\left(\boldsymbol q\cdot\boldsymbol r_a,yr_y\right)
\right)
=
\left[
\sum_{z\in\mathcal{Z}}
\mu_t(z)\,
\operatorname{CE}^{z}(U\left(\boldsymbol q\cdot\boldsymbol r_a,yr_y\right))^{1-\eta}
\right]^{\frac{1}{1-\eta}},
\]
where $\mathcal{Z}$ denotes the set of possible hidden states and
$\mu_t(z)$ is the posterior probability of state $z$, conditional on
information available at date $t$. In this representation, each state
indexes a conditional joint distribution of asset returns and income
growth, and $\operatorname{CE}^{z}_{\gamma}$ denotes the corresponding
risk certainty equivalent, computed with risk-aversion parameter
$\gamma$. The authors denote the parameter $\eta$  as the \emph{ambiguity aversion parameter},  $\eta>\gamma$ implies
ambiguity aversion, whereas $\eta=\gamma$ yields ambiguity neutrality. It is clear that our case will feature $\mathcal{Z} = \{P_0, P_C\}$, $\mu(P_C) = 1 -\varepsilon$ and $\eta = \gamma$, but our case is not a case of ambiguity neutrality, and the main reason behind that is that we do not take $P_C$ to be a primitive; it is endogenously selected through an adversarial minimization over admissible dependence structures, and this selection can in principle depend on the policy rule itself.

This observation clarifies why maxmin preferences in \cite{ju2012ambiguity} correspond to infinite ambiguity aversion, which would also follow if we stopped at the representation in Proposition \ref{maxmin_optimality}, yet the mixture representation implied by Proposition \ref{proposition_properties_V} could be rationalized as ambiguity-neutral pricing. From a broader theoretical point of view, our results show that reducibility to a mixture representation does not imply the absence of ambiguity aversion when one of the mixture components is endogenously selected through an adversarial minimization.   From an econometric perspective, this reduction to a mixture representation lets us characterize and isolate portfolio exposures to the worst-case distribution (which is the ambiguity component of asset premia) whenever log-consumption growth and log-portfolio returns belong to the same location-scale family under the comonotone specification.\footnote{For instance, in our empirical specification of Section \ref{sec_ambiguity_risk_aversion}, we consider the case in which log-consumption growth and log-portfolio returns are normal under the comonotone specification. Let $R_c=C_{t+1}/C_t$. We may then write $\log R_c=\widetilde{\mu}_c+\widetilde{\sigma}_c Z$ and $\log(w\cdot R^a)=\mu_{F^*}+\sigma_{F^*}Z$, with the same $Z\sim N(0,1)$. Consequently, $\operatorname{Cov}^{C}(\log R_c,\log(w\cdot R^a))=\widetilde{\sigma}_c\sigma_{F^*}$, and the adverse marginal-utility adjustment in the pricing equation is $\exp(-\gamma\widetilde{\sigma}_c\sigma_{F^*})$. Thus, in the cross-section of portfolios, greater comonotone volatility implies greater exposure to the ambiguity component of pricing and a higher expected return, holding reference consumption risk exposure fixed.} We then use our econometric method to estimate portfolio weights that approximate target quantile functions with mixtures of individual return quantiles, thereby constructing portfolios whose exposures can be measured and used in the structural estimation, avoiding the need for globally solving the model and the Value Function Iteration. In contrast, \cite{ju2012ambiguity} build on the estimated two-regime Markov-switching consumption process of \cite{cecchetti2000asset} and incorporate Bayesian learning about hidden regimes to obtain the updated beliefs $\mu_t$. Their pricing kernel depends on unobserved continuation values, making it difficult to measure individual portfolios' exposure to ambiguity directly and complicating joint structural estimation using the cross-section of portfolio returns. In their quantitative exercise, they instead fix risk aversion and intertemporal substitution, calibrate the discount factor and ambiguity-aversion parameter $\eta$ to match aggregate equity premium, and assess the model's implications for aggregate return dynamics.

\subsection{Proof of Proposition \ref{prop_asset_pricing}}
\label{proof_asset_pricing}

\begin{proof}
 Recall that, for any asset $j$ held in equilibrium, condition \eqref{eq_foc_pricing}   implies that:
\begin{equation*}
    1 =\beta  \mathbb{E}_{G}\left[\frac{u'(C_{t+1})}{u'(C_t)}R_{j,t+1} \right] \, ,
\end{equation*}
where $G$ denotes the mixture $(1-\epsilon)P^0_{t+1} + \epsilon P^C_{t+1}$.

For the risk-free asset, the condition above implies that:

\begin{equation*}
    \frac{1}{\beta R_{f,t+1}} = \mathbb{E}_{G}\left[\frac{u'(C_{t+1})}{u'(C_t)}\right] \, ,
\end{equation*}
from which one obtains that, for any asset held in equilibrium:

\begin{equation*}\mathbb{E}_{G}\left[\frac{u'(C_{t+1})}{u'(C_t)}R_{j,t+1} \right] = R_{f,t+1} \mathbb{E}_{G}\left[\frac{u'(C_{t+1})}{u'(C_t)} \right] \, .
\end{equation*}

Now consider a portfolio $\boldsymbol{w} \in \Delta^{J-1}$ satisfying the assumptions in the statement of Proposition \ref{prop_asset_pricing}. We have that:

\begin{equation}
\label{eq_equilibria_mix}
\mathbb{E}_{G}\left[\frac{u'(C_{t+1})}{u'(C_t)}(\boldsymbol{w}\cdot \boldsymbol{R}^a_{t+1} )\right] = R_{f,t+1} \mathbb{E}_{G}\left[\frac{u'(C_{t+1})}{u'(C_t)} \right] \, .
\end{equation}

We now compute the expectation in the left-hand side. Observe that, under the approximation that $R_{c,t+1}$ and $\boldsymbol{w}\cdot \boldsymbol{R}^a_{t+1} $ are jointly log-normally distributed under $P^0_{t+1}$, we have that:\footnote{A log-normal approximation may be alternatively seen as approximating the expectation of $\exp(X)$ through the Taylor expansions:
\begin{align*}
  \mathbb{E}[\exp(X)]  \approx\mathbb{E}\left[\exp(\mu_X) + \exp(\mu_X)(X-\mu_X) + \frac{1}{2}\exp(\mu_X)(X-\mu_X)^2\right] =
\\= \exp(\mu_X)\left(1+\frac{1}{2}\sigma^2_X\right) \approx \exp(\mu_X)\exp\left(\frac{\sigma^2_X}{2}\right)\, .
\end{align*}
}
\begin{equation}
\begin{aligned}
\label{exp_p0}
\mathbb{E}_{P^0_{t+1}}\left[\frac{u'(C_{t+1})}{u'(C_t)}(\boldsymbol{w}\cdot \boldsymbol{R}^a_{t+1} )\right]=\\\exp\left( -\gamma \mu_c +\gamma^2\frac{\sigma_{c}^2}{2} + \mu_{\boldsymbol{w}} +\frac{\sigma_{\boldsymbol{w}}^2}{2}\right)\exp\left(-\gamma \operatorname{cov}_0(\log(R_{c,t+1}), \log(\boldsymbol{w}\cdot \boldsymbol{R}^a_{t+1} )\right) = \\
    = \mathbb{E}_{P^0_{t+1}}\left[\frac{u'(C_{t+1})}{u'(C_t)}\right]\mathbb{E}_{P^0_{t+1}}\left[\boldsymbol{w}\cdot \boldsymbol{R}^a_{t+1}  \right]\exp\left(-\gamma \operatorname{cov}_0(\log(R_{c,t+1}), \log(\boldsymbol{w}\cdot \boldsymbol{R}^a_{t+1} )\right)\, ,
\end{aligned}
\end{equation}
where $(\mu_c,\sigma^2_c)$ and $(\mu_{\boldsymbol{w}},\sigma^2_{\boldsymbol{w}})$ denote, respectively, the mean and variance of log-consumption growth and the portfolio $\boldsymbol{w}$ log-return under $P^0_{t+1}$. 

Next, we turn to computing the expectation under $P^C$. Observe that, by Assumption \ref{ass_policy} and the equivariance of quantiles to monotone transformations \citep{Castro2023}, $R_{c,t+1}$ has quantile function under $P^C_{t+1}$ given by:
$$u \mapsto g_{t+1}(\boldsymbol{Q}^a_{t+1}(u), Q^y_{t+1}(u))\, ,$$
where $\boldsymbol{Q}^a_{t+1}(u)$ is a $J \times 1$ vector stacking the $u$-th quantile of each of the $J$ assets, and $Q^y_{t+1}(u)$ is the quantile function of income growth. It then follows from the Skorokhod representation of a random variable \citep{Williams1991} that:

\begin{equation}
\label{exp_pc_int}
\mathbb{E}_{P^C_{t+1}}\left[\frac{u'(C_{t+1})}{u'(C_t)}(\boldsymbol{w}\cdot \boldsymbol{R}^a_{t+1} )\right] = \int_0^1 g_{t+1}(\boldsymbol{Q}^a_{t+1}(u), Q^y_{t+1}(u))^{-\gamma}(\boldsymbol{w}\cdot Q^a_{t+1}(u))du\, ,
\end{equation}

Now, the location-scale condition on Assumption \ref{ass_econometrician_knowledge} and the condition that the distribution of $\log\left(\boldsymbol{w} \cdot \boldsymbol{R}^a_{t+1}\right)$ belongs to $\mathcal{F}$ under $P^C_{t+1}$ imply that, for some quantile function $\varphi$ such that $\int_0^1 \varphi(u) du = 0$ and $\int_0^1 \varphi(u)^2 du = 1$:

\begin{align*}
    g_{t+1}(\boldsymbol{Q}^a_{t+1}(u), Q^y_{t+1}(u)) = \exp(\tilde{\mu}_c + \tilde{\sigma}_c \varphi(u))\, , \\
    \boldsymbol{w}\cdot Q^a_{t+1}(u) = \exp(\mu_{F^*} +\sigma_{F^*}\varphi(u))\, ,
\end{align*}
where $(\tilde{\mu}_c,\tilde{\sigma}^2_c)$ and $(\mu_{F^*},\sigma^2_{F^*})$ denote, respectively, the mean and variance of log-consumption growth and the portfolio $\boldsymbol{w}$ log-return under $P^C_{t+1}$. Plugging these expressions back onto \eqref{exp_pc_int} allows us to write:

$$\mathbb{E}_{P^C_{t+1}}\left[\frac{u'(C_{t+1})}{u'(C_t)}(\boldsymbol{w}\cdot \boldsymbol{R}^a_{t+1} )\right] = \int_0^1 \exp\left((-\gamma\tilde{\mu}_c+\mu_{F^*}) + (-\gamma\tilde{\sigma_c}+\sigma_{F^*})\varphi(u)\right)du\, .$$

Under a log-normal approximation under $P^C_{t+1}$, we thus have that:

\begin{equation}
\begin{aligned}
\label{exp_pc}\mathbb{E}_{P^C_{t+1}}\left[\frac{u'(C_{t+1})}{u'(C_t)}(\boldsymbol{w}\cdot \boldsymbol{R}^a_{t+1} )\right] =  \int_0^1 \exp\left((-\gamma\tilde{\mu}_c+\mu_{F^*}) + (-\gamma\tilde{\sigma_c}+\sigma_{F^*})\varphi(u)\right)du = \\ \exp\left( -\gamma \tilde{\mu}_c +\gamma^2\frac{\tilde{\sigma}_{c}^2}{2} + \mu_{F^*} +\frac{\sigma_{F^*}^2}{2}\right)\exp\left(-\gamma \sigma_{F^*}\tilde{\sigma}_c\right) = \\
    = \mathbb{E}_{P^C_{t+1}}\left[\frac{u'(C_{t+1})}{u'(C_t)}\right]\mathbb{E}_{P^C_{t+1}}\left[\boldsymbol{w}\cdot \boldsymbol{R}^a_{t+1}  \right]\exp\left(-\gamma \sigma_{F^*}\tilde{\sigma}_c\right)\,.
\end{aligned}
\end{equation}

Finally, plugging \eqref{exp_p0}
and \eqref{exp_pc} back into \eqref{eq_equilibria_mix}, and using that $\mathbb{E}_{P^0_{t+1}}\left[\boldsymbol{w}\cdot \boldsymbol{R}^a_{t+1}  \right] =\mathbb{E}_{P^C_{t+1}}\left[\boldsymbol{w}\cdot \boldsymbol{R}^a_{t+1}  \right] $ yields:

\begin{equation*}
\begin{aligned}
   \frac{ (1-\epsilon)\mathbb{E}_{P^0_{t+1}}\left[\frac{u'(C_{t+1})}{u'(C_t)} \right] \exp\left(-\gamma \operatorname{cov}_0(\log(R_{c,t+1}), \log(\boldsymbol{w}\cdot \boldsymbol{R}^a_{t+1} )\right) + \epsilon \mathbb{E}_{P^C_{t+1}}\left[\frac{u'(C_{t+1})}{u'(C_t)} \right]\exp\left(-\gamma \sigma_{F^*}\tilde{\sigma}_c\right)}{\mathbb{E}_{G}\left[\frac{u'(C_{t+1})}{u'(C_t)} \right]} = \\
   \frac{R_{f,t+1}}{\mathbb{E}_{P^0_{t+1}}\left[\boldsymbol{w}\cdot \boldsymbol{R}^a_{t+1}  \right] }\, ,
   \end{aligned}
\end{equation*}
from which we obtain the desired result.

\end{proof}

\subsection{Proof of results in Appendix \ref{app_optimality_principle_ambiguity}}
\subsubsection{Proof of Proposition \ref{prop_bellman} }
\label{proof_prop_bellman}

\begin{proof}
    Since $\mathcal{I}_1$ is the trivial $\sigma$-algebra, the set $\mathcal{M}_+^{{J}}(\mathcal{I}_1)$ reduces to $\mathbb{R}^J_+$. Next, for a given $G \in \mathcal{H}^{\otimes}_{\epsilon}$, let $G_1$ denote the push-through probability measure induced by the projection onto the first $J+1$ entries that represent asset returns and income growth between period $1$ and $2$. Notice that $G=G_1 \otimes G_{-1}$, where $G_{-1}$ denotes the push-through measure onto the remaining entries of the process. Next, we observe that, since $\gamma > 1$, $u$ is a nonpositive function. Consequently, for any feasible and adapted (to $(\mathcal{H}_\tau)_{\tau \geq 1}$) sequence of consumption processes $(c_{\tau})_{\tau \geq 1}$, we have that:

\begin{equation*}
    \begin{aligned}
   \int \left(\sum_{\tau=1}^\infty \beta^{\tau-1} u(c_\tau)\right)dG =\\ u(c_1) + \beta \int\left( \sum_{\tau=1}^\infty \beta^{\tau-1} u(c_{\tau+1}) \right) dG = \\
      u(c_1)+ \beta \int \left(\sum_{\tau=1}^\infty \beta^{\tau-1} u(c_{\tau+1}) \right)d(G_1\otimes G_{-1}) =\\
       u(c_1)+ \beta \int \left[\int\left(\sum_{\tau=1}^\infty \beta^{\tau-1} u(c_{\tau+1}) \right)d G_{-1}\right] dG_1\, ,
    \end{aligned}
\end{equation*}
    where the first equality uses that $c_1$ is constant, and the final passage uses Tonelli's theorem. But then, it is immediate from the product structure of $\mathcal{H}_\epsilon^{\otimes}$:

    $$\inf_{G \in \mathcal{H}_\epsilon^{\otimes}}  \int \left(\sum_{\tau=1}^\infty \beta^{\tau-1} u(c_\tau)\right)dG = u(c_1) + \beta \inf_{P \in \mathcal{H}_\epsilon}\int  \left[\inf_{G' \in \mathcal{H}^\otimes_\epsilon}\int \left(\sum_{\tau=1}^\infty \beta^{\tau-1} u(c_{\tau+1}) \right) dG'\right] dP$$

    Let $\Pi(w,y)$ denote the sequence of feasible and adapted (to the sequence of returns) portfolio allocation decision rules, starting from an initial amount of available wealth and income $(w,y)$. We first observe that:
        
\begin{equation}
\begin{aligned}
    V(w,t) = \sup_{(\boldsymbol{q}_{\tau})_{\tau \geq 1}\in \Pi(w+y)} \int \left(\sum_{\tau=1}^\infty \beta^{\tau-1} u(\boldsymbol{q}_{\tau-1}\cdot \boldsymbol{R}^a_{\tau} + y\prod_{l=1}^\tau R_{y,\tau} -\boldsymbol{q}_{\tau}\cdot 1)\right)dG \\ = \sup_{\boldsymbol{q}_1 \geq 0} \Big\{ u(w+y-\boldsymbol{q}\cdot 1) + \\ \beta \sup_{(\boldsymbol{q}_\tau)_{\tau \geq 2}: (\boldsymbol{q}_\tau)_{\tau \geq 1} \in \Pi(w+y)} \inf_{P \in \mathcal{H}_\epsilon}\int  \left[\inf_{G' \in \mathcal{H}^\otimes_\epsilon}\int \left(\sum_{\tau=1}^\infty \beta^{\tau-1} u\left(\boldsymbol{q}_{\tau}\cdot \boldsymbol{R}^a_{\tau+1} + y \prod_{l=2}^{\tau+1}R_{y,l} - \boldsymbol{q}_{\tau+1} \cdot 1 \right) \right) dG'\right]dP \Big\}\, .
    \end{aligned}
\end{equation}
Therefore, in order to establish that $V$ satisfies the Bellman
equation, it suffices to establish that, for every
$\boldsymbol q_1\geq0$,
\begin{equation}
\label{eq:continuation_interchange}
\begin{aligned}
&\sup_{(\boldsymbol q_\tau)_{\tau\geq2}:
(\boldsymbol q_\tau)_{\tau\geq1}\in\Pi(w,y)}
\inf_{P\in\mathcal H_\epsilon}
\int
\mathcal J\left(
\boldsymbol q_1\cdot\boldsymbol R_2^a,
yR_{y,2};
(\boldsymbol q_\tau)_{\tau\geq2}
\right)dP
\\
&\qquad =
\inf_{P\in\mathcal H_\epsilon}
\int
\sup_{(\boldsymbol q_\tau)_{\tau\geq2}
\in\Pi(\boldsymbol q_1\cdot\boldsymbol R_2^a,yR_{y,2})}
\mathcal J\left(
\boldsymbol q_1\cdot\boldsymbol R_2^a,
yR_{y,2};
(\boldsymbol q_\tau)_{\tau\geq2}
\right)dP,
\end{aligned}
\end{equation}
where, for $(w',y')\in\mathbb R_+^2$ and a feasible continuation
decision rule $(\boldsymbol q_\tau)_{\tau\geq2}$, we define
\[
\begin{aligned}
&\mathcal J\left(
w',y';
(\boldsymbol q_\tau)_{\tau\geq2}
\right)
\\
&\qquad :=
\inf_{G'\in\mathcal H_\epsilon^\otimes}
\int
\Bigg[
u\left(w'-\boldsymbol q_2\cdot\mathbf 1\right)
+
\sum_{\tau=2}^{\infty}
\beta^{\tau-1}
u\left(
\boldsymbol q_\tau\cdot\boldsymbol R_{\tau+1}^a
+
y'\prod_{l=2}^{\tau+1}R_{y,l}
-
\boldsymbol q_{\tau+1}\cdot\mathbf 1
\right)
\Bigg]dG'.
\end{aligned}
\]

We first show that it is without loss of generality to restrict
attention to continuation decision rules in
$\Pi(\boldsymbol q_1\cdot\boldsymbol R_2^a,yR_{y,2})$. Let
\[
W_2=\boldsymbol q_1\cdot\boldsymbol R_2^a,
\qquad
Y_2=yR_{y,2},
\]
and consider an arbitrary continuation decision rule
$(\boldsymbol q_\tau)_{\tau\geq2}$ such that
$(\boldsymbol q_\tau)_{\tau\geq1}\in\Pi(w,y)$. By adaptedness, this
decision rule may depend on the entire history of returns realized
prior to each decision.

For each $(w',y')$, consider the set of histories of returns at the
beginning of period $2$ that generate the state $(w',y')$. Since the
measures in $\mathcal H_\epsilon^\otimes$ are product measures, the
distribution of future returns, conditional on any such history, is
the same and depends on the past only through the current state.
Consequently, the continuation problem following any two histories
that generate the same $(w',y')$ is identical. We may therefore
select, on each level set of $(W_2,Y_2)$, a feasible continuation
decision rule that maximizes the continuation payoff from that state.
That is, there exists a state-contingent selection
\[
\pi^*(w',y')
=
\left(
\boldsymbol q_\tau^*(w',y')
\right)_{\tau\geq2}
\in\Pi(w',y')
\]
such that
\[
\mathcal J\left(
w',y';\pi^*(w',y')
\right)
=
\sup_{\pi\in\Pi(w',y')}
\mathcal J(w',y';\pi).
\]
Evaluated at the realized state $(W_2,Y_2)$, this selection defines an
admissible continuation decision rule. In particular, its components
have the form
\[
\begin{aligned}
\boldsymbol q_2^*
&=\boldsymbol q_2^*(W_2,Y_2),\\
\boldsymbol q_3^*
&=\boldsymbol q_3^*
   (W_2,Y_2,\boldsymbol R_3^a,R_{y,3}),\\
\boldsymbol q_4^*
&=\boldsymbol q_4^*
   (W_2,Y_2,\boldsymbol R_3^a,R_{y,3},
    \boldsymbol R_4^a,R_{y,4}),\\
&\ \vdots\\
\boldsymbol q_\tau^*
&=
\boldsymbol q_\tau^*
\left(
W_2,Y_2,
(\boldsymbol R_s^a,R_{y,s})_{s=3}^{\tau}
\right),
\qquad \tau\geq2.
\end{aligned}
\]
Thus, the selected continuation rule belongs to
$\Pi(W_2,Y_2)$ and, by construction, yields a continuation payoff
weakly larger than that of the original rule. Hence,
\begin{equation}
\label{eq:state_reduction}
\begin{aligned}
&\sup_{(\boldsymbol q_\tau)_{\tau\geq2}:
(\boldsymbol q_\tau)_{\tau\geq1}\in\Pi(w,y)}
\mathcal J\left(
W_2,Y_2;
(\boldsymbol q_\tau)_{\tau\geq2}
\right)
\\
&\qquad =
\sup_{(\boldsymbol q_\tau)_{\tau\geq2}
\in\Pi(W_2,Y_2)}
\mathcal J\left(
W_2,Y_2;
(\boldsymbol q_\tau)_{\tau\geq2}
\right)
\end{aligned}
\end{equation}
almost surely.

We can now establish \eqref{eq:continuation_interchange}. The
inequality $\leq$ follows immediately from
\eqref{eq:state_reduction}. Indeed, for every admissible continuation
decision rule and every $P\in\mathcal H_\epsilon$,
\[
\begin{aligned}
&\mathcal J\left(
W_2,Y_2;
(\boldsymbol q_\tau)_{\tau\geq2}
\right)
\\
&\qquad\leq
\sup_{(\widetilde{\boldsymbol q}_\tau)_{\tau\geq2}
\in\Pi(W_2,Y_2)}
\mathcal J\left(
W_2,Y_2;
(\widetilde{\boldsymbol q}_\tau)_{\tau\geq2}
\right)
\end{aligned}
\]
almost surely for every $P$. Integrating with respect to $P$, taking the infimum
over $P$, and then the supremum over admissible continuation decision
rules gives the desired inequality.

For the converse inequality, let
\[
\pi^*(w',y')
=
\left(
\boldsymbol q_\tau^*(w',y')
\right)_{\tau\geq2}
\in\Pi(w',y')
\]
be the state-contingent optimal continuation rule constructed above.
Importantly, this mapping depends on the state $(w',y')$, but not on
the particular $P\in\mathcal H_\epsilon$. Therefore, for every
$P\in\mathcal H_\epsilon$,
\[
\begin{aligned}
&\int
\mathcal J\left(
W_2,Y_2;
\pi^*(W_2,Y_2)
\right)dP
\\
&\qquad =
\int
\sup_{\pi\in\Pi(W_2,Y_2)}
\mathcal J(W_2,Y_2;\pi)dP.
\end{aligned}
\]
Since $\pi^*(W_2,Y_2)$ is an admissible continuation decision rule
from $(w,y)$, taking the infimum over $P$ and then the supremum over
admissible continuation rules yields the reverse inequality in
\eqref{eq:continuation_interchange}. Hence,
\eqref{eq:continuation_interchange} holds.

Finally, by the definition of the value function,
\[
\begin{aligned}
&\sup_{(\boldsymbol q_\tau)_{\tau\geq2}
\in\Pi(W_2,Y_2)}
\mathcal J\left(
W_2,Y_2;
(\boldsymbol q_\tau)_{\tau\geq2}
\right)
\\
&\qquad =
V(W_2,Y_2)
=
V\left(
\boldsymbol q_1\cdot\boldsymbol R_2^a,
yR_{y,2}
\right).
\end{aligned}
\]
Consequently,
\[
\begin{aligned}
&\sup_{(\boldsymbol q_\tau)_{\tau\geq2}:
(\boldsymbol q_\tau)_{\tau\geq1}\in\Pi(w,y)}
\inf_{P\in\mathcal H_\epsilon}
\int
\mathcal J\left(
\boldsymbol q_1\cdot\boldsymbol R_2^a,
yR_{y,2};
(\boldsymbol q_\tau)_{\tau\geq2}
\right)dP
\\
&\qquad =
\inf_{P\in\mathcal H_\epsilon}
\int
V\left(
\boldsymbol q_1\cdot\boldsymbol R_2^a,
yR_{y,2}
\right)dP.
\end{aligned}
\]
Substituting this equality into the preceding representation of
$V(w,y)$ gives
\[
V(w,y)
=
\sup_{\boldsymbol q_1\geq0}
\left\{
u(w+y-\boldsymbol q_1\cdot\mathbf 1)
+
\beta
\inf_{P\in\mathcal H_\epsilon}
\int
V(\boldsymbol q_1\cdot\boldsymbol r_a,yr_y)\,P(d\boldsymbol r)
\right\}.
\]
This establishes the Bellman equation.

\end{proof}

\subsubsection{Proof of Lemma \ref{lemma_weighted_space}}
\label{proof_lemma_weighted_space}

\begin{proof}
Let
\[
p:=\gamma-1>0
\qquad\text{and}\qquad
m_{-p}:=\mathbb E[R_y^{-p}]
=\mathbb E[R_y^{1-\gamma}].
\]
Since
\[
u(c)
=
\frac{1-c^{-p}}{p},
\]
we have, for every $c>0$,
\begin{equation}
\label{eq:utility_bounds}
u(c)
\leq
\frac{1}{p}.
\end{equation}

We first obtain an upper bound. Since $u(c)\leq 1/p$ for every
$c>0$, for every admissible portfolio rule and every
$P\in\mathcal H_\epsilon^\otimes$,
\[
\int
\sum_{\tau=1}^\infty
\beta^{\tau-1}u(C_\tau)\,dP
\leq
\frac{1}{p}\sum_{\tau=1}^\infty\beta^{\tau-1}
=
\frac{1}{p(1-\beta)}.
\]
Taking the infimum over $P$ and the supremum over admissible portfolio
rules therefore gives
\begin{equation}
\label{eq:V_upper_bound}
V(w,y)
\leq
\frac{1}{p(1-\beta)}.
\end{equation}

We next obtain a lower bound. Consider the feasible policy that sets
\[
\boldsymbol q_\tau=0
\qquad\text{for all }\tau\geq1.
\]
Under this policy,
\[
C_1=w+y
\]
and, for $\tau\geq2$,
\[
C_\tau
=
y\prod_{l=2}^{\tau}R_{y,l}.
\]
Since the measures in $\mathcal H_\epsilon^\otimes$ are product
measures and the marginal distribution of $R_{y,\tau}$ is fixed,
\[
\mathbb E_P\left[C_\tau^{-p}\right]
=
y^{-p}
\left(\mathbb E[R_y^{-p}]\right)^\tau
=
y^{-p}m_{-p}^{\tau-1}
\qquad
\text{for every }P\in\mathcal H_\epsilon^\otimes.
\]
Moreover,
\[
(w+y)^{-p}\leq y^{-p}.
\]
Therefore, using \eqref{eq:utility_bounds}, the expected utility
generated by the zero-portfolio policy satisfies
\[
\begin{aligned}
\inf_{P\in\mathcal H_\epsilon^\otimes}
\int
\sum_{\tau=1}^\infty
\beta^{\tau-1}u(C_\tau)\,dP
&\geq
\frac{1}{p}
\left[
\sum_{\tau=1}^\infty\beta^{\tau-1}
-
y^{-p}
\sum_{\tau=1}^\infty
\beta^{\tau-1}m_{-p}^{\tau-1}
\right]
\\
&=
\frac{1}{p}
\left[
\frac{1}{1-\beta}
-
y^{-p}
\frac{1}{1-\beta m_{-p}}
\right].
\end{aligned}
\]
where we used condition \eqref{eq:negative_moment_condition} to ensure finiteness of the lower-bound. Now, since the zero-portfolio policy is feasible,
\begin{equation}
\label{eq:V_lower_bound}
V(w,y)
\geq
\frac{1}{p}
\left[
\frac{1}{1-\beta}
-
\frac{1}{1-\beta m_{-p}}y^{-p}
\right].
\end{equation}

Combining \eqref{eq:V_upper_bound} and
\eqref{eq:V_lower_bound}, we obtain
\[
|V(w,y)|
\leq
K_0+K_1y^{-p}
\]
for finite constants $K_0,K_1$ independent of $(w,y)$. Hence,
\[
|V(w,y)|
\leq
K\left(1+y^{-p}\right)
=
K\left(1+y^{1-\gamma}\right)
=
K\kappa(y)
\]
for some $K<\infty$. Therefore,
\[
\sup_{(w,y)\in\mathbb R_+^2}
\frac{|V(w,y)|}{\kappa(y)}
<\infty,
\]
which proves that $V\in\mathcal B_\kappa$.
\end{proof}

\subsubsection{Proof of Lemma \ref{lemma_operator}}
\label{proof_lemma_operator}

\begin{proof}
Let
\[
m:=\mathbb{E}[R_y^{1-\gamma}].
\]
Since $\kappa(y)=1+y^{1-\gamma}$,
\[
\frac{\mathbb{E}[\kappa(yR_y)]}{\kappa(y)}
=
\frac{1+y^{1-\gamma}m}
     {1+y^{1-\gamma}}.
\]
As $y^{1-\gamma}$ ranges over $\mathbb{R}_+$, it follows that
\[
\alpha
=
\sup_{z\geq0}\frac{1+mz}{1+z}
=
\max\{1,m\}.
\]
The condition $\beta m<1$ from Lemma
\ref{lemma_weighted_space}, together with $\beta<1$, therefore implies
\[
\beta\alpha
=
\max\{\beta,\beta m\}<1.
\]

We first establish part (a). Fix $v\in\mathcal{B}_\kappa$ and $x \in \mathbb{R}^2_+ $. We note that, for every $\boldsymbol q\geq0$ and
$P\in\mathcal H_\epsilon$,
\[
\begin{aligned}
\left|
\int
v(\boldsymbol q\cdot\boldsymbol r_a,x_2r_y)
P(d\boldsymbol r)
\right|
&\leq
\lVert v\rVert_\kappa
\int
\kappa(x_2r_y)P(d\boldsymbol r)
\\
&=
\lVert v\rVert_\kappa
\mathbb E[\kappa(x_2R_y)]
\\
&\leq
\alpha\lVert v\rVert_\kappa\kappa(x_2).
\end{aligned}
\]
where we have used that: first, by definition of $\mathcal{B}_\kappa$
$
|v(z)|
\leq
\lVert v\rVert_\kappa\kappa(z_2)$ for every $z \in \mathbb{R}^2_+$; second, that the marginal distribution of $R_y$ is
the same under every $P\in\mathcal H_\epsilon$, and, finally, the definition of $\alpha$.

Since $\gamma>1$,
\[
u(c)=\frac{1-c^{1-\gamma}}{\gamma-1}
\leq
\frac{1}{\gamma-1}.
\]
Therefore,
\[
(Tv)(x)
\leq
\frac{1}{\gamma-1}
+
\beta\alpha
\lVert v\rVert_\kappa\kappa(x_2).
\]
For a lower bound, consider the feasible choice
$\boldsymbol q=\boldsymbol 0$. We have
\[
u(x_1+x_2)
\geq
-\frac{x_2^{1-\gamma}}{\gamma-1},
\]
and
\[
\inf_{P\in\mathcal H_\epsilon}
\int
v(0,x_2r_y)P(d\boldsymbol r)
\geq
-\alpha\lVert v\rVert_\kappa\kappa(x_2).
\]
Consequently,
\[
(Tv)(x)
\geq
-\frac{x_2^{1-\gamma}}{\gamma-1}
-
\beta\alpha
\lVert v\rVert_\kappa\kappa(x_2).
\]
Since $x_2^{1-\gamma}\leq\kappa(x_2)$, the preceding two inequalities
imply
\[
|Tv(x)|
\leq
\left[
\frac{1}{\gamma-1}
+
\beta\alpha\lVert v\rVert_\kappa
\right]\kappa(x_2).
\]
Thus
\[
\lVert Tv\rVert_\kappa
\leq
\frac{1}{-1}
+
\beta\alpha\lVert v\rVert_\kappa
<\infty,
\]
and hence
\[
T(\mathcal B_\kappa)\subseteq\mathcal B_\kappa.
\]

We next establish part (b). Let $s,v\in\mathcal B_\kappa$. For any
$\boldsymbol q\geq0$ and $P\in\mathcal H_\epsilon$,
\[
\begin{aligned}
&
\left|
\int
v(\boldsymbol q\cdot\boldsymbol r_a,x_2r_y)P(d\boldsymbol r)
-
\int
s(\boldsymbol q\cdot\boldsymbol r_a,x_2r_y)P(d\boldsymbol r)
\right|
\\
&\qquad\leq
\lVert v-s\rVert_\kappa
\int
\kappa(x_2r_y)P(d\boldsymbol r)
\\
&\qquad\leq
\alpha
\lVert v-s\rVert_\kappa
\kappa(x_2).
\end{aligned}
\]
Using
\[
\left|\inf_{P}a_P-\inf_{P}b_P\right|
\leq
\sup_P|a_P-b_P|,
\]
we obtain, for every $\boldsymbol q\geq0$,
\[
\begin{aligned}
&
\left|
\inf_{P\in\mathcal H_\epsilon}
\int
v(\boldsymbol q\cdot\boldsymbol r_a,x_2r_y)P(d\boldsymbol r)
-
\inf_{P\in\mathcal H_\epsilon}
\int
s(\boldsymbol q\cdot\boldsymbol r_a,x_2r_y)P(d\boldsymbol r)
\right|
\\
&\qquad\leq
\alpha
\lVert v-s\rVert_\kappa
\kappa(x_2).
\end{aligned}
\]
Since the current-period utility term does not depend on $v$ or $s$,
and since
\[
\left|\sup_{\boldsymbol q}A(\boldsymbol q)
-\sup_{\boldsymbol q}B(\boldsymbol q)\right|
\leq
\sup_{\boldsymbol q}
|A(\boldsymbol q)-B(\boldsymbol q)|,
\]
it follows that
\[
|Tv(x)-Ts(x)|
\leq
\beta\alpha
\lVert v-s\rVert_\kappa
\kappa(x_2).
\]
Taking the supremum over $x\in\mathbb R^2_+$ gives
\[
\lVert Tv-Ts\rVert_\kappa
\leq
\beta\alpha
\lVert v-s\rVert_\kappa.
\]
Since $\beta\alpha<1$, $T$ is a contraction on
$\mathcal B_\kappa$.
\end{proof}

\subsubsection{Proof of Proposition \ref{proposition_properties_V}}
\label{proof_properties_V}
    \begin{proof}
For item (a), let $Cb_{\kappa}$ denote the set of functions $v$ in $\mathcal{B}_\kappa$ that are also continuous. Denote by $\tilde{T}$ the restriction of $T$ to  $Cb_{\kappa}$. It is not difficult to show that $\tilde{T}$ is a self-map. Since $(Cb_{\kappa},\lVert \cdot \rVert_{\kappa})$ is complete \citep[Theorem 12.2.4]{stachurski2024economic}, it follows from the Banach fixed point theorem that $\tilde{T}$ has a fixed point in $Cb_{\kappa}$, and by Corollary \ref{maxmin_optimality}, it must be then that $V \in Cb_{\kappa}$. As for concavity and nondecreasingness, it is not difficult to show that, if $s \in Cb_{\kappa} $ is concave and nondecreasing, $Ts$ is also concave and nondecreasing.  The conclusion then follows from the fact that the set of elements in $Cb_{\kappa}$ that are  concave and nondecreasing is closed.

As for item (b), we closely follow the argument on Page 351 of \citet{stachurski2024economic}. Fix $(w,y)\in\mathbb{R}^2_+$, $w+y > 0$ and let $v \in Cb_{\kappa}$ be a non-decreasing and concave function. Let 
$ q_v(w,y)$ denote a greedy policy that achieves the supremum in the definition of $Tv$. Since $u$ is strictly concave, it is not difficult to see that $ s_v(w,y) = q_v(w,y) \cdot \mathbf{1}$ is unique. Define the consumption $v$-greedy policy.
\[
c_v(w,y)
:=
w+y- s_v(w,y).
\]
Observe that, since $w+y>0$, it must be that $c_v(w,y)>0$.  Consequently, for $h$ in a sufficiently small neighborhood of
zero, $s_v(w,y)$ remains feasible at $(w+h,y)$. Hence, by
optimality of the greedy policy,\footnote{Notice that, even though our state space for wealth is $R^2_+$, we can compute $(Tv)(h,y)$ for small enough $h$ even when $w=0$, provided that $w+y>0$, thus allowing us to also compute the derivative at the boundary of the support of wealth in this case. }
\[
\begin{aligned}
(Tv)(w+h,y)-(Tv)(w,y)
&\geq
u\big(c_v(w,y)+h\big)-u\big(c_v(w,y)\big),
&& h>0,\\
(Tv)(w+h,y)-(Tv)(w,y)
&\leq
u\big(c_v(w,y)+h\big)-u\big(c_v(w,y)\big),
&& h<0.
\end{aligned}
\]
Since $Tv(\cdot,y)$ is concave, its right derivative is no greater than its
left derivative. Dividing the preceding inequalities by $h$ and letting
$h\to0$ therefore yields
\[
\partial_w(Tv)(w,y)
=
u'\big(c_v(w,y)\big)
=
u'\left(
c_v(w,y)
\right).
\]
Thus, whenever the greedy policy leaves strictly positive current
consumption (which will be the case if $w+y>0$), $Tv$ is differentiable with respect to $w$ and satisfies the
envelope condition
\[
\partial_w(Tv)(w,y)
=
u'\left(c_v(w,y)
\right).
\]

Finally, for item (d), since item (c) entails that:
$$\partial_w V = u'(c^*)\, , $$ it follows that, under non-decreasingness of $c^*$ in $y$, the value function $V$ is submodular. Consequently, by a similar argument to the one in Footnote \ref{foot_submodular} of the proof of Lemma \ref{lemma_sosd}, one can use submodularity and concavity of $V$ to establish that the map $(\boldsymbol{r}^a, r_y)\mapsto V(\boldsymbol{q}\cdot \boldsymbol{r}^a, r_y y)$ is submodular in each of its two entries at a time, for every $\boldsymbol{q}\geq 0$. Since $V$ is bounded by $\kappa$, whose expectation does not vary with $P \in \mathcal{H}_\epsilon$, item (a) of Theorem 5 of \citet{tchen1980inequalities} implies that the infimum in the definition of \eqref{eq_value} is attained at $(1-\epsilon)P^0+\epsilon P^C$.
    \end{proof}

\section{Appendix to Section \ref{tail_approximation}}
\label{app_tail}

In this Appendix, we illustrate through examples that, by considering nonparametric quantile mixture models $(\mathcal{G},\mathcal{M})$ where $\mathcal{G}$ is infinite-dimensional, one is able to approximate an arbitrary ``smooth'' quantile function $Q$ in the $L^p$ norm, in sub-intervals of $[0,1]$. We consider two scenarios for the mixing weights.

\subsection{Approximation through unconstrained mixture weights}
\label{app_unconstrained}
\begin{example}[Polynomial quantiles]
\label{example_poly}
    For $n \in \mathbb{N}$, define the vector of polynomials:

    $$J_n(u) \coloneqq \begin{pmatrix}
        1 \\
        u \\
        u^2 \\
        \vdots \\
        u^n
    \end{pmatrix} \, .$$

    It follows from monotone approximation theory \citep{Shvedov1981} that, for any $p \in [1,\infty]$ and quantile function $Q \in L^p[0,1]$, and for every $n \in \mathbb{N}$, there exists $\theta^*_n \in \mathbb{R}^n$ such that ${\theta^*_n}'J_n$ is a quantile function and:

    $$\lVert Q(\cdot) - {\theta^*_n}'J_n(\cdot)\rVert_{L_p[0,1]} \leq C \omega_{2,p}(Q, n^{-1}) \, ,$$
    where $C > 0$ is an absolute constant and $\omega_{2,p}(Q,\delta) = \sup_{0 < h \leq \delta} \lVert Q(\cdot + 2\delta) - Q(\cdot + \delta) - ( Q(\cdot + \delta) - Q(\cdot))  \rVert_{L_p[0,1]}$ is the second modulus of continuity. If $Q$ is absolutely continuous, with density $q \in L^p[0,1]$, then we can further show that \citep[page 44]{Devore1993}:

     $$\lVert Q(\cdot) - {\theta^*_n}'J_n(\cdot)\rVert_{L_p[0,1]} \leq C n^{-1} \omega_{p}(q, n^{-1}) \, ,$$
    where $\omega_{p}(q,\delta) = \sup_{0 < h \leq \delta} \lVert q(\cdot +\delta) - q(\cdot) \rVert_{L_p[0,1]}$ is the (first) modulus of continuity.
\end{example}

\begin{example}[Pareto mixtures] Consider the class of generalized Pareto distributions with shape parameter $k \in \mathbb{R}$. In this case, the associated quantile functions are given by \citep{Hosking1987}:

$$Q_k(u) = \begin{cases}
    \frac{(1 - (1-u)^k)}{k}, & \text{if } k \neq 0 \\
    - \log(1-u), & \text{if } k = 0
\end{cases} \, .$$

Since $\log(1 - x)$ is analytic on $[0,1]$, we are able to show that the class of quantile mixtures on the Pareto family is able to reproduce any polynomial on $[0,1]$. It then follows from Example \ref{example_poly} that, for a given $p \in [1,\infty]$ and every quantile function $Q \in L^p[0,1]$, and for every $\epsilon > 0$, there exists a quantile mixture $Q_{\mu^*}$ on the family of Pareto distributions such that:

$$\lVert Q(\cdot) - Q_{\mu^*}(\cdot) \rVert_{L^p[0,1]} \leq C \omega_{2,p}(Q, \epsilon)  \, .$$

\end{example}

\begin{example}[Extreme Value mixtures]
Consider the class of generalized extreme value distributions with shape parameter $k \in \mathbb{R}$. In this case, the associated quantile functions are given by \citep{Hosking1985}:

$$Q_k(u) = \begin{cases}
    \frac{(1 - (-\log u)^k)}{k}, & \text{if } k \neq 0 \\
    - \log(-\log u), & \text{if } k = 0
\end{cases} \, .$$

Notice that mixtures on this class are able to reproduce any polynomial of $-\log(u)$. Consequently, for a given $p \in [1,\infty]$, every $\underline{u} \in (0,1)$ and quantile $Q \in L^p[0,1]$, we have that, for every $\epsilon > 0$, there exists a quantile mixture $Q_{\mu^*}$ such that:
$$\lVert Q(\cdot) - Q_{\mu^*}(\cdot)  \rVert_{L^p[\underline{u},1]} \leq C \omega_{2,p}(Q, \epsilon)  \, .$$

By assuming that the lower tail of $Q$ asymptotically behaves as a member of the extreme value family, we can then extend this approximation to the entire interval $[0,1]$. 
\end{example}

\subsection{Approximation through nonnegative mixture weights}
\label{app_nonnegative}
 The previous examples rely on possibly signed measures to construct quantile mixtures that arbitrarily approximate a target quantile function. One question is whether similar approximations can be constructed by relying solely on nonnegative measures. In this Appendix, we answer this question by showing that any nonnegative random variable whose quantile function satisfies the smoothness requirement in Assumption \ref{ass_app_nn}  below can be arbitrarily well approximated (in the $L^2$-norm)  by a mixture of ``truncated'' Extreme Value quantiles with an underlying nonnegative measure. Our proof strategy adapts the ideas from \cite{Nguyen2018} and \cite{Nguyen2020}, who show general approximation properties of \emph{density mixtures}, to a quantile mixture setting.

\subsubsection{Setup}

We consider the problem of approximating a quantile function $Q$ by ``truncations'' of quantile functions given by

$$Q_\theta(u) = \frac{1}{\theta}(- \log u)^{-1} , \quad \theta \in (0,\infty)$$
The quantile functions presented above represent the quantiles of random variables that conform to a generalized extreme value distribution, with associated scale parameter given by $\sigma = \frac{1}{\theta}$, shape parameter given by $\xi = 1$ and scale given by  $\mu = \frac{1}{\theta}$. 

\begin{assumption}
\label{ass_app_nn}
We make additional assumptions about Q

\begin{enumerate}
    \item $Q(0) \geq 0$.
    \item $Q \in L^2[0,1]$.
    \item $Q$ is differentiable and strictly increasing in $(0,1)$.
\end{enumerate}
\end{assumption}

\subsubsection{Approximation Result}

\begin{proposition}
\label{prop_approx}
    Let $Q$ be a quantile function satisfying Assumption \ref{ass_app_nn} and let, 
    \[ \alpha_{\theta,k} (u) := \frac{1}{\theta}  (-\log u)^{-1} \mathbf{1} \left[ \theta \geq \frac{u}{k}\right] \mathbf{1} \left[ \theta \leq \frac{u^{\left(1 - \frac{C}{k} \right)}}{k}\right] ,\]
    for some $C>0$. There exists a sequence of nonnegative measures $\{\mu^+_k\}_{k \in \mathbb{N}}$ on $(\mathbb{R}_{+}, \mathcal{B}[\mathbb{R}_{+}])$, such that,
    \[ \left\|Q - \int_{\mathbb{R}_{++}} \alpha_{\theta,k}  \mu^+_k(d\theta) \right\|_{L^2[0,1]} \rightarrow 0, \]
    as $k \to \infty$. Moreover, these mixtures are themselves quantiles.
\end{proposition}

\begin{proof}
Fix $C>0$. Define the following functions:
    \[ \alpha(m) := \frac{1}{m} \]
    \[ h(m,x) := m^{- \log x} \]
    \[ g(m,k) := (e m)^k\]
    \[ h^{-1} (z,x) := z^{-  \frac{1}{\log x}}.\]
Here $h(e^{-1},x) = e^{ \log x} = x$, then we define the identity element $\eta := e^{-1}$.  Define the sequence $\{m_k\}_{k \in \mathbb{N}}$, $m_k = \exp \left( \frac{C}{k} - 1\right)$  and define a sequence of functions indexed by $k \in \mathbb{N}$,
\[ \alpha_k(m) = \frac{d g(m,k)}{dm} \alpha(m) =  \frac{k}{m}. \]
We  claim that $\alpha_k(m)$ is an approximate identity. First,
\[ \int_{\eta}^{m_k} \frac{k}{m} = k \left( \log \left( \exp \left( \frac{C}{k} - 1\right) \right)  + 1 \right)  = Cz\, . \]

Moreover, for every $\delta > 0$,
\[ \lim_{k \to \infty} \int^\infty_{\eta + \delta}  k \mathbf{1}\left( e^{-1} + \delta < \exp \left( \frac{C}{k} - 1\right) \right) dm = 0 \]
then we can apply Lemma \ref{app_l3} to conclude that $\alpha_k(m)$ is a $C$-approximate identity.  Defining 
\[ \left[\alpha_{k}  * \frac{Q}{C} \right] (u) := \int_{\eta}^{m_k}  \alpha_k(m) \frac{Q(h(m,u))}{C} dm, \]
we can apply Lemma \ref{app_l1} to conclude 
\[ \left\|\alpha_{k}  * \frac{Q}{C} -Q\right\|_{L^2[0,1]} \rightarrow 0, \quad \textrm{ as $k \to \infty$}\]
Next, we show that the function $ \left[\alpha_{k}  * \frac{Q}{C} \right]$  is a quantile function.  We can rewrite:
 \[ \left[\alpha_{k}  * \frac{Q}{C} \right] (u) = \int_{\eta}^{m_k}  \alpha_k(m) \frac{Q(h(m,u))}{C} dm=\int_{u}^{u^{\left(1 - \frac{C}{K} \right)}} \frac{d h^{-1}(z,u) }{d z} \alpha_k (h^{-1}(z,u))   \frac{Q(z)}{C} dz  =    \]
\[ = \int_{u}^{u^{\left(1 - \frac{C}{K} \right)}} \frac{1}{- z \log u}   z^{-  \frac{1}{\log u}} \frac{k}{z^{-  \frac{1}{\log u}}}  \frac{Q(z)}{C} dz  = \int_{u}^{u^{\left(1 - \frac{C}{K} \right)}} \frac{k}{z} (-\log u)^{-1}   \frac{Q(z)}{C} dz, \]
where the second equality follows from the change of variables formula of the Riemann Integral by letting $z:= h(m,x)$. Since $Q$ is nonnegative, $\left[\alpha_{k}  * \frac{Q}{C} \right]$ is non negative as well. Taking the derivative with respect to $u$ by applying the Leibniz Rule and simplifying we get:
\[ \frac{d}{d u} \left[\alpha_{k}  * \frac{Q}{C} \right] (u) = \frac{k}{C} \frac{1}{u (\log u)^2} \left( \int_{u}^{u^{\left(1 - \frac{C}{K} \right)}}  \frac{Q(z)}{z} dz + (-\log u) \left( Q\left(u^{\left(1 - \frac{C}{K} \right)} \right) - Q(u) \right) \right), \]
further integrating by parts the term $\int_{u}^{u^{\left(1 - \frac{C}{K} \right)}}  \frac{Q(z)}{z} dz$, we conclude 
\[ \frac{d}{d u} \left[\alpha_{k}  * \frac{Q}{C} \right] (u) \geq 0 \iff \int_{u}^{u^{\left(1 - \frac{C}{K} \right)}} (- \log z) Q'(z) dz  \geq 0,  \]
which is true by Assumption \ref{ass_app_nn}. Finally, we can get the desired result, by defining $\theta:= \frac{z}{k}$ and applying  the change of variables formula again to conclude:

\[ \left[\alpha_{k}  * \frac{Q}{C} \right] (u) = \int_{0}^\infty \frac{1}{\theta}  (-\log u)^{-1} \mathbf{1} \left[ \theta \geq \frac{u}{k}\right] \mathbf{1} \left[ \theta \leq \frac{u^{\left(1 - \frac{C}{k} \right)}}{k}\right]   \frac{ k Q(\theta k)}{C} d\theta\]

\end{proof}

\begin{remark}
    The result goes through if we replace $[0,1]$ by any closed interval $\mathcal{X} \subseteq [0,1]$ and/or $Q(0) \geq 0$ by  $Q(1) \leq 1$ in Assumption \ref{ass_app_nn}. In this case, the approximation is with respect to the norm of $L^2(\mathcal{X})$.
\end{remark}

\subsubsection{Auxiliary Definitions and Lemmas}

The proof of Proposition \ref{prop_approx} shares the general idea of \cite{Nguyen2018} and \cite{Nguyen2020} of constructing convolution-based approximations to a given target. However, because we are working with mixture of quantiles instead of mixture of densities (as considered by these authors), we have to adapt their definitions and proofs. In what follows, we provide such adaptations to our setting.

\paragraph{Definition of Approximate Identity:}
 Let $\{ \mathcal{M}_k\}_{k \in \mathbb{N}}$ be a sequence of sets, where for all $k$, $\mathcal{M}_k \subset \mathbb{R}_+$ and let  $h_k: \mathcal{M}_k \times \mathbb{R}_+ \to  \mathbb{R}_+$, be a family of functions indexed by $k$ such that, there exists $\eta \in \mathbb{R}_+$ with $h_k(x,\eta) = x$, for all $x \in \mathbb{R}_+$.  We define the modified convolution operator $*$, such that
\[ [f * g]_k (x)= \int_{\mathcal{M}_k}  f( m ) g\left( h_k(m,x) \right) d m.  \]
When there is no ambiguity, we will drop the subscript $k$ of the left-hand side. 

\begin{definition}
Let $k \in \mathbb{N}$, and $k^*$ be a limit point of $\mathbb{N}$. A family of functions $\left\{\alpha_{k}\right\}_{k \in \mathbb{N}}$ defined on $ \mathbb{R}_+$ is called a $C$-approximate identity  if
\begin{enumerate}
    \item   $\int_{\mathcal{M}_K} |\alpha_k(m) dm| \leq \tilde{C}$, for all  $k \in \mathbb{R}_+$
    \item $\int_{\mathcal{M}_k} \alpha_k(m) dm = C$,  for all  $k \in \mathbb{R}_+$, where $C \not = 0$ is a constant. 
    \item $\int_{{\mathcal{M}_k} / B_{\eta}(\delta)} |\alpha_{k}(m)| d m \underset{k \rightarrow k^*}{\longrightarrow} 0$ for every $\delta>0$. 
    \item $\eta \in \mathcal{M}_k$, for all $k \in \mathbb{R}_+$
\end{enumerate}

where $B_\eta (\delta)$ denotes the ball centered at $\eta$ with radius $\delta$.

\paragraph{Auxiliary lemmas:} In what follows, we provide two lemmas that are used IN the proof of proposition \ref{prop_approx}. The first lemma provides a useful tool for constructing approximate identities. The second lemma provides sufficient conditions for convolutions based on approximate identities to have general $L^2$ approximation properties. 

\begin{lemma} \label{app_l3}
    Let $g: \mathbb{R}_+ \times \mathbb{N} \to \mathbb{R}_+$, and $\alpha :\mathbb{R}_+  \to \mathbb{R}_+ $, if:
    \begin{enumerate}
        \item  $\frac{d g(m,k)}{d m}$ exists and is positive almost everywhere,
        \item   There exists a sequence  $\{m_{k}\}_{k \in \mathbb{N}}$, such that, for every $k$, $\mathcal{M}_k = [\eta, m_k]$, $m_{k+1} \leq m_{k}$, $\lim_{k \to \infty} m_k = \eta$, 
        \[ \int_{\eta}^{m_k} \frac{d g(m,k)}{d m} \alpha(g(m,k)) dm = C \]
        for some $C \not = 0$ and, for every $\delta >0$,
         \[ \lim_{k \to \infty} \int^\infty_{\eta + \delta} \frac{d g(m,k)}{d m} \alpha(g(m,k)) \mathbf{1}\left( n + \delta < m_k \right) dm = 0 \]
    \end{enumerate}
    then 
    \[ \alpha_k(x) :=  \frac{d g(m,k)}{d m} \alpha(g(m,k)) \]
    is a $C-$approximate identity with $k^* = \infty$.
\end{lemma}

\begin{proof}
The proof is direct by verifying that the definition holds.
    
\end{proof}

\end{definition}

\begin{lemma} \label{app_l1}
Let $\alpha_{k}$ be a $C$-approximate identity  for some $k^{*} \in[0, \infty]$.  If $\mathcal{X} \subseteq \mathbb{R}_+$,  $f$ $\in \mathcal{L}_{2}\left( \mathcal{X} \right)$, and, for all $k \in \mathbb{N}$, $f(h_k(m,x))$  is continuous in $m$ and uniformly continuous in a neighborhood of $\eta$, then $\left\|\alpha_{k}  * \frac{f}{C} -f\right\|_{2} \rightarrow 0$ as $k \rightarrow k^{*}$.
\end{lemma}

\begin{proof}

\begin{align*}
     & \left| \left[\alpha_k*\frac{f}{C} \right] (x) - f(x)  \right | = \left |\int_{\mathcal{M}_k} \alpha_k(m) \frac{f(h_k(m,x))}{C} dm - f(x) \right| \\
    & = \frac{1}{|C|} \left |\int_{\mathcal{M}_k} \alpha_k(m) [f(h_k(m,x)) - f(x) ] dm  \right| \quad \textsf{ (by 2.)} \\
    & \leq \frac{1}{|C|} \int_{\mathcal{M}_k}  \left | \alpha_k(m) [f(h_k(m,x)) - f(x) ] \right| dm   \\
    &= \frac{1}{|C|} \int_{\mathcal{M}_k}   | \alpha_k(m)|^{\frac{1}{2}} |[f(h_k(m,x)) - f(x) ] | | \alpha_k(m)|^{\frac{1}{2}} dm  \\
    &\leq  \frac{1}{|C|} \left( \int_{\mathcal{M}_k}   | \alpha_k(m)| [f(h_k(m,x)) - f(x) ]^2 dm \right)^\frac{1}{2} \left( \int_{\mathcal{M}_k}   | \alpha_k(m)| dm \right)^\frac{1}{2}  \quad \textsf{ (by C-S)} \\
    &\leq \frac{1}{\sqrt{|C|}} \left( \int_{\mathcal{M}_k}   | \alpha_k(m)| [f(h_k(m,x)) - f(x) ]^2 dm \right)^\frac{1}{2}   \quad \textsf{ (by 1.)}.
\end{align*}
We can bound the $L_2$ norm:
\begin{align*}
       & \int_\mathcal{X}\left| \left[\alpha_k*\frac{f}{K}\right] (x) - f(x)  \right| ^2 dx \leq  \frac{1}{\sqrt{|C|}}  \int_\mathcal{X} \int_{\mathcal{M}_k}   | \alpha_k(m)| [f(h_k(m,x)) - f(x) ]^2 dm dx    \\
      & = \frac{1}{\sqrt{|C|}}  \int_{\mathcal{M}_k}  |\alpha_k(m)| \left( \int_\mathcal{X} [f(h_k(m,x)) - f(x) ]^2 dx \right) dm \quad \textsf{(Fubinis).}
\end{align*}
Note that we have that as $m \to \eta$,
\[  \lim_{m \to \eta} \left( \int_\mathcal{X} [f(h_k(m,x)) - f(x) ]^2 dx \right) = 0 \quad \textsf{ (By continuity of $f(h_k(m,x))$  with respect to $m$).}\]

Define $g_k(m) \equiv  \left( \int_\mathcal{X} [f(h_k(m,x)) - f(x) ]^2 dx \right) $, then $g(\eta) = 0$. Moreover, 
\begin{align*}
    &\int_{\mathcal{M}_k} |\alpha_k(m)| g_k(m)  dm \leq  \int_{\mathcal{M}_k}  |\alpha_k(m)| |g_k(m)|  dm \\
    &= \int_{B_{\eta} (\delta)} |\alpha_k(m)| |g_k(m)| dm + \int_{\mathcal{M}_k/B_{\eta} (\delta)} |\alpha_k(m)| |g_k(m)| dm \\
    &\leq \sup_{B_{\eta} (\delta)} |g_k(m )| \int_{B_{\eta} (\delta)} |\alpha_k(m)| dm +    \sup_{\mathcal{M}_k/B_{\eta(\delta)}} |g_k(m)| \int_{\mathcal{M}_k/B_{\eta} (\delta)} |\alpha_k(m)|  dm
\end{align*}
Since we can bound $|g_k(m)| \leq M$, taking the limit we get
\[ \lim_{k \to k^*} \int_{\mathcal{M}_k}  |\alpha_k(m)| g_k(m)  dm \leq  C  \lim_{k \to k^*} \sup_{B_{\eta} (\delta)} |g_k(m)|  \quad \textsf{ (By 1. and 2.)}   \]
Since $g(\eta) = 0$, $f(h_k(m,x))$ is continuous in $m$ we can pick delta such that the right-hand side is close enough to 0. Then we conclude that
\[  \lim_{k \to k^*}   \int_\mathcal{X} \left| \left[\alpha_k*\frac{f}{C}\right] (x) - f(x)  \right |^2 dx  = 0\]

\end{proof}

\section{Statistical Appendix}
\subsection{Proofs of results in Section \ref{statistical_theory}}
\subsubsection{Proof of Proposition \ref{prop_gmlm_identity}}
\label{proof_gmlm_identity}
\begin{proof}

Put $D_{\lambda_n} = \operatorname{diag}(\boldsymbol{\Pi}^*_n)^{-1/2}$.
    We begin by observing that:
       \begin{equation*}
       \begin{aligned}
         \sqrt{n}(  \hat \theta_{\lambda_n,n}  - \theta^*_{\lambda_n,n} )= \\ [\hat{P}_n-P_n][\boldsymbol{b}_n  + \sqrt{n}(\boldsymbol{q}_0 - \boldsymbol{J}^*_n\theta_{0,n})  + \sqrt{n}(\hat{\boldsymbol{J}}_n - \boldsymbol{J}^*)\theta_{0,n} +  (\sqrt{n}(\hat{\boldsymbol{q}}_n - \boldsymbol{q}_0)-\boldsymbol{b}_n)  ] +\\ +P_n[ (\sqrt{n}(\hat{\boldsymbol{q}}_n - \boldsymbol{q}_0)-\boldsymbol{b}_n)  + \sqrt{n}(\hat{\boldsymbol{J}}_n - \boldsymbol{J}^*)\theta_{0,n}] + (\hat{S}_n - S_n)\lambda \sqrt{n} A (w_0-\theta_{0,n})\, ,
       \end{aligned}
   \end{equation*} 
   where $\hat{P}_n = (\hat{\boldsymbol{J}}'\hat{\boldsymbol{J}} +\lambda_n  A)^{-1}\hat{\boldsymbol{J}}'$, $P_n = ({\boldsymbol{J}}^{*'}{\boldsymbol{J}}^* +\lambda_n  A)^{-1}{\boldsymbol{J}}^{*'}$, $\hat{S}_n = (\hat{\boldsymbol{J}}'\hat{\boldsymbol{J}} +\lambda_n  A)^{-1}$ and $S_n = ({\boldsymbol{J}}^{*'}{\boldsymbol{J}}^* +\lambda_n  A)^{-1}\, $.
   
We shall use the above decomposition to bound $\lVert D_{\lambda_n}^{-1/2} \sqrt{n}(\hat \theta_{\lambda_n,n}  - \theta^*_{\lambda_n,n})\rVert_{\infty}$ by bounding each term separately. First, we observe that:
   \begin{align*}
   \lVert     D_{\lambda_n}^{-1/2} [\hat{P}_n-P_n] (\boldsymbol{b}_n  + \sqrt{n}(\boldsymbol{q}_0 - \boldsymbol{J}^*_n\theta_{0,n})  + \sqrt{n}(\hat{\boldsymbol{J}}_n - \boldsymbol{J}^*)\theta_{0,n} +  (\sqrt{n}(\hat{\boldsymbol{q}}_n - \boldsymbol{q}_0)-\boldsymbol{b}_n)  )  \rVert_\infty \leq \\
       \lVert     D_{\lambda_n}^{-1/2} [\hat{P}_n-P_n] \rVert_{2\to \infty}(\lVert \boldsymbol{b}_n\rVert_{2} +  \sqrt{n}\lVert(\boldsymbol{q}_0 - \boldsymbol{J}^*_n\theta_{0,n})\rVert_2 + \sqrt{n}\lVert(\hat{\boldsymbol{J}}_n - \boldsymbol{J}^*)\theta_{0,n}\rVert_2 +\sqrt{n} \lVert ((\hat{\boldsymbol{q}}_n - \boldsymbol{q}_0)-\boldsymbol{b}_n)  \rVert_2)\, ,
   \end{align*}
where $\lVert \cdot \rVert_{2\to \infty}$ denotes the $L_2 \mapsto L_\infty$ operator norm, defined as  $\lVert F_{k\times l}\rVert_{2\to \infty} := \sup_{e \in \mathbb{R}^l: \lVert e \rVert_2 \leq 1} \lVert Fe \rVert_\infty$.

By Lemma \ref{lem:standardized_diff_op} and Assumption \ref{ass_basis_restrictions},  $\lVert     D_{\lambda_n}^{-1/2} [\hat{P}_n-P_n] \rVert_{2\to \infty} = O_{\mathbb{P}}\left( \sqrt{\frac{\nu_n}{\underline{\varrho_n}}}\right)$. Next, by application of Bessel's inequality \citep[Theorem 3.2.8]{kreyszig1978introductory} and Assumption \ref{ass_gauss}:

   $$\lVert \boldsymbol{b}_n\rVert_2^2 \leq \int_{\underline{u}_n}^{\overline{u}_n} B_{0,n}(u)du= O_{\mathbb{P}}(1)\, ,$$

$$ \lVert \sqrt{n}(\boldsymbol{q}_0 - \boldsymbol{J}^*_n\theta_{0,n})\rVert_2^2 \leq \int_{\underline{u}_n}^{\overline{u}_n} (Q(u)-\boldsymbol{J}^*_{n,p}(u)'\theta_{0,n})^2  du = \ell_{n,2}\, , $$

  $$ \lVert (\hat{\boldsymbol{J}}_n - \boldsymbol{J}^*)\theta_{0,n} \rVert_2^2 \leq \int_{\underline{u}_n}^{\overline{u}_n} [(\boldsymbol{J}_{p,n}(u)-{\boldsymbol{J}}_{p,n}^*(u))'\theta_{0,n}]^2 du = O_{\mathbb{P}}\left(\zeta_{n,2}\right)\, ,$$
and
$$\lVert(\sqrt{n}(\hat{\boldsymbol{q}}_n - \boldsymbol{q}_0)-\boldsymbol{b}_n) \rVert_2^2\leq \int_{\underline{u_n}}^{\overline{u}_n}[\sqrt{n}(\hat{Q}_n(u)-Q(u)) - B_{0,n}(u)]^2du = O_{\mathbb{P}}(r_n^2)\, .$$

From which we obtain that:
\begin{align*}
 \lVert     D_{\lambda_n}^{-1/2} [\hat{P}_n-P_n] (\boldsymbol{b}_n  + \sqrt{n}(\boldsymbol{q}_0 - \boldsymbol{J}^*_n\theta_{0,n})  + \sqrt{n}(\hat{\boldsymbol{J}}_n - \boldsymbol{J}^*)\theta_{0,n} +  (\sqrt{n}(\hat{\boldsymbol{q}}_n - \boldsymbol{q}_0)-\boldsymbol{b}_n)  )  \rVert_\infty = \\ O_{\mathbb{P}}\left(\sqrt{\frac{\nu_n}{\underline{\varrho_n}}}(1\lor \sqrt{n\ell_{n,2}} \lor \sqrt{n\zeta_{n,2}}\lor r_n) \right)\, .
\end{align*}

Next, application of Lemma \ref{lem:standard_op} implies that

$$\lVert D_{\lambda_n}^{-1/2}  P_n[ (\sqrt{n}(\hat{\boldsymbol{q}}_n - \boldsymbol{q}_0)-\boldsymbol{b}_n)  + \sqrt{n}(\hat{\boldsymbol{J}}_n - \boldsymbol{J}^*)\theta_{0,n}] \rVert_\infty \leq \sqrt{\frac{1}{\underline{\varrho_n}}} O_{\mathbb{P}}(r_n \lor \sqrt{n\zeta_{2,n}})\, ,$$
and Assumption \ref{ass_basis_restrictions} and Lemma \ref{lem:standardized_inv_diff} further yields that:

$$\lVert D_{\lambda_n}^{-1/2}(\hat{S}_n - S_n)\lambda \sqrt{n} A (w_0-\theta_{0,n})\rVert_\infty = O_{\mathbb{P}}\left( \sqrt{\frac{\nu_n }{\lambda_n \underline{a}_n \underline{\varrho}_n}} \overline{a}_n\sqrt{n}\lambda_n \lVert w_0 - \theta_{0,n}\rVert \right)\, .$$

Combining the above, and using that $\nu_n \lor 1 = O(1)$, entails that $ \lVert D_{\lambda_n}^{-1/2}\sqrt{n}(  \hat \theta_{\lambda_n,n}  - \theta^*_{\lambda_n,n} )\rVert_\infty =  O_{\mathbb{P}}\left(R_n^I(\lambda_n)\right)$.

That $\lVert (\boldsymbol{\Pi}^*_n)^{-1/2}\sqrt{n}(  \hat \theta_{\lambda_n,n}  - \theta^*_{\lambda_n,n} )\rVert_2 =  O_{\mathbb{P}}\left(R_n^I(\lambda_n)\right)$ follows by essentially repeating the preceding argument with $(\boldsymbol{\Pi}^*_n)^{-1/2}$ in the place of $D_{\lambda_n}^{-1/2}$, and applying the corresponding case of Lemma \ref{lemma_spectral_bounds} in the place of Lemmas \ref{lem:standardized_inv_diff}, \ref{lem:standardized_diff_op} and \ref{lem:standard_op}.

As for the final step, we follow the argument of \citet{Chernozhukov2017Annals} closely. Put $Z_n = \begin{pmatrix}
    D_{\lambda_n}^{-1/2}\sqrt{n}(  \hat \theta_{\lambda_n,n} -\theta_{0,n}) \\
   - D_{\lambda_n}^{-1/2}\sqrt{n}(  \hat \theta_{\lambda_n,n}  - \theta_{0,n})
\end{pmatrix}$ and $Z^*_n = \begin{pmatrix}
    D_{\lambda_n}^{-1/2}\sqrt{n}(  \theta^*_{\lambda_n,n} -\theta_{0,n}) \\
   - D_{\lambda_n}^{-1/2}\sqrt{n}( \theta^*_{\lambda_n,n}  - \theta_{0,n})
\end{pmatrix} $. It is straightforward to see that:

$$\sup_{B \in \mathcal{R}_p}|\mathbb{P}[\sqrt{n} ( \hat \theta_{\lambda,n} - \theta_{0,n}) \in B] -\mathbb{P}[\sqrt{n} \left( \theta_{\lambda,n}^* - \theta_{0,n}\right) \in B]| = \sup_{C \in \mathcal{C}_p}|\mathbb{P}[Z_n \in C] -\mathbb{P}[Z_n^* \in C]|\, $$
where $\mathcal{C}_p = \{(-\infty,a]: a \in \mathbb{R}^p\}$ denotes the class of left-unbounded semi-intervals in $\mathbb{R}^p$. Application of Lemma \ref{lemma_decomp} with $s=\infty$ then implies that, for every $\delta > 0$:

\begin{align*}
 \sup_{C \in \mathcal{C}_p}|\mathbb{P}[Z_n \in C] -\mathbb{P}[Z_n^* \in C]| \leq \\ \mathbb{P}[\lVert (D_{\lambda_n})^{-1/2}\sqrt{n}(  \hat \theta_{\lambda_n,n}  - \theta^*_{\lambda_n,n} )\rVert_\infty\geq \delta ] + \sup_{y \in \mathbb{R}^p}([\mathbb{P}[Z^*_n \leq \boldsymbol{y}+\delta \mathbf{1}_p] - [\mathbb{P}[Z^*_n \leq \boldsymbol{y}-\delta \mathbf{1}_p])\, ,
\end{align*}
and Nazarov's inequality (Lemma \ref{lemma_nazarov}) yields:

$$\sup_{y \in \mathbb{R}^p}([\mathbb{P}[Z^*_n \leq \boldsymbol{y}+\delta \mathbf{1}_p] - [\mathbb{P}[Z^*_n \leq \boldsymbol{y}-\delta \mathbf{1}_p]) \leq 2\delta (\sqrt{2 \log(p)}+2) \, .$$

Combining the above yields that, for every $\delta \geq 0$:

\begin{equation*}
\begin{aligned}
    \sup_{B \in \mathcal{R}_p}|\mathbb{P}[\sqrt{n} ( \hat \theta_{\lambda,n} - \theta_{0,n}) \in B] -\mathbb{P}[\sqrt{n} \left( \theta_{\lambda,n}^* - \theta_{0,n}\right) \in B]| \leq \\ \mathbb{P}[\lVert (D_{\lambda_n})^{-1/2}\sqrt{n}(  \hat \theta_{\lambda_n,n}  - \theta^*_{\lambda_n,n} )\rVert_\infty\geq \delta ]+  2\delta (\sqrt{2 \log(p)}+2)    
\end{aligned}
\end{equation*}

Next, recall that a sequence of random variables is $O_{\mathbb{P}}(1)$ if, and only if, $\mathbb{P}[|X_n|>\delta_n]\to 0$ for any $(\delta_n)_n$ such that  $\lim_{n\to \infty}\delta_n = \infty $ \citep[see, for example, the proof of Theorem 3 in][]{Belloni2019}. Consequently, if $R_n^I(\lambda_n)\sqrt{\log(p)} \to 0$, one may take $\delta_n = \sqrt{\frac{R_n^I(\lambda_n)}{(\log(p))^{1/2}}}$ in the above and obtain that:

\begin{align*}
   \mathbb{P}[\lVert (D_{\lambda_n})^{-1/2}\sqrt{n}(  \hat \theta_{\lambda_n,n}  - \theta^*_{\lambda_n,n} )\rVert_\infty\geq \delta_n] = \\ \mathbb{P}[\underbrace{(R^I_n(\lambda_n))^{-1}\lVert (D_{\lambda_n})^{-1/2}\sqrt{n}(  \hat \theta_{\lambda_n,n}  - \theta^*_{\lambda_n,n} )\rVert_\infty}_{=O_{\mathbb{P}}(1)}\geq \underbrace{(R^I_n(\lambda_n)\sqrt{\log(p)})^{-1/2}}_{\to \infty} ] \to 0\, ,
\end{align*}
and $2\delta_n (\sqrt{2 \log(p)}+2)  \to 0$, thus establishing that:

$$\lim_{n \to \infty}    \sup_{B \in \mathcal{R}_p}|\mathbb{P}[\sqrt{n} ( \hat \theta_{\lambda,n} - \theta_{0,n}) \in B] -\mathbb{P}[\sqrt{n} \left( \theta_{\lambda,n}^* - \theta_{0,n}\right) \in B]| = 0\, ,$$
as desired.

\end{proof}
\subsubsection{Proof of Lemma \ref{lemma_bridge_poly}}
\label{proof_lemma_bridge_poly}
\begin{proof}
    We begin by noticing that, under the equal span assumption, there exists a $p \times p$ full-rank matrix $A$ such that $\boldsymbol{J}^*A = \boldsymbol{C}^*$, where $\boldsymbol{C}^*$ denotes the $L \times p$ matrix whose columns contain the first $L$ L-moments of each of the first $p$ monomialS. As a consequence, we obtain that:

    $$\lambda_{\min}\left((\boldsymbol{J}^{*'}\boldsymbol{J}^{*})^{-1/2}\boldsymbol{J}^{*'}\mathbb{V}[\boldsymbol{b}_n]\boldsymbol{J}^{*}(\boldsymbol{J}^{*'}\boldsymbol{J}^{*})^{-1/2}\right) = \lambda_{\min}\left((\boldsymbol{C}^{*'}\boldsymbol{C}^{*})^{-1/2}\boldsymbol{C}^{*'}\mathbb{V}[\boldsymbol{b}_n]\boldsymbol{C}^{*}(\boldsymbol{C}^{*'}\boldsymbol{C}^{*})^{-1/2}\right)\, , $$

    Now, under the conditions that $\inf_{u \in (0,1)}Q'(u) > 0$ and $ \sup_{u \in (0,1)}|Q''(u)| < \infty$, Lemma \ref{lem:min_eig_weighted_bridge} implies the existence of a constants $\tilde{C}>0$, with the property that,

    $$\mathbb{V}[\boldsymbol{b}_n] \succeq  \tilde{C} A_L\, ,$$
    where $\succeq$ denotes the Lowehner order, and $A_L$ is the matrix with entry $(i,j)$ given by $\int_{0}^{1} \int_{\underline{u}_n}^{\overline{u}_n} P_i(u)\mathcal{B}(u,v) P_j(u) du dv$.
    Consequently, we have that:

    $$\lambda_{\min}\left((\boldsymbol{C}^{*'}\boldsymbol{C}^{*})^{-1/2}\boldsymbol{C}^{*'}\mathbb{V}[\boldsymbol{b}_n]\boldsymbol{C}^{*}(\boldsymbol{C}^{*'}\boldsymbol{C}^{*})^{-1/2}\right) \geq \tilde{C} \lambda_{\min}\left((\boldsymbol{C}^{*'}\boldsymbol{C}^{*})^{-1/2}\boldsymbol{C}^{*'}A_L\boldsymbol{C}^{*}(\boldsymbol{C}^{*'}\boldsymbol{C}^{*})^{-1/2}\right)\, . $$

    Now, using that Legendre polynomials are such that $\int u^j P_l(u) du = 0$ for $l \leq j+1$, it is straightforward to see that $\boldsymbol{C}^{*'}A_L\boldsymbol{C}^{*} = \boldsymbol{C}_p^{*'}A_p\boldsymbol{C}_p^{*}$, where $\boldsymbol{C}_p$ corresponds to the first $p$ lines of $\boldsymbol{C}^*$. Similarly, $\boldsymbol{C}^{*'}
    \boldsymbol{C}^{*} = \boldsymbol{C}_p^{*'}\boldsymbol{C}_p^{*}$, and since $(\boldsymbol{C}_p^{*'}\boldsymbol{C}_p^{*})^{-1/2} \boldsymbol{C}_p^{*'}$ is an orthogonal matrix, we obtain that:

$$\tilde{C} \lambda_{\min}\left((\boldsymbol{C}^{*'}\boldsymbol{C}^{*})^{-1/2}\boldsymbol{C}^{*'}A_L\boldsymbol{C}^{*}(\boldsymbol{C}^{*'}\boldsymbol{C}^{*})^{-1/2}\right) = \tilde{C} \lambda_{\min}\left(A_p\right)\, .$$

    The desired conclusion then follows from Lemma \ref{lem:min_eig_bridge}.

    As for the second part of the Lemma, if $\sup_{u \in (0,1)}Q'(u) du$, Lemma \ref{lem:min_eig_weighted_bridge} implies that, for some $\tilde{D}> 0$:

     $$\mathbb{V}[\boldsymbol{b}_n] \preceq  \tilde{D} A_L\, ,$$
     and repeating the previous arguments we obtain that:

     $$\lambda_{\min}\left((\boldsymbol{C}^{*'}\boldsymbol{C}^{*})^{-1/2}\boldsymbol{C}^{*'}\mathbb{V}[\boldsymbol{b}_n]\boldsymbol{C}^{*}(\boldsymbol{C}^{*'}\boldsymbol{C}^{*})^{-1/2}\right) \leq \tilde{D}\lambda_{\min}(A_p)\, .$$
     
     The desired conclusion then follows from the upper bound on $\lambda_{\min}(A_p)$ established in bthe final part of Lemma \ref{lem:min_eig_bridge}.

\end{proof}

\subsubsection{Proof of Proposition \ref{prop_gmlm_optimal}}
\label{proof_gmlm_optimal}
\begin{proof}
The proof follows similar steps to Proposition \ref{prop_gmlm_identity}, and we follow its notation closely. Put $D_{\lambda_n} = \operatorname{diag}(\boldsymbol{\Pi}^*_n)^{-1/2}$ and $V_n = \mathbb{V}[\boldsymbol{b}_n]$. We begin by observing that:
       \begin{equation*}
       \begin{aligned}
         \sqrt{n}(  \hat \theta_{\lambda_n,n}  - \theta^*_{\lambda_n,n} )= \\ [\hat{P}_n-P_n]V_n^{1/2}[V_n^{-1/2}\boldsymbol{b}_n  + V_n^{-1/2}\sqrt{n}(\boldsymbol{q}_0 - \boldsymbol{J}^*_n\theta_{0,n})  + V_n^{-1/2}\sqrt{n}(\hat{\boldsymbol{J}}_n - \boldsymbol{J}^*)\theta_{0,n} + V_n^{-1/2}(\sqrt{n}(\hat{\boldsymbol{q}}_n - \boldsymbol{q}_0)-\boldsymbol{b}_n)  ] +\\ +P_nV_n^{1/2}[ V_n^{-1/2}(\sqrt{n}(\hat{\boldsymbol{q}}_n - \boldsymbol{q}_0)-\boldsymbol{b}_n)  + V_n^{-1/2}\sqrt{n}(\hat{\boldsymbol{J}}_n - \boldsymbol{J}^*)\theta_{0,n}] + (\hat{S}_n - S_n)\lambda \sqrt{n} A (w_0-\theta_{0,n})\, ,
       \end{aligned}
   \end{equation*} 
where $\hat{P}_n = (\hat{\boldsymbol{J}}'\hat{W}_{L,n}\hat{\boldsymbol{J}} +\lambda_n  A)^{-1}\hat{\boldsymbol{J}}'\hat{W}_{L,n}$, $P_n = ({\boldsymbol{J}}^{*'}\Omega_{L,n}{\boldsymbol{J}}^* +\lambda_n  A)^{-1}{\boldsymbol{J}}^{*'}\Omega_{L,n}$, $\hat{S}_n = (\hat{\boldsymbol{J}}'\hat{W}_{L,n}\hat{\boldsymbol{J}} +\lambda_n  A)^{-1}$ and $S_n = ({\boldsymbol{J}}^{*'}\Omega_{L,n}{\boldsymbol{J}}^* +\lambda_n  A)^{-1}\, $.

By Lemma \ref{lem:standardized_diff_op} and Assumptions \ref{ass_matrix} and \ref{ass_basis_restrictions}, we have that:

$$\lVert D_{\lambda_n}^{-1/2}(\hat{P}_n-P_n)V_n^{1/2}\rVert_{2\to \infty} = O_{\mathbb{P}}(\sqrt{\nu_n} \lor s_n)\, ,$$
where $\lVert \cdot \rVert_{2\to \infty}$ denotes the $L_2 \mapsto L_\infty$ operator norm. 

Next, Lemma \ref{lem:standardized_inv_diff} yields:

$$\lVert D_{\lambda_n}^{-1/2} (\hat{S}_n - S_n) \rVert_{2\to \infty} = O_{\mathbb{P}}\left(\frac{s_n \lor \sqrt{\nu_n}}{\sqrt{\underline{a}_n\lambda}}\right)\, ,$$
and Lemma \ref{lem:standard_op} implies that:

$$\lVert D_{\lambda_n}^{-1/2}P_nV_n^{1/2}\rVert_{2\to \infty} = 1$$

Next, we notice that, $\lVert V_n^{-1/2}\boldsymbol{b}_n\rVert_2^2$ follows a chi-squared distribution with $L$ degrees of freedom, from which Markov inequality entails that:

$$\lVert V_n^{-1/2}\boldsymbol{b}_n\rVert_2 = O_{\mathbb{P}}(\sqrt{L})\, .$$

Finally, by the restriction that $\inf_{u \in (0,1)}Q'(u) > 0$ and $ \sup_{u \in (0,1)}|Q''(u)| < \infty$ and Lemma \ref{lem:weighted-error}, we obtain that:

\begin{align*}
\lVert V_n^{-1/2}\sqrt{n}(\boldsymbol{q}_0 - \boldsymbol{J}^*_n\theta_{0,n}) \rVert_2 = O(L\sqrt{\log(L)}\sqrt{n\ell_{n,\infty}})\, ,\\ \lVert V_n^{-1/2}\sqrt{n}(\hat{\boldsymbol{J}}_n - \boldsymbol{J}^*)\theta_{0,n}  \rVert_2= O_{\mathbb{P}}(L\sqrt{\log(L)}\sqrt{n\zeta_{n,\infty}})\, \\\ \lVert V_n^{-1/2}(\sqrt{n}(\hat{\boldsymbol{q}}_n - \boldsymbol{q}_0)-\boldsymbol{b}_n) \rVert_2 = O_{\mathbb{P}}(L\sqrt{\log(L)}r_n)\, .
\end{align*}

Combination of the above through the inequality $\lVert F_{k\times l} x_{l\times 1}\rVert\leq \lVert F\rVert_{2\to \infty} \lVert x \rVert_2$ entails that $\lVert D_{\lambda_n}^{-1/2} \sqrt{n} (\hat{\theta}_{\lambda_n,n}-\theta^*_{\lambda_n,n})\rVert_\infty = O_{\mathbb{P}}(R^O_n(\lambda_n))$. That $\lVert (\Pi_n^*)^{-1/2} \sqrt{n} (\hat{\theta}_{\lambda_n,n}-\theta^*_{\lambda_n,n})\rVert_2 = O_{\mathbb{P}}(R^O_n(\lambda_n))$ follows by replacing $D_{\lambda_n}$ with $(\Pi_n^*)^{-1/2} $, and Lemmas \ref{lem:standardized_inv_diff}, \ref{lem:standardized_diff_op} and \ref{lem:standard_op} with the corresponding case of Lemma \ref{lemma_spectral_bounds} in the preceding argument.  The uniform asymptotic validity in the class of hyper-rectangles follows by analogous reasoning to the proof of Proposition \ref{prop_gmlm_identity}.

\end{proof}

\subsubsection{Proof of Proposition \ref{proposition_comparison}}
\label{proof_proposition_comparison}
\begin{proof}
    By the triangle inequality:
\begin{equation*}
\begin{aligned}
        \sup_{A \in \mathcal{R}_p}| \mathcal{N}_p(A|\theta_{0,n} + \boldsymbol{B}_n^*/\sqrt{n}, \boldsymbol{\Pi}_n^*/n) - \mathcal{N}_p(A|\theta_{0,n}+\tilde{\boldsymbol{B}}_n(\theta_{0,n})/\sqrt{n}, \tilde{\boldsymbol{\Pi}}_n/n)| \leq \\ 
       \underbrace{ \sup_{A \in \mathcal{R}_p}| \mathcal{N}_p(A|\theta_{0,n}+\tilde{\boldsymbol{B}}_n(\theta_{0,n})/\sqrt{n}, \boldsymbol{\Pi}_n^*/n) - \mathcal{N}_p(A| \theta_{0,n}+\tilde{\boldsymbol{B}}_n(\theta_{0,n}), \hat{\boldsymbol{\Pi}}_n/n)| }_{=U_1}+ \\
            \underbrace{  \sup_{A \in \mathcal{R}_p}| \mathcal{N}_p(A|\theta_{0,n}+\tilde{\boldsymbol{B}}_n(\theta_{0,n})/\sqrt{n}, \boldsymbol{\Pi}_n^*/n) - \mathcal{N}_p(A| \theta_{0,n}+{\boldsymbol{B}}_n^*/\sqrt{n}, {\boldsymbol{\Pi}^*}_n/n)|}_{=U_2}\, .
\end{aligned}
\end{equation*}

We bound each term separately. By Theorem 2.2 of \citet{Lopes2026}:

$$U_1 \leq D \log(p) \log\left(1+\frac{1}{\Delta'}\right)\Delta'\, , $$ and:

$$\Delta' = \max_{v \in \{e_1,\ldots, e_p\} \cup \{e_i \pm e_j : i < j \leq p\}}\frac{ v'\left( \operatorname{diag}(\boldsymbol{\Pi}^*_n)^{-1/2} (\hat{\boldsymbol{\Pi}}_n-  \boldsymbol{\Pi}^*_n) \operatorname{diag}(\boldsymbol{\Pi}^*_n)^{-1/2}\right) v}{v'[\operatorname{diag}(\boldsymbol{\Pi}^*_n)^{-1/2} \boldsymbol{\Pi}^*_n\operatorname{diag}(\boldsymbol{\Pi}^*_n)^{-1/2} ] v}\, .$$

 Next, we observe that

 $$\Delta' \leq\lVert (\boldsymbol{\Pi}^*_n)^{-1/2} (\hat{\boldsymbol{\Pi}}_n-  \boldsymbol{\Pi}^*_n) (\boldsymbol{\Pi}^*_n)^{-1/2}\rVert_2  \, ,$$
 and, consequently, recalling that $\log(p) \log \log(p)\lVert (\boldsymbol{\Pi}^*_n)^{-1/2} (\hat{\boldsymbol{\Pi}}_n-  \boldsymbol{\Pi}^*_n) (\boldsymbol{\Pi}^*_n)^{-1/2}\rVert_2 = o_{\mathbb{P}}(1)$, we obtain that for large enough $n$, $\log(1+1/\Delta') \leq \log(2/\Delta')$, and, therefore:

 $$U_1 \leq D \left(\left[\frac{\log\left(\frac{1}{\Delta' \log(p)}\right)}{\frac{1}{\log(p) \Delta'}}\right] + \log(2\log(p)) \log(p)\Delta'\right) = o_{\mathbb{P}}(1)\, , $$
 thus establishing that $U_1 = o_{\mathbb{P}}(1)$.
 
 Next, we notice that $U_2$ is trivially bounded above by the total variation distance between $\mathcal{N}_p(\cdot|\theta_{0,n}+\tilde{\boldsymbol{B}}_n(\theta_{0,n})/\sqrt{n}, \boldsymbol{\Pi}_n^*/n)$ and $\mathcal{N}_p(\cdot| \theta_{0,n}+{\boldsymbol{B}}_n^*/\sqrt{n}, {\boldsymbol{\Pi}^*}_n/n)$. But Lemma \ref{lem:tvGaussianshift} in the Supplemental Appendix entails that this distance is bounded above by:

  $$2 \Phi\left(\frac{(\boldsymbol{B}^*_n - \tilde{\boldsymbol{B}}_n(\theta_{0,n}))'\boldsymbol{\Pi}^{*-1}_n(\boldsymbol{B}^*_n - \tilde{\boldsymbol{B}}_n(\theta_{0,n}))}{2}\right)-1 = 2 \Phi\left(\frac{\lVert(\boldsymbol{\Pi}^*_n)^{-1/2}[\boldsymbol{B}^*_n - \tilde{\boldsymbol{B}}_n(\theta_{0,n})]\rVert_2^2}{2}\right)-1\, . $$

  But, in the case of an identity weighting scheme, using the notation in the proof of Proposition \ref{prop_gmlm_identity}: 

\begin{equation*}
    \begin{aligned}
\lVert(\boldsymbol{\Pi}^*_n)^{-1/2}[\boldsymbol{B}^*_n - \tilde{\boldsymbol{B}}_n(\theta_{0,n})]\rVert_2 \leq \\ \lVert(\boldsymbol{\Pi}^*_n)^{-1/2}(\hat{S}_{n}-S_n)\sqrt{n}\lambda_n A_n(w_0-\theta_{0,n})\rVert_2 + \lVert(\boldsymbol{\Pi}^*_n)^{-1/2}P_{n}\sqrt{n}[\boldsymbol{q}_0-\boldsymbol{J}^*\theta_{0,n}
]\rVert_2 = \\ O_{\mathbb{P}}\left(\left[\sqrt{\frac{\nu_n  \lambda_n}{\underline{\rho}_n\underline{a}_n}} \overline{a}_n\lVert w_0 - \theta_{0,n}\rVert\right]\lor \left[\sqrt{\frac{n \ell_{n,2}}{\underline{\rho}_n}}\right]\right) = o_{\mathbb{P}}(1)\, ,
    \end{aligned}
\end{equation*}
and, in the case of the optimal weighting scheme, we similarly have that, using the notation of Proposition \ref{prop_gmlm_optimal}:

\begin{equation*}
    \begin{aligned}
\lVert(\boldsymbol{\Pi}^*_n)^{-1/2}[\boldsymbol{B}^*_n - \tilde{\boldsymbol{B}}_n(\theta_{0,n})]\rVert_2 \leq \\ \lVert(\boldsymbol{\Pi}^*_n)^{-1/2}(\hat{S}_{n}-S_n)\sqrt{n}\lambda_n A_n(w_0-\theta_{0,n})\rVert_2 + \lVert(\boldsymbol{\Pi}^*_n)^{-1/2}P_{n}V_n^{1/2} V_n^{-1/2}\sqrt{n}[\boldsymbol{q}_0-\boldsymbol{J}^*\theta_{0,n}
]\rVert_2 = \\ O_{\mathbb{P}}\left(\left[(\sqrt{\nu}_n \lor s_n)\sqrt{\frac{\lambda_n}{\underline{a}_n}} \overline{a}_n\lVert w_0 - \theta_{0,n}\rVert\right]\lor \left[L\sqrt{ \log(L) n \ell_{n,\infty}}\right]\right) = o_{\mathbb{P}}(1)\, ,
    \end{aligned}
\end{equation*}
from which we conclude that  $   \sup_{A \in \mathcal{R}_p}| \mathcal{N}_p(A|\theta_{0,n} + \boldsymbol{B}_n^*/\sqrt{n}, \boldsymbol{\Pi}_n^*/n) - \mathcal{N}_p(A|\theta_{0,n}+\tilde{\boldsymbol{B}}_n(\theta_{0,n})/\sqrt{n}, \tilde{\boldsymbol{\Pi}}_n/n)|  = o_{\mathbb{P}}(1)$. The desired conclusion then follows from the triangular inequality
\end{proof}

\subsubsection{Proof of Proposition \ref{proposition_j_test_main}}
\label{proof_prop_j_test_main}

\begin{proof}
  
 Let $\hat{\mathbb{M}_n} = \mathbb{I}_{L\times L} - \hat{\boldsymbol{J}}(\hat{\boldsymbol{J}}'\hat{W}_{L,n}\hat{\boldsymbol{J}}' +\lambda_n  A)^{-1}\hat{\boldsymbol{J}}$ denote the sample quasi-residual maker and $\mathbb{M}_n:= \mathbb{I}_{L \times L}-{\boldsymbol{J}}^{*} ({\boldsymbol{J}}^{*'}\Omega_{n,L}{\boldsymbol{J}}^* +\lambda  A)^{-1}{\boldsymbol{J}}^{*'}\Omega_{n,L}$ its population counterpart. In addition, let $\hat{S}_{n}$ and $S_n$ be as in the proof of Proposition \ref{prop_gmlm_optimal}. We observe that the test statistic can be written as:

    \begin{equation*}
    \hat{J}_{n} = n \left(\hat{\mathbb{M}}_n\boldsymbol{q}_n - \lambda_n \hat{\boldsymbol{J}}\hat{S}_n Aw_0\right)'\widehat{\mathbb{V}[\boldsymbol{b}_n]}^{-1}\left(\hat{\mathbb{M}}_n\boldsymbol{q}_n - \lambda_n \hat{\boldsymbol{J}}\hat{S}_n Aw_0 \right)  \, ,
\end{equation*}
Next, we observe that we may write:

\begin{equation*}
    \begin{aligned}
  \left(\hat{\mathbb{M}}_n\boldsymbol{q}_n - \lambda_n \hat{\boldsymbol{J}}\hat{S}_n Aw_0\right)'\widehat{\mathbb{V}[\boldsymbol{b}_n]}^{-1}\left(\hat{\mathbb{M}}_n\boldsymbol{q}_n - \lambda_n \hat{\boldsymbol{J}}\hat{S}_n Aw_0\right)  = \\\left(\hat{\mathbb{M}}_n\boldsymbol{q}_n - \lambda_n \hat{\boldsymbol{J}}\hat{S}_n Aw_0\right)'\mathbb{V}[\boldsymbol{b}_n]^{-1/2} \underbrace{\mathbb{V}[\boldsymbol{b}_n]^{1/2}\left[\widehat{\mathbb{V}[\boldsymbol{b}_n]}^{-1}-  {\mathbb{V}[\boldsymbol{b}_n]}^{-1} \right]\mathbb{V}[\boldsymbol{b}_n]^{1/2}}_{=\Delta_n} \mathbb{V}[\boldsymbol{b}_n]^{-1/2}\left(\hat{\mathbb{M}}_n\boldsymbol{q}_n - \lambda_n \hat{\boldsymbol{J}}\hat{S}_n Aw_0\right) + \\ \left\lVert \mathbb{V}[\boldsymbol{b}_n]^{-1/2}\left(\hat{\mathbb{M}}_n\boldsymbol{q}_n - \lambda_n \hat{\boldsymbol{J}}\hat{S}_n Aw_0 \right)\right\rVert_2^2
    \end{aligned}
\end{equation*}
where $\lVert \Delta \rVert_2 = O_{\mathbb{P}}(s_n)$ by Assumption \ref{ass_matrix}. Next, we observe that one can write:

\begin{equation*}
    \begin{aligned}
       \mathbb{V}[\boldsymbol{b}_n]^{-1/2}\left(\hat{\mathbb{M}}_n\boldsymbol{q}_n- \lambda_n \hat{\boldsymbol{J}}\hat{S}_n Aw_0 \right) = \mathbb{V}[\boldsymbol{b}_n]^{-1/2}\left(\hat{\mathbb{M}}_n-\mathbb{M}_n\right)(\boldsymbol{q}_n-\boldsymbol{q}_0) +  \\ \mathbb{V}[\boldsymbol{b}_n]^{-1/2}\left(\left(\hat{\mathbb{M}}_n-\mathbb{M}_n\right)\boldsymbol{q}_0 + \lambda_n [\boldsymbol{J}^*S_n - \hat{\boldsymbol{J}}\hat{S}_n] Aw_0 \right)+\\ \mathbb{V}[\boldsymbol{b}_n]^{-1/2}\mathbb{M}_n[\boldsymbol{q}_n -\boldsymbol{q}_0]  + \mathbb{V}[\boldsymbol{b}_n]^{-1/2}(\mathbb{M}_n[\boldsymbol{q}_0] -\lambda_n \boldsymbol{J}^* S_n Aw_0)     
       \, .
    \end{aligned}
\end{equation*}

The above allow us to write that:

\begin{equation*}
    \begin{aligned}
      \sqrt{n} \mathbb{V}[\boldsymbol{b}_n]^{-1/2}\left(\hat{\mathbb{M}}_n\boldsymbol{q}_n \right) = \mathbb{V}[\boldsymbol{b}_n]^{-1/2}\left(\hat{\mathbb{M}}_n-\mathbb{M}_n\right)  \mathbb{V}[\boldsymbol{b}_n]^{+1/2}\mathbb{V}[\boldsymbol{b}_n]^{-1/2}\left[\sqrt{n}(\boldsymbol{q}_n-\boldsymbol{q}_0) - \boldsymbol{b}_n\right] +\\
  \sqrt{n} \mathbb{V}[\boldsymbol{b}_n]^{-1/2}\left(\left(\hat{\mathbb{M}}_n-\mathbb{M}_n\right)\boldsymbol{q}_0 + \lambda_n [\boldsymbol{J}^*S_n - \hat{\boldsymbol{J}}\hat{S}_n] Aw_0 \right) +\\ \mathbb{V}[\boldsymbol{b}_n]^{-1/2}\mathbb{M}_n \mathbb{V}[\boldsymbol{b}_n]^{+1/2}\mathbb{V}[\boldsymbol{b}_n]^{-1/2} [\sqrt{n}(\boldsymbol{q}_n -\boldsymbol{q}_0) - \boldsymbol{b}_n]  +\sqrt{n}\mathbb{V}[\boldsymbol{b}_n]^{-1/2}[\mathbb{M}_n(\boldsymbol{q}_0)-\lambda_n \boldsymbol{J}^*S_n A w_0] + \\
      \mathbb{V}[\boldsymbol{b}_n]^{-1/2}
    \boldsymbol{M}_n \mathbb{V}[\boldsymbol{b}_n]^{+1/2} \mathbb{V}[\boldsymbol{b}_n]^{-1/2}\boldsymbol{b}_n
    \end{aligned}
\end{equation*}
 
By Lemma \ref{lem:projection-bounds}  $\lVert \mathbb{V}[\boldsymbol{b}_n]^{-1/2}
    \boldsymbol{M}_n \mathbb{V}[\boldsymbol{b}_n]^{+1/2} \rVert_2 \leq 1$,\footnote{This can also be immediately established by using the singular value decomposition of $(\Omega_{n,L}A^{1/2}\boldsymbol{J}^*A^{1/2})$ on $\mathbb{R}_n = \mathbb{I} - (\Omega_{n,L}\boldsymbol{J}^*A^{1/2})(A^{1/2}\boldsymbol{J}^{*'}\Omega_{n,L} \boldsymbol{J}^* A^{1/2} + \lambda \mathbb{I})^{-1} (\Omega_{n,L}\boldsymbol{J}^*A^{1/2})'$, which shows the eigenvalues of $\mathbb{R}_n$ have the form $\frac{\lambda}{\partial_j+\lambda}$, where $\partial_j$ is an eigenvalue of $A^{1/2}\boldsymbol{J}^{*'}\Omega_{n,L} \boldsymbol{J}^* A^{1/2} $.}  and, consequently, by the spectral theorem,  $ \lVert \mathbb{V}[\boldsymbol{b}_n]^{-1/2}
    \boldsymbol{M}_n \mathbb{V}[\boldsymbol{b}_n]^{+1/2} \mathbb{V}[\boldsymbol{b}_n]^{-1/2}\boldsymbol{b}_n\rVert_2^2 = O(\operatorname{trace}(\mathbb{R}^{*2}_n)) = O(\tau^2_n)$. We shall bound the remaining terms in the expression. First, Lemma \ref{lem:projection-bounds} entails that $\lVert\mathbb{V}[\boldsymbol{b}_n]^{-1/2}\left(\hat{\mathbb{M}}_n-\mathbb{M}_n\right)  \mathbb{V}[\boldsymbol{b}_n]^{+1/2} \rVert = O_{\mathbb{P}}(s_n \lor \sqrt{\nu_n})$. Moreover, by Lemma \ref{lem:weighted-error}:

    $$\lVert \mathbb{V}[\boldsymbol{b}_n]^{-1/2}\left[\sqrt{n}(\boldsymbol{q}_n-\boldsymbol{q}_0) - \boldsymbol{b}_n\right]\rVert_{2} = O_{\mathbb{P}}(L\sqrt{\log(L)}r_n)\, ,$$
and $\lVert \mathbb{V}[\boldsymbol{b}_n]^{-1/2} \boldsymbol{b}_n\rVert = O_{\mathbb{P}}(\sqrt{L}) $. Next, we note that:

     $$\mathbb{V}[\boldsymbol{b}_n]^{-1/2}[\mathbb{M}_n(\boldsymbol{q}_0)-\lambda_n \boldsymbol{J}^*S_n A w_0] = \mathbb{V}[\boldsymbol{b}_n]^{-1/2}(\boldsymbol{q}_0 -\boldsymbol{J}^*\theta^L_{\lambda_n,n})\, ,$$
where $\theta^L_{\lambda_n,n}$ is the population ridge estimand $\theta^L_{\lambda_n,n} = (\boldsymbol{J}^{*'}\boldsymbol{\Omega}_{n,L}\boldsymbol{J}^*)^{-1}(\boldsymbol{J}^{*'}\Omega_{n,L}\boldsymbol{q}_0 + \lambda R w_0)$. By the dual of the optimization program that has $\theta^L_{\lambda_n,n}$ as a solution, we obtain that

\begin{equation}
\label{trick_bound}
    \begin{aligned}
            \lVert \mathbb{V}[\boldsymbol{b}_n]^{-1/2}  \mathbb{M}_n \boldsymbol{q}_0\rVert_2^2 \leq \left(\boldsymbol{q}_0 -\boldsymbol{J}^*\theta_{0,n}\right)'\mathbb{V}[\boldsymbol{b}_n]^{-1} \left(\boldsymbol{q}_0 -\boldsymbol{J}^*\theta_{0,n}\right) + \lambda[ (\theta_{0,n} -w_0)'A(\theta_{0,n} -w_0)]  \leq \\
            \lVert\mathbb{V}[\boldsymbol{b}_n]^{-1/2} \left(\boldsymbol{q}_0 -\boldsymbol{J}^*\theta_{0,n}\right)  \rVert_2^2 + \overline{a}_n \lambda_n \lVert w_0 -\theta_{0,n}\rVert^2\, ,
    \end{aligned}
\end{equation}
and Lemma \ref{lem:weighted-error} thus entails that:

$$  \lVert \mathbb{V}[\boldsymbol{b}_n]^{-1/2}  \mathbb{M}_n \boldsymbol{q}_0\rVert_2 = O(L\sqrt{\log(L) \ell_{n,\infty}} \lor \sqrt{\lambda \overline{a}_n}\lVert w_0 -\theta_{0,n}\rVert)\, .$$

Finally, Lemma \ref{lem:projection-vector-perturbation} implies that: 
 
 \begin{equation}
   \begin{aligned}
      \lVert  \mathbb{V}[\boldsymbol{b}_n]^{-1/2}\left(\left(\hat{\mathbb{M}}_n-\mathbb{M}_n\right)\boldsymbol{q}_0 + \lambda_n [\boldsymbol{J}^*S_n - \hat{\boldsymbol{J}}\hat{S}_n] Aw_0 \right)\rVert_2=\\ O_{\mathbb{P}}(\lVert \mathbb{V}[\boldsymbol{b}_n]^{-1/2} (\boldsymbol{J}^{*}-\hat{\boldsymbol{J}})\theta^L_{\lambda_n,n}\rVert \lor \left[(s_n \lor \sqrt{\nu}_n) \lVert \mathbb{V}[\boldsymbol{b}_n]^{-1/2} (\boldsymbol{q}_0 - \boldsymbol{J}^*\theta_{\lambda_n,n}^L)\rVert_2\right]) \, . 
   \end{aligned}  
 \end{equation}

But 
\begin{equation}
    \begin{aligned}
       \lVert \mathbb{V}[\boldsymbol{b}_n]^{-1/2} (\boldsymbol{J}^{*}-\hat{\boldsymbol{J}})\theta^L_{\lambda_n,n}\rVert  \leq \lVert \mathbb{V}[\boldsymbol{b}_n]^{-1/2} (\boldsymbol{J}^{*}-\hat{\boldsymbol{J}})\theta_{0,n}\rVert + \\ \lVert \mathbb{V}[\boldsymbol{b}_n]^{-1/2} (\boldsymbol{J}^{*}-\hat{\boldsymbol{J}})(\boldsymbol{J}^{*'}\Omega_{n,L}\boldsymbol{J}^{*})^{-1/2}\rVert\lVert (\boldsymbol{J}^{*'}\Omega_{n,L}\boldsymbol{J}^{*})^{1/2}(\theta_{0,n}-\theta^L_{\lambda_n,n})\rVert \leq\\ O_{\mathbb{P}}(L\sqrt{\log(L)\zeta_{n,\infty}}) + O_{\mathbb{P}}(\sqrt{\nu_n})[\lVert \mathbb{V}[\boldsymbol{b}_n]^{-1/2} (\boldsymbol{q}_0 - \boldsymbol{J}^*\theta_{\lambda_n,n}^L)\rVert_2 + \lVert \mathbb{V}[\boldsymbol{b}_n]^{-1/2} (\boldsymbol{q}_0 - \boldsymbol{J}^*\theta_{0,n})\rVert_2] = \\
O_{\mathbb{P}}\left(L\sqrt{\log(L)\zeta_{n,\infty}}\lor \left(\sqrt{\nu_n}\left[ L\sqrt{\log(L) \ell_{n,\infty}} \lor \sqrt{\lambda \overline{a}_n}\lVert w_0 -\theta_{0,n}\rVert \right]\right)\right) 
    \end{aligned}
\end{equation}

Consequently, we obtain that:

\begin{equation}
    \begin{aligned}
      \hat{J}_n = \underbrace{\lVert \mathbb{V}[\boldsymbol{b}_n]^{-1/2}
    \boldsymbol{M}_n \mathbb{V}[\boldsymbol{b}_n]^{+1/2} \mathbb{V}[\boldsymbol{b}_n]^{-1/2}\boldsymbol{b}_n\rVert_2^2}_{=\psi_n} + O_{\mathbb{P}}\left( (R^O_n(\lambda_n)[R^O_n(\lambda_n) \lor \tau_n]) \lor( \varphi_n(\varphi_n \lor \tau_n))  \right)  \, ,
    \end{aligned}
\end{equation}
where $\varphi_n = L\sqrt{n\log(L) \ell_{n,\infty}} \lor \sqrt{n\lambda \overline{a}_n}\lVert w_0 - \theta_{0,n}\rVert$.

 Moreover, application of Theorem 2.7 of \citet{Gotze2019} reveals that, for some universal constant $C$ and every $\epsilon > 0$

\begin{equation}
    \label{anticoncentration_j_main}
    \sup_{x\in \mathbb{R}}\mathbb{P}[x\leq \chi_n \leq x+\epsilon] \leq \frac{C\epsilon}{{\tau_n}}\, . 
\end{equation}

Since, under (a)-(c) and the sequence of null-hypothesis, $\liminf_{n \to \infty} \tau_n > 0$, and $R^O_n(\lambda_n) \lor \varphi_n \to 0$, it follows that, by taking $\delta_n = \sqrt{\left[(R^O_n(\lambda_n)[R^O_n(\lambda_n) \lor \tau_n]) \lor( \varphi_n(\varphi_n \lor \tau_n)) \right]\tau_n}$ in Lemma \ref{lemma_decomp}, one obtains
$$\limsup_{n \to \infty}\sup_{c \in \mathbb{R}}|\mathbb{P}[\hat{\boldsymbol{J}}_{\boldsymbol{a}_n} \leq c] -G_n(c)|=0\,,$$
and that $G_n$ corresponds to a chi-squared distribution with $\tau_n^2$ degrees of freedom when $\lambda_n \approx 0$ follows from the fact that, in this case, $\mathbb{R}_n^*$ is a proper residual maker matrix.
\end{proof}

\subsubsection{Proof of Corollary \ref{cor_ignore_bias}}
\label{proof_cor_ignore_bias}
\begin{proof}
    By Lemma \ref{lem:tvGaussianshift} in the Supplemental Appendix, $\sup_{A \in \mathcal{R}_p}|\mathcal{N}_p(A|\theta_{0,n}/\sqrt{n}, \boldsymbol{\Pi}_n^*/n) - \mathcal{N}_p(A|\theta_{0,n}+\boldsymbol{B}_n^*/\sqrt{n}, \boldsymbol{\Pi}_n^*/n)|\leq 2 \Phi\left(\frac{\boldsymbol{B}_n^{*'}\left(\boldsymbol{\Pi}^{*}_n\right)^{-1}\boldsymbol{B}_n^{*}}{2}\right)-1 $. Next, define:
    
   $$  \theta^L_{0,n} = (\boldsymbol{J}^{*'}\boldsymbol{J}^*+\lambda_n A)^{-1}\boldsymbol{J}^{*'}\boldsymbol{q}_0\, .$$
   
    We observe that $\boldsymbol{B}_n^{*} = \sqrt{n} (\theta^L_{0,n} - \theta_{0,n})$. But then, by Lemma \ref{lem:bound_diff_objectives} in the Supplemental Appendix, we have that:

 $$\lVert \boldsymbol{B}_n^{*'}\left(\boldsymbol{\Pi}^{*}_n\right)^{-1}\boldsymbol{B}_n^{*}\rVert   \leq \frac{ n}{\lambda_{\min}(\boldsymbol{\Pi}^*_n)(\check{\underline{\rho}}_n +\lambda_n)}\sup_{\theta\in\mathbb{R}^p: \lVert \theta \rVert^2 \leq \frac{\int_{\underline{u}_n}^{\overline{u}_n} Q(u)^2 du}{{\lambda_n}} }
\sum_{r>L}
\left[
\int_{\underline{u}_n}^{\overline{u}_n}
\{Q(u)-J(u)'\theta\}P_r(u)\,du
\right]^2 \to 0\, ,$$
and the desired conclusion then follows from the triangle inequality.
\end{proof}

\subsubsection{Proof of Proposition \ref{prop_inference_linear}}
\label{proof_prop_inference_linear}

\begin{proof}
Let
\[
a_n:=r_n\land\sqrt n,
\qquad
\delta_n:=\hat\gamma_n-\gamma_n,
\]
and define
\[
V_n:=
\frac{a_n^2}{n}
\gamma_n'\boldsymbol{\Pi}_n^*\gamma_n
+
\frac{a_n^2}{r_n^2}\sigma_n^2.
\]
For conciseness, also put
\[
\mu_n^*:=\theta_{0,n}
+\frac{\boldsymbol B_n^*}{\sqrt n},
\qquad
e_n:=\sqrt n
(\hat\theta_{\lambda_n,n}-\theta_{\lambda_n,n}^*),
\]
and
\[
\xi_n:=\sqrt n
(\theta_{\lambda_n,n}^*-\mu_n^*).
\]
By construction,
$\xi_n\sim N(0,\boldsymbol{\Pi}_n^*)$.

We have
\begin{align*}
&\hat\gamma_n'\hat\theta_{\lambda_n,n}
-\gamma_n'\theta_{0,n}
-\gamma_n'\frac{\boldsymbol B_n^*}{\sqrt n}\\
&\quad=
\gamma_n'(\hat\theta_{\lambda_n,n}-\mu_n^*)
+(\mu_n^*)'\delta_n
+\delta_n'(\hat\theta_{\lambda_n,n}-\mu_n^*)\\
&\quad=
\frac{\gamma_n'\xi_n}{\sqrt n}
+(\mu_n^*)'\delta_n
+\frac{\gamma_n'e_n}{\sqrt n}
+\frac{\delta_n'\xi_n}{\sqrt n}
+\frac{\delta_n'e_n}{\sqrt n}.
\end{align*}
Consequently, dividing by $\sqrt{V_n}/a_n$,
the normalized statistic may be written as
\[
T_n=X_{1,n}+\omega_{2,n}Z_{2,n}
+R_{1,n}+R_{2,n}+R_{3,n},
\]
where
\[
X_{1,n}:=
\frac{a_n\gamma_n'\xi_n}{\sqrt{nV_n}},
\qquad
Z_{2,n}:=
\frac{r_n(\mu_n^*)'\delta_n}{\sigma_n},
\]
and
\[
\omega_{1,n}:=
\sqrt{
\frac{
\frac{a_n^2}{n}
\gamma_n'\boldsymbol{\Pi}_n^*\gamma_n
}{
V_n
}
},
\qquad
\omega_{2,n}:=
\sqrt{
\frac{
\frac{a_n^2}{r_n^2}\sigma_n^2
}{
V_n
}
},
\]
so that
\[
\omega_{1,n}^2+\omega_{2,n}^2=1.
\]
The remainder terms are given by
\[
R_{1,n}:=
\frac{a_n\gamma_n'e_n}{\sqrt{nV_n}},
\qquad
R_{2,n}:=
\frac{a_n\delta_n'\xi_n}{\sqrt{nV_n}},
\qquad
R_{3,n}:=
\frac{a_n\delta_n'e_n}{\sqrt{nV_n}}.
\]

We first show that all three remainder terms are
$o_{\mathbb P}(1)$. By Cauchy--Schwarz,
\begin{align*}
|R_{1,n}|
&=
\frac{a_n}{\sqrt{nV_n}}
\left|
\gamma_n'(\boldsymbol{\Pi}_n^*)^{1/2}
(\boldsymbol{\Pi}_n^*)^{-1/2}e_n
\right|\\
&\leq
\frac{
a_n\sqrt{
\gamma_n'\boldsymbol{\Pi}_n^*\gamma_n
}
}{
\sqrt{nV_n}
}
\left\|
(\boldsymbol{\Pi}_n^*)^{-1/2}e_n
\right\|\\
&=
\omega_{1,n}
\left\|
(\boldsymbol{\Pi}_n^*)^{-1/2}e_n
\right\|\\
&\leq
\left\|
(\boldsymbol{\Pi}_n^*)^{-1/2}e_n
\right\|
=o_{\mathbb P}(1),
\end{align*}
where the last equality follows from (a).

Next, conditional on $\hat\gamma_n$, assumption (c)
and the Gaussian distribution of $\xi_n$ imply that
$R_{2,n}$ is conditionally Gaussian with mean zero
and conditional variance
\begin{align*}
\mathbb{V}(R_{2,n}\mid\hat\gamma_n)
&=
\frac{
a_n^2\delta_n'\boldsymbol{\Pi}_n^*\delta_n
}{
nV_n
}\\
&=
\frac{
\delta_n'\boldsymbol{\Pi}_n^*\delta_n
}{
\gamma_n'\boldsymbol{\Pi}_n^*\gamma_n
+\frac{n}{r_n^2}\sigma_n^2
}
=o_{\mathbb P}(1),
\end{align*}
where the last equality follows from (d).
By the conditional Markov inequality, for any
$\varepsilon>0$,
\[
\mathbb P
\left[
|R_{2,n}|>\varepsilon
\mid\hat\gamma_n
\right]
\leq
\frac{
\mathbb{V}(R_{2,n}\mid\hat\gamma_n)
}{
\varepsilon^2
}
\overset{\mathbb P}{\longrightarrow}0.
\]

Since the conditional probabilities are bounded by one,
the bounded convergence theorem \citep[Exercise 2.3.5]{Durrett_2019} implies that:
\begin{align*}
\mathbb P[|R_{2,n}|>\varepsilon]
&=
\mathbb E\left[
\mathbb P[
|R_{2,n}|>\varepsilon\mid\hat\gamma_n]
\right]\\
&\longrightarrow0,
\end{align*}
which establishes that $R_{2,n}=o_{\mathbb P}(1)$.

Finally, applying Cauchy--Schwarz as in the bound
for $R_{1,n}$, we obtain
\begin{align*}
|R_{3,n}|
&=
\frac{a_n}{\sqrt{nV_n}}
\left|
\delta_n'(\boldsymbol{\Pi}_n^*)^{1/2}
(\boldsymbol{\Pi}_n^*)^{-1/2}e_n
\right|\\
&\leq
\sqrt{
\frac{
a_n^2\delta_n'\boldsymbol{\Pi}_n^*\delta_n
}{
nV_n
}
}
\left\|
(\boldsymbol{\Pi}_n^*)^{-1/2}e_n
\right\|\\
&=
\sqrt{
\frac{
\delta_n'\boldsymbol{\Pi}_n^*\delta_n
}{
\gamma_n'\boldsymbol{\Pi}_n^*\gamma_n
+\frac{n}{r_n^2}\sigma_n^2
}
}
\left\|
(\boldsymbol{\Pi}_n^*)^{-1/2}e_n
\right\|\\
&=o_{\mathbb P}(1),
\end{align*}
where the last equality follows from (a) and (d).

It remains to establish the asymptotic distribution
of the leading terms. By the Gaussian distribution
of $\xi_n$,
\[
X_{1,n}\sim N(0,\omega_{1,n}^2)
\]
for every $n$, with the convention that
$N(0,0)$ denotes a point mass at zero.
By (b),
\[
Z_{2,n}\overset{d}{\longrightarrow}N(0,1).
\]
Furthermore, (c) implies that $X_{1,n}$ and $Z_{2,n}$
are independent for every $n$.

Although the weights $\omega_{1,n}$ and
$\omega_{2,n}$ need not converge, they satisfy
\[
\omega_{1,n}^2+\omega_{2,n}^2=1.
\]
Hence the sequence
$\omega_n:=(\omega_{1,n},\omega_{2,n})'$
lies in a compact set. Consider any subsequence.
It has a further subsequence, denoted $\{n_j\}$,
such that
\[
\omega_{n_j}\to\omega
\]
for some $\omega=(\omega_1,\omega_2)'$ satisfying
$\|\omega\|=1$.

Along this subsequence, we have
\[
X_{1,n_j}\overset{d}{\longrightarrow}
N(0,\omega_1^2),
\qquad
\omega_{2,n_j}Z_{2,n_j}
\overset{d}{\longrightarrow}
N(0,\omega_2^2).
\]
Since $X_{1,n_j}$ and $Z_{2,n_j}$ are independent
for each $n_j$, the preceding convergences also
hold jointly, with independent limiting random variables.
Consequently, by the continuous mapping theorem:
\[
X_{1,n_j}+\omega_{2,n_j}Z_{2,n_j}
\overset{d}{\longrightarrow}
N(0,\omega_1^2+\omega_2^2)
=N(0,1).
\]
Since every subsequence has a further subsequence
with this same limiting distribution, it follows that
\[
X_{1,n}+\omega_{2,n}Z_{2,n}
\overset{d}{\longrightarrow}N(0,1).
\]
Combining this result with
$R_{1,n},R_{2,n},R_{3,n}=o_{\mathbb P}(1)$
and applying Slutsky's theorem yields
\[
T_n\overset{d}{\longrightarrow}N(0,1),
\]
which proves the result.
\end{proof}

\subsection{Strong approximation for alternative quantile estimators}
\label{app_strong_yurinski}

Consider a quantile estimator $\hat{Q}(u) =h(u;\hat{\gamma})$ where $\hat{\gamma}$ is an estimator taking values in a subset $\Gamma$ of a Banach Space $(\mathbb{B},\lVert \cdot\rVert_{\mathbb{B}})$. This formulation is general enough to accommodate parametric and semiparametric quantile estimators, e.g. value-at-risk estimates  from a semiparametric location-scale model for  the conditional distribution of an asset return at horizon $h$ given information up until period $T$ \citep{Fan2014}. 

Suppose that, for $u$ in an interval $[\underline{u},\overline{u}]\subseteq [0,1]$, we are able to derive the following linearization:
\begin{equation}
\label{rep_if}
\sqrt{n}(\hat{Q}(u;\hat \gamma) - Q(u)) = \delta(u)'\frac{1}{\sqrt{n}}\sum_{t=1}^n \xi_t + R_n(u)\, ,
\end{equation}
where the remainder satisfies $\sup_{u\in [\underline{u},\overline{u}]}|R_n(u)| du = O_{\mathbb{P}}(\phi_n)$, $\sup_{u \in [\underline{u},\overline{u}]}\lVert \delta(u) \rVert du <\infty$, and $(\xi_t)_{t=1}^n$ are zero mean random variables with finite second moment.  Representation \eqref{rep_if} assumes that the influence function of $\hat{Q}(u;\hat \gamma) $ can be interactively decomposed into a term due to sample uncertainty ($ \xi_t$), and another term that captures quantile level effects ($\delta(u)$).  Parametric quantile estimators, i.e. situations when $\mathbb{B}$ is finite dimensional, can be shown to admit representations such as \eqref{rep_if} under conditions that enable the application of the Delta method. For semiparametric estimators with a ``flexible'' nonparametric form, the influence function can be derived (and thus representation \eqref{rep_if} can be checked) using the arguments of \citet{Newey1994} and \citet{Ichimura2022}. Finally, we require the linearization error to be controlled uniformly over $u \in [\underline{u},\overline{u}]$ norm, and that $u \mapsto \lVert \delta(u)\rVert$ be uniformly bounded over  $u \in [\underline{u},\overline{u}]$.

Suppose now that we are able to define, in the same probability space as $(\xi_t)_t$, a sequence of Gaussian random vectors $(Z_n)_{n \in \mathbb{N}}$ with the property that:

\begin{equation}
\left\lVert \frac{1}{\sqrt{n}}\sum_{t=1}^n \xi_t - Z_n \right\rVert = O_{\mathbb{P}}(\varphi_n)\, .
\end{equation}
For example, if the $\xi_t$ are iid scalar random variables, the $Z_n$ can be defined using a Hungarian construction \citep[Theorem 2.6.6]{Csorgo1981}, in which case $Z_n \sim \mathcal{N}(0,\mathbb{V}[\xi_1])$ and the rate $\varphi_n$ depends on the tail behaviour of $\xi_1$. If the $\xi_t$ are iid but nonscalar, one can use Yurinskii's coupling \citep[Theorem 4.10]{Pollard_2001} to define a strong approximation where the rate $\varphi_n$ depends on third moments and the dimension of $\xi_1$. Yurinskii's coupling can also be extended to the case where the $\xi_t$ are serially dependent \citep{Cattaneo2025}.

Under the previous setting, it is immediate that Assumption \ref{ass_gauss} in the main text is satisfied, with $\overline{u}_n=\overline{u}$, $\overline{u}_n=\underline{u}$, $\boldsymbol{b}_n = \delta(u)'Z_n$ and $r_n = \phi_n\lor \varphi_n$.

\begin{remark}[Nonparametric conditional quantile estimators]
    The previous construction applies to a general class of (semi)parametric quantile estimators, whereas the leading example in the main text concerns nonparametric estimation of unconditional quantiles. In some applications of interest, though, the target of interest may be the conditional quantile of a random variable $Y$ given $X=x$. This is the case of risk management applications, when one wishes to provide risk control conditionally on an information set. While the construction \eqref{rep_if} accommodates (semi)parametric conditional quantile estimation in a large class of models, it does not accommodate nonparametric conditional quantile estimation,as in this case the influence function is not interactively separable. For this case, \citet{Belloni2019} provide strong approximation for sieve conditional quantile estimators that may be used to verify Assumption \ref{ass_gauss}.
\end{remark}
\subsection{Inference under nonstochastic radius asymptotics}
\label{app_stochastic_penalty}
We fix a sequence of deterministic radii $(M_n)_{n \in \mathbb{N}}$, and consider the generalized L-moment estimator \eqref{eq_estimator} with choice set given by $\Theta_n(M_n) = \{w \in \mathbb{R}^p: (w-w_0)'A(w-w_0) \leq M_n^2\}$. In this case, using the notation in the main text, the estimator can be written as:

\begin{equation}
\label{eq_estimator_radius}
    \hat{\theta}(M_n) \in \operatorname{arginf}_{\theta \in \Theta_n(M_n)} \theta'\hat{\boldsymbol{J}}'W_{L,n}\hat{\boldsymbol{J}}\theta - 2 \theta' \hat{\boldsymbol{J}}' W_{L,n}\boldsymbol{q}_n\, .
\end{equation}

We consider that the target estimand is given by the population analog of \eqref{eq_estimator_radius}, namely

\begin{equation}
\label{eq_estimand_appendix}
    {\theta}_{0,n}^L(M_n)\in \operatorname{arginf}_{\theta \in \Theta_n(M_n)} \theta'{\boldsymbol{J}}^{*'
}\Omega_{L,n}{\boldsymbol{J}}^{*}\theta - 2 \theta' {\boldsymbol{J}}^{*'} \Omega_{L,n}\boldsymbol{q}_0\, .
\end{equation}

Albeit distinct from the estimand \eqref{eq_estimand} considered in the main text, we note that $\theta_{0,n}$ and $\theta_{0,n}^L(M_n)$ are intimately connected. Indeed, consider a setting where both the radius in the programs \eqref{eq_estimand} and \eqref{eq_estimand_appendix} coincide. If there is no approximation bias  -- meaning that the program defining \eqref{eq_estimand} attains the value zero -- then Supplemental Appendix C of \citet{alvarez2025inferencemodelparameterslmoments} establishes that, under mild conditions, $\lim_{R \to \infty}\theta_{0,n}^R(M_n)=\theta_{0,n}$. Consequently, it suffices that the number of L-moments be sufficiently large for both estimands to coincide. If there is approximation bias (meaning that the infimum in program \eqref{eq_estimand} is not zero), then the choice of weights matters \citep{andrews2025purpose}. In this case, Lemma \ref{lem:bound_diff_objectives} establishes that, under identity weights, i.e. $\Omega_{L,n}=W_{L,n}=\mathbb{I}_{L\times L}$,  $\lim_{R \to \infty}\theta_{0,n}^R(M_n)=\theta_{0,n}$. 

We note that the estimand \eqref{eq_estimand} can be represented as:

\begin{equation}
    {\theta}_{0,n}^L(M_n) = 
({\boldsymbol{J}}^{*'}\Omega_{L,n}{\boldsymbol{J}}^* +\lambda_n(M_n)  A)^{-1}({\boldsymbol{J}}^{*'}\Omega_{L,n}\boldsymbol{q}_0 + \lambda_n(M_n) A w_0) =: \upsilon_n(\lambda_n(M_n))\, ,
\end{equation}
where $\lambda_n(M_n)$ is given by $0$, if $(\upsilon_n(0) - w_0)'A(\upsilon_n(0) - w_0) \leq M_n^2$, and as the solution to $(\upsilon_n(\lambda_n(M_n)) - w_0)'A(\upsilon_n(\lambda_n(M_n)) - w_0)  = M_n^2$, if $(\upsilon_n(0) - w_0)'A(\upsilon_n(0) - w_0) >  M_n^2$.

The asymptotic theory in the main text provides asymptotically valid confidence regions for $(\nu_n(\bar{\lambda}_n))_{n \in\mathbb{N}}$, where $(\bar{\lambda}_n)_{n \in \mathbb{N}}$ is a sequence of \textbf{known} multipliers. Let $\mathcal{I}_{n}({\lambda}|1-a)$ denote the confidence region construction in the main text for parameter $\upsilon_n(\lambda)$ at the $1- a$ confidence level. If one has access to an (approximate) confidence region $\mathcal{L}_n(1-b)$ for $\lambda_n(M_n)$ at the $1-b$ confidence level, then, for any $\alpha, \beta\geq 0$, we have that:

\begin{equation}   
\label{eq_ci_stochastic_lambda}
\cup_{\lambda \in \mathcal{L}_n(1-\beta) }\mathcal{I}_n(\lambda|1-\alpha + \beta)\,,
\end{equation}
is an (approximate) confidence region for $\theta_{0,n}^L(M_n)$ at the $(1-\alpha)$-confidence level.

It remains to specify the confidence region $\mathcal{L}_n(1-b)$ for $\lambda_n(M_n)$. For that, we rely on test inversion. Suppose we seek to test the null that $\lambda_n(M_n) =\bar{\lambda}_n$, where $\bar{\lambda}_n \geq 0$. Define the test statistic:
\begin{equation}
T_n(\bar{\lambda}_n) =
    \begin{cases}
\sqrt{n}\left(\lVert \hat{\theta}_{0,n} - w_0\rVert_A - M_n\right) & \text{if } \bar{\lambda}_n = 0\\
\sqrt{n}\left|\lVert \hat{\theta}_{\bar{\lambda}_n,n} - w_0\rVert_A - M_n\right| & \text{if } \bar{\lambda}_n > 0
\end{cases}\, ,
\end{equation}
 where $\lVert \cdot \rVert_A$ is the (semi)norm induced by $A$. We propose to construct a test that rejects the null when $T_n(\bar{\lambda}_n) > c_n(\bar{\lambda}_n;1-b)$, where $c_n(\bar{\lambda}_n;1-b)$ is a suitably chosen critical value. Observe that, when one tests $\lambda_n(M_n)=\bar{\lambda}_n=0$, we reject the null if the empirical radius $\lVert \hat{\theta}_{0,n} - w_0\rVert_A $ exceeds $c_n(0;1-b)/\sqrt{n}$. On the other hand, if we test   $\lambda_n(M_n) = \bar{\lambda}_n>0$, we reject the null if the empirical radius $\lVert \hat{\theta}_{\bar{\lambda}_n,n} - w_0\rVert_A $ is either $c_n(\bar{\lambda}_n;1-b)/\sqrt{n}$ \emph{above or below} $M_n$. Since we have that $\lambda_n(M_n)=0$ iff $\lVert \upsilon_n(0) -w_0\rVert_A \leq M_n$ and, for $\lambda_n(M_n)>0$,  $\lambda_n(M_n)$ is defined by $\lVert \upsilon_n({\lambda_n(M_n)}) -w_0\rVert_A =M_n$, our test is precisely constructed to detect ``violations'' in the conditions that imply $\lambda_n(M_n)=\bar{\lambda}_n$, from which we expect our construction to exhibit nontrivial power.

Having defined the format of the decision rule, all that is left is to find the critical value that ensures proper size control. We begin by noting that, under the null $\lambda_n(M_n)=\bar{\lambda}_n$, one has that:

$$T_n(\bar{\lambda}_n) \leq \sqrt{n}\lVert\hat{\theta}_{\bar{\lambda}_n,n} - \nu_n(\bar{\lambda}_n)\rVert_A \, . $$

By the distributional theory laid out in the main text, the distribution of $\sqrt{n}\lVert\hat{\theta}_{\bar{\lambda}_n,n} - \nu_n(\bar{\lambda}_n)\rVert_A $ can be approximated by the $\lVert \cdot \rVert_A$  norm of a Gaussian random vector. Indeed, under the conditions of the main text, there exists a sequence of Gaussian random vectors $G_n(\bar{\lambda}_n) := ({\boldsymbol{J}}^{*'}\Omega_{L,n}{\boldsymbol{J}}^* +\lambda_n(M_n)  A)^{-1}{\boldsymbol{J}}^{*'}\Omega_{L,n}\boldsymbol{b}_n $ such that:\footnote{Notice that no approximation bias term appears in the mean of the Gaussian approximation $G_n(\bar{\lambda}_n)$. This is because, in constructing the test, we are targeting fluctuations of $\hat{\theta}_{\bar{\lambda}_n,n}$ around the population analog of the generalized L-moment estimator $\nu_n(\bar{\lambda}_n)$.
}
\begin{equation} 
\label{eq_strong_app}
|\sqrt{n}\lVert\hat{\theta}_{\bar{\lambda}_n,n} - \nu_n(\bar{\lambda}_n)\rVert_A  -\lVert G_n(\bar{\lambda}_n)\rVert_A| = O_{\mathbb{P}}(\mu_n)\, ,
\end{equation}

Moreover, by Theorem 2.7 of \citet{Gotze2019}, we know that, for some universal constant $C > 0$:

$$\sup_{x \in \mathbb{R}} \mathbb{P}[x < \lVert G_n(\bar{\lambda}_n)\rVert_A < x + \epsilon] \leq \frac{C\epsilon}{g_n}\, ,$$
where $g_n$ is the Frobenius norm of $\mathbb{V}[A^{1/2}  G_n(\bar{\lambda}_n)]$. Consequently, if \eqref{eq_strong_app} holds and $\mu_n/g_n \to 0$, Lemma \ref{lemma_decomp} in the Appendix implies that:

$$\sup_{x \in \mathbb{R}}|\mathbb{P}[\sqrt{n}\lVert\hat{\theta}_{\bar{\lambda}_n,n} - \nu_n(\bar{\lambda}_n)\rVert_A \leq x] - \mathbb{P}[\lVert G_n(\bar{\lambda}_n)\rVert_A \leq x]| = o(1)\, . $$

Therefore a test that rejects the null if $T_n(\bar{\lambda}_n)$ exceeds the $1-b$ quantile of $\lVert G_n(\bar{\lambda}_n)\rVert_A$ asymptotically controls size. As a consequence, one may take $c_n(\bar{\lambda}_n;1-b)$ as a consistent estimate of the the $1-b$ quantile of $\lVert G_n(\bar{\lambda}_n)\rVert_A$ of $\lVert G_n(\bar{\lambda}_n)\rVert_A$.

Having constructed a test for the desired null, the confidence region can be simply taken as:

$$\mathcal{L}_n(1-b) = \{\bar{\lambda}\geq 0: T_n(\bar{\lambda})\leq c_n(\bar{\lambda};1-b)\}\, . $$

\begin{remark}[Choosing $\beta$]
    There is some degree of freedom in choosing the level $\beta$ of the auxiliary confidence region. A natural approach is to choose it so as to minimize the volume of the resulting confidence region \eqref{eq_ci_stochastic_lambda}. However, such data-driven choice will tend to break down coverage of the resulting construction, as $\beta$ would now be a random variable. A natural alternative is to rely on an auxiliary independent dataset (e.g. pre-treatment data in DSC applications) to tune $\beta$ -- by mimicking the inference procedure in such data --, and then use the resulting data-driven $\beta$ in the estimation sample of interest.  
\end{remark}

\begin{remark}[Comparison with a ``naive'' confidence region]
Let $\hat{\lambda}_n(M_n)$ denote the multiplier associated with the ball constraint in the sample estimation problem \eqref{eq_estimator_radius}. Observe that, by construction,     $\hat{\lambda}_n(M_n) \in \mathcal{L}_n(1-b)$. Consequently our proposed confidence region construction \eqref{eq_ci_stochastic_lambda} always contains the ``naive'' region $\mathcal{I}(\hat{\lambda}_n(M_n))$ that ignores stochasticity in $\hat{\lambda}_n(M_n)$.
\end{remark}

\begin{remark}[Connection with numerical bootstrap] Our construction \eqref{eq_ci_stochastic_lambda} closely resembles a numerical bootstrap approach to inference in constrained optimization problems. To see this, consider, for simplicity, the case where $A=\mathbb{I}_{p \times p}$ and $w_0=0$. Following equation 4.9 in \citet{Hong2020}, a numerical bootstrap approach to inference in our setting would consider a distributional approximation to  $\sqrt{n}(\hat{\theta}_n(M_n)-\theta^L_{0,n}(M_n))$ from bootstrap draws (in population) as follows:

\begin{equation}
    \label{numerical_bs}
    \begin{aligned}
\tilde{Z}_n  \in \operatorname{arg inf}_{ z: \lVert z - \hat{\theta} \rVert \leq \sqrt{\gamma_n}{M_n}} + \frac{1}{2}z'\boldsymbol{J}^{*'}\Omega_{n,L}\boldsymbol{J}^{*'}z -   z'\Omega_{n,L}\boldsymbol{b}_n \, ,
    \end{aligned}
\end{equation}
where $(\gamma_n)_{n \in \mathbb{N}}$ is a sequence of constants with $\gamma_n \to \infty$ but $\gamma_n/n \to 0$. In contrast, a ``naive'' bootstrap implementation to inference  on \eqref{eq_estimand} would set:

\begin{equation}
    \label{naive_bs}
    \begin{aligned}
\tilde{Z}_n^{\text{Naive}}  \in \operatorname{arg inf}_{ z: \lVert z - \hat{\theta} \rVert \leq \sqrt{\color{red}n}{M_n}} + \frac{1}{2}z'\boldsymbol{J}^{*'}\Omega_{n,L}\boldsymbol{J}^{*'}z -   z'\Omega_{n,L}\boldsymbol{b}_n \, ,
    \end{aligned}
\end{equation}

Therefore, the numerical bootstrap \eqref{numerical_bs} considers an approximation where the ball constraint will be more likely to be binding, relatively to a ``naive'' bootstrap approximation \eqref{naive_bs}. Since binding constraints imply positive multipliers, this construction shares the same basic idea as our proposed region \eqref{eq_ci_stochastic_lambda}, where we consider a larger set of feasible multipliers than a ``naive'' approximation that fixes those at the sample multiplier $\hat{\lambda}_n(M_n)$. 
\end{remark}

\subsection{Bias-aware inference in the presence of approximation bias}
\label{app_bias_aware}
\subsubsection{Proposed construction}
\label{app_bias_construct}
In this Appendix, we show that, under an identity weighting scheme, if $L$ diverges sufficiently fast, it is possible to construct confidence regions that account for both the approximation and regularization bias terms. Our method borrows insights from the recent literature on ``bias-aware'' inference in nonparametric regression \citep[e.g][]{Armstrong2018,Armstrong2020,Schennach2020,Armstrong2022,Armstrong2023}. We depart from the observation that, if a consistent (at the $\log(p)\log\log (p)$ rate) variance estimator is available, but approximation bias is nonnegligible, then, a similar reasoning to the proof of Proposition \ref{proposition_comparison} establishes that:

\begin{equation}
  \sup_{A \in \mathcal{R}_p}|\boldsymbol{F}_{\hat{\theta}_{\lambda_n,n}}(A) - \mathcal{N}_p(A|\theta_{0,n} + \lambda_n A[w_0 - \theta_{0,n}], \tilde{\boldsymbol{\Pi}}_n/n)| = \left[2 \Phi\left(\frac{\boldsymbol{B}^{a'}_n\boldsymbol{\Pi}^{*-1}_n\boldsymbol{B}^{a}_n }{2}\right)-1 \right]+  o_{\mathbb{P}}(1)\, ,
\end{equation}
where $\boldsymbol{B}^{a}_n = ({\boldsymbol{J}}^{*'}\Omega_{L,n}{\boldsymbol{J}}^* +\lambda  A)^{-1}\sqrt{n}{\boldsymbol{J}}^{*'}\Omega_{L,n} {\boldsymbol{e}_n} $ is the approximation bias component of $\boldsymbol{B}^*_n$. Consequently, if we were equipped with an approximate $(1-\alpha')$-confidence region $\mathcal{B}_{1-\alpha'}$  for $\boldsymbol{B}^{a}_n $, then, defining the quantity:

$$\tilde{\beta}(\alpha')= \sup_{\boldsymbol{b}\in \mathcal{B}_{1-\alpha'}} 2 \Phi\left(\frac{\boldsymbol{b}'\tilde{\boldsymbol{\Pi}}^{-1}_n\boldsymbol{b}}{2}\right)-1\, ,$$
a simple application of the union bound would reveal that the region
\begin{equation}
\label{eq_flci}
    \mathcal{I}^*_{1-\alpha} = \left[\hat{\theta}_{0,n} \pm \frac{1}{\sqrt{n}}\operatorname{diag}(\tilde{\boldsymbol{\Pi}}_n)^{1/2}  Z_\infty^{-1}(1-\alpha +\alpha' + \tilde{\beta}(\alpha')|\hat{\boldsymbol{C}} )\right]\, ,
\end{equation}
produces an approximately valid $(1-\alpha)$-confidence region for $\theta_{0,n} + \lambda_n A[w_0 - \theta_{0,n}]$.\footnote{The idea of combining a confidence set for a nuisance parameter (in our case, approximation bias) with a region whose coverage can be established were the nuisance known has a long tradition in the statistics literature and can be traced to at least \citet{Berger1994}.} An application of the bias correction in the preceding section then should produce a valid confidence region for $\theta_{0,n}$.

It remains to specify the auxiliary confidence region $\mathcal{B}_{1-\alpha'}$. For that, we rely on a region based on the J-test of \citet{alvarez2025inferencemodelparameterslmoments}. We shall consider the generalized L-moment estimator $\hat{\theta}_{0,n}$ computed under identity weights, in which case $W_{L,n}=\Omega_{L,n}=\mathbb{I}_n$. This must be the case for, in the presence of nonnegligible biases (``misspecification''), different weighting schemes target different estimands \citep{andrews2025purpose}, and the choice of identity weights in the L-moment estimator corresponds to our target \eqref{eq_estimand}. Specifically, suppose we seek to test that ${\boldsymbol{e}_n} = \boldsymbol{a}_n$. We consider the test statistic:

\begin{equation}
    \label{eq_j_test}
    \footnotesize
    \hat{J}_{\boldsymbol{a}_n} = n \left(\int_{\underline{u}_n}^{\overline{u}_n} (\hat{Q}_n(u) - \hat{\theta}_{0,n} '\boldsymbol{J}_{p,n}(u) )\boldsymbol{P}_L(u) du -  \boldsymbol{a}_n\right)'\left(\widehat{\mathbb{M}_n}'\widehat{\mathbb{V}[\boldsymbol{b}_n]}\widehat{\mathbb{M}_n}\right)^{-} \left(\int_{\underline{u}_n}^{\overline{u}_n} (\hat{Q}_n(u) - \hat{\theta}_{0,n}'\boldsymbol{J}_{p,n}(u))\boldsymbol{P}_L(u) du -  \boldsymbol{a}_n \right) \, ,
\end{equation}
where $\widehat{\mathbb{M}_n} = \mathbb{I}_{L\times L} - \hat{\boldsymbol{J}}(\hat{\boldsymbol{J}}'\hat{W}_{L,n}\hat{\boldsymbol{J}} +\lambda_n  A)^{-1}\hat{\boldsymbol{J}}'$ is a quasi-residual maker and $A^-$ denotes the generalized inverse of a matrix. 

If $L$ diverges sufficiently fast to infinity as $n \to \infty$, the distribution of \eqref{eq_j_test} under the null can be approximated by a chi-squared distribution with degrees of freedom given by the rank of $\mathbb{M}_{n}' \mathbb{V}[\boldsymbol{b}_n]\mathbb{M}_n$. The proof of this fact can be established by following a similar reasoning to the argument to the Proof of Proposition \ref{proposition_j_test_main} (using Lemmas \ref{lem:projection-bounds} and \ref{lem:projection-vector-perturbation} with identity weights), with the additional observation that, since, under the null, $\boldsymbol{a}_n = (\boldsymbol{q}_0 -\boldsymbol{J}^{*'}\boldsymbol{q}_0)$, the difference between $\boldsymbol{a}_n$ and the error term appearing in the statistic:

$$(\mathbb{M}_n(\boldsymbol{q}_0)-\lambda_n \boldsymbol{J}^*S_n A w_0)\, ,$$
is bounded above by the spectral norm  $$\lVert \boldsymbol{J}^*(\theta^L_{\lambda_n,n}-\theta_{0,n})\rVert\, ,$$ where $\theta^L_{\lambda_n,n}$ is the population analog of the identity-L-moment estimator. Consequently, using the same argument in Corollary \ref{cor_ignore_bias} (specifically, Lemma \ref{lem:bound_diff_objectives}), one can establish that this term vanishes if $L$ is sufficiently large.

In light of the above, one can consider the following confidence region for the approximation bias term: $$\mathcal{B}_{1-\alpha'} = \{(\hat{\boldsymbol{J}}'\hat{\boldsymbol{J}} +\lambda_n  A)^{-1}\hat{\boldsymbol{J}}' \sqrt{n}\boldsymbol{b}: \boldsymbol{b}\in \mathbb{R}^p, \hat{J}_{\boldsymbol{b}} \leq q^*_{1-\alpha'}\}\, ,$$ where $q^*_{1-\alpha'}$ is the $1-\alpha'$ quantile of a chi-squared distribution with $\operatorname{rank}(\mathbb{M}_n'\mathbb{V}[\boldsymbol{b}_n]^{-1}\mathbb{M}_n)$ degrees of freedom. In this case, one has that $\tilde{\beta}(\alpha')$ may be obtained as:

\begin{equation}
    \label{beta_main}
\tilde{\beta}(\alpha')= \sup_{\boldsymbol{b} \in \mathbb{R}^p: \hat{J}_{\boldsymbol{b}} \leq q^*_{1-\alpha'}} 2 \Phi\left(\frac{\boldsymbol{b}'\hat{\boldsymbol{J}}(\hat{\boldsymbol{J}}'\hat{\boldsymbol{J}} +\lambda_n  A)^{-1}\tilde{\boldsymbol{\Pi}}_n(\hat{\boldsymbol{J}}'\hat{\boldsymbol{J}} +\lambda_n  A)^{-1}\hat{\boldsymbol{J}}'\boldsymbol{b}}{2/n}\right)-1\, ,\end{equation} which can be numerically computed in closed form (see Supplemental Appendix \ref{computation_beta} for implementation details).

\begin{remark}[Choosing $\alpha'$]
    Observe that there is some freedom in choosing the auxiliary level $\alpha'$, as any value would suffice in the construction. A natural construction would be to choose $\alpha^*$ that minimizes $\alpha' + \tilde{\beta}(\alpha')$, as this would minimize the resulting confidence region length. However, this would imply that $\alpha^*$ is a data-dependent quantity, which will generally break down the validity of the auxiliary confidence region $\mathcal{B}_{1-\alpha^*}$. As an alternative, if auxiliary independent data is available, $\alpha'$ could be tuned by minimizing $\alpha' + \check{\beta}(\alpha')$, with $\check{\beta}$ computed as $\hat{\beta}$, but using only data from the independent sample.\footnote{For example, in distributional synthetic control applications, one may have access to more than one pre-treatment period, which could be used to tune $\alpha'$.} This would result in a choice $\alpha^*$ that is independent from the data where the confidence region for the bias is constructed, thus ensuring validity of the approach.
\end{remark}

\begin{remark}[Connection with fixed-length confidence intervals]  Our approach to bias-aware inference is related to the fixed-length confidence interval construction \citep[see e.g.][]{Armstrong2020}, whereby confidence intervals for a parameter $\mu$ based on a biased estimator $\hat{\mu}$  are given by $\hat{\mu}\pm \hat{\sigma} \tilde{q}_{1-\alpha/2}$, with $ \hat{\sigma} $ an estimate of the sampling variability of $\hat{\mu}$, and $\tilde{q}_{1-\alpha/2}$ a critical value that accounts for both sampling uncertainty and worst-case bias. The uniform confidence region \eqref{eq_flci} closely resembles this type of construction, in that Gaussian-based critical values are enlarged to account for approximation bias, though we observe that our proposed bands need not encompass bias with probability one, but only on the event where the auxiliary confidence region contains the approximation bias term.
\end{remark}

\subsubsection{Numerical computation of $\tilde{\beta}(\alpha')$}
\label{computation_beta}

The optimization problem defining $\tilde{\beta}(\alpha')$ in Section \ref{app_bias_construct} is a special case of the following
general quadratic maximization problem. We first establish the relevant
results in general notation and subsequently map the notation to the
problem in Section \ref{app_bias_construct}.

Consider
\begin{equation}
\label{eq:generic_quadratic_problem}
V(y,v)
:=
\sup_{\boldsymbol a\in\mathbb R^l}
\left\{
\boldsymbol a'W\boldsymbol a:
(y-\boldsymbol a)'K(y-\boldsymbol a)\leq v
\right\},
\end{equation}
where $W,K\in\mathbb R^{l\times l}$ are symmetric positive definite,
$v>0$, and $y \sim N(\mu,\Sigma)$, with $\Sigma$ positive definite.

Define
\begin{equation}
\label{eq:generic_C_d}
C:=K^{-1/2}WK^{-1/2},
\qquad
d:=K^{-1/2}Wy.
\end{equation}
Under the transformation
\[
x=K^{1/2}(\boldsymbol a-y),
\qquad
\boldsymbol a=y+K^{-1/2}x,
\]
the constraint becomes
\[
\|x\|^2\leq v,
\]
while the objective becomes
\begin{equation}
\label{eq:transformed_generic_problem}
\boldsymbol a'W\boldsymbol a
=
x'Cx+2d'x+y'Wy.
\end{equation}
Hence,
\begin{equation}
\label{eq:sphere_problem}
V(y,v)
=
y'Wy+
\sup_{\|x\|^2\leq v}
\left\{
x'Cx+2d'x
\right\}.
\end{equation}

Let
\[
\gamma_{\max}
:=
\lambda_{\max}(C)
=
\lambda_{\max}(K^{-1/2}WK^{-1/2}).
\]

\paragraph{Step 1: establishing a (weak) dual representation}
\label{duality}

Consider the Lagrangian associated with the constraint in
\eqref{eq:sphere_problem},
\[
\mathcal L(x,\gamma)
=
x'Cx+2d'x-\gamma(x'x-v),
\qquad
\gamma\geq0,
\]
and define the dual function
\[
g(\gamma)
:=
\sup_{x\in\mathbb R^l}\mathcal L(x,\gamma).
\]

For any feasible $x$ and any $\gamma\geq0$,
\[
x'x-v\leq0,
\]
and hence
\[
x'Cx+2d'x
\leq
\mathcal L(x,\gamma)
\leq
g(\gamma).
\]
Taking the supremum over all feasible $x$ gives
\[
\sup_{\|x\|^2\leq v}
\left\{
x'Cx+2d'x
\right\}
\leq
g(\gamma).
\]
Therefore,
\begin{equation}
\label{eq:weak_duality}
V(y,v)
\leq
y'Wy+g(\gamma),
\qquad
\gamma\geq0,
\end{equation}
and, consequently,
\begin{equation}
\label{eq:weak_duality_inf}
V(y,v)
\leq
y'Wy+
\inf_{\gamma\geq0}g(\gamma).
\end{equation}
Thus, weak duality holds.

We next characterize the domain on which the dual function is finite.
If
\[
\gamma<\gamma_{\max},
\]
then, by Weyl's inequality, $C-\gamma I$ has a positive  eigenvalue, so
\[
\sup_{x\in\mathbb R^l}
\left\{
x'(C-\gamma I)x+2d'x+\gamma v
\right\}
=+\infty.
\]
Hence
\begin{equation}
\label{eq:dual_infinite_below}
g(\gamma)=+\infty,
\qquad
\gamma<\gamma_{\max}.
\end{equation}
Thus, the dual problem can be restricted to
$\gamma\geq\gamma_{\max}$.

For $\gamma>\gamma_{\max}$, the matrix
$C -A\gamma I$ is negative definite, so the Lagrangian is strictly
concave in $x$. Its unique maximizer is characterized by
\[
(C-\gamma I)x+d=0,
\]
and therefore
\begin{equation}
\label{eq:x_gamma}
x(\gamma)
=
(\gamma I-C)^{-1}d.
\end{equation}
Substituting \eqref{eq:x_gamma} into the Lagrangian gives
\begin{equation}
\label{eq:dual_function}
g(\gamma)
=
\gamma v+d'(\gamma I-C)^{-1}d,
\qquad
\gamma>\gamma_{\max}.
\end{equation}

At the boundary $\gamma=\gamma_{\max}$, let $P_{\max}$ denote the
orthogonal projection onto the eigenspace of $C$ associated with
$\gamma_{\max}$. If
\[
P_{\max}d\neq0,
\]
then the Lagrangian is unbounded above in a direction belonging to this
eigenspace, and hence
\[
g(\gamma_{\max})=+\infty.
\]
Under the Gaussian assumption
\[
y\sim\mathcal N(\mu,\Sigma),
\qquad
\Sigma\succ0,
\]
we have
\[
d=K^{-1/2}Wy
\]
with covariance matrix
\[
K^{-1/2}W\Sigma WK^{-1/2}\succ0.
\]
Therefore,
\[
\Pr(P_{\max}d=0)=0.
\]
Consequently,
\begin{equation}
\label{eq:dual_domain}
\inf_{\gamma\geq0}g(\gamma)
=
\inf_{\gamma>\gamma_{\max}}g(\gamma)
\qquad
\text{a.s.}
\end{equation}

\paragraph{Step 2: establishing strong duality}
\label{strong_duality}

We now show that the dual optimum equals the value of the original
maximization problem. 

For $\gamma>\gamma_{\max}$, differentiation of
\eqref{eq:dual_function} gives
\begin{equation}
\label{eq:dual_derivative}
g'(\gamma)
=
v-d'(\gamma I-C)^{-2}d,
\end{equation}
and
\begin{equation}
\label{eq:dual_second_derivative}
g''(\gamma)
=
2d'(\gamma I-C)^{-3}d.
\end{equation}
Thus, whenever $d\neq0$ (which occurs a.s.), $g$ is strictly convex on
$(\gamma_{\max},\infty)$. In this case, the first order condition is necessary and sufficient for the optimum, and we thus have that at the minimizing choice $\gamma^*$, it must be that:

\begin{equation}
\label{eq:gamma_star}
d'(\gamma^*I-C)^{-2}d=v.
\end{equation}

Let
\begin{equation}
   \label{eq:x_star} 
   x^*
:=
(\gamma^*I-C)^{-1}d.
\end{equation}

By \eqref{eq:gamma_star},
\[
\|x^*\|^2
=
d'(\gamma^*I-C)^{-2}d
=
v.
\]
Thus $x^*$ is feasible for \eqref{eq:sphere_problem}, and the constraint
binds. Consequently,
\[
\mathcal L(x^*,\gamma^*)
=
x^{*\prime}Cx^*+2d'x^*.
\]
Since $x^*$ is the maximizer of the Lagrangian for $\gamma^*$,
\[
g(\gamma^*)
=
x^{*\prime}Cx^*+2d'x^*.
\]
Hence
\[
V(y,v)
\geq
y'Wy+g(\gamma^*).
\]
On the other hand, weak duality in \eqref{eq:weak_duality_inf} gives
\[
V(y,v)
\leq
y'Wy+g(\gamma^*).
\]
Therefore,
\begin{equation}
\label{eq:strong_duality}
{
V(y,v)
=
y'Wy+
\min_{\gamma>\gamma_{\max}}
\left\{
\gamma v+d'(\gamma I-C)^{-1}d
\right\}.
}
\end{equation}

Using
\[
C=K^{-1/2}WK^{-1/2},
\qquad
d=K^{-1/2}Wy,
\]
and the identity
\[
(\gamma I-C)^{-1}
=
K^{1/2}(\gamma K-W)^{-1}K^{1/2},
\]
we obtain the equivalent representation
\begin{equation}
\label{eq:generic_value_original}
{
V(y,v)
=
\min_{\gamma>\gamma_{\max}}
\left\{
\gamma(v-y'Ky)
+
\gamma^2
y'K(\gamma K-W)^{-1}Ky
\right\}.
}
\end{equation}
Thus, computation of the original $l$-dimensional maximization problem
reduces to solving a one-dimensional optimization. In particular, optimization can be achieved by finding $\gamma^* > \gamma_{\max}$ that solves $\eqref{eq:gamma_star}$, computing $x^*$ from \eqref{eq:x_star}, and then plugging it back into the objective.

\paragraph{Step 3: Connection with bias-aware inference}
\label{connection_main_text}

We now map the preceding result to the optimization problem defining
$\tilde{\beta}(\alpha')$ in equation \eqref{beta_main}. Define
\[
y_n
:=
\int_{\underline u_n}^{\overline u_n}
\left(
\hat Q_n(u)
-
\hat\theta_{0,n}'\boldsymbol J_{p,n}(u)
\right)
\boldsymbol P_L(u)\,du,
\]
and
\[
K_n
:=
\left(
\widehat{\mathbb M_n}'
\widehat{\mathbb V[\boldsymbol b_n]}
\widehat{\mathbb M_n}
\right)^{-},
\]
so that
\[
\hat J_{\boldsymbol a_n}
=
n(y_n-\boldsymbol a_n)'K_n(y_n-\boldsymbol a_n).
\]
Furthermore, define
\[
W_n
:=
\hat{\boldsymbol J}
(\hat{\boldsymbol J}'\hat{\boldsymbol J}
+\lambda_n A)^{-1}
\tilde{\boldsymbol\Pi}_n
(\hat{\boldsymbol J}'\hat{\boldsymbol J}
+\lambda_n A)^{-1}
\hat{\boldsymbol J}'.
\]
The optimization problem entering $\tilde{\beta}(\alpha')$ can therefore
be written as
\[
\tilde{\beta}(\alpha')
=
\left[2\Phi\left(\sup_{\boldsymbol a_n}
\left\{
\frac{n}{2}\boldsymbol a_n'W_n\boldsymbol a_n:
(y_n-\boldsymbol a_n)'K_n(y_n-\boldsymbol a_n)
\leq
\frac{q^*_{1-\alpha'}}{n}
\right\}\right)-1\right].
\]

Under the Assumptions in the main text, the distribution of $y_n$ may be approximated by $\mathcal{N}\left(\mu_n, \Sigma_n\right)$ where $\Sigma_n = \mathbb{M}_n \mathbb{V}[\boldsymbol{b}_n]  \mathbb{M}_n$ and $r_n =\operatorname{rank}(\Sigma_n)\geq 1$. Moreover, in large samples $K_n \approx \left(\Sigma_n\right)^{-}$. Although $\Sigma_n$ is rank deficient, the optimization problem can be reduced to the support of the Gaussian distribution. Indeed, let \[ \Sigma_n=U_nD_nU_n', \] where $U_n\in\mathbb{R}^{l\times r_n}$ has orthonormal columns and $D_n\in\mathbb{R}^{r_n\times r_n}$ is positive definite. Writing \[ \tilde y_n:=U_n'(y_n-\mu_n), \qquad \tilde a_n:=U_n'(\boldsymbol a_n-\mu_n), \] we have \[ \tilde y_n\sim\mathcal{N}(0,D_n) \] and \[ (y_n-\boldsymbol a_n)'K_n(y_n-\boldsymbol a_n) \approx (\tilde y_n-\tilde a_n)'D_n^{-1} (\tilde y_n-\tilde a_n). \] Thus, on the $r_n$-dimensional support of $y_n$, the problem is of the form \eqref{eq:generic_quadratic_problem} with \[ K=D_n^{-1}, \qquad W=U_n'W_nU_n, \qquad v=\frac{q^*_{1-\alpha'}}{n}. \] In particular, defining \[ C_n := D_n^{1/2}(U_n'W_nU_n)D_n^{1/2}, \qquad d_n := D_n^{1/2}(U_n'W_nU_n)\tilde y_n, \] we have \[ \operatorname{Var}(d_n) = D_n^{1/2}(U_n'W_nU_n)D_n^{1/2} = C_n. \] Hence, provided $U_n'W_nU_n\succ0$, $d_n$ is a nondegenerate Gaussian vector on $\mathbb{R}^{r_n}$. Therefore, if $P_{\max,n}$ denotes the orthogonal projection onto the eigenspace of $C_n$ associated with $\lambda_{\max}(C_n)$, \[ \Pr(P_{\max,n}d_n=0)=0. \] Consequently, the result above applies almost surely on the support of the Gaussian distribution, and the required value is obtained by solving \[ d_n'(\gamma_n^*I-C_n)^{-2}d_n = \frac{q^*_{1-\alpha'}}{n}, \qquad \gamma_n^*>\lambda_{\max}(C_n), \] and substituting $\gamma_n^*$ into \eqref{eq:generic_value_original}, with the corresponding $r_n$-dimensional quantities.

\subsection{Verification of conditions (b) and (d) in Proposition \ref{prop_inference_linear} for DSC applications}
\label{example_linear}

This Appendix verifies conditions (b) and (d) of Proposition
\ref{prop_inference_linear} in the particular case of DSC
applications, where interest lies in a counterfactual
$q$-quantile recovered through a quantile mixture evaluated
at $u=q$, for a fixed $q\in(0,1)$.

In this setting, $\hat\gamma_n=J_{p,t^*+h}(q)$ denotes the vector
of empirical $q$-quantiles of the $p$ control units at
post-treatment period $t^*+h$, with
$\gamma_n=J^*_{p,t^*+h}(q)$ denoting their population
counterpart. In this case, a linearization argument suggests
the following decomposition:
\begin{align*}
\hat\gamma_n-\gamma_n
&=
-\begin{pmatrix}
\left.\frac{dJ^*_{1,p,t^*+h}(u)}{du}\right|_{u=q}
& \cdots & 0\\
\vdots & \ddots & \vdots\\
0 & \cdots &
\left.\frac{dJ^*_{p,p,t^*+h}(u)}{du}\right|_{u=q}
\end{pmatrix}\\
&\qquad\times
\begin{pmatrix}
\frac{1}{n_{1,t^*+h}}
\sum_{i=1}^{n_{1,t^*+h}}
(\mathbb I\{U_{i,1}\leq q\}-q)\\
\vdots\\
\frac{1}{n_{p,t^*+h}}
\sum_{i=1}^{n_{p,t^*+h}}
(\mathbb I\{U_{i,p}\leq q\}-q)
\end{pmatrix}
+R_n\\
&=:S_n+R_n,
\end{align*}
where $(U_{i,j})_{i=1}^{n_{j,t^*+h}}$ are a set of uniform
random variables representing underlying sampling uncertainty
in the construction of the quantile of the $j$-th random
variable, and $R_n$ denotes a vector stacking linearization
errors.

In what follows, we shall assume that the $U_{i,j}$ are
independent across $i$ and $j$, and take
\[
r_n=\min_{j=1,\ldots,p}\sqrt{n_{j,t^*+h}}\, ,
\]
which, as in Proposition \ref{prop_inference_linear},
is assumed to diverge to $\infty$ as $n\to \infty$ ($r_n\to\infty$).

Finally, for conciseness, in what follows, let
\[
\mu_n^*:=\theta_{0,n}+\boldsymbol B_n^*/\sqrt n,
\qquad
a_{j,n}(q):=
\left.\frac{dJ^*_{j,p,t^*+h}(u)}{du}\right|_{u=q}.
\]

\subsubsection{Verification of condition (b)}

We proceed in two steps. We first show that
$r_n(\mu_n^*)'S_n/\sigma_n
\overset{d}{\longrightarrow}\mathcal N(0,1)$,
where $\sigma_n^2$ is the variance of
$r_n(\mu_n^*)'S_n$, and then provide sufficient conditions
such that $r_n(\mu_n^*)'R_n/\sigma_n=o_{\mathbb P}(1)$.

\paragraph{Step 1: Establishing weak convergence of the
linear term.}

The variance of $r_n(\mu_n^*)'S_n$ is given by
\[
\sigma_n^2
=
q(1-q)r_n^2
\sum_{j=1}^p
\frac{(\mu_{j,n}^*)^2a_{j,n}(q)^2}
{n_{j,t^*+h}}.
\]

Provided that $\sigma_n>0$ for every $n$ sufficiently
large, weak convergence of $r_n(\mu_n^*)'S_n/\sigma_n$
to a standard Gaussian random variable follows from
a central limit theorem for triangular arrays.
To see this, write
\[
\frac{r_n(\mu_n^*)'S_n}{\sigma_n}
=
\sum_{j=1}^p\sum_{i=1}^{n_{j,t^*+h}}X_{i,j,n},
\]
where
\[
X_{i,j,n}
:=
-\frac{
r_n\mu_{j,n}^*a_{j,n}(q)
}{
\sigma_n n_{j,t^*+h}
}
(\mathbb I\{U_{i,j}\leq q\}-q).
\]
By construction, the $X_{i,j,n}$ are independent,
zero-mean random variables, and
\[
\sum_{j=1}^p\sum_{i=1}^{n_{j,t^*+h}}
\mathbb V[X_{i,j,n}]=1.
\]
Moreover, since all summands entering the expression
for $\sigma_n^2$ are nonnegative, for each $j\leq p$
we have
\[
\sigma_n^2
\geq
q(1-q)r_n^2
\frac{
(\mu_{j,n}^*)^2a_{j,n}(q)^2
}{
n_{j,t^*+h}
}.
\]
It then follows, using
$|\mathbb I\{U_{i,j}\leq q\}-q|\leq1$, that
\begin{align*}
|X_{i,j,n}|
&\leq
\frac{
r_n|\mu_{j,n}^*a_{j,n}(q)|
}{
\sigma_n n_{j,t^*+h}
}\\
&\leq
\frac{1}{\sqrt{q(1-q)n_{j,t^*+h}}}\\
&\leq
\frac{1}{\sqrt{q(1-q)}r_n}.
\end{align*}
Consequently, for a fixed $q\in(0,1)$, the summands
are uniformly bounded in absolute value by a
nonstochastic sequence converging to zero. This
implies that, for any $\varepsilon>0$,
\[
\sum_{j=1}^p\sum_{i=1}^{n_{j,t^*+h}}
\mathbb E\left[
X_{i,j,n}^2
\mathbb I\{|X_{i,j,n}|>\varepsilon\}
\right]=0
\]
for every $n$ sufficiently large. Hence, the
Lindeberg condition is satisfied, and an application
of the Lindeberg--Feller central limit theorem yields
\[
\frac{r_n(\mu_n^*)'S_n}{\sigma_n}
\overset{d}{\longrightarrow}N(0,1).
\]
Importantly, this argument neither imposes restrictions
on the rate of divergence of $p$ nor requires $\sigma_n$
to be bounded away from zero.

\paragraph{Step 2: Establishing negligibility of the
remainder.}

We now provide sufficient conditions such that
\[
\frac{r_n}{\sigma_n}(\mu_n^*)'R_n
=o_{\mathbb P}(1).
\]

Indeed, suppose that the first derivatives of
$J^*_{j,p,t^*+h}$ at $u=q$ are uniformly bounded in
$j\leq p$, and that the second derivatives of these
functions are uniformly bounded in a common neighborhood
of $q$ of nonvanishing radius. Then Theorem 6.3.1 of
\citet{Reiss1989}, coupled with the transformation technique
outlined on page 217 of the same reference, implies that,
if $p=O(r_n^\kappa)$ for some $\kappa>0$,
\begin{equation}
\label{eq_deriv_reiss}
\lVert R_n\rVert_\infty
=
O_{\mathbb P}\left(
\left(\frac{\log r_n}{r_n^2}\right)^{3/4}
\right)\, .
\end{equation}

To see this, let $G_{j,n}$ denote the empirical distribution
function associated with the uniform random variables
$(U_{i,j})_{i=1}^{n_{j,t^*+h}}$, i.e.,
\[
G_{j,n}(u)
:=
\frac{1}{n_{j,t^*+h}}
\sum_{i=1}^{n_{j,t^*+h}}
\mathbb I\{U_{i,j}\leq u\},
\]
and let $G_{j,n}^{-1}$ denote the corresponding empirical
quantile function. For conciseness, in the remainder of
this step, write $m_{j,n}:=n_{j,t^*+h}$.

Following the steps in page 217 of \citet{Reiss1989}, we may
represent the observations associated with the $j$-th
control unit as $J^*_{j,p,t^*+h}(U_{i,j})$. Consequently, the empirical functions of each auxiliary sample satisfy:
\[
J_{j,p,t^*+h}(q)
=
J^*_{j,p,t^*+h}(G_{j,n}^{-1}(q)).
\]

The above representation will then
allows us to leverage results on the accuracy of the
Bahadur approximation in the uniform case, for which
the constants entering the approximation bounds do not
depend on the particular configuration of population
quantile functions.

Specifically, define the Bahadur approximation error
associated with the uniform random variables by
\[
\mathcal B_{j,n}(q)
:=
(G_{j,n}^{-1}(q)-q)+(G_{j,n}(q)-q).
\]
By Theorem 6.3.1 of \citet[p.~218]{Reiss1989}, for every
$s>0$ there exist constants $C_s,K_s<\infty$, independent
of $j$ and $n$, such that, for $n$ sufficiently large,
\[
\mathbb P\left[
|\mathcal B_{j,n}(q)|
>
K_s\left(\frac{\log m_{j,n}}{m_{j,n}}\right)^{3/4}
\right]
\leq C_s m_{j,n}^{-s}.
\]
Importantly, the fact that the exponent $s$ may be taken
to be arbitrarily large allows us to establish a bound
on the approximation error that holds uniformly over a
polynomially diverging number of control units.

Indeed, recall that $r_n=\min_{j=1,\ldots,p}\sqrt{m_{j,n}}$.
Since the map $x\mapsto(\log x)/x$ is decreasing for
$x>e$, we have, for $n$ sufficiently large,
\[
\max_{j=1,\ldots,p}
\frac{\log m_{j,n}}{m_{j,n}}
\leq
\frac{\log(r_n^2)}{r_n^2}
=
\frac{2\log r_n}{r_n^2}.
\]
Consequently, by a simple application of the union bound,
\begin{align*}
&\mathbb P\left[
\max_{j=1,\ldots,p}|\mathcal B_{j,n}(q)|
>
2^{3/4}K_s
\left(\frac{\log r_n}{r_n^2}\right)^{3/4}
\right]\\
&\quad\leq
\sum_{j=1}^p
\mathbb P\left[
|\mathcal B_{j,n}(q)|
>
K_s\left(\frac{\log m_{j,n}}{m_{j,n}}\right)^{3/4}
\right]\\
&\quad\leq
C_s\sum_{j=1}^p m_{j,n}^{-s}\\
&\quad\leq
C_s p r_n^{-2s}
=
O(r_n^{\kappa-2s}).
\end{align*}
Since $p=O(r_n^\kappa)$, taking $s>\kappa/2$ ensures
that the right-hand side converges to zero. We thus
have that
\begin{equation}
\label{eq_dsc_uniform_bahadur}
\max_{j=1,\ldots,p}|\mathcal B_{j,n}(q)|
=
O_{\mathbb P}\left(
\left(\frac{\log r_n}{r_n^2}\right)^{3/4}
\right).
\end{equation}

To transfer the above result to approximation errors in
the original problem, we shall also need to control the
estimation error of the empirical quantiles of the uniform
random variables, uniformly over $j\leq p$. To this end,
observe that Lemma 6.3.2 of \citet[p.~218]{Reiss1989},
applied to the interval $(0,q]$, implies that, for every
$s>0$, there exist constants $A_s,D_s<\infty$, independent
of $j$ and $n$, such that, for $n$ sufficiently large,
\[
\mathbb P\left[
|G_{j,n}(q)-q|
>
D_s\left(\frac{\log m_{j,n}}{m_{j,n}}\right)^{1/2}
\right]
\leq A_s m_{j,n}^{-s}.
\]
Adopting the same union-bound argument as above, we
obtain
\begin{align*}
&\mathbb P\left[
\max_{j=1,\ldots,p}|G_{j,n}(q)-q|
>
\sqrt{2}D_s
\left(\frac{\log r_n}{r_n^2}\right)^{1/2}
\right]\\
&\quad\leq
A_s\sum_{j=1}^p m_{j,n}^{-s}
\leq
A_s p r_n^{-2s}
=
O(r_n^{\kappa-2s}).
\end{align*}
Taking $s>\kappa/2$ yields
\[
\max_{j=1,\ldots,p}|G_{j,n}(q)-q|
=
O_{\mathbb P}\left(
\left(\frac{\log r_n}{r_n^2}\right)^{1/2}
\right).
\]
Consequently, since, by construction,
\[
G_{j,n}^{-1}(q)-q
=
\mathcal B_{j,n}(q)-(G_{j,n}(q)-q),
\]
combining the preceding result with
\eqref{eq_dsc_uniform_bahadur} establishes that
\begin{equation}
\label{eq_dsc_uniform_quantile}
\max_{j=1,\ldots,p}|G_{j,n}^{-1}(q)-q|
=
O_{\mathbb P}\left(
\left(\frac{\log r_n}{r_n^2}\right)^{1/2}
\right).
\end{equation}

We may now leverage the restrictions on the derivatives
of the population quantile functions. Specifically, let
$\eta>0$ be such that $[q-\eta,q+\eta]\subset(0,1)$ and
the second derivatives of $J^*_{j,p,t^*+h}$ are uniformly
bounded over this interval and over $j\leq p$.
It follows from \eqref{eq_dsc_uniform_quantile} that
the event
\[
\mathcal A_n
:=
\left\{
\max_{j=1,\ldots,p}|G_{j,n}^{-1}(q)-q|\leq\eta
\right\}
\]
has probability approaching one.

On this event, a second-order Taylor expansion around
$q$ yields, simultaneously for all $j\leq p$,
\begin{align*}
&J_{j,p,t^*+h}(q)-J^*_{j,p,t^*+h}(q)\\
&\quad=
J^*_{j,p,t^*+h}(G_{j,n}^{-1}(q))
-J^*_{j,p,t^*+h}(q)\\
&\quad=
a_{j,n}(q)(G_{j,n}^{-1}(q)-q)\\
&\qquad+
\frac{1}{2}
\left.
\frac{d^2J^*_{j,p,t^*+h}(u)}{du^2}
\right|_{u=\tilde q_{j,n}}
(G_{j,n}^{-1}(q)-q)^2,
\end{align*}
where $\tilde q_{j,n}$ lies between $q$ and
$G_{j,n}^{-1}(q)$ and, consequently, belongs to
$[q-\eta,q+\eta]$.

Substituting
\[
G_{j,n}^{-1}(q)-q
=
-(G_{j,n}(q)-q)+\mathcal B_{j,n}(q)
\]
into the above expression, we obtain the linearization
at the beginning of this Appendix, where the $j$-th
entry of $R_n$ is, on $\mathcal A_n$, given by
\begin{align*}
R_{j,n}
&=
a_{j,n}(q)\mathcal B_{j,n}(q)\\
&\qquad+
\frac{1}{2}
\left.
\frac{d^2J^*_{j,p,t^*+h}(u)}{du^2}
\right|_{u=\tilde q_{j,n}}
(G_{j,n}^{-1}(q)-q)^2.
\end{align*}
By the restrictions on the first and second derivatives
of the population quantile functions, we thus have, with
probability approaching one,
\begin{align*}
\lVert R_n\rVert_\infty
&= O\left(
\max_{j=1,\ldots,p}|\mathcal B_{j,n}(q)|\right)\\
&\qquad+
\max_{j=1,\ldots,p}|G_{j,n}^{-1}(q)-q|^2\\
&=
O_{\mathbb P}\left(
\left(\frac{\log r_n}{r_n^2}\right)^{3/4}
+
\frac{\log r_n}{r_n^2}
\right)\\
&=
O_{\mathbb P}\left(
\left(\frac{\log r_n}{r_n^2}\right)^{3/4}
\right),
\end{align*}
where the first equality in order notation follows from
\eqref{eq_dsc_uniform_bahadur} and
\eqref{eq_dsc_uniform_quantile}. This establishes
\eqref{eq_deriv_reiss}.

In light of the preceding discussion, it follows from
\eqref{eq_deriv_reiss} that
\begin{align*}
\frac{r_n}{\sigma_n}
|(\mu_n^*)'R_n|
&\leq
\frac{r_n}{\sigma_n}
\|\mu_n^*\|_1\|R_n\|_\infty\\
&=
O_{\mathbb P}\left(
\frac{\|\mu_n^*\|_1}{\sigma_n}
\frac{(\log r_n)^{3/4}}{\sqrt{r_n}}
\right).
\end{align*}

Consequently, a sufficient condition for the remainder
to be asymptotically negligible is that
\begin{equation}
\label{eq_cond_b_primitive}
\frac{\|\theta_{0,n}+\boldsymbol B_n^*/\sqrt n\|_1}
{\sigma_n}
\frac{(\log r_n)^{3/4}}{\sqrt{r_n}}
\longrightarrow0\, ,
\end{equation}
which is satisfied if the $L_1$-norm of the population
weights (plus bias), once rescaled by $\sigma_n$, is
bounded or diverges slower than
$\sqrt{r_n}/(\log r_n)^{3/4}$.

Under this restriction, combining the results in Steps
1 and 2 and applying Slutsky's theorem yields
\[
\frac{r_n(\mu_n^*)'(\hat\gamma_n-\gamma_n)}
{\sigma_n}
=
\frac{r_n(\mu_n^*)'S_n}{\sigma_n}
+
\frac{r_n(\mu_n^*)'R_n}{\sigma_n}
\overset{d}{\longrightarrow}N(0,1),
\]
which establishes condition (b) of Proposition
\ref{prop_inference_linear}.

To get some intuition for the restriction in
\eqref{eq_cond_b_primitive}, suppose that the sample sizes
used to estimate the quantiles of the control units are
of comparable magnitude and that $a_{j,n}(q)$ are uniformly
bounded above and away from zero. In this case,
$\sigma_n^2\asymp\|\mu_n^*\|^2$, and the restriction
reduces to
\[
\frac{\|\mu_n^*\|_1}{\|\mu_n^*\|}
\frac{(\log r_n)^{3/4}}{\sqrt{r_n}}
\longrightarrow0.
\]
Observe that this restriction depends on how concentrated
the weights $\mu_n^*$ are, rather than on their magnitude.
Since $\|\mu_n^*\|_1\leq\sqrt p\|\mu_n^*\|$, the restriction
is satisfied irrespective of the particular configuration
of these weights if
\begin{equation}
\label{eq_cond_b_dimension}
\frac{p(\log r_n)^{3/2}}{r_n}
\longrightarrow0.
\end{equation}

\subsubsection{Verification of condition (d)}

Next, we verify condition (d) of Proposition
\ref{prop_inference_linear}. Define
\[
\mathcal V_n
:=
\gamma_n'\boldsymbol{\Pi}_n^*\gamma_n
+\frac{n}{r_n^2}\sigma_n^2,
\]
and observe that
\begin{align*}
&\frac{
\|(\boldsymbol{\Pi}_n^*)^{1/2}
(\hat\gamma_n-\gamma_n)\|^2
}{
\mathcal V_n
}\\
&\qquad\leq
2\frac{S_n'\boldsymbol{\Pi}_n^*S_n}{\mathcal V_n}
+
2\frac{R_n'\boldsymbol{\Pi}_n^*R_n}{\mathcal V_n}.
\end{align*}
Under independence of the $U_{i,j}$ across $i$ and $j$,
the covariance matrix of $S_n$ is given by
\[
\mathbb V[S_n]
=
q(1-q)\operatorname{diag}
\left(
\frac{a_{1,n}(q)^2}{n_{1,t^*+h}},
\ldots,
\frac{a_{p,n}(q)^2}{n_{p,t^*+h}}
\right).
\]
Consequently, since $\mathbb E[S_n]=0$ and
$\boldsymbol{\Pi}_n^*$ is nonstochastic,
\begin{align*}
\mathbb E[S_n'\boldsymbol{\Pi}_n^*S_n]
&=
\operatorname{tr}
(\boldsymbol{\Pi}_n^*\mathbb V[S_n])\\
&=
q(1-q)
\sum_{j=1}^p
(\boldsymbol{\Pi}_n^*)_{j,j}
\frac{a_{j,n}(q)^2}{n_{j,t^*+h}}.
\end{align*}
Moreover, using the bound on the linearization errors
established in the argument for (b), we have
\begin{align*}
R_n'\boldsymbol{\Pi}_n^*R_n
&\leq
\|\boldsymbol{\Pi}_n^*\|\|R_n\|^2\\
&\leq
\|\boldsymbol{\Pi}_n^*\|p\|R_n\|_\infty^2\\
&=
O_{\mathbb P}\left(
p\|\boldsymbol{\Pi}_n^*\|
\left(\frac{\log r_n}{r_n^2}\right)^{3/2}
\right).
\end{align*}
It then follows, by a simple application of Markov's
inequality to the first term and the preceding
stochastic bound on the second term, that sufficient
conditions for (d) are
\begin{equation}
\label{eq_cond_d_weak1}
\frac{
q(1-q)
\sum_{j=1}^p
(\boldsymbol{\Pi}_n^*)_{j,j}
a_{j,n}(q)^2/n_{j,t^*+h}
}{
\mathcal V_n
}
\longrightarrow0
\end{equation}
and
\begin{equation}
\label{eq_cond_d_strong2}
\frac{
p\|\boldsymbol{\Pi}_n^*\|
}{
\mathcal V_n
}
\left(\frac{\log r_n}{r_n^2}\right)^{3/2}
\longrightarrow0.
\end{equation}

In particular, if the first derivatives of the population
quantile functions at $q$ are uniformly bounded in $j\leq p$,
then, since $n_{j,t^*+h}\geq r_n^2$ for all $j\leq p$,
\[
q(1-q)
\sum_{j=1}^p
(\boldsymbol{\Pi}_n^*)_{j,j}
\frac{a_{j,n}(q)^2}{n_{j,t^*+h}}
= O\left(
\frac{\operatorname{tr}(\boldsymbol{\Pi}_n^*)}{r_n^2}\right)\, .
\]
Consequently, \eqref{eq_cond_d_weak1} is implied by
\begin{equation}
\label{eq_cond_d_strong1}
\frac{\operatorname{tr}(\boldsymbol{\Pi}_n^*)}
{r_n^2\mathcal V_n}
\longrightarrow0.
\end{equation}

Notice, moreover, that, since
$\lVert\boldsymbol{\Pi}_n^*\rVert\leq
\operatorname{tr}(\boldsymbol{\Pi}_n^*)$, we have
\begin{align*}
&\frac{
p\|\boldsymbol{\Pi}_n^*\|
}{
\mathcal V_n
}
\left(\frac{\log r_n}{r_n^2}\right)^{3/2}\\
&\qquad\leq
\frac{\operatorname{tr}(\boldsymbol{\Pi}_n^*)}
{r_n^2\mathcal V_n}
\frac{p(\log r_n)^{3/2}}{r_n}.
\end{align*}
It then follows that \eqref{eq_cond_d_strong2} is implied
by \eqref{eq_cond_d_strong1} whenever
$p(\log r_n)^{3/2}/r_n=O(1)$. In particular, under the
dimensional restriction in \eqref{eq_cond_b_dimension}
discussed in the verification of condition (b), we need
only impose the additional restriction
\[
\frac{
\operatorname{tr}(\boldsymbol{\Pi}_n^*)
}{
r_n^2\gamma_n'\boldsymbol{\Pi}_n^*\gamma_n
+n\sigma_n^2
}
\longrightarrow0
\]
to establish condition (d).

\subsection{Lemmata}

\subsubsection{Bounds on the $\lVert \cdot \rVert_{2\to\infty}$ operator norm of standardized regularized inverses}

This section summarizes some bounds on the $\lVert \cdot \rVert_{2\to\infty}$-operator norm of linear maps $F:\mathbb{R}^l \mapsto \mathbb{R}^m$, defined as:

$$\lVert F \rVert_{2\to\infty} :=\sup_{x \in \mathbb{R}^m:\lVert x \rVert_2 \leq 1}\lVert Fx \rVert_\infty= \max_{1\leq j\leq m }\lVert e_j'F\rVert_2$$

Throughout, $2\le K\le L$, $S\in\mathbb{R}^{L\times L}$ and
$W\in\mathbb{R}^{L\times L}$ are symmetric positive definite, $\hat{W}  \in \mathbb{R}^{L\times L}$ is positive semidefinite, and
$C\in R^{L\times K}$ has full column rank. We also let $R$ denote a $K \times K$ positive definite matrix with smallest eigenvalue given by $\underline{r}$.  For $\lambda\ge0$, put
\begin{align*}
G&=C'WC, & \widehat G&=\hat{C}'\hat{W}\hat{C},
& B_\lambda&=(G+\lambda R)^{-1},\\ \hat{B}&=(\widehat G+\lambda R)^{-1},&
T_\lambda&=B_\lambda C'W,
&\hat{T}&=\hat{B}\hat{C}'\hat{W},\\
M&=C'WSWC,&
\Sigma_\lambda&=T_\lambda S T_\lambda'=B_\lambda M B_\lambda,
&D_\lambda&=\operatorname{diag}(\Sigma_\lambda),
\end{align*}

We will be interested in the operator norm of the rescaled maps $D_\lambda^{-1/2}(\hat{T}-T_\lambda)$, $D_\lambda^{-1/2}(\hat{B}-B_\lambda)$ and $D_\lambda^{-1/2}T_\lambda$. These objects will be useful well bounding $$\lVert \operatorname{diag}(\boldsymbol{\Pi}^*_n)^{-1/2}(\hat{\theta}_{\lambda_n,n} - {\theta}_{\lambda_n,n}^*  )\rVert_\infty$$ in probability, which can then be coupled with Nazarov's inequality \citep{Nazarov2003,Chernozhukov2017Note} and Lemma \ref{lemma_decomp} in the Appendix to establish valid distributional approximations to our GMLM estimator uniformly in the class of semi-intervals.

In what follows, we use repeatedly that, by the definition of $\lVert \cdot \rVert_{2,\infty}$:
$\|Fx\|_\infty\le\|F\|_{2\to\infty}\|x\|_2$. A direct consequence of this fact is that for a map $T: \mathbb{R}^k \mapsto \mathbb{R}^l$:

$$\|FT\|_{2\to \infty} \leq \|F\|_{2\to \infty}\|T\|_{2}$$

Finally, we also define the auxiliary objects entering our rates.
\begin{align}
\gamma&=\lambda_{\min}(G^{-1/2}MG^{-1/2})>0,
&
\label{eq:gamma-rho}\\
\epsilon_C&=\|W^{1/2}(\hat{C}-C)G^{-1/2}\|_2,
&\epsilon_W&=\|W^{-1/2}(\hat{W}-W)W^{-1/2}\|_2,\notag\\
\epsilon&=2\epsilon_C+\epsilon_C^2+\epsilon_W(1+\epsilon_C)^2,
&\Phi&=\epsilon_C+\epsilon_W(1+\epsilon_C)
+\frac{\epsilon(1+\epsilon_C)(1+\epsilon_W)}{1-\epsilon}.
\label{eq:errors}
\end{align}
In the perturbation results we assume $\epsilon<1$, and that $\hat{C}$ and $\hat{W}$ have full rank whenever we set $\lambda = 0$. We also use $\preceq$ to denote the Lowener order, i.e. for two positive-semidefinite matrices of same dimension $P$ and $Q$, $P \preceq Q$ iff $Q-P$ is positive semidefinite.

\begin{lemma}[Standardized inverse perturbation]\label{lem:standardized_inv_diff}
For every $\lambda> 0$ and $\epsilon<1$,
\begin{equation}\label{eq:A-main}
\left\|D_\lambda^{-1/2}(\hat{B}-B_\lambda)\right\|_{2\to\infty}
\le \frac{\epsilon}{2\sqrt{\gamma(1-\epsilon)\underline{r}\lambda}}.
\end{equation}
\end{lemma}
\begin{proof}
Put
\[
U=W^{1/2}CG^{-1/2},\qquad
V=W^{1/2}(\hat{C}-C)G^{-1/2},\qquad
J=W^{-1/2}(\hat{W}-W)W^{-1/2}.
\]
By the definition of $G$, we have
\[
U'U=G^{-1/2}C'WC G^{-1/2}=I_K,
\]
and therefore $\|U\|_2=1$. Moreover,
$\|V\|_2=\epsilon_C$ and $\|J\|_2=\epsilon_W$. Notice that
\[
W^{1/2}\hat{C} G^{-1/2}=U+V,
\qquad
W^{-1/2}\hat{W} W^{-1/2}=I_L+J.
\]
Inserting these two identities into the definition of $\widehat G$
gives
\begin{align*}
G^{-1/2}\widehat G G^{-1/2}
&=G^{-1/2}\hat{C}'\hat{W}\hat{C} G^{-1/2}\\
&=(U+V)'(I_L+J)(U+V).
\end{align*}
Since $E=\widehat G-G$, put
$\Delta=G^{-1/2}EG^{-1/2}$. Then
\begin{align*}
\Delta
&=(U+V)'(I_L+J)(U+V)-I_K\\
&=U'V+V'U+V'V+(U+V)'J(U+V),
\end{align*}
where we used $U'U=I_K$. By the triangle inequality and
submultiplicativity of the spectral norm,
\begin{align*}
\|\Delta\|_2
&\le 2\|U\|_2\|V\|_2+\|V\|_2^2
  +\|U+V\|_2^2\|J\|_2\\
&\le 2\epsilon_C+\epsilon_C^2
  +\epsilon_W(1+\epsilon_C)^2
=\epsilon.
\end{align*}
Because $\Delta$ is symmetric, the spectral-norm bound implies
$-\epsilon I_K\preceq\Delta\preceq\epsilon I_K$. Hence
\[
(1-\epsilon)I_K
\preceq I_K+\Delta
=G^{-1/2}\widehat G G^{-1/2}
\preceq(1+\epsilon)I_K.
\]
which yields the relative
Loewner comparison
\begin{equation}\label{eq:gram-comparison}
(1-\epsilon)G\preceq\widehat G\preceq(1+\epsilon)G.
\end{equation}
In particular, when $\epsilon<1$ the estimated Gram matrix
is positive definite. Since $\lambda R\succeq
(1-\epsilon)\lambda R$ for $\lambda \geq 0$, we also obtain
\[
\widehat G+\lambda R\succeq
(1-\epsilon)(G+\lambda R).
\]
Inversion reverses the Loewner order, so
\begin{equation}\label{eq:inverse-comparison}
\widehat B_\lambda
\preceq(1-\epsilon)^{-1}B_\lambda,
\qquad\lambda\ge0.
\end{equation}

Next, the resolvent implies  that $\hat{B}-B_\lambda=-B_\lambda E\hat{B}$.
The key coordinatewise inequality follows from $M = G^{1/2}(G^{-1/2}MG^{-1/2})G^{1/2}\succeq\gamma G$:
\begin{align*}
\|D_\lambda^{-1/2}B_\lambda G^{1/2}\|_{2\to\infty}^2
&=\max_j\frac{e_j'B_\lambda G B_\lambda e_j}{(D_\lambda)_{jj}}\\
&\le\frac1\gamma\max_j
\frac{e_j'B_\lambda M B_\lambda e_j}{(D_\lambda)_{jj}}
=\gamma^{-1}.
\end{align*}
Therefore
\[
\|D_\lambda^{-1/2}(\hat{B}-B_\lambda)\|_{2\to\infty}
\le\gamma^{-1/2}\epsilon\|G^{1/2}\hat{B}\|_2.
\]
For $\lambda>0$, since $G\preceq(1-\epsilon)^{-1}\widehat G$,
\[
\|G^{1/2}\hat{B}\|_2^2
=\|\hat{B} G\hat{B}\|_2
\le\frac1{1-\epsilon}\|\hat{B}\widehat G\hat{B}\|_2\, .
\]

But, since $\hat{B}^{-1} - \lambda R = \hat{G}$, we have that $\hat{B}\widehat G\hat{B} = \hat{B} - \lambda \hat{B} R \hat{B} \preceq \hat{B} - \lambda \underline{r} \hat{B}^2$. But the spectral decomposition of $\hat{B} - \lambda \underline{r} \hat{B}^2$ then implies that:

\begin{align*}
\lVert \hat{B} - \lambda \underline{r} \hat{B}^2 \rVert_2^2 = \lambda_{\max}\left(\hat{B} - \lambda \underline{r} \hat{B}^2\right) = \max_{ j=1,\ldots, K} (\lambda_j(\hat{B}) - \lambda \underline{r}  \lambda_j(\hat{B})^2) =\\ =  \max_{ j=1,\ldots, K} \left(\frac{1}{4\lambda \underline{r}} - \lambda\underline{r} \left(\lambda_j(\hat{B}) -\frac{1}{2\lambda \underline{r}}\right)^2\right) \leq 
\frac{1}{4\lambda \underline{r}} \, .
\end{align*}

Combining the above yields the desired result.

\end{proof}

\begin{lemma}[Standardized estimator perturbation]\label{lem:standardized_diff_op}
Under the assumptions above, for every $\lambda\ge0$ and $\epsilon<1$,
\begin{align}
\|D_\lambda^{-1/2}(\hat{T}-T_\lambda)\|_{2\to\infty}
&\le\sqrt{\frac{\|W\|_2}{\gamma}}\,\Phi,
\label{eq:B-unwhite}\\
\|D_\lambda^{-1/2}(\hat{T}-T_\lambda)S^{1/2}\|_{2\to\infty}
&\le\sqrt{\frac{\|W^{1/2}SW^{1/2}\|_2}{\gamma}}\,\Phi.
\label{eq:B-white}
\end{align}
In particular, $\Phi=O(\epsilon_C+\epsilon_W)$ when the relative
errors converge to zero. Both bounds are uniform over
$\lambda\ge0$, including $\lambda=0$. 
\end{lemma}
\begin{proof}
Let $F=C'W$, $\widehat F=\hat{C}'\hat{W}$, and $E=\widehat G-G$.
By the resolvent identity,
\begin{equation}\label{eq:res-B}
\hat{T}-T_\lambda=B_\lambda\{(\widehat F-F)-E\hat{T}\}.
\end{equation}
With $U,V,J,\Delta$ as in the preceding proof,
\begin{align*}
G^{-1/2}(\widehat F-F)
&=[(U+V)'(I+J)-U']W^{1/2},\\
G^{-1/2}E\hat{T}
&=\Delta(G^{1/2}\hat{B} G^{1/2})(U+V)'(I+J)W^{1/2}.
\end{align*}
Since
\[
\|(U+V)'(I+J)-U'\|_2
\le\epsilon_C+\epsilon_W(1+\epsilon_C),
\qquad
\|G^{1/2}\hat{B} G^{1/2}\|_2\le(1-\epsilon)^{-1},
\]
we obtain
\[
\left\|G^{-1/2}\{(\widehat F-F)-E\hat{T}\}\right\|_2
\le\Phi\|W^{1/2}\|_2.
\]

Using \eqref{eq:res-B}, we may write
\begin{equation}
\lVert \hat{T}-T_\lambda\rVert_{2\to \infty}=\lVert D_\lambda^{-1/2}B_\lambda G^{1/2}\rVert_{2\to \infty} \lVert  G^{-1/2}\{(\widehat F-F)-E\hat{T}\} \rVert_{2}.
\end{equation}

But Lemma~\ref{lem:standardized_inv_diff} implies
$\|D_\lambda^{-1/2}B_\lambda G^{1/2}\|_{2\to\infty}
\le\gamma^{-1/2}$, thus yielding \eqref{eq:B-unwhite}.
For \eqref{eq:B-white}, retain the rightmost factor
$W^{1/2}S^{1/2}$ in the decomposition, whose norm is
$\sqrt{\|W^{1/2}SW^{1/2}\|_2}$. The argument does not use
$\lambda^{-1}$ and applies at $\lambda=0$. 
\end{proof}

\begin{lemma}[Standardized population operators bounds]\label{lem:standard_op}
For every $\lambda\ge0$,
\begin{equation}\label{eq:C-exact}
\|D_\lambda^{-1/2}T_\lambda S^{1/2}\|_{2\to\infty}
=\|D_\lambda^{-1/2}B_\lambda M^{1/2}\|_{2\to\infty}=1.
\end{equation}
Furthermore,
\begin{align}
\|D_\lambda^{-1/2}T_\lambda\|_{2\to\infty}
&\le\sqrt{\|W\|_2/\gamma},\label{eq:C-T}\\
\|D_\lambda^{-1/2}B_\lambda\|_{2\to\infty}
&\le\lambda_{\min}(M)^{-1/2}.\label{eq:C-B}
\end{align}
For $\lambda>0$, an alternative bound is
\begin{equation}\label{eq:C-B-lambda}
\|D_\lambda^{-1/2}B_\lambda\|_{2\to\infty}
\le (\lambda\underline{r}\sqrt{\operatorname{sde}(\Sigma_\lambda)})^{-1},
\end{equation}
where $\operatorname{sde}$ denotes the smallest diagonal entry of a square matrix. 
\end{lemma}
\begin{proof}
The identity $T_\lambda ST_\lambda'=B_\lambda M B_\lambda
=\Sigma_\lambda$ gives, for each $j$,
\begin{align*}
\|e_j'D_\lambda^{-1/2}T_\lambda S^{1/2}\|_2^2
&=\frac{(\Sigma_\lambda)_{jj}}{(D_\lambda)_{jj}}=1,\\
\|e_j'D_\lambda^{-1/2}B_\lambda M^{1/2}\|_2^2&=1.
\end{align*}
This proves \eqref{eq:C-exact}.
Put $U=W^{1/2}CG^{-1/2}$, so $U'U=I_K$. Then
\[
T_\lambda=B_\lambda G^{1/2}U'W^{1/2} \implies \lVert D_\lambda^{-1/2} T_\lambda \rVert_{2,\infty} \leq \|D_\lambda^{-1/2}B_\lambda G^{1/2}\|_{2\to\infty} \lVert U' W^{1/2}\rVert_{2} \leq \|D_\lambda^{-1/2}B_\lambda G^{1/2}\|_{2\to\infty} \sqrt{\lVert W \rVert_2} .
\]
But recall from the proof of Lemma \ref{lem:standardized_inv_diff} that the inequality $M\succeq\gamma G$ implies

\begin{equation*}
    \begin{aligned}
\|D_\lambda^{-1/2}B_\lambda G^{1/2}\|_{2\to\infty} \leq \max_{j=1\,\ldots, K} \sqrt{e_j' D_\lambda^{-1/2}B_\lambda G B_\lambda D_\lambda^{-1/2} e_j } \leq \frac{1}{\sqrt{\gamma}} \max_{j=1\,\ldots, K} \sqrt{e_j' D_\lambda^{-1/2}B_\lambda M B_\lambda D_\lambda^{-1/2} e_j }
=\gamma^{-1/2},        
    \end{aligned}
\end{equation*}
proving \eqref{eq:C-T}.
Next, factor
\[
D_\lambda^{-1/2}B_\lambda=
(D_\lambda^{-1/2}B_\lambda M^{1/2})M^{-1/2},
\]
which proves \eqref{eq:C-B}. Finally, for every $j$,
\[
\|e_j'D_\lambda^{-1/2}B_\lambda\|_2
\le\frac{\|B_\lambda\|_2}{\sqrt{(D_\lambda)_{jj}}}
\le\frac{1}{\lambda\underline{r}\sqrt{(D_\lambda)_{jj}}},
\]
establishing \eqref{eq:C-B-lambda}. 
\end{proof}

\subsubsection{Bounds on the spectral norm of standardized inverses}

In this section, we establish similar bounds as those obtained for the $\lVert \cdot \rVert_{2,\infty}$-norm in the preceding section, but for the spectral $\lVert \cdot \rVert_2$-norm.

Our first set of results depart from the observation that, if one replaces normalization by $D_\lambda^{-1/2}$ with normalization by the full covariance matrix $\Sigma_\lambda^{-1/2}$ in the quantities of interest, then similar rates hold for the spectral norm  in place of $\lVert \cdot \rVert_{2,\infty}$. To see this, we observe that the crucial step where a bound in $\lVert \cdot \rVert_{2,\infty}$ enters in the proof of Lemmas \ref{lem:standardized_inv_diff}, \ref{lem:standardized_diff_op} and \ref{lem:standard_op} lies in establishing that 

$$\|D_\lambda^{-1/2}B_\lambda G^{1/2}\|_{2\to\infty} \leq \gamma^{-1/2}\, . $$

But note that, similarly:

\begin{align*}
  \|\Sigma_\lambda^{-1/2}B_\lambda G^{1/2}\|_{2}^2 =  \|G^{1/2} B_\lambda \Sigma_\lambda^{-1/2}\|_{2}^2  =\sup_{ \lVert e \rVert \leq 1}e'\Sigma_\lambda^{-1/2}  B_\lambda G B_\lambda \Sigma_\lambda^{-1/2} e \overset{G \preceq \frac{1}{\gamma} M}{\leq} \\ \frac{1}{\gamma} \sup_{ \lVert e \rVert \leq 1}e'\Sigma_\lambda^{-1/2}  B_\lambda M B_\lambda \Sigma_\lambda^{-1/2} e  = \frac{1}{\gamma}\, ,   
\end{align*}
and thus, repeating the same steps of the proofs of Lemmas \ref{lem:standardized_inv_diff}, \ref{lem:standardized_diff_op} and \ref{lem:standard_op}  (using $\lVert FT\rVert_2 \leq \lVert F\rVert_2 \lVert T \rVert_2$ in place of $\lVert FT\rVert_{2\to \infty} \leq \lVert F\rVert_{2\to\infty} \lVert T \rVert_2$) establishes the following analog to the preceding results, summarized in the following Lemma:

\begin{lemma}
\label{lemma_spectral_bounds}

For every $\lambda > 0$:

    \begin{align}
\left\|\Sigma_\lambda^{-1/2}(\hat{B}-B_\lambda)\right\|_{2\to\infty}
\le \frac{\epsilon}{2\sqrt{\gamma(1-\epsilon)\underline{r}\lambda}}\, ,\\
\|\Sigma_\lambda^{-1/2}(\hat{T}-T_\lambda)\|_{2}
\le\sqrt{\frac{\|W\|_2}{\gamma}}\,\Phi,
\\
\|\Sigma_\lambda^{-1/2}(\hat{T}-T_\lambda)S^{1/2}\|_{2}
\le\sqrt{\frac{\|W^{1/2}SW^{1/2}\|_2}{\gamma}}\,\Phi\, , \\
\|\Sigma_\lambda^{-1/2}T_\lambda S^{1/2}\|_{2}
=\|\Sigma_\lambda^{-1/2}B_\lambda M^{1/2}\|_{2}=1\, , \\
\|\Sigma_\lambda^{-1/2}T_\lambda\|_{2}
\le\sqrt{\|W\|_2/\gamma}\, ,\\
\|\Sigma_\lambda^{-1/2}B_\lambda\|_{2}
\le\lambda_{\min}(M)^{-1/2}. \\
\|\Sigma_\lambda^{-1/2}B_\lambda\|_{2}
\le (\lambda\underline{r}\sqrt{\lambda_{\min}(\Sigma_\lambda)})^{-1}.
\end{align}

\end{lemma}

Our second result  establishes bounds for standardized versions of the quasi-projection $P_\lambda = C(C'WC+\lambda R)^{-1}C'W$ matrix. These are useful when establishing the properties of the specification (J-)test (e.g. Proposition \ref{proposition_j_test_main}).

\begin{lemma}[Bounds on regularized projection and residual operators]
\label{lem:projection-bounds}
Under the assumptions of the preceding lemma, let
\[
P_\lambda=CT_\lambda,\qquad
\hat{P}=\hat{C}\hat{T},\qquad
M_\lambda=I_L-P_\lambda,
\]
and put
\[
Q=S^{1/2}WS^{1/2},\qquad
\Psi=\epsilon_C+(1+\epsilon_C)\Phi.
\]
Then, for every $\lambda\geq0$,
\begin{equation}\label{eq:residual-bound}
\|S^{-1/2}M_\lambda S^{1/2}\|_2
\leq\sqrt{\kappa(Q)},
\end{equation}
where $\kappa(Q)=\lambda_{\max}(Q)/\lambda_{\min}(Q)$.
Moreover, whenever $\epsilon<1$,
\begin{equation}\label{eq:projection-perturbation}
\|S^{-1/2}(\hat{P}-P_\lambda)S^{1/2}\|_2
\leq\sqrt{\kappa(Q)}\,\Psi.
\end{equation}
In particular, both bounds are uniform over $\lambda\geq0$,
and $\Psi=O(\epsilon_C+\epsilon_W)$ as the relative
errors converge to zero.
\end{lemma}

\begin{proof}
Recall from the proof of Lemma~\ref{lem:standardized_inv_diff}
that $U=W^{1/2}CG^{-1/2}$ satisfies $U'U=I_K$.
Since $G+\lambda R\succeq G$, we have
\[
0\preceq G^{1/2}B_\lambda G^{1/2}\preceq I_K.
\]
Consequently,
\[
0\preceq W^{1/2}P_\lambda W^{-1/2}
=UG^{1/2}B_\lambda G^{1/2}U'
\preceq UU'\preceq I_L,
\]
which implies that
\[
\|W^{1/2}M_\lambda W^{-1/2}\|_2\leq1.
\]

To establish the second bound, recall from the proof of
Lemma~\ref{lem:standardized_diff_op} that
\[
\left\|
G^{-1/2}\{(\widehat F-F)-E\hat{T}\}W^{-1/2}
\right\|_2\leq\Phi.
\]
Combining this inequality with \eqref{eq:res-B} and
$\|G^{1/2}B_\lambda G^{1/2}\|_2\leq1$ gives
\[
\|G^{1/2}(\hat{T}-T_\lambda)W^{-1/2}\|_2
\leq\Phi.
\]
Moreover, since
\[
G^{1/2}T_\lambda W^{-1/2}
=G^{1/2}B_\lambda G^{1/2}U',
\]
we have $\|G^{1/2}T_\lambda W^{-1/2}\|_2\leq1$.
Thus, recalling the definition of $V$ in the proof of
Lemma~\ref{lem:standardized_inv_diff}, we obtain
\begin{align*}
&\|W^{1/2}(\hat{P}-P_\lambda)W^{-1/2}\|_2\\
&\quad=
\|VG^{1/2}T_\lambda W^{-1/2}
+(U+V)G^{1/2}(\hat{T}-T_\lambda)W^{-1/2}\|_2\\
&\quad\leq\epsilon_C+(1+\epsilon_C)\Phi
=\Psi.
\end{align*}

Finally, for any $A\in\mathbb{R}^{L\times L}$,
submultiplicativity of the spectral norm gives
\begin{align*}
\|S^{-1/2}AS^{1/2}\|_2
&\leq
\|S^{-1/2}W^{-1/2}\|_2
\|W^{1/2}AW^{-1/2}\|_2
\|W^{1/2}S^{1/2}\|_2\\
&=\sqrt{\kappa(Q)}
\|W^{1/2}AW^{-1/2}\|_2.
\end{align*}
Applying this inequality with $A=M_\lambda$ and
$A=\hat{P}-P_\lambda$ establishes
\eqref{eq:residual-bound} and
\eqref{eq:projection-perturbation}, respectively.
\end{proof}

The following two results are also used in the proof of the J-test, in order to control approximation error under the null:

\begin{lemma}[Bounds on regularized projection and residual operators]
\label{lem:projection-bounds}
Under the assumptions of the preceding lemmata, let
\[
P_\lambda=CT_\lambda,\qquad
\hat{P}=\hat{C}\hat{T},\qquad
M_\lambda=I_L-P_\lambda,
\]
and put
\begin{align*}
Q&=S^{1/2}WS^{1/2},\\
\Psi&=\epsilon_C+(1+\epsilon_C)\Phi,\\
\alpha_\lambda
&=\|G^{1/2}B_\lambda G^{1/2}\|_2
=\frac{1}{
1+\lambda\lambda_{\min}(G^{-1/2}RG^{-1/2})}
\leq1.
\end{align*}
Then, for every $\lambda\geq0$,
\begin{align}
\|W^{1/2}P_\lambda W^{-1/2}\|_2
&=\alpha_\lambda,
\label{eq:weighted-projection-bound}\\
\|W^{1/2}M_\lambda W^{-1/2}\|_2
&\leq1,
\label{eq:weighted-residual-bound}\\
\|S^{-1/2}M_\lambda S^{1/2}\|_2
&\leq\sqrt{\kappa(Q)},
\label{eq:residual-bound}
\end{align}
where $\kappa(Q)=\lambda_{\max}(Q)/\lambda_{\min}(Q)$.
Moreover, whenever $\epsilon<1$,
\begin{align}
\|W^{1/2}(\hat{P}-P_\lambda)W^{-1/2}\|_2
&\leq\alpha_\lambda\Psi,
\label{eq:weighted-projection-perturbation}\\
\|W^{1/2}(I_L-\hat{P})W^{-1/2}\|_2
&\leq1+\alpha_\lambda\Psi,
\label{eq:weighted-estimated-residual}\\
\|S^{-1/2}(\hat{P}-P_\lambda)S^{1/2}\|_2
&\leq\sqrt{\kappa(Q)}\,\alpha_\lambda\Psi.
\label{eq:projection-perturbation}
\end{align}
In particular, all bounds hold uniformly over $\lambda\geq0$,
and $\Psi=O(\epsilon_C+\epsilon_W)$ as the relative
errors converge to zero.
\end{lemma}

\begin{proof}
Recall from the proof of Lemma~\ref{lem:standardized_inv_diff}
that $U=W^{1/2}CG^{-1/2}$ satisfies $U'U=I_K$.
Notice that
\[
G^{1/2}B_\lambda G^{1/2}
=(I_K+\lambda G^{-1/2}RG^{-1/2})^{-1}.
\]
Consequently,
\[
0\preceq G^{1/2}B_\lambda G^{1/2}
\preceq\alpha_\lambda I_K\preceq I_K.
\]
It follows that
\[
0\preceq W^{1/2}P_\lambda W^{-1/2}
=UG^{1/2}B_\lambda G^{1/2}U'
\preceq\alpha_\lambda UU'\preceq I_L.
\]
Since $U'U=I_K$, we have
\[
\|W^{1/2}P_\lambda W^{-1/2}\|_2
=\|G^{1/2}B_\lambda G^{1/2}\|_2
=\alpha_\lambda.
\]
Moreover,
\[
0\preceq W^{1/2}M_\lambda W^{-1/2}
=I_L-UG^{1/2}B_\lambda G^{1/2}U'
\preceq I_L,
\]
which establishes \eqref{eq:weighted-projection-bound}
and \eqref{eq:weighted-residual-bound}.

To establish the perturbation bounds, recall from the proof of
Lemma~\ref{lem:standardized_diff_op} that
\[
\left\|
G^{-1/2}\{(\widehat F-F)-E\hat{T}\}W^{-1/2}
\right\|_2\leq\Phi.
\]
Combining this inequality with \eqref{eq:res-B} yields
\[
\|G^{1/2}(\hat{T}-T_\lambda)W^{-1/2}\|_2
\leq\alpha_\lambda\Phi.
\]
Moreover, since
\[
G^{1/2}T_\lambda W^{-1/2}
=G^{1/2}B_\lambda G^{1/2}U',
\]
we have
$\|G^{1/2}T_\lambda W^{-1/2}\|_2\leq\alpha_\lambda$.

Thus, recalling the definition of $V$ in the proof of
Lemma~\ref{lem:standardized_inv_diff}, and using the decomposition
\[
\hat{P}-P_\lambda
=(\hat{C}-C)T_\lambda+
\hat{C}(\hat{T}-T_\lambda),
\]
we obtain
\begin{align*}
&\|W^{1/2}(\hat{P}-P_\lambda)W^{-1/2}\|_2\\
&\quad=
\|VG^{1/2}T_\lambda W^{-1/2}
+(U+V)G^{1/2}(\hat{T}-T_\lambda)W^{-1/2}\|_2\\
&\quad\leq
\alpha_\lambda\epsilon_C
+(1+\epsilon_C)\alpha_\lambda\Phi
=\alpha_\lambda\Psi,
\end{align*}
establishing \eqref{eq:weighted-projection-perturbation}.
Moreover, since
$I_L-\hat{P}=M_\lambda-(\hat{P}-P_\lambda)$,
the triangle inequality and \eqref{eq:weighted-residual-bound}
give
\[
\|W^{1/2}(I_L-\hat{P})W^{-1/2}\|_2
\leq1+\alpha_\lambda\Psi,
\]
establishing \eqref{eq:weighted-estimated-residual}.

Finally, for any $A\in\mathbb{R}^{L\times L}$,
submultiplicativity of the spectral norm gives
\begin{align*}
\|S^{-1/2}AS^{1/2}\|_2
&\leq
\|S^{-1/2}W^{-1/2}\|_2
\|W^{1/2}AW^{-1/2}\|_2
\|W^{1/2}S^{1/2}\|_2\\
&=\sqrt{\kappa(Q)}
\|W^{1/2}AW^{-1/2}\|_2,
\end{align*}
where the last equality follows from
\[
\|S^{-1/2}W^{-1/2}\|_2^2=\|Q^{-1}\|_2,
\qquad
\|W^{1/2}S^{1/2}\|_2^2=\|Q\|_2.
\]
Applying this inequality with $A=M_\lambda$ and
$A=\hat{P}-P_\lambda$ establishes
\eqref{eq:residual-bound} and
\eqref{eq:projection-perturbation}, respectively.
\end{proof}

\begin{lemma}[Perturbation of the regularized projection of a vector]
\label{lem:projection-vector-perturbation}

Under the assumptions of the preceding lemmata, let
$q_L\in\mathbb{R}^L$ and $w_0\in\mathbb{R}^K$.
Define the population regularized projection coefficient
centered at $w_0$ and its associated residual by
\begin{align*}
\theta_{\lambda,w_0}
&=B_\lambda(C'Wq_L+\lambda Rw_0)
=w_0+T_\lambda(q_L-Cw_0),\\
r_{\lambda,w_0}
&=q_L-C\theta_{\lambda,w_0}
=M_\lambda(q_L-Cw_0).
\end{align*}
Moreover, put
\[
\mathcal E_\lambda
=(\hat{P}-P_\lambda)q_L
+(\hat{C}\hat{B}-CB_\lambda)\lambda Rw_0,
\]
and define the auxiliary quantities
\begin{align*}
\tau_{S,W}
&=\|S^{-1/2}W^{-1/2}\|_2
=\frac{1}{\sqrt{\lambda_{\min}(S^{1/2}WS^{1/2})}},\\
\zeta&=\epsilon_C+(1+\epsilon_C)\epsilon_W,
\end{align*}
with $\alpha_\lambda$ and $\Psi$ as defined in
Lemma~\ref{lem:projection-bounds}.

Then, for every $\lambda\geq0$ and $\epsilon<1$,
\begin{align}
&\|S^{-1/2}\mathcal E_\lambda\|_2
\notag\\
&\quad\leq\tau_{S,W}\Bigg[
(1+\alpha_\lambda\Psi)
\|W^{1/2}(\hat{C}-C)\theta_{\lambda,w_0}\|_2
\notag\\
&\qquad\qquad+
\frac{\alpha_\lambda(1+\epsilon_C)\zeta}{1-\epsilon}
\|W^{1/2}r_{\lambda,w_0}\|_2
\Bigg].
\label{eq:projection-vector-perturbation}
\end{align}
\end{lemma}

\begin{proof}
Let $F=C'W$, $\widehat F=\hat{C}'\hat{W}$, and define
\[
\hat{\theta}_{\lambda,w_0}
=\hat{B}(\widehat Fq_L+\lambda Rw_0).
\]
By construction,
\[
\mathcal E_\lambda
=\hat{C}\hat{\theta}_{\lambda,w_0}
-C\theta_{\lambda,w_0}.
\]
Moreover, the population first-order condition
\[
(G+\lambda R)\theta_{\lambda,w_0}
=Fq_L+\lambda Rw_0
\]
implies that
\[
Fr_{\lambda,w_0}
=\lambda R(\theta_{\lambda,w_0}-w_0).
\]
Consequently,
\begin{align*}
&\hat{\theta}_{\lambda,w_0}-\theta_{\lambda,w_0}\\
&\quad=
\hat{B}\Big[
\widehat Fq_L+\lambda Rw_0
-(\widehat G+\lambda R)\theta_{\lambda,w_0}
\Big]\\
&\quad=
\hat{B}\Big[
\widehat F(q_L-\hat{C}\theta_{\lambda,w_0})
-\lambda R(\theta_{\lambda,w_0}-w_0)
\Big]\\
&\quad=
\hat{B}\Big[
(\widehat F-F)r_{\lambda,w_0}
-\widehat F(\hat{C}-C)\theta_{\lambda,w_0}
\Big],
\end{align*}
where the last equality follows from the population
first-order condition.

Substituting this identity into
\[
\mathcal E_\lambda
=(\hat{C}-C)\theta_{\lambda,w_0}
+\hat{C}(\hat{\theta}_{\lambda,w_0}
-\theta_{\lambda,w_0}),
\]
and recalling that $\hat{P}=\hat{C}\hat{B}\widehat F$,
we obtain the exact decomposition
\begin{equation}
\label{eq:projection-vector-decomposition}
\begin{aligned}
\mathcal E_\lambda
={}&(I_L-\hat{P})(\hat{C}-C)\theta_{\lambda,w_0}\\
&+\hat{C}\hat{B}(\widehat F-F)r_{\lambda,w_0}.
\end{aligned}
\end{equation}

We now bound the operators entering
\eqref{eq:projection-vector-decomposition}.
First, Lemma~\ref{lem:projection-bounds} implies that
\[
\|W^{1/2}(I_L-\hat{P})W^{-1/2}\|_2
\leq1+\alpha_\lambda\Psi.
\]
Next, recalling the definitions of $U$, $V$ and $J$
in the proof of Lemma~\ref{lem:standardized_inv_diff},
we have
\[
G^{-1/2}(\widehat F-F)W^{-1/2}
=(U+V)'(I_L+J)-U'.
\]
Since $\|U\|_2=1$, $\|V\|_2=\epsilon_C$ and
$\|J\|_2=\epsilon_W$, it follows that
\begin{align*}
\|G^{-1/2}(\widehat F-F)W^{-1/2}\|_2
&\leq\|V\|_2+\|U+V\|_2\|J\|_2\\
&\leq\epsilon_C+(1+\epsilon_C)\epsilon_W
=\zeta.
\end{align*}
Furthermore, by the Loewner comparison
\eqref{eq:inverse-comparison},
\[
G^{1/2}\hat{B}G^{1/2}
\preceq
(1-\epsilon)^{-1}
G^{1/2}B_\lambda G^{1/2}.
\]
Consequently, using
$W^{1/2}\hat{C}G^{-1/2}=U+V$, we obtain
\begin{align*}
\|W^{1/2}\hat{C}\hat{B}G^{1/2}\|_2
&\leq
\|U+V\|_2
\|G^{1/2}\hat{B}G^{1/2}\|_2\\
&\leq
\frac{(1+\epsilon_C)\alpha_\lambda}{1-\epsilon}.
\end{align*}

Finally, premultiplying
\eqref{eq:projection-vector-decomposition}
by $S^{-1/2}$ and applying submultiplicativity
of the spectral norm gives
\begin{align*}
&\|S^{-1/2}\mathcal E_\lambda\|_2\\
&\quad\leq
\|S^{-1/2}W^{-1/2}\|_2
\Big[
\|W^{1/2}(I_L-\hat{P})W^{-1/2}\|_2
\|W^{1/2}(\hat{C}-C)\theta_{\lambda,w_0}\|_2\\
&\qquad\qquad+
\|W^{1/2}\hat{C}\hat{B}G^{1/2}\|_2
\|G^{-1/2}(\widehat F-F)W^{-1/2}\|_2
\|W^{1/2}r_{\lambda,w_0}\|_2
\Big]\\
&\quad\leq
\tau_{S,W}\Bigg[
(1+\alpha_\lambda\Psi)
\|W^{1/2}(\hat{C}-C)\theta_{\lambda,w_0}\|_2\\
&\qquad\qquad+
\frac{\alpha_\lambda(1+\epsilon_C)\zeta}{1-\epsilon}
\|W^{1/2}r_{\lambda,w_0}\|_2
\Bigg],
\end{align*}
which establishes \eqref{eq:projection-vector-perturbation}.
\end{proof}

Our final result in this section provides a bound on the spectral norm of a unstandardized version of the population analog of the inverse map used in the construction of the GMLM estimator in the main text. This result exploits the special structure of singular values to provide a bound that depends on the smallest positive eigenvalue of a Gram matrix, thus allowing for rank deficient designs.

\begin{lemma}[Operator norm of a weighted regularized inverse]
\label{lemma_regularization_inv}

Let $Z\in\mathbb{R}^{n\times p}$ be an arbitrary
matrix, $\Omega\in\mathbb{R}^{n\times n}$ be
symmetric positive semidefinite, and
$R\in\mathbb{R}^{p\times p}$ be symmetric
positive definite. Define
\[
\underline r=\lambda_{\min}(R)>0,
\qquad
\Gamma=Z'\Omega Z,
\qquad
\widetilde\Gamma
=R^{-1/2}\Gamma R^{-1/2}.
\]

For $\lambda>0$, consider the linear map
\[
\mathcal T_\lambda
=(\Gamma+\lambda R)^{-1}Z'\Omega.
\]
For $\lambda=0$, define its limiting counterpart by
\[
\mathcal T_0
=R^{-1/2}\widetilde\Gamma^\dagger
R^{-1/2}Z'\Omega,
\]
where $\widetilde\Gamma^\dagger$ denotes the
Moore--Penrose pseudoinverse of
$\widetilde\Gamma$.

Suppose that $\Gamma\neq0$, and let
\[
\mu_+
=\lambda_{\min}^+(\widetilde\Gamma)>0
\]
denote the smallest strictly positive eigenvalue
of $\widetilde\Gamma$. Then, for every
$\lambda\geq0$,
\begin{equation}\label{eq:weighted-inverse-bound}
\|\mathcal T_\lambda\|_2
\leq
\sqrt{\frac{\|\Omega\|_2}{\underline r}}
\min\left\{
\frac{1}{2\sqrt{\lambda}},
\frac{1}{\sqrt{\mu_+}}
\right\},
\end{equation}
where the first term is interpreted as $+\infty$
when $\lambda=0$.

If $\Gamma=0$, then $\mathcal T_\lambda=0$
for every $\lambda\geq0$.

In particular, no full-column-rank assumption
on $Z$, nor positive definiteness of $\Omega$,
is required. Furthermore,
$\mathcal T_0=\lim_{\lambda\downarrow0}
\mathcal T_\lambda$.
\end{lemma}

\begin{proof}
Since $R$ is positive definite, we may write
\[
\Gamma+\lambda R
=
R^{1/2}(\widetilde\Gamma+\lambda I_p)R^{1/2}.
\]
Let
\[
X=\Omega^{1/2}ZR^{-1/2}.
\]
By construction,
\[
X'X=\widetilde\Gamma,
\qquad
R^{-1/2}Z'\Omega=X'\Omega^{1/2}.
\]
Consequently, for every $\lambda>0$,
\begin{align*}
\mathcal T_\lambda
&=(\Gamma+\lambda R)^{-1}Z'\Omega\\
&=R^{-1/2}(\widetilde\Gamma+\lambda I_p)^{-1}
R^{-1/2}Z'\Omega\\
&=R^{-1/2}(X'X+\lambda I_p)^{-1}
X'\Omega^{1/2}.
\end{align*}

If $\Gamma=0$, then $X'X=0$, implying
$X=0$. Since
$Z'\Omega=R^{1/2}X'\Omega^{1/2}$,
we also have $Z'\Omega=0$. Hence
$\mathcal T_\lambda=0$ for every
$\lambda\geq0$.

Suppose henceforth that $\Gamma\neq0$,
and let $r=\operatorname{rank}(\Gamma)\geq1$.
Consider a compact singular value
decomposition of $X$:
\[
X=U_r\operatorname{diag}(s_1,\ldots,s_r)V_r',
\]
where $U_r'U_r=V_r'V_r=I_r$ and
$s_1,\ldots,s_r>0$ are the strictly
positive singular values of $X$.

Substituting this decomposition into the
expression for $\mathcal T_\lambda$ gives,
for $\lambda>0$,
\[
\mathcal T_\lambda
=
R^{-1/2}V_r
\operatorname{diag}\left(
\frac{s_1}{s_1^2+\lambda},
\ldots,
\frac{s_r}{s_r^2+\lambda}
\right)U_r'\Omega^{1/2}.
\]

At $\lambda=0$, the Moore--Penrose
pseudoinverse satisfies
\[
\widetilde\Gamma^\dagger
=
V_r\operatorname{diag}
(s_1^{-2},\ldots,s_r^{-2})V_r'.
\]
Therefore,
\[
\mathcal T_0
=
R^{-1/2}V_r
\operatorname{diag}
(s_1^{-1},\ldots,s_r^{-1})
U_r'\Omega^{1/2}.
\]

Thus, the representation
\begin{equation}\label{eq:weighted-inverse-svd}
\mathcal T_\lambda
=
R^{-1/2}V_r
\operatorname{diag}\left(
\frac{s_1}{s_1^2+\lambda},
\ldots,
\frac{s_r}{s_r^2+\lambda}
\right)U_r'\Omega^{1/2}
\end{equation}
holds for every $\lambda\geq0$,
including $\lambda=0$. In particular,
it shows that
\[
\mathcal T_0
=\lim_{\lambda\downarrow0}\mathcal T_\lambda.
\]

By submultiplicativity of the spectral norm,
and since the columns of $U_r$ and $V_r$
are orthonormal,
\[
\|\mathcal T_\lambda\|_2
\leq
\sqrt{\frac{\|\Omega\|_2}{\underline r}}
\max_{1\leq j\leq r}
\frac{s_j}{s_j^2+\lambda}.
\]

For $\lambda>0$, the arithmetic-geometric
mean inequality gives
\[
s_j^2+\lambda\geq2s_j\sqrt{\lambda},
\]
so that
\[
\frac{s_j}{s_j^2+\lambda}
\leq\frac{1}{2\sqrt{\lambda}}.
\]

On the other hand, the strictly positive
eigenvalues of $\widetilde\Gamma=X'X$
are $s_1^2,\ldots,s_r^2$. Consequently,
\[
\mu_+=\min_{1\leq j\leq r}s_j^2>0,
\]
and, for every $\lambda\geq0$,
\[
\frac{s_j}{s_j^2+\lambda}
\leq\frac{1}{s_j}
\leq\frac{1}{\sqrt{\mu_+}}.
\]

Combining the two inequalities establishes
\eqref{eq:weighted-inverse-bound}.
\end{proof}

\subsubsection{Covariance bounds for weighted Brownian-bridge L-moments}
\label{app:weighted-bridge}

This section provides primitive conditions under which the covariance matrix of the
first $L$ L-moments of a Brownian-bridge-type process is well conditioned at a
polynomial rate. We also study the effect of premultiplying the L-moment
approximation error by the inverse square root of this covariance matrix. These results are important when deriving our rates of approximation for the GMLM estimator that targets empirical quantiles. We first consider a standard
Brownian bridge and subsequently allow for a nonconstant multiplicative term.

Let $\mathsf L_j$ be the Legendre polynomial of degree $j$ on $[-1,1]$,
normalized by $\mathsf L_j(1)=1$, and write\footnote{For easiness of computation, in this section the shifted normalized Legendre polynomials are indexed by $P_0, P_1,\ldots$, instead of the indexing $P_1, P_2, \ldots $ adopted in the main text.}
\[
P_j(u)=\sqrt{2j+1}\,\mathsf L_j(2u-1),\qquad j=0,1,\ldots.
\]
Thus $\{P_j\}_{j\geq0}$ are orthonormal in $L^2[0,1]$, and the polynomials
$P_0,\ldots,P_{m}$ span the space $\mathcal{P}_m$ of polynomials of degree at
most $m$. For an integer $L\geq1$, consider the $L\times L$ matrix
\begin{equation}\label{eq:A-definition}
(A_L)_{jk}=\int_0^1\int_0^1P_j(u)\mathcal{B}(u,v)P_k(v)\,du\,dv,
\quad 0\leq j,k<L,\qquad
\mathcal{B}(u,v)=\min\{u,v\}-uv.
\end{equation}

For a measurable and bounded function $e:[0,1]\to\mathbb{R}$, define its first $L$
Legendre coefficients by
\begin{equation}\label{eq:H-definition}
H_L(e)=\left(\int_0^1e(u)P_0(u)\,du, \int_0^1e(u)P_1(u)\,du, \ldots , \int_0^1e(u)P_{L-1}(u)\,du\right)'\,.
\end{equation}

We reserve $\|\cdot\|$ for Euclidean and spectral norms, write
$\|f\|_{L^2}=(\int_0^1|f(u)|^2du)^{1/2}$, and denote by
$\|f\|_\infty$ the essential supremum norm on $[0,1]$.

We begin with an identity for the Brownian-bridge covariance. Given
$f\in L^2[0,1]$, put $F_f(u)=\int_0^u f(v)\,dv$ and
$\overline F_f=\int_0^1F_f(u)\,du$. Since
\[
\mathcal{B}(u,v)=\int_0^1\bigl(\mathbf 1\{t\leq u\}-u\bigr)
\bigl(\mathbf 1\{t\leq v\}-v\bigr)\,dt,
\]
Fubini's theorem gives
\begin{equation}\label{eq:bridge-primitive}
\int_0^1\int_0^1f(u)\mathcal{B}(u,v)g(v)\,du\,dv
=\int_0^1\bigl(F_f(t)-\overline F_f\bigr)
\bigl(F_g(t)-\overline F_g\bigr)\,dt.
\end{equation}
In particular, if $f=\sum_{j=0}^{L-1}x_jP_j$, then
$x'A_Lx=\|F_f-\overline F_f\|_{L^2}^2$. Since $f$ is a polynomial,
this quantity is strictly positive whenever $x\ne0$.

In what follows, we shall rely on the following two facts about (shifted) Legendre polynomials:

\begin{fact}
\label{eq:weighted-derivative}
$\int_0^1u(1-u)P_m'(u)P_k'(u)\,du
=m(m+1)\mathbf 1\{m=k\}$.
\end{fact}
\begin{proof}
 Equation 12.110 of \citet{ArfkenWeber2005} yields that:
$$\int_{-1}^1 L'_m(z) L_k'(z)dz =\frac{2(m+1)m}{2m+1}\mathbf{1}\{m=k\}\, .$$
and using the change of variables $u=\frac{1}{2}(z+1)$ establishes \eqref{eq:weighted-derivative}. 
\end{proof}

\begin{fact}
\label{eq:derivative-L2}
$\|P_m'\|_{L^2}^2=2m(m+1)(2m+1),\qquad
\sum_{m=1}^L\|P_m'\|_{L^2}^2=L(L+1)^2(L+2)$.
\end{fact}
\begin{proof}
    The change of variables formula implies that:

$$\int_0^1 P'_m(u)^2du = P_m P'_m\Big|_{0}^1 - \int_0^1 P_m(u) P''_m(u) du\, .$$
since $P''_m(u)$ is a polynomial of degree at most $m-2$, we have that $\int_0^1 P_m(u) P''_m(u) du = 0$ by the Gramm-Schmidt orthogonalization process that defines Legendre polynomials (see e.g. Section 3.7.2 of \citet{kreyszig1978introductory}). The discussion after equation (2b) and (2c) in page 177 of \citet{kreyszig1978introductory}  establishes that $L_m(1)=1$ and $L_m(-1)=(-1)^m$, and equation (5) in page 180 of the same reference further allow us to deduce that $L'_m(1)  = \frac{m(m+1)}{2}$ and $L'_m(-1)= \frac{m(m+1)(-1)^{m+1}}{2}$. We thus have that $\int_0^1P'_m(u)^2 du = P_m(1)P_m'(1) - P_m(0)P'_m(0) = 2(2m+1)^2(L_m(1)L_m'(1)-L_m(-1)L'_m(1)) = 2m(2m+1)^2(m+1)$, from which the summation result then follows. 
\end{proof}

The first result establishes the polynomial rate of the minimum
eigenvalue of $A_L$. The lower bound is explicit, and the matching
upper bound shows that its dependence on $L$ cannot be improved.

\begin{lemma}\label{lem:min_eig_bridge}
For every $L\geq1$,
\begin{equation}\label{eq:A-lower}
\lambda_{\min}(A_L)\geq\frac1{L(L+1)^2(L+2)}.
\end{equation}
Moreover, for $L\geq4$,
\begin{equation}\label{eq:A-upper}
\lambda_{\min}(A_L)\leq\frac{50}{L^4}.
\end{equation}
\end{lemma}
\begin{proof}
Fix $x\in\mathbb{R}^L$ and let $f=\sum_{j=0}^{L-1}x_jP_j$.
The centered primitive $F_f-\overline F_f$ belongs to $\mathcal{P}_L$,
has zero mean, and can thus be written as
$p=\sum_{m=1}^Lb_mP_m$, with $p' = (F_f-\bar{F}_f) = f$. By \eqref{eq:bridge-primitive},
$x'A_Lx=\|p\|_{L^2}^2$, whereas
$\|x\|^2=\|f\|_{L^2}^2=\|p'\|_{L^2}^2$. Cauchy--Schwarz
applied to the expansion of $p'$ and \eqref{eq:derivative-L2} imply
\[
\|p'\|_{L^2}^2
\leq\left(\sum_{m=1}^Lb_m^2\right)
\left(\sum_{m=1}^L\|P_m'\|_{L^2}^2\right)
=L(L+1)^2(L+2)\|p\|_{L^2}^2 \implies \frac{x A_L x}{\lVert x \rVert_2^2} \geq \frac{1}{L(L+1)^2(L+2)}
\]
Taking the infimum over $x$ proves \eqref{eq:A-lower}.

To establish the reverse bound, we first note that, for $m>j\geq0$,
polynomial orthogonality and integration by parts give
\[
\int_0^1P_m'(u)P_j(u)\,du
=[P_mP_j]_0^1
=\sqrt{(2m+1)(2j+1)}\bigl(1-(-1)^{m+j}\bigr).
\]
As $P_m'$ has degree $m-1$, its expansion in the orthonormal
Legendre basis is therefore
\[
P_m'=2\sqrt{2m+1}
\sum_{\substack{0\leq j<m\\m-j\ \mathrm{odd}}}
\sqrt{2j+1}\,P_j.
\]
It follows by orthonormality that, when $m,k$ have the same parity,
\begin{equation}\label{eq:derivative-cross}
\int_0^1P_m'(u)P_k'(u)\,du
=2\sqrt{(2m+1)(2k+1)}\,r(r+1),
\qquad r=\min\{m,k\},
\end{equation}
and the integral vanishes when their parities differ.

For $L\geq4$, choose a subset $I_L$ of one parity among
$\{\lceil L/2\rceil,\ldots,L\}$ with at least $L/4$ elements,
and put
\[
Q_L(u)=\sum_{m\in I_L}\sqrt{2m+1}\,P_m(u),
\qquad f_L=Q_L'\in\mathcal{P}_{L-1}.
\]
Orthonormality gives $\|Q_L\|_{L^2}^2\leq(L+1)^2$.
By \eqref{eq:derivative-cross}, every term in the expansion of
$\|Q_L'\|_{L^2}^2$ is nonnegative. Since $m,k\geq L/2$
for $m,k\in I_L$, each term is at least $L^4/2$, so
\[
\|Q_L'\|_{L^2}^2\geq\frac{L^4}{2}|I_L|^2
\geq\frac{L^6}{32}.
\]
The centered primitive of $f_L$ is $Q_L-\int_0^1Q_L$.
Hence \eqref{eq:bridge-primitive} gives
\[
\frac{\langle f_L,\mathsf T f_L\rangle}{\|f_L\|_{L^2}^2}
=\frac{\|Q_L-\int_0^1Q_L\|_{L^2}^2}{\|Q_L'\|_{L^2}^2}
\leq\frac{32(L+1)^2}{L^6}\leq\frac{50}{L^4},
\]
where $\mathsf T f(u)=\int_0^1\mathcal{B}(u,v)f(v)\,dv$.
Since $f_L$ belongs to $\mathcal{P}_{L-1}$, the left-hand side is
an admissible lower bound for $\lambda_{\min}(A_L)$, proving \eqref{eq:A-upper}.
\end{proof}

We next extend the preceding result to a process with a
multiplicatively separable covariance kernel. Let $q$ be absolutely
continuous on $[0,1]$ and assume that, for constants $q_-,q_+,d_q$,
\begin{equation}\label{eq:q-assumptions}
0<q_-\leq q(u)\leq q_+<\infty,\qquad
|q'(u)|\leq d_q<\infty\quad\text{for almost every }u\in[0,1].
\end{equation}
Define the covariance matrix
\begin{equation}\label{eq:weighted-A-definition}
\bigl(\widetilde A_L(q)\bigr)_{jk}
=\int_0^1\int_0^1P_j(u)q(u)\mathcal{B}(u,v)q(v)P_k(v)\,du\,dv,
\quad 0\leq j,k<L.
\end{equation}
The next lemma provides a comparison in the Loewner order. The
regularity restriction on $q$ is used to make the comparison
independent of $L$.

\begin{lemma}\label{lem:min_eig_weighted_bridge}
Let \eqref{eq:q-assumptions} hold, and put
\begin{equation}\label{eq:q-constants}
a_q=\left(\frac1{q_-}+\frac{d_q}{\pi q_-^2}\right)^{-2},
\qquad b_q=\left(q_++\frac{d_q}{\pi}\right)^2.
\end{equation}
For every $L\geq1$,
\begin{equation}\label{eq:Loewner}
a_q A_L\preceq\widetilde A_L(q)\preceq b_q A_L.
\end{equation}
Consequently,
\begin{equation}\label{eq:weighted-eigen-lower}
\lambda_{\min}\bigl(\widetilde A_L(q)\bigr)
\geq\frac{a_q}{L(L+1)^2(L+2)},
\end{equation}
and, for $L\geq4$,
\begin{equation}\label{eq:weighted-eigen-upper}
\lambda_{\min}\bigl(\widetilde A_L(q)\bigr)
\leq\frac{50b_q}{L^4}.
\end{equation}
In particular,
$\lambda_{\min}(\widetilde A_L(q)) \sim L^{-4}$ as $L$ diverges.
\end{lemma}
\begin{proof}
Let $H_0^1(0,1)$ denote the space of absolutely continuous
functions $h$ such that $h(0)=h(1)=0$ and $h'\in L^2[0,1]$.
For $f\in L^2[0,1]$, define
\[
\|f\|_{-1}=
\sup_{\substack{h\in H_0^1(0,1)\\ \|h'\|_{L^2}\leq1}}
\left|\int_0^1f(u)h(u)\,du\right|.
\]
By integration by parts, $\int_0^1fh=-\int_0^1(F_f-\overline F_f)h'$.
Moreover, the derivatives of functions in $H_0^1(0,1)$ range over
all mean-zero functions in $L^2[0,1]$, since for any $g \in L^2[0,1]$ such that $\int_0^1 g(u) du = 0$,
$h(u)=\int_0^u g(v)\,dv$ has zero boundary values and thus $h \in H_0^1(0,1)$.
It thus follows by Cauchy-Schwarz that:
\begin{equation}\label{eq:negative-one}
\|f\|_{-1}=\|F_f-\overline F_f\|_{L^2} \implies 
\|f\|_{-1}^2=\int_0^1\int_0^1f(u)\mathcal{B}(u,v)f(v)\,du\,dv.
\end{equation}

Next, by the Poincaré-Wirtinger inequality \citep{payne1960optimal}:
\begin{equation}\label{eq:Poincare}
\|h\|_{L^2}\leq\pi^{-1}\|h'\|_{L^2},
\qquad \forall h\in H_0^1(0,1).
\end{equation}

By the product rule, \eqref{eq:q-assumptions}, and \eqref{eq:Poincare},
\begin{align*}
\|(qh)'\|_{L^2}
&\leq q_+\|h'\|_{L^2}+d_q\|h\|_{L^2}
\leq\sqrt{b_q}\,\|h'\|_{L^2},\\
\|(h/q)'\|_{L^2}
&\leq q_-^{-1}\|h'\|_{L^2}+d_qq_-^{-2}\|h\|_{L^2}
\leq a_q^{-1/2}\|h'\|_{L^2}.
\end{align*}
Multiplication by either $q$ or $1/q$ preserves the zero boundary
conditions. Thus, by integration by parts, Cauchy-Schwarz and \eqref{eq:negative-one}:
\begin{align*}
\|qf\|_{-1}&=\sup_{\|h'\|_{L^2}\leq1}|\langle f,qh\rangle| = \sup_{\|h'\|_{L^2}\leq1}|\langle F_f-\bar{F}_f,(qh)'\rangle| 
\leq\sqrt{b_q}\,\|f\|_{-1},\\
\|f\|_{-1}&=\sup_{\|h'\|_{L^2}\leq1}|\langle qf,h/q\rangle|
\leq a_q^{-1/2}\|qf\|_{-1}.
\end{align*}
For $x\in\mathbb{R}^L$, put $f_x=\sum_{j=0}^{L-1}x_jP_j$.
The identities \eqref{eq:negative-one}, \eqref{eq:A-definition},
and \eqref{eq:weighted-A-definition} give
\[
x'A_Lx=\|f_x\|_{-1}^2,\qquad
x'\widetilde A_L(q)x=\|qf_x\|_{-1}^2.
\]
The two-sided norm comparison proves \eqref{eq:Loewner} for
all $x$. The eigenvalue bounds then follow from Lemma~\ref{lem:min_eig_bridge}.
\end{proof}

Next, we establish an upper bound on the effect of standardization by
$\widetilde A_L(q)^{-1/2}$ on the Euclidean norm of a vector $H_L(e) = (\int_0^1P_l(u) h(u)du)_{l=1}^L$, when the norm $\lVert h \rVert_\infty$ is known. This result is used when establishing the rate of distributional approximation of the optimally weighted GMLM estimator. 

\begin{lemma}\label{lem:weighted-error}
Suppose \eqref{eq:q-assumptions} holds and let $H_L(e)$ be defined by
\eqref{eq:H-definition}. For every bounded measurable $e$ and $L\geq1$,
\begin{equation}\label{eq:main-error-bound}
\|\widetilde A_L(q)^{-1/2}H_L(e)\|
\leq\left(\frac1{q_-}+\frac{d_q}{\pi q_-^2}\right)
\left[\sqrt{2L(L+2)}
+2\sqrt{L(L+1)\log(L+1)}\right]\|e\|_\infty.
\end{equation}
Consequently, if $L=L_n$ and $q=q_n$ obey uniform bounds in
\eqref{eq:q-assumptions}, and $\|e_n\|_\infty=O(\nu_n)$,
then
\begin{equation}\label{eq:main-error-rate}
\|\widetilde A_{L_n}(q_n)^{-1/2}H_{L_n}(e_n)\|
=O\bigl(L_n\sqrt{\log(eL_n)}\,\nu_n\bigr).
\end{equation}
The assertion also holds with $O_{\mathbb{P}}$ in place of $O$ when $e_n$
is random. The order $L\sqrt{\log L}$ cannot be improved
uniformly over bounded $e$ and functions $q$ satisfying the
stated restrictions.
\end{lemma}
\begin{proof}
Since \eqref{eq:Loewner} holds between positive-definite
matrices, inversion reverses the Loewner order and gives
\[
\widetilde A_L(q)^{-1}\preceq a_q^{-1}A_L^{-1}.
\]
In particular,
\begin{equation}\label{eq:transfer-H}
\|\widetilde A_L(q)^{-1/2}H_L(e)\|
\leq a_q^{-1/2}\|A_L^{-1/2}H_L(e)\|.
\end{equation}
We now bound the right-hand side directly, without invoking
additional results on $A_L$.

For any positive-definite matrix $A$ and any vector $z$, the
Cauchy--Schwarz inequality (with equality for $x=A^{-1}z$)
gives
\[
\|A^{-1/2}z\|=\sup_{x\ne0}\frac{|x'z|}{\sqrt{x'Ax}}.
\]
Applying this identity with $A=A_L$ and using
\eqref{eq:bridge-primitive}, we obtain
\begin{align}
\|A_L^{-1/2}H_L(e)\|
&=\sup_{\substack{f\in\mathcal{P}_{L-1}\\f\ne0}}
\frac{|\int_0^1e(u)f(u)\,du|}{\|F_f-\overline F_f\|_{L^2}}\notag\\
&=\sup_{\substack{p\in\mathcal{P}_L,\ \int_0^1p=0\\p\ne0}}
\frac{|\int_0^1e(u)p'(u)\,du|}{\|p\|_{L^2}}
\label{eq:variational-error}\\
&\leq\|e\|_\infty
\sup_{\substack{p\in\mathcal{P}_L,\ \int_0^1p=0\\\|p\|_{L^2}=1}}
\int_0^1|p'(u)|\,du.\notag
\end{align}
The second equality uses the one-to-one correspondence between
$f\in\mathcal{P}_{L-1}$ and its centered antiderivative $p\in\mathcal{P}_L$.

Consider $p=\sum_{m=1}^Lb_mP_m$ with
$\|p\|_{L^2}^2=\sum_{m=1}^Lb_m^2=1$. By
Fact \ref{eq:weighted-derivative},
\begin{equation}\label{eq:weighted-polynomial-control}
\int_0^1u(1-u)|p'(u)|^2\,du
=\sum_{m=1}^Lm(m+1)b_m^2\leq L(L+1).
\end{equation}
Also, Cauchy--Schwarz applied pointwise to the expansion of $p'$
and Fact \ref{eq:derivative-L2} give
\begin{equation}\label{eq:ordinary-polynomial-control}
\|p'\|_{L^2}^2\leq\sum_{m=1}^L\|P_m'\|_{L^2}^2
=L(L+1)^2(L+2).
\end{equation}
Put $\delta=(L+1)^{-2}$. Cauchy--Schwarz with weights
$u(1-u)$ on $[\delta,1-\delta]$ yields
\begin{align*}
\int_\delta^{1-\delta}|p'(u)|\,du
&\leq\sqrt{L(L+1)}
\left(\int_\delta^{1-\delta}\frac{du}{u(1-u)}\right)^{1/2}\\
&=\sqrt{2L(L+1)\log\frac{1-\delta}{\delta}}
\leq2\sqrt{L(L+1)\log(L+1)}.
\end{align*}
The two endpoint intervals have total length $2\delta$.
By \eqref{eq:ordinary-polynomial-control},
\[
\int_{[0,\delta]\cup[1-\delta,1]}|p'(u)|\,du
\leq\sqrt{2\delta}\,\|p'\|_{L^2}
\leq\sqrt{2L(L+2)}.
\]
Combining these estimates with \eqref{eq:variational-error}
and \eqref{eq:transfer-H} proves \eqref{eq:main-error-bound}.
The rate in \eqref{eq:main-error-rate} follows immediately.

To show that the order cannot be improved uniformly for bounded
$e$, we first establish the corresponding lower bound for $A_L$.
Let $U_L$ be the Chebyshev polynomial of
the second kind, defined by
\[
U_L(\cos\theta)=\frac{\sin((L+1)\theta)}{\sin\theta},
\quad 0<\theta<\pi,
\]
and put $r_L(u)=U_L(2u-1)$. The recurrence
$U_{L+1}(x)=2xU_L(x)-U_{L-1}(x)$, with
$U_0=1$ and $U_1=2x$, shows that $r_L\in\mathcal{P}_L$.
Changing variables $2u-1=\cos\theta$ gives
\[
\|r_L\|_{L^2}^2
=\frac12\int_0^\pi\frac{\sin^2((L+1)\theta)}{\sin\theta}\,d\theta
\leq C\log(eL).
\]
Here we use $|\sin((L+1)\theta)|\leq(L+1)\theta$ near
$\theta=0$, the analogous inequality near $\pi$, and
$\sin\theta\geq2\theta/\pi$ on $[0,\pi/2]$.
Writing $N=L+1$ and differentiating $U_L(\cos\theta)$, we also obtain
\begin{align*}
\int_0^1|r_L'(u)|\,du
&=\int_0^\pi\left|\frac{d}{d\theta}
\frac{\sin(N\theta)}{\sin\theta}\right|\,d\theta\\
&\geq N\int_{10/N}^{1}\frac{|\cos(N\theta)|}{\theta}\,d\theta
-C\int_{10/N}^{1}\frac{d\theta}{\theta^2}
\geq cN\log N-C'N.
\end{align*}
For the last inequality, partition $[10,N]$ into periods of
$|\cos t|$ and use that the integral of $|\cos t|$ over each
period equals $2$, so $\int_{10}^N|\cos t|t^{-1}dt\geq c\log N$.
Hence $\int_0^1|r_L'|\geq c'L\log L$ for large $L$.
Subtracting the mean from $r_L$ does not change its derivative
and cannot increase its $L^2$ norm. The variational identity
\eqref{eq:variational-error}, together with the choice
$e(u)=\operatorname{sgn}(r_L'(u))$, therefore shows
\[
\sup_{\|e\|_\infty\leq1}\|A_L^{-1/2}H_L(e)\|
\geq c''L\sqrt{\log L}.
\]
Finally, the upper comparison in \eqref{eq:Loewner} implies
$\widetilde A_L(q)^{-1}\succeq b_q^{-1}A_L^{-1}$ and, hence,
\[
\sup_{\|e\|_\infty\leq1}
\|\widetilde A_L(q)^{-1/2}H_L(e)\|
\geq b_q^{-1/2}c''L\sqrt{\log L}.
\]
Since $b_q$ is uniformly bounded under the stated restrictions,
this establishes the asserted sharpness for each admissible $q$.
\end{proof}

Finally, we provide a bound on the difference between inverse covariance
matrices, $\tilde{A}_L(q)$ and   $\tilde{A}_L(h)$, measured relatively to the covariance matrix of the first
process. This bound is useful in establishing the rate $s_n$ of estimation of the weighting matrix that appears in Assumption \ref{ass_matrix}, when a feasible estimator of the optimal weights (for the case where $\hat{Q}_n$ are empirical quantiles of a random sample) is adopted. 

\begin{lemma}\label{lem:relative-covariance}
Let $q$ and $h$ satisfy \eqref{eq:q-assumptions}, possibly with
different constants, and define
\[
\delta(q,h)
=
\left\|\frac{q}{h}-1\right\|_\infty
+
\frac{1}{\pi}
\left\|\left(\frac{q}{h}\right)'\right\|_\infty.
\]
Then, for every $L\geq 1$,
\begin{align}
&\left\|
\widetilde A_L(q)^{1/2}
\left[
\widetilde A_L(q)^{-1}
-
\widetilde A_L(h)^{-1}
\right]
\widetilde A_L(q)^{1/2}
\right\| \notag\\
&\qquad\leq 2\delta(q,h)+\delta(q,h)^2.
\label{eq:relative-covariance}
\end{align}
In particular, if $h(u)\geq h_->0$, then
\[
\delta(q,h)
\leq
\left(
\frac{1}{h_-}
+
\frac{\|h'\|_\infty}{\pi h_-^2}
\right)\|q-h\|_\infty
+
\frac{\|q'-h'\|_\infty}{\pi h_-}.
\]
Consequently, if $q$ and $h$ are uniformly bounded away from zero
and $\|h'\|_\infty=O(1)$, the left-hand side of
\eqref{eq:relative-covariance} is
\[
O\left(
\|q-h\|_\infty+\|q'-h'\|_\infty
\right),
\]
as these differences converge to zero, uniformly in $L$.
\end{lemma}

\begin{proof}
We begin by observing that, for any absolutely continuous
function $a$ with bounded derivative, the product rule and
\eqref{eq:Poincare} imply
\[
\|(a\varphi)'\|_{L^2}
\leq
\left(
\|a\|_\infty+\pi^{-1}\|a'\|_\infty
\right)\|\varphi'\|_{L^2},
\qquad \varphi\in H_0^1(0,1).
\]
Since multiplication by $a$ preserves zero boundary conditions,
the dual representation in \eqref{eq:negative-one} gives
\begin{equation}\label{eq:multiplication-negative}
\|af\|_{-1}
\leq
\left(
\|a\|_\infty+\pi^{-1}\|a'\|_\infty
\right)\|f\|_{-1}.
\end{equation}

Fix $x\in\mathbb R^L$ and write
$f_x=\sum_{j=0}^{L-1}x_jP_j$. Applying
\eqref{eq:multiplication-negative} with
$a=q/h-1$ and $f=hf_x$, we obtain
\[
\|(q-h)f_x\|_{-1}
\leq \delta(q,h)\|hf_x\|_{-1}.
\]
Since $qf_x=hf_x+(q-h)f_x$, the Cauchy--Schwarz inequality gives
\begin{align*}
\left|
\|qf_x\|_{-1}^2-\|hf_x\|_{-1}^2
\right|
&\leq
2\|hf_x\|_{-1}\|(q-h)f_x\|_{-1}
+\|(q-h)f_x\|_{-1}^2\\
&\leq
\left(2\delta(q,h)+\delta(q,h)^2\right)
\|hf_x\|_{-1}^2.
\end{align*}
By \eqref{eq:negative-one} and
\eqref{eq:weighted-A-definition}, this implies
\[
-\eta\widetilde A_L(h)
\preceq
\widetilde A_L(q)-\widetilde A_L(h)
\preceq
\eta\widetilde A_L(h),
\]
where $\eta=2\delta(q,h)+\delta(q,h)^2$.
Premultiplication and postmultiplication by
$\widetilde A_L(h)^{-1/2}$ thus yield
\[
\left\|
\widetilde A_L(h)^{-1/2}
\widetilde A_L(q)
\widetilde A_L(h)^{-1/2}-I_L
\right\|
\leq\eta.
\]

Finally, notice that
\[
\widetilde A_L(h)^{-1/2}
\widetilde A_L(q)
\widetilde A_L(h)^{-1/2}
\]
and
\[
\widetilde A_L(q)^{1/2}
\widetilde A_L(h)^{-1}
\widetilde A_L(q)^{1/2}
\]
have the same eigenvalues. Since both matrices are symmetric,
the preceding inequality establishes
\eqref{eq:relative-covariance}.

The final bound follows by observing that
\[
\left(\frac{q}{h}\right)'
=
\frac{q'-h'}{h}
-
\frac{(q-h)h'}{h^2},
\]
and applying the triangle inequality.
\end{proof}

\subsubsection{Auxiliary Lemmas for Section \ref{sec_inference}}
\begin{lemma}\label{lem:tvGaussianshift}
Let
\[
P\sim N(\mu_1,\Sigma),
\qquad
Q\sim N(\mu_2,\Sigma),
\]
where $\Sigma$ is positive definite. Define
\[
\Delta=\mu_2-\mu_1,
\qquad
\delta^2=\Delta'\Sigma^{-1}\Delta.
\]
Then
\[
d_{\mathrm{TV}}(P,Q)
=
2\Phi\!\left(\frac{\delta}{2}\right)-1,
\]
where $\Phi$ denotes the standard normal distribution function.
\end{lemma}

\begin{proof}
Let $p$ and $q$ denote the densities of $P$ and $Q$, respectively. A direct calculation gives
\[
\frac{q(x)}{p(x)}
=
\exp\!\left(
-\frac12(x-\mu_2)'\Sigma^{-1}(x-\mu_2)
+\frac12(x-\mu_1)'\Sigma^{-1}(x-\mu_1)
\right),
\]
and therefore
\[
\log\frac{q(x)}{p(x)}
=
\Delta'\Sigma^{-1}x
-\frac12
\left(
\mu_2'\Sigma^{-1}\mu_2
-
\mu_1'\Sigma^{-1}\mu_1
\right).
\]
Consequently,
\[
A:=\{x \in \mathbb{R}^d :p(x)\ge q(x)\}
=
\left\{
x:
\Delta'\Sigma^{-1}x
\le
\frac12
\left(
\mu_2'\Sigma^{-1}\mu_2
-
\mu_1'\Sigma^{-1}\mu_1
\right)
\right\},
\]
which is a half-space.

By the definition of total variation,
\[
d_{\mathrm{TV}}(P,Q)
=
\sup_{B\in\mathcal B(\mathbb R^d)}
|P(B)-Q(B)|.
\]
Now, for any $B \in \mathcal{B}(\mathbb{R}^d)$, $ P(B)-Q(D) \geq |P(B) - Q(B)| = (P(B)-Q(B))\lor (P(B^{\complement})-Q(B^{\complement}))$. Since $B \in \mathcal{B}(\mathbb{R}^d)$, we thus have that:

\[
d_{\mathrm{TV}}(P,Q)
=
\sup_{B\in\mathcal{B}(\mathbb R^d)}
P(B)-Q(B).
\]

Next, since, for any measurable set $B$:

\[
P(B)-Q(B)
=
\int_B(p-q) d\operatorname{Leb} =
\int_{A\cap B}(p-q)d\operatorname{Leb} 
+
\int_{A^\complement \cap B}(p-q) d\operatorname{Leb} \, ,
\]
and since $p-q\ge0$ on $A$ and $p-q<0$ on $A^\complement$, it follows that
\[
\int_B(p-q) d\operatorname{Leb} 
\le
\int_{A\cap B}(p-q) d\operatorname{Leb} 
\le 
\int_A(p-q) d\operatorname{Leb} .
\]
Hence the supremum is attained at $A$, and therefore
\[
d_{\mathrm{TV}}(P,Q)
=
P(A)-Q(A).
\]

Now define
\[
Z=\Delta'\Sigma^{-1}X.
\]
Under $X \sim P$,
\[
Z\sim N(m_1,\delta^2),
\qquad
m_1=\Delta'\Sigma^{-1}\mu_1,
\]
whereas under $X \sim Q$,
\[
Z\sim N(m_2,\delta^2),
\qquad
m_2=\Delta'\Sigma^{-1}\mu_2
=
m_1+\delta^2.
\]
Moreover, the half-space $A$ may be written as
\[
A=\{Z\le c\},
\qquad
c=\frac{m_1+m_2}{2}.
\]
Therefore,
\[
P(A)
=
\Phi\!\left(\frac{c-m_1}{\delta}\right)
=
\Phi\!\left(\frac{\delta}{2}\right),
\]
while
\[
Q(A)
=
\Phi\!\left(\frac{c-m_2}{\delta}\right)
=
\Phi\!\left(-\frac{\delta}{2}\right)
=
1-\Phi\!\left(\frac{\delta}{2}\right).
\]
Hence,
\[
d_{\mathrm{TV}}(P,Q)
=
P(A)-Q(A)
=
2\Phi\!\left(\frac{\delta}{2}\right)-1,
\]
as claimed.
\end{proof}

\begin{lemma}
\label{lem:bound_diff_objectives}
Let $\{P_r\}_{r\geq 1}$ be an orthonormal basis of $L^2[0,1]$, and define

$$
Q_R=
\left(
\int_0^1Q(u)P_r(u)\,du
\right)_{r=1}^R,
\qquad
J_R=
\left(
\int_0^1J(u)P_r(u)\,du
\right)_{r=1}^R,
$$

where $J(u)=(J_1(u),\ldots,J_p(u))'$. For $\theta\in\mathbb R^p$, let

$$
V_R^I(\theta)
=
(Q_R-J_R\theta)'(Q_R-J_R\theta)
$$

and

$$
V_\infty^I(\theta)
=
\int_0^1
\left[Q(u)-J(u)'\theta\right]^2du.
$$

Let

$$
G\equiv\int_0^1J(u)J(u)'\,du,
$$

Fix $\lambda>0$. For each $R$, let $\theta_R$ be the solution to the constrained problem

$$
\min_{\theta:\|\theta\|\leq M_R}V_R^I(\theta)\,, $$
where the constraint, written as $\lVert\theta\rVert^2\leq M_R^2$, has Kuhn--Tucker multiplier $\lambda$. Let $\theta_\infty$ be the analogous solution for $V_\infty^I$, with Kuhn--Tucker multiplier $\lambda$.

Then, defining

$$
\overline M\equiv \frac{\|Q\|_{L^2}}{\sqrt{\lambda}},
$$

we have $\theta_R,\theta_\infty\in\Theta_{\overline M}$, where

$$
\Theta_{\overline M}
=
\{\theta\in\mathbb R^p:\|\theta\|\leq\overline M\}.
$$

Moreover, defining

$$
\delta_R
\equiv
\sup_{\theta\in\Theta_{\overline M}}
\left|V_R^I(\theta)-V_\infty^I(\theta)\right|
,
$$
one obtains that

$$
{
\|J'\theta_R-J'\theta_\infty\|_{L^2}^2
\leq
2
\delta_R.
}
$$
and, since,$$\lim_{R \to \infty}\delta_R = 0\, ,$$
one obtains that
$$\lim_{R\to \infty}\|J'\theta_R-J'\theta_\infty\|_{L^2}\longrightarrow0.
$$

Finally, if $\lambda_{\min}(G) + \lambda > 0$, then, in addition, one has that:

$$\lVert  \theta_R -  \theta_\infty \rVert^2 \leq \frac{2}{\lambda_{\min}(G) + \lambda}\delta_R\, , $$
and therefore: $\lim_{R \to \infty}\lVert  \theta_R -  \theta_\infty \rVert = 0 $.

\end{lemma}

\begin{proof}
The proof proceeds in four steps.

\paragraph{Step 1: A common compact set.}

Because the constraint is written as

$$
\|\theta\|^2\leq M_R^2,
$$
the Kuhn--Tucker conditions with multiplier $\lambda$ imply that
$\theta_R$ minimizes the penalized criterion

$$
F_R(\theta)
\equiv
V_R^I(\theta)+\lambda\|\theta\|^2.
$$

The same argument implies that $\theta_\infty$ minimizes

$$
F_\infty(\theta)
\equiv
V_\infty^I(\theta)+\lambda\|\theta\|^2.
$$

Now, since $\theta_R$ minimizes $F_R$,

$$
V_R^I(\theta_R)+\lambda\|\theta_R\|^2
\leq
F_R(0)
=
V_R^I(0).
$$

As $V_R^I(\theta_R)\geq0$,

$$
\lambda\|\theta_R\|^2
\leq
V_R^I(0).
$$

By orthonormality of ${P_r}$ and Bessel's inequality,

$$
V_R^I(0)
=
\sum_{r=1}^R
\left(
\int_0^1Q(u)P_r(u)\,du
\right)^2
\leq
\|Q\|_{L^2}^2.
$$

Therefore

$$
\|\theta_R\|
\leq
\frac{\|Q\|_{L^2}}{\sqrt{\lambda}}
=
\overline M.
$$

The identical argument for $F_\infty$ gives

$$
\|\theta_\infty\|\leq\overline M.
$$

Hence both minimizers belong to the common compact set

$$
\Theta_{\overline M}
=
\{\theta:\|\theta\|\leq\overline M\}.
$$

\paragraph{Step 2: Quantitative bound.}

Set

$$
\Delta_R\equiv\theta_R-\theta_\infty.
$$

Since $\theta_R$ minimizes $F_R$,

$$
F_R(\theta_R)\leq F_R(\theta_\infty).
$$

Therefore

$$
\begin{aligned}
F_\infty(\theta_R)-F_\infty(\theta_\infty)
&=
\bigl[F_\infty(\theta_R)-F_R(\theta_R)\bigr]
\\
&\quad+
\bigl[F_R(\theta_R)-F_R(\theta_\infty)\bigr]
\\
&\quad+
\bigl[F_R(\theta_\infty)-F_\infty(\theta_\infty)\bigr]
\\
&\leq
|V_\infty^I(\theta_R)-V_R^I(\theta_R)|
+
|V_R^I(\theta_\infty)-V_\infty^I(\theta_\infty)|
\\
&\leq 2\delta_R.
\end{aligned}
$$

Now $F_\infty$ is quadratic:

$$
F_\infty(\theta)
=
\|q\|_{L^2}^2
-2\theta'
\int_0^1J(u)Q(u)\,du
+\theta'(G+\lambda I)\theta.
$$

Because $\theta_\infty$ is the unconstrained minimizer of $F_\infty$, its first-order condition is

$$
(G+\lambda I)\theta_\infty
=
\int_0^1J(u)Q(u)\,du.
$$

Consequently, for $\Delta_R=\theta_R-\theta_\infty$,

$$
F_\infty(\theta_R)-F_\infty(\theta_\infty)
=
\Delta_R'(G+\lambda I)\Delta_R.
$$

Combining this with the preceding inequality gives

$$
\Delta_R'(G+\lambda I)\Delta_R
\leq
2\delta_R.
$$

We now relate this quadratic form to the $L^2$ distance between the fitted quantile functions. By definition of $G$,

$$
\|J'\theta_R-J'\theta_\infty\|_{L^2}^2
=
\int_0^1
[J(u)'\Delta_R]^2du
=
\Delta_R'G\Delta_R.
$$

Consequently, we obtain that:

$$
\|J'\theta_R-J'\theta_\infty\|_{L^2}^2 = \Delta_R'G\Delta_R\leq \Delta_R'(G+\lambda I)\Delta_R \leq 2\delta_R
\
$$

\paragraph{Step 3: Uniform convergence by Dini's theorem.}

For every $\theta$,

$$
V_R^I(\theta)
=
\sum_{r=1}^R
\left[
\int_0^1
\{Q(u)-J(u)'\theta\}P_r(u)\,du
\right]^2.
$$

Since every summand is nonnegative,

$$
V_R^I(\theta)\leq V_{R+1}^I(\theta).
$$

Moreover, Parseval's identity gives

$$
\lim_{R\to\infty}V_R^I(\theta)
=
\int_0^1
\{Q(u)-J(u)'\theta\}^2du
=
V_\infty^I(\theta).
$$

Thus

$$
V_R^I(\theta)\uparrow V_\infty^I(\theta)
\qquad
\text{for every }\theta.
$$

For each $R$, $V_R^I$ is a quadratic polynomial in $\theta$ and hence is continuous. Also,

$$
V_\infty^I(\theta)
=
\|Q\|_{L^2}^2
-2\theta'
\int_0^1J(u)Q(u)\,du
+\theta'G\theta,
$$
so $V_\infty^I$ is continuous. Since $\Theta_{\overline M}$ is compact, Dini's theorem therefore implies that the pointwise monotone convergence is uniform:

$$
\sup_{\theta\in\Theta_{\overline M}}
|V_R^I(\theta)-V_\infty^I(\theta)|
\longrightarrow0.
$$

Hence

$$
\delta_R\to0.
$$

Equivalently, by Parseval,

$$
\delta_R
=
\sup_{\theta\in\Theta_{\overline M}}
\sum_{r>R}
\left[
\int_0^1
\{Q(u)-J(u)'\theta\}P_r(u)\,du
\right]^2
\longrightarrow0.
$$

\paragraph{Step 4: Implied convergence.}

As a consequence of the preceding bounds, one has that:

$$\|J'\theta_R-J'\theta_\infty\|_{L^2}^2 \leq 2\delta_R \overset{\delta_R \to 0}{\implies} \|J'\theta_R-J'\theta_\infty\|_{L^2}^2 \to 0\, .$$

Moreover, since:

$$2 \delta_R \geq \Delta_R'G\Delta_R\geq \lVert \Delta_R\rVert^2 \lambda_{\min}(G+\lambda I)\geq  \lVert \Delta_R\rVert^2 (\lambda_{\min}(G)+\lambda)\, ,$$
and $\lambda_{\min}(G)+\lambda > 0$, we get that:

$$\lVert  \theta_R -  \theta_\infty \rVert^2 \leq \frac{2}{\lambda_{\min}(G) + \lambda}\delta_R\, , $$
and therefore: $\lim_{R \to \infty}\lVert  \theta_R -  \theta_\infty \rVert = 0 $. 

\end{proof}

\subsubsection{Miscellanea}
Here, we compile, for completeness, some lemmas that are used repeatedly throughout the paper.

The first result appears as Lemma S.14 of \citet{Fan2022}. This inequality allows us to combine rates of strong approximation with anticoncentration inequalities to establish valid distributional approximations to a random vector, uniformly in a subset of $\mathcal{C}\subseteq \mathcal{B}(\mathbb{R}^p)$.

\begin{lemma}
    \label{lemma_decomp}
    Let $X$ and $Y$ be two random variables on $(\mathbb{R}^p, \mathcal{B}(\mathbb{R}^p), \mathbb{P})$. Then, for any $\mathcal{C} \subseteq \mathcal{B}(\mathbb{R}^p)$, we have that:

    $$\sup_{A \in \mathcal{C}}|\mathbb{P}[X \in A] - \mathbb{P}[Y \in A] | \leq \inf_{s \in [2,\infty]} \inf_{\delta \geq 0} \{\mathbb{P}[\lVert X - Y\rVert_s \geq \delta] + \Psi_s(\mathcal{C};\delta)  \}\, ,$$
    where $\Psi_s(\mathcal{C};\delta):= \sup_{A \in \mathcal{C}}\mathbb{P}[Y \in A^\delta_s \setminus A^{-\delta}_s]$, where $A^{\delta}_s = \{x \in \mathbb{R}^p: \inf_{a \in A} \lVert x - a \rVert_s \leq \delta\}$ and $A^{-\delta}_s = \mathbb{R}^p \setminus (\mathbb{R}^p \setminus A)^{\delta}_s$.

\end{lemma}

The second result is an immediate consequence of Nazarov's inequality \citep{Nazarov2003}, as stated in Theorem 1 of \citet{Chernozhukov2017Note}:

\begin{lemma}
    \label{lemma_nazarov} Let $Y \sim \mathcal{N}(0,\Sigma)$ be a Gaussian random vector in $\mathbb{R}^p$, and $\mathcal{C}_p = \{(-\infty,a]: a \in \mathbb{R}^p\}$. Then, for every $\delta > 0$:

    $$\Psi_\infty(\mathcal{C}_p;\delta) = \sup_{y \in \mathbb{R}^p} |\mathbb{P}[Y \leq y + \delta\mathbf{1}_p] -\mathbb{P}[Y \leq y - \delta\mathbf{1}_p]| \leq \frac{2 \delta}{\sqrt{\min_{j=1\,\ldots p} \Sigma_{j,j}}} (\sqrt{2\log(p)} +2)\, .$$
\end{lemma}

\section{Empirical Applications}
\label{app_empirical_applications}
\subsection{Robust risk management}  \label{app_empirical_applications_portfolio_choice}

\subsubsection{Numerical Implementation}
\label{app_numerical_portfolio_choice}
At each rebalancing date $t$, the inputs are the DCC--GARCH forecast of the joint distribution of returns over the subsequent five trading days, the baseline weights $w_{0,t}$ obtained from \ref{QMM_ES_BASELINE}, the predicted quantile function $\hat{Q}^*_0$ of the baseline portfolio, the vector $\hat{Q}$ of predicted asset quantile functions, and the forecast second-moment matrix $\widehat{\mathrm{E}}_0[R_{t+1} R_{t+1}']$, all computed from simulated draws of the forecast distribution. We solve the problem in penalized form: for $\lambda \ge 0$,
\begin{equation}
 \label{eq:penalized_qmm}
    \begin{aligned}    
\omega_{\lambda,t} =  \arg\min_{w \in \mathbb{R}^{2J}:  \sum_{j}w_j=1}\left\lVert {\int^{1}_{0}} (\hat{Q}^*_{t+5}(u) - w'{\hat{Q}_{t+5}(u)}){\boldsymbol{P}_L}^*(u) du\right\rVert^2_{\hat{\Omega}_{L,n}} +\\ 
\lambda [(w - w_{0,t})' \widehat{\mathbb{E}_0}[R_{t+5}R'_{t+5}] (w - w_{0,t}) ]
    \end{aligned}
\end{equation}
Because the objective and constraint set are convex, the solutions of~\eqref{eq:penalized_qmm} as $\lambda$ ranges over $[0,\infty)$ coincide with the solutions of \eqref{QMM_PC} as $\phi(\varepsilon)$ varies. We compute~\eqref{eq:penalized_qmm} on the grid $\lambda \in \{0, 0.025, 0.05, \dots, 5\}$ and map each $\lambda$ to a value of $\varepsilon$ by evaluating the attained constraint $\psi(\lambda) = (\omega_{\lambda,t} - w_{0,t})' \widehat{\mathbb{E}_0}[R_{t+5}R'_{t+5}] (\omega_{\lambda,t} - w_{0,t})$ and then observing that, by the envelope theorem, a marginal change of the radius $\phi$ on the square-root of the minimized objective $O^*(\phi)$ of \eqref{QMM_PC} is $-\frac{1}{2\sqrt{O(\phi)}}\lambda(\phi)\phi$, where $\lambda(\phi)$ is the multiplier associated with radius $\phi$. We can then use this representation and condition \eqref{eq_phi_eps} to invert in $\lambda$ for the implied $\epsilon$.

The integral criterion in~\eqref{eq:penalized_qmm} is evaluated on a polynomial sieve. For $k = 0, \dots, L-1$ with $L = 200$, we compute the probability-weighted moments $\beta_k(Q) = \int_0^1 Q(u)\, u^k\, du$, a nonsingular linear transformation of the first $L$ L-moments, for the target and for each asset. Given an ordered sample $y_{(1)} \le \dots \le y_{(N)}$, the probability-weighted moments are estimated by the c\`agl\`ad plug-in estimator $\hat{\beta}_k = \sum_{i=1}^{N} y_{(i)} \big[(i/N)^{k+1} - ((i-1)/N)^{k+1}\big]/(k+1)$, which integrates the empirical quantile function exactly; the unbiased (under random sampling) estimator of $\beta_r$ given by \citep{Landwehr1979} (see also \citep{Hosking1990}) yields nearly identical results in our setting. Because the quantile function of a comonotone portfolio is additive in its components' quantile functions, the moment vector of the portfolio is linear in $w$, and the criterion reduces to the quadratic form $(\hat{\beta}^* - \widehat{B}w)'\widehat{W}(\hat{\beta}^* - \widehat{B}w)$, where $\hat{\beta}^*$ stacks the target moments and the columns of $\widehat{B}$ stack the asset moments. The weighting matrix $\widehat{W}$ is the Moore--Penrose pseudoinverse of the estimated asymptotic covariance matrix of $\hat{\beta}^*$, whose $(k,l)$ entry is $\int_0^1\!\int_0^1 (\min(u,v) - uv)\, \hat{q}(u)\hat{q}(v)\, u^k v^l\, du\, dv$; the double integral is computed by the midpoint rule on a uniform grid, with the quantile density $\hat{q}$ estimated by first differences of the order statistics.

Short positions are accommodated by the decomposition $w = w^{+} + w^{-}$ with $w^{+} \ge 0 \ge w^{-}$. The quantile function of a short position is the reflection $u \mapsto -Q(1-u)$ of the asset's quantile function, so the moments associated with $w^{-}$ are computed from the decreasing rearrangement of the asset's returns; the design matrix $\widehat{B}$ is augmented accordingly and~\eqref{eq:penalized_qmm} remains a quadratic program in $(w^{+}, w^{-})$ under the budget constraint $\mathbf{1}'(w^{+} + w^{-}) = 1$ and the sign restrictions. The complementarity condition $w_j^{+} w_j^{-} = 0$ is imposed in two steps: we first solve the relaxed quadratic program without it; we then set to zero, asset by asset, the position of smaller magnitude and re-solve under the resulting equality constraints. As a check, we also solve the exact mixed-integer quadratic reformulation, in which binary indicators and big-$M$ bounds enforce that at most one side of each pair is active. All quadratic programs are solved with an interior-point method.

\subsubsection{Additional Results}

\begin{figure}[H]   
    \caption{Expected Shortfall Back Test} 
     \label{fig_es_backtest}
    \vspace{15mm}
    \centering
    % First subfigure
    \begin{subfigure}[b]{\textwidth}
        \centering
        \includegraphics[width=0.8\textwidth]{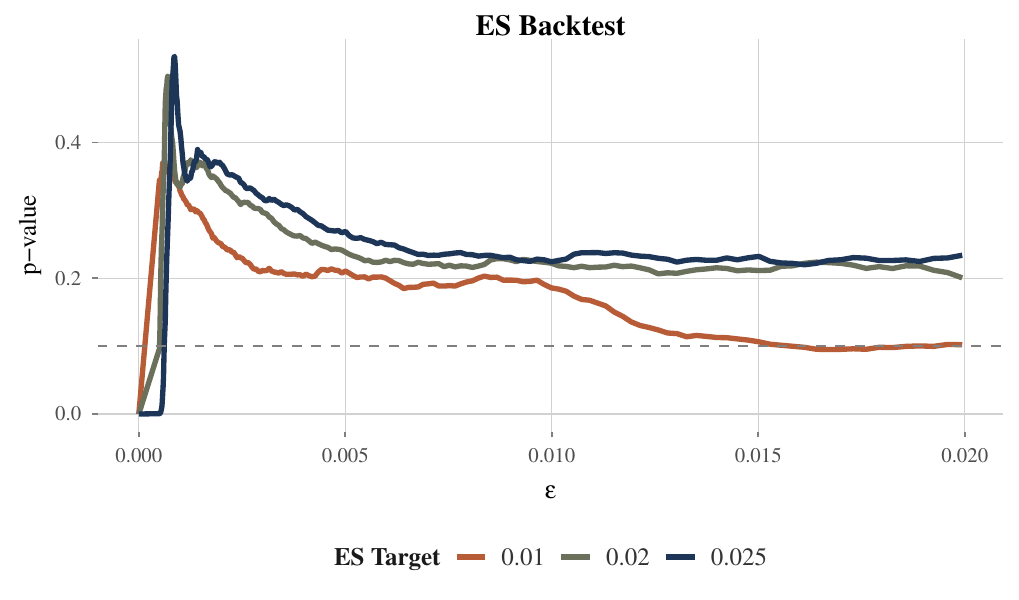}
            \vspace{5mm}
    \end{subfigure}
\footnotesize 
\justifying
\noindent\textbf{Note}: p-values for the \cite{du2017backtesting} expected shortfall backtest, whose null hypothesis is that the model-implied ES forecasts are correctly specified. Dashed line is at 0.10. Portfolios are obtained as solutions to problem~\eqref{QMM_PC}, rebalanced every five trading days, and estimated using a rolling window of the past 2{,}000 trading days. Results are reported for the period January 2000 through May 2025. The asset universe consists of the 49 Fama--French industry portfolios and the risk-free asset.

\end{figure}

\begin{figure}[H]  
    \caption{Expected Shortfall Reduction Decomposition} 
    \label{fig_decomp}
    \vspace{15mm}
    \centering
    % First subfigure
    \begin{subfigure}[b]{\textwidth}
        \centering
        \includegraphics[width=0.8\textwidth]{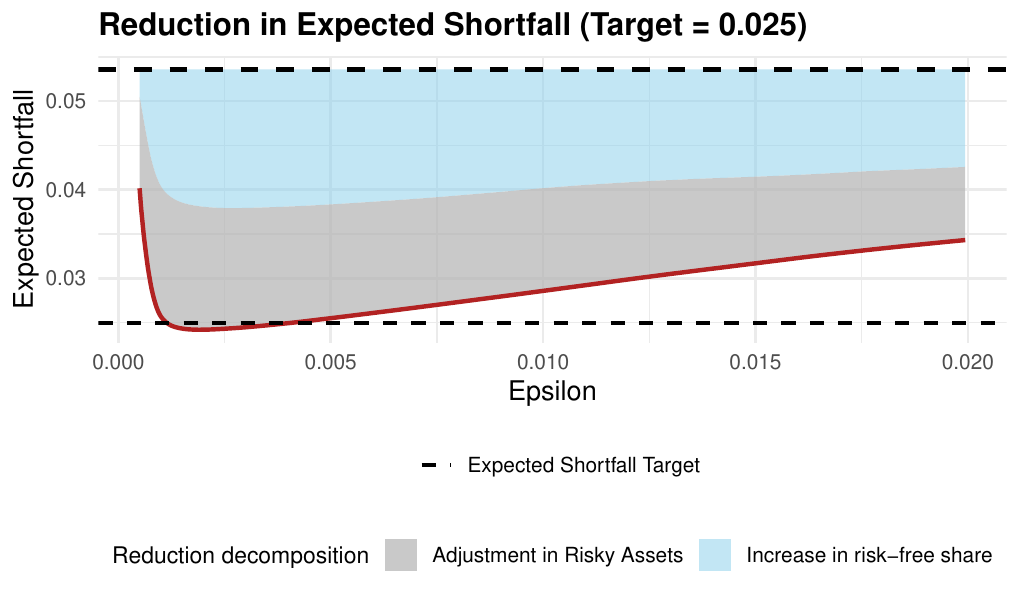}
            \vspace{5mm}
    \end{subfigure}
\footnotesize 
\justifying
\noindent\textbf{Note}: We decompose the reduction in expected shortfall into two components: (i) the increase in the share allocated to the risk-free asset, and (ii) a residual term capturing changes in the composition of risky assets. The first component is computed as the expected shortfall of a portfolio that retains the baseline portfolio’s relative weights among risky assets while adjusting only the risk-free share to match that of the robust portfolio. Portfolios are obtained as solutions to problem~\eqref{QMM_PC}, rebalanced every five trading days, and estimated using a rolling window of the past 2{,}000 trading days. Results cover the period January 2000 through May 2025. The asset universe consists of the 49 Fama--French industry portfolios and the risk-free asset.
\end{figure}

\begin{figure}[H]  
    \caption{Realized returns during major crisis} 
    \label{fig:ret_crisis}
    \vspace{15mm}
    \centering
    % First subfigure
    \begin{subfigure}[b]{\textwidth}
        \centering
        \includegraphics[width=0.8\textwidth]{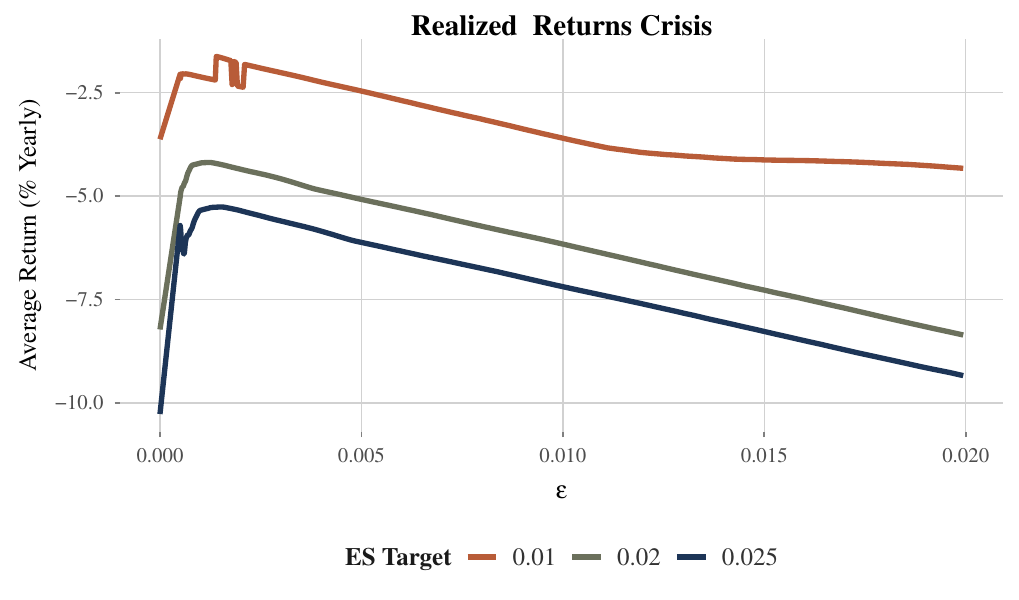}
            \vspace{5mm}
    \end{subfigure}
\footnotesize 
\justifying
\noindent\textbf{Note}: Realized average yearly returns  as functions of the ambiguity parameter~$\varepsilon$ for three expected-shortfall targets $\bar{\tau} \in \{0.01, 0.02, 0.025\}$. Portfolios are obtained as solutions to problem~\eqref{QMM_PC}, rebalanced every five trading days, and estimated using a rolling window of the past 2{,}000 trading days. We look at results during the Global Financial Crisis and COVID period: October 2007 - June 2009 and March 2020 - April 2020. The asset universe consists of the 49 Fama--French industry portfolios and the risk-free asset.
\end{figure}

\subsection{Consumption-based asset pricing under model misspecification}

\subsubsection{Preliminaries: construction of target portfolios and the market portfolio} \label{app_CCAPM_prelim}

\noindent\paragraph{Construction of the target portfolios}
The portfolio construction is implemented directly in terms of the first $L=500$ probability-weighted moments. For each of the 165 assets, we sort the observed returns and compute the corresponding vector of 500 empirical L-moments, which is collected in the matrix $\widehat P_X$. For a given volatility parameter $\sigma$, we construct the target $\operatorname{Lognormal}(0,\sigma^2)$ distribution on a uniform probability grid with $999$ points, evaluating its quantile function as $\exp\{\sigma\Phi^{-1}(u)\}$. We then compute its 500 L-moments to obtain the target vector $P_Y(\sigma)$.

The weighting matrix is constructed from the covariance structure of probability-weighted moments estimator under the target distribution. In particular, on the same probability grid we use the derivative of the lognormal quantile function, $Q'_{\sigma}(u)=\exp\{\sigma\Phi^{-1}(u)\}/\phi(\Phi^{-1}(u))$, together with the Brownian-bridge covariance kernel $\min(u,v)-uv$, and project this covariance matrix onto the basis $(1,u,\ldots,u^{L-1})$. The resulting $L\times L$ matrix is inverted using its Moore--Penrose pseudoinverse to obtain the model-implied weighting matrix $\Pi_L(\sigma)$.

For a candidate value of $\mu$, the target vector of probability-weighted moments is rescaled as $L_Y(\mu,\sigma)=\exp(\mu)L_Y(\sigma)$, with the corresponding weighting matrix rescaled by $\exp(-2\mu)$. Portfolio weights are then obtained by minimizing the resulting quadratic discrepancy, $\lVert P_Y(\mu,\sigma) - \hat{P}_Xw\rVert_{\Pi_L(\sigma)} $ plus the ridge penalty $\lambda\|w\|_2^2$, subject to $w_j\geq0$ and $\sum_{j=1}^{J}w_j=1$. Thus, the portfolios are long-only. Given L-moments are obtained from a nonsingular of probability-weighted moments, this program is identical to \eqref{eq:lognormal_projection} discussed in the main text. For each $\sigma$, we then find $\hat{\mu}(\sigma)$ by minimizing the minimized L-moment discrepancy over the interval $[-0.4,0.4]$, using one-dimensional numerical optimization.

\noindent \paragraph{Construction of the market portfolio}  
We restrict the sample to securities with non-missing returns in every month of the sample period, yielding a balanced panel of 165 stocks. This restriction ensures that the investment opportunity set remains fixed over time and that differences in portfolio returns are not driven by changes in asset availability. We proxy for the market portfolio using a constant-weight, long-only portfolio that tracks the S\&P 500 total-return index. Although the framework does not require portfolio weights to be constant, imposing constant weights simplifies the computation, provides a transparent benchmark, and facilitates comparisons across alternative portfolio specifications.

Let \(R \in \mathbb{R}^{T \times N}\) denote the matrix of gross real returns of the \(N=165\) stocks, and let \(r^{\mathrm{S\&P}} \in \mathbb{R}^{T}\) denote the gross real return of the S\&P 500. We estimate the portfolio weights as
\[
\widehat{w}
=
\underset{
    \substack{
        w \in \mathbb{R}^{N},\;
        \mathbf{1}^{\prime}w=1,\;
        w \geq 0
    }
}{\arg\min}
\left\|Rw-r^{\mathrm{S\&P}}\right\|_2^2.
\]
The resulting market-proxy return is given by $r_t^{M}=\widehat{w}^{\prime}R_t.$ The market-proxy returns have a correlation of $0.988$ with the S\&P 500 returns. Their standard deviation is $7.3\%$, compared with $7.6\%$ for the S\&P 500.

\subsubsection{Identification} \label{CCAPM_ident} 

We begin by rewriting the moment condition implied by Proposition \ref{prop_asset_pricing} under the assumption that consumption growth is lognormally distributed under both the baseline and worst-case.

\begin{equation} \label{app_ident_musigma}
    \mathbb{E}\left[\frac{\boldsymbol{R}_{t+1}^p}{R_{t+1}^f}\right] = \left((1-\kappa) \exp(-\gamma \operatorname{cov}_0(\log(R_{c,t+1}), \log(\boldsymbol{R}^p_{t+1}) )+ \kappa \exp( -\gamma  \tilde{\sigma}_c \boldsymbol{\tilde{\sigma}}^p) \right)^{-1}
\end{equation}
\begin{equation}
    \operatorname{cov}_0(\log(R_{c,t+1}), \log(\boldsymbol{R}^p_{t+1}) ) = \frac{\operatorname{cov}(\log(R_{c,t+1}), \log(\boldsymbol{R}^p_{t+1})) - \varepsilon \tilde{\sigma}_c \tilde{\boldsymbol{\sigma}}^p }{1 -\varepsilon}
\end{equation}
\begin{equation}
  \kappa  =  \varepsilon \frac{   \exp(-\gamma \tilde{\mu}_c + \gamma^2 \tilde{\sigma}_c^2/2)  }{ \mathbb{E}[R_{c,t+1}^{-\gamma}]},
\end{equation}
\begin{equation} \label{app_ident_reg}
    0 \leq \mathbb{E}_c[R_{c,t+1}] \leq \mathbb{E}_0[R_{c,t+1}]
\end{equation}
where $\boldsymbol{R}^{p}_{t+1}$ denotes the vector of returns on the target portfolios, and $\widetilde{\boldsymbol{\sigma}}^{p}$ collects the corresponding standard deviations under the comonotone copula. Condition \eqref{app_ident_reg} is a regularity condition requiring expected consumption growth under the comonotone specification to be nonnegative and no greater than under the reference measure, consistent with interpreting $P_c$ as the adverse specification.
 
\paragraph{Identification of $\varepsilon$ :} We assume that, under the reference measure $P_0$, individual asset returns admit a one-factor representation:
$$\mathbb{V}_0\left(\frac{1}{R^f_{t+1}}\boldsymbol{R}_{t+1}^a \right) = \beta' \mathbb{V}_0 \left( \frac{1}{R_{f,t+1}} R_{c,t+1} \right) \beta+ \Sigma\,  $$
where $\beta$ is a vector of loadings and $\boldsymbol{R}^{a}_{t+1}$ denote the vector of individual gross stock returns. Define $
\Sigma
\equiv
\operatorname{Var}\!\left(\frac{\boldsymbol{R}^{a}_{t+1}}{R_{f,t+1}}\right),
\Sigma_{c}
\equiv
\operatorname{Var}_{c}\!\left(\frac{\boldsymbol{R}^{a}_{t+1}}{R_{f,t+1}}\right).
$
For any candidate $\varepsilon\in[0,1)$, the mixture restriction implies
\[
\Sigma_0(\varepsilon)
=
\frac{\Sigma-\varepsilon\Sigma_{c}}{1-\varepsilon}.
\]
Because $P_0$ and $P_{tc}$ share the same marginal return distributions, the diagonal matrix
$
D
=
\operatorname{diag}\!\left(
\sqrt{\Sigma_{11}},\ldots,\sqrt{\Sigma_{JJ}}
\right)
$
is common to both specifications. We impose the one-factor restriction
\[
\Sigma_0(\varepsilon)
=
D\left[
\boldsymbol{\lambda}(\varepsilon)
\boldsymbol{\lambda}(\varepsilon)'
+
\Psi(\varepsilon)
\right]D,
\]
where $\boldsymbol{\lambda}(\varepsilon)$ denotes the vector of factor loadings with the factor scale absorbed into it and $\Psi(\varepsilon)$ is a diagonal matrix of idiosyncratic variances.  Then epsilon is identified by the condition
\begin{equation} \label{app_eps_ident}
\varepsilon
=
\arg\min_{e\in\mathcal [0,1]}
\left\|
\Sigma
-
\left\{
(1-e)D
\left[
\boldsymbol{\lambda}(e)\boldsymbol{\lambda}(e)'
+
\Psi(e)
\right]D
-
e\Sigma_{c}
\right\}
\right\|_2,
\end{equation}
with $(\boldsymbol{\lambda}(e), \Psi(e))$ obtained from the one-factor maximum-likelihood decomposition of $D^{-1} \Sigma_0(e) D^{-1}$. Identification exploits the restriction that, for the individual assets, the marginal return distributions coincide under $P_0$ and $P_{c}$. Consequently, the diagonal scale matrix $D$ is common across the two cases, so variation in $e$ affects only the cross-sectional dependence structure; $\varepsilon$ is therefore identified by the requirement that the covariance matrix remaining after removing the comonotone component admit the maintained one-factor representation.

\noindent \paragraph{Identification of $\tilde{\mu}_0$:} Next we show that  $\tilde{\mu}_0$ is identified conditional on $\tilde{\sigma}_0$ and $\varepsilon$. We start by decomposing the covariance of a target portfolio with consumption growth:
\begin{equation*}
\operatorname{Cov}\left( \frac{R_{j,t+1}^p}{R_{f,t+1}}  ,  \frac{R_{c,t+1}}{R_{f,t+1}}   \right) = (1-\varepsilon) \operatorname{Cov}_0\left( \frac{R_{j,t+1}^p}{R_{f,t+1}}  ,  \frac{R_{c,t+1}}{R_{f,t+1}}   \right)  + \varepsilon \operatorname{Cov}_c\left( \frac{R_{j,t+1}^p}{R_{f,t+1}}  ,  \frac{R_{c,t+1}}{R_{f,t+1}}   \right) 
\end{equation*}
Given the one-factor structure the first term of the LHS is:
\[ \operatorname{Cov}_0\left( \frac{R_{j,t+1}^p}{R_{f,t+1}}  ,  \frac{R_{c,t+1}}{R_{f,t+1}}   \right)  = \sum_{i} w_{i,t+1}^j \operatorname{Cov}_0\left( \frac{R_{i,t+1}^a}{R_{f,t+1}}  ,  \frac{R_{c,t+1}}{R_{f,t+1}}   \right) = \sum_{i}w_{i,t+1}^j  \beta_i  \mathbb{V}_0 \left( \frac{R_{c,t+1}}{R_{f,t+1}}  \right), \]
where $\beta_i$ is individual stock $i$'s factor loading and $w_{i,t+1}^j$ is the respective weight of stock $i$ on target portfolio $j$. Turning to the second term, note first that the return on each target portfolio is lognormally distributed under $P^C$ by definition. By the same argument used in the proof of Proposition~\ref{prop_asset_pricing}, its log return is jointly normally distributed with log consumption growth under the comonotone specification. As a consequence,
{\small
\[ \operatorname{Cov}_c\left( \frac{R_{j,t+1}^p}{R_{f,t+1}}  ,  \frac{R_{c,t+1}}{R_{f,t+1}}   \right) =   \exp(\tilde{\mu}_c) \left( \exp\left[\mu_j^p  + (\tilde{\sigma}_{j}^p+\tilde{\sigma}_{c})^2/2\right] - \exp\left[\mu_j^p + ({\tilde{\sigma}_{j}^{p \ 2}}+\tilde{\sigma}_{c}^2)/2\right]  \right),  \]
}
where
\[
\mu_j^p
\equiv
\mathbb{E}_{c}\!\left[
\log\!\left(\frac{R_{j,t+1}^p}{R_{f,t+1}}\right)
\right]
\qquad\text{and}\qquad
\widetilde{\sigma}_j^p
\equiv
\sqrt{
\operatorname{Var}_{c}\!\left[
\log\!\left(\frac{R_{j,t+1}^p}{R_{f,t+1}}\right)
\right]
}
\]
denote, respectively, the mean and standard deviation of the log return on target portfolio $j$, relative to the risk-free return, under the comonotone specification $P_C$. Then we can collect  the terms to get:
{\small
\[ \operatorname{Cov}\left( \frac{R_{j,t+1}^p}{R_{f,t+1}}  ,  \frac{R_{c,t+1}}{R_{f,t+1}}   \right) = \alpha_1 \left( \sum_{i}w_{i,t+1}^j  \beta_i \right)   + \alpha_2 \left( \exp\left[\mu_j^p  + (\tilde{\sigma}_{j}^p+\tilde{\sigma}_{c})^2/2\right] - \exp\left[\mu_j^p + ({\tilde{\sigma}_{j}^{p \ 2} }+\tilde{\sigma}_{c}^2)/2\right] \right) ,\]
}
\begin{equation} \label{app_muc_ident}
  \tilde{\mu}_c = \log\left( \frac{\alpha_2}{\varepsilon} \right).  
\end{equation}
Note that, conditional on $(\widetilde{\sigma}_c,\varepsilon)$, the coefficients $(\alpha_1,\alpha_2)$ are identified from a cross-sectional regression, across target portfolios $j$, of $\operatorname{Cov}\!\left(R_{j,t+1}^p/R_{f,t+1},R_{c,t+1}/R_{f,t+1}\right)$ on the factor exposure $\sum_i w_{i,t+1}^j\beta_i$ and the comonotone covariance term.

\noindent \paragraph{Identification of $\tilde{\sigma}_c$ and $\gamma$:} Because $\varepsilon$ is identified from condition \eqref{app_eps_ident} and $\widetilde{\mu}_c$ is determined as a function of $(\varepsilon,\widetilde{\sigma}_c)$ by condition \eqref{app_muc_ident}, conditions \eqref{app_ident_musigma}--\eqref{app_ident_reg} jointly identify $\widetilde{\sigma}_c$ and $\gamma$ from the cross section of target-portfolio returns.

\subsubsection{Estimation and Inference} \label{CCAPM_est_inf}

Let $T$ denote the number of time-series observations, $J$ the number of individual assets, and $K$ the number of target portfolios. Collect the target-portfolio weights in
$
W
=
\left(
\boldsymbol{w}^{1},\ldots,\boldsymbol{w}^{K}
\right),
$ where $\boldsymbol{w}^{j}$ is the vector of individual-asset weights associated with target portfolio $j$. Throughout, all returns and covariances are constructed using the same normalization as in the pricing equations. For each individual asset $i$, let $R^{a}_{i,(t)}$ denote its $t$th order statistic. The empirical comonotone return on target portfolio $j$ is
\[
\widehat{R}_{j,t}^{p,c}
=
\sum_{i=1}^{J}w_i^jR^{a}_{i,(t)},
\qquad
t=1,\ldots,T.
\]
We estimate the mean and standard deviation of the log return on target portfolio $j$ under the comonotone specification by
\[
\widehat{\mu}_j^p
=
\frac{1}{T}
\sum_{t=1}^{T}
\log\widehat{R}_{j,t}^{p,c}
\]
and
\[
\widehat{\sigma}_j^p
=
\left\{
\frac{1}{T-1}
\sum_{t=1}^{T}
\left(
\log\widehat{R}_{j,t}^{p,c}
-
\widehat{\mu}_j^p
\right)^2
\right\}^{1/2}.
\]

\paragraph{Estimation of $\varepsilon$.}
We estimate the ambiguity parameter from the covariance structure of the individual asset returns. Let
$\widehat{\Sigma}
=
\widehat{\operatorname{Var}}
\left(
\frac{\boldsymbol{R}_{t+1}^{a}}{R_{f,t+1}}
\right)
$
denote its sample covariance matrix and the empirical comonotone covariance matrix is $\widehat{\Sigma}_{c}$.

For each candidate $e\in\mathcal{E}\subset[0,1)$, the mixture restriction implies the candidate reference covariance matrix
\[
\widehat{\Sigma}_{0}(e)
=
\frac{
\widehat{\Sigma}
-
e\widehat{\Sigma}_{c}
}{
1-e
},
\]
and diagonal scale matrix
$
\widehat{D}
=
\operatorname{diag}
\left(
\sqrt{\widehat{\Sigma}_{11}},
\ldots,
\sqrt{\widehat{\Sigma}_{JJ}}
\right).
$
is common to the two specifications and does not depend on $e$. We fit a one-factor model to $\widehat{\Sigma}_{0}(e)$ by maximum likelihood and denote the resulting loading vector and diagonal uniqueness matrix by $\widehat{\boldsymbol{\lambda}}(e)$ and $\widehat{\Psi}(e)$. The covariance matrix implied by the fitted factor model and the candidate mixture weight is
\[
\widehat{\Sigma}^{\,\mathrm{model}}(e)
=
(1-e)\widehat{D}
\left[
\widehat{\boldsymbol{\lambda}}(e)
\widehat{\boldsymbol{\lambda}}(e)'
+
\widehat{\Psi}(e)
\right]
\widehat{D}
+
e\widehat{\Sigma}_{c}.
\]
We then estimate $\varepsilon$ by
\[
\widehat{\varepsilon}
=
\arg\min_{e\in[0,0.05]}
\left\|
\widehat{\Sigma}
-
\widehat{\Sigma}^{\,\mathrm{model}}(e)
\right\|_{2},
\]
using the spectral norm. The minimization is performed numerically using a bounded one-dimensional optimizer. The corresponding loadings in covariance units are
$
\widehat{\boldsymbol{\beta}}
=
\widehat{D}
\widehat{\boldsymbol{\lambda}}
\left(
\widehat{\varepsilon}
\right).
$
The factor exposure of target portfolio $j$ is therefore
\[
\widehat{\beta}_j^p
=
(\boldsymbol{w}^j)'
\widehat{\boldsymbol{\beta}}
=
\sum_{i=1}^{J}
w_i^j\widehat{\beta}_i.
\]

\paragraph{Estimation of $\widetilde{\mu}_c$ conditional on  $\widetilde{\sigma}_c$.}
For each candidate value $s$ of $\widetilde{\sigma}_c$, define
\[
\widehat{h}_j(s)
=
\widehat{\varepsilon}
\exp
\left\{
\widehat{\mu}_j^p
+
\frac{
(\widehat{\sigma}_j^p)^2+s^2
}{2}
\right\}
\left[
\exp
\left(
s\widehat{\sigma}_j^p
\right)
-
1
\right].
\]
Let $\widehat{y}_j
=
\widehat{\operatorname{Cov}}
\left(
\frac{R_{j,t+1}^p}{R_{f,t+1}},
\frac{R_{c,t+1}}{R_{f,t+1}}
\right)
$
and collect these covariances in
$
\widehat{\boldsymbol{y}}
=
\left(
\widehat{y}_1,\ldots,\widehat{y}_K
\right)'.
$
Similarly, define
$
\widehat{\boldsymbol{X}}(s)
=
\begin{bmatrix}
\widehat{\boldsymbol{\beta}}^p
&
\widehat{\boldsymbol{h}}(s)
\end{bmatrix},
$
Conditional on $s$, we estimate
\[
\widehat{\boldsymbol{a}}(s)
=
\begin{pmatrix}
\widehat{\alpha}_1(s)\\
\widehat{a}_2(s)
\end{pmatrix}
=
\left[
\widehat{\boldsymbol{X}}(s)'
\widehat{\boldsymbol{X}}(s)
\right]^+
\widehat{\boldsymbol{X}}(s)'
\widehat{\boldsymbol{y}},
\]
where $A^+$ denotes the Moore--Penrose generalized inverse. Then the estimator is
\begin{equation}
\widehat{\widetilde{\mu}}_c(s)
=
\log\widehat{a}_2(s),
\label{eq:profile_mu_c}
\end{equation}
provided that $\widehat{a}_2(s)>0$. 

\paragraph{Pricing moments.}
For each target portfolio, define
$
\widehat{c}_j
=
\widehat{\operatorname{Cov}}
\left(
\log R_{c,t+1},
\log R_{j,t+1}^p
\right).
$.
For a candidate value $s$ of $\widetilde{\sigma}_c$, the covariance under the reference measure is estimated as
\[
\widehat{c}_{0j}(s)
=
\frac{
\widehat{c}_j
-
\widehat{\varepsilon}
s\widehat{\sigma}_j^p
}{
1-\widehat{\varepsilon}
}.
\]
Let
$
\theta
=
(
s,
\gamma
)
$
denote a candidate value of
$(\widetilde{\sigma}_c,\gamma)'$. Define
\[
\widehat{m}_c(\gamma)
=
\frac{1}{T}
\sum_{t=1}^{T}
R_{c,t+1}^{-\gamma}
, \quad  \text{and} \quad
\widehat{\kappa}(\theta)
=
\widehat{\varepsilon}
\frac{
\exp
\left\{
-\gamma
\widehat{\widetilde{\mu}}_c(s)
+
\gamma^2s^2/2
\right\}
}{
\widehat{m}_c(\gamma)
}.
\]
The concentrated pricing moment for target portfolio $j$ is
\begin{align}
\widehat{g}_{1j}^c(\theta)
={}
\left[
\frac{1}{T}
\sum_{t=1}^{T}
\frac{R_{j,t+1}^p}{R_{f,t+1}}
\right]^{-1}
-
\left[
\left\{
1-\widehat{\kappa}(\theta)
\right\}
\exp
\left\{
-\gamma
\widehat{c}_{0j}(s)
\right\}
+
\widehat{\kappa}(\theta)
\exp
\left\{
-\gamma
s\widehat{\tilde{\sigma}}_j^p
\right\}
\right].
%\label{eq:concentrated_pricing_moment}
\end{align}
Stacking the pricing moments across target portfolios gives
$
\widehat{\boldsymbol{g}}_1^c(\theta)
=
\left(
\widehat{g}_{11}^c(\theta),
\ldots,
\widehat{g}_{1K}^c(\theta)
\right)'.
$

\paragraph{Weighted minimum-distance estimation.} We estimate $(\widetilde{\sigma}_c,\gamma)$ by minimum distance:
\begin{equation}
\left(
\widehat{\widetilde{\sigma}}_c,
\widehat{\gamma}
\right)
\in
\arg\min_{(s,\gamma)\in\Theta}
\widehat{\boldsymbol{g}}_1(s,\gamma)'
\widehat{\Omega}_1(s,\gamma)^{+}
\widehat{\boldsymbol{g}}_1(s,\gamma),
%\label{eq:ccapm_md_estimator}
\end{equation}
The parameter space $\Theta$ imposes
$
s>0,
\gamma>0,
0\leq\widehat{\kappa}(s,\gamma)\leq1,
$
together with the adverse-specification restriction
\[
0
\leq
\exp\left\{
\widehat{\widetilde{\mu}}_c(s)+s^2/2
\right\}
\leq
\widehat{\mathbb{E}}_0[R_{c,t+1}].
\]
In the empirical implementation, we evaluate the objective over a fine grid for
$(s,\gamma)$. To estimate the weighting matrix, define the vector
\[
\widehat{\boldsymbol{\phi}}
=
\left(
\widehat{\boldsymbol{\phi}}_1',
\widehat{\boldsymbol{\phi}}_2',
\widehat{\phi}_3,
\widehat{\boldsymbol{\phi}}_4',
\widehat{\boldsymbol{\phi}}_5',
\widehat{\boldsymbol{\phi}}_6'
\right)',
\]
where
\begin{align*}
\widehat{\phi}_{1j}
&=
\left[
\frac{1}{T}
\sum_{t=1}^{T}
\frac{R^p_{j,t+1}}{R^f_{t+1}}
\right]^{-1},
&
\widehat{\phi}_{2j}
&=
\widehat{\sigma}_j^p,\\
\widehat{\phi}_3
&=
\frac{1}{T}
\sum_{t=1}^{T}R_{c,t+1},
&
\widehat{\phi}_{4j}
&=
\widehat{c}_j,\\
\widehat{\phi}_{5j}
&=
\widehat{y}_j,
&
\widehat{\phi}_{6j}
&=
\widehat{\mu}_j^p.
\end{align*}
We estimate the covariance matrix of
$\widehat{\boldsymbol{\phi}}$ using a nonparametric bootstrap that resamples the time-series observations with replacement. Let
$\widehat{\boldsymbol{\phi}}^{*(b)}$ denote the statistic obtained in bootstrap replication $b$, for $b=1,\ldots,B$, and define $
\widehat{V}_{\phi}
=
\widehat{\operatorname{Var}}^{*}
\left(
\widehat{\boldsymbol{\phi}}^{*}
\right).
$ Let
\[
\widehat{G}^1_\phi(s,\gamma)
=
\frac{
\partial
\boldsymbol{g}_1(s,\gamma;\boldsymbol{\phi})
}{
\partial\boldsymbol{\phi}'
}
\bigg|_{\boldsymbol{\phi}=\widehat{\boldsymbol{\phi}}}
\]
denote the Jacobian of the pricing moments with respect to the preliminary statistics. The delta-method covariance estimator is
\[
\widehat{\Omega}_1(s,\gamma)
=
\widehat{G}_\phi(s,\gamma)
\widehat{V}_{\phi}
\widehat{G}_\phi(s,\gamma)'.
\]

\noindent\paragraph{Inference.} Point estimation proceeds sequentially: for each candidate value of $\widetilde{\sigma}_c$, the covariance regression identifies $\widetilde{\mu}_c$, and the pricing equations then identify $(\widetilde{\sigma}_c,\gamma)$. For inference, it is convenient to represent these two steps as a single system of moments. Accordingly, define now 
$\theta
=
\left(
\tilde{\mu}_c,\gamma,\tilde{\sigma}_c
\right),
$. Let the residual-maker matrix be
\[
\widehat{M}_{\beta}
=
I_K
-
\widehat{\boldsymbol{\beta}}
\left[
(\widehat{\boldsymbol{\beta}})'
\widehat{\boldsymbol{\beta}}
\right]^{-1}
(\widehat{\boldsymbol{\beta}})'.
\]
We therefore define the covariance-regression moments as
\begin{equation}
\widehat{\boldsymbol{g}}_2(\theta)
=
\widehat{M}_{\beta}
\left[
\widehat{\boldsymbol{y}}
-
\exp(\tilde{\mu}_c)\widehat{\boldsymbol{h}}(\tilde{\sigma}_c)
\right].
\label{eq:covariance_regression_moments}
\end{equation}
We stack the two sets of moments as 
$
\widehat{\boldsymbol{g}}(\boldsymbol{\theta})
=
(\widehat{\boldsymbol{g}}_1(\boldsymbol{\theta}), \widehat{\boldsymbol{g}}_2(\boldsymbol{\theta}) )
$, and let
\[
G_{\theta}
=
\left.
\frac{\partial
\boldsymbol{g}(\boldsymbol{\theta};\boldsymbol{\phi})}
{\partial\boldsymbol{\theta}'}
\right|_{(\boldsymbol{\theta},\boldsymbol{\phi})
=(\boldsymbol{\theta}_0,\boldsymbol{\phi}_0)},
\qquad
G_{\phi}
=
\left.
\frac{\partial
\boldsymbol{g}(\boldsymbol{\theta};\boldsymbol{\phi})}
{\partial\boldsymbol{\phi}'}
\right|_{(\boldsymbol{\theta},\boldsymbol{\phi})
=(\boldsymbol{\theta}_0,\boldsymbol{\phi}_0)}.
\]
Under the maintained regularity and rank conditions,
\begin{equation}
\sqrt{T}
\left(
\widehat{\boldsymbol{\theta}}
-
\boldsymbol{\theta}_0
\right)
\overset{d}{\longrightarrow}
\mathcal{N}
\left(
\boldsymbol{0},
V_0
\right),
\qquad
V_0
=
\left[
G_{\theta}'
\left(G_{\phi}'V_\phi G_{\phi}\right)^{+}
G_{\theta}
\right]^{+},
\label{eq:ccapm_parameter_limit}
\end{equation}
Define
\[
\widehat{G}_{\phi}
=
\left.
\frac{\partial
\boldsymbol{g}(\boldsymbol{\theta};\boldsymbol{\phi})}
{\partial\boldsymbol{\phi}'}
\right|_{(\boldsymbol{\theta},\boldsymbol{\phi})
=(\widehat{\boldsymbol{\theta}},
\widehat{\boldsymbol{\phi}})},
\qquad
\widehat{G}_{\theta}
=
\left.
\frac{\partial
\boldsymbol{g}(\boldsymbol{\theta};\boldsymbol{\phi})}
{\partial\boldsymbol{\theta}'}
\right|_{(\boldsymbol{\theta},\boldsymbol{\phi})
=(\widehat{\boldsymbol{\theta}},
\widehat{\boldsymbol{\phi}})}.
\]
The finite-sample covariance matrix of $\widehat{\boldsymbol{\theta}}$ is estimated by
\begin{equation*}
\widehat{V}
=
\left[
\widehat{G}_{\theta}'
\left(\widehat{G}_{\phi}
\widehat{V}_{\phi}
\widehat{G}_{\phi}'\right)^{+}
\widehat{G}_{\theta}
\right]^{+}.
\label{eq:parameter_covariance_estimator}
\end{equation*}
All derivatives were computed analytically and the notes are available upon request. Because the bootstrap holds the target-portfolio weights, the estimated factor loadings, and $\widehat{\varepsilon}$ fixed, these standard errors are conditional on the portfolio-construction procedure and on the covariance-based first-stage estimates.

\subsubsection{Alternative Specifications}  \label{CCAPM_rob}

\noindent \paragraph{Specification 2: No Ambiguity} We follow the approach of using the target portfolios from the previous section but set $\varepsilon = 0$. The moment condition simplifies to:
\begin{align}
\widehat{g}_{1j}(\gamma)
={}
\left[
\frac{1}{T}
\sum_{t=1}^{T}
\frac{R_{j,t+1}^p}{R_{f,t+1}} 
\right]^{-1} -
\exp
\left\{
-\gamma
\widehat{c}_{j}
\right\}
%\label{eq:concentrated_pricing_moment}
\end{align}
Stacking the pricing moments across target portfolios gives
$
\widehat{\boldsymbol{g}}_1(\gamma)
=
\left(
\widehat{g}_{11}(\gamma),
\ldots,
\widehat{g}_{1K}(\gamma)
\right)'.
$
We estimate gamma by solving:
\begin{equation}
\widehat{\gamma}
\in
\arg\min_{(\gamma)\in\mathbb{R}_+}
\widehat{\boldsymbol{g}}_1(\gamma)'
\widehat{\boldsymbol{g}}_1(\gamma),
%\label{eq:ccapm_md_estimator}
\end{equation}
Standard errors are obtained by a nonparametric bootstrap that recomputes the sample moments and $\widehat{\gamma}$ in each replication while holding the target-portfolio weights fixed.

\noindent \paragraph{Specification 3: Standard CCAPM} 
We set $\varepsilon=0$ and impose the pricing restriction using only the market portfolio as in the standard CCAPM. Let $R_{m,t+1}$ denote the gross market return and define
\[
\widehat{c}_m
=
\widehat{\operatorname{Cov}}
\left(
\log R_{c,t+1},
\log R_{m,t+1}
\right).
\]
The sample pricing moment is
\begin{equation}
\widehat{g}_m(\gamma)
=
\left[
\frac{1}{T}
\sum_{t=1}^{T}
\frac{R_{m,t+1}}{R_{f,t+1}}
\right]^{-1}
-
\exp\left\{
-\gamma\widehat{c}_m
\right\}.
\label{eq:market_pricing_moment}
\end{equation}
We estimate $\gamma$ by imposing $\widehat{g}_m(\gamma)=0$. The resulting closed-form estimator is
\begin{equation}
\widehat{\gamma}^{\,m}
=
\frac{
\log\left[
\frac{1}{T}
\sum_{t=1}^{T}
\frac{R_{m,t+1}}{R_{f,t+1}}
\right]
}{
\widehat{c}_m
}.
\label{eq:market_gamma_estimator}
\end{equation}
Standard errors are obtained by a nonparametric bootstrap that jointly resamples the time-series observations and recomputes the mean market return relative to the risk-free return, $\widehat{c}_m$, and $\widehat{\gamma}^{\,m}$ in each replication.

\noindent \paragraph{Specification 4: Rare Disaster}  In this specification, we calibrate $\varepsilon$, $\widetilde{\mu}_c$, and $\widetilde{\sigma}_c$ to match the cross-country frequency and severity of contractions in real GDP per capita reported by \cite{barro2006rare}. Following their definition, a disaster is an episode in which real GDP per capita declines by at least $15\%$. The calibration targets are drawn from Table I of \cite{barro2006rare} and are implemented as follows:

\begin{enumerate}
    \item We set $\varepsilon = 0.0042$ to match the quarterly probability of a disaster.
    
    \item We choose $\widetilde{\mu}_c$ and $\widetilde{\sigma}_c$ to match, respectively, the cross-country mean and standard deviation of the decline in real GDP per capita during disaster episodes, which are $29\%$ and $14\%$.
\end{enumerate}
The pricing moment we use to estimate $\gamma$ is:
\begin{align}
\widehat{g}_{m}(\gamma)
={}
\left[
\frac{1}{T}
\sum_{t=1}^{T}
\frac{R_{m,t+1}}{R_{f,t+1}}
\right]^{-1}
\left[
\left\{
1-\widehat{\kappa}(\gamma)
\right\}
\exp
\left\{
-\gamma
\widehat{c}_{0m}
\right\}
+
\widehat{\kappa}(\gamma)
\exp
\left\{
-\gamma
\tilde{\sigma}_c \widehat{\tilde{\sigma}}_m
\right\}
\right].
%\label{eq:concentrated_pricing_moment}
\end{align}
The covariance under the reference measure is estimated as
\[
\widehat{c}_{0m}
=
\frac{
\widehat{c}_m
-
\varepsilon
\tilde{\sigma}_c \widehat{\tilde{\sigma}}_m
}{
1-\varepsilon
},
\]
And finally,
\[
\widehat{\kappa}(\theta)
=
\varepsilon
\frac{
\exp
\left\{
-\gamma
\widetilde{\mu}_c
+
\gamma^2\tilde{\sigma}_c^2/2
\right\}
}{
\frac{1}{T}
\sum_{t=1}^{T}
R_{c,t+1}^{-\gamma}
}.
\]
We estimate $\gamma$ numerically by imposing $\widehat{g}_m(\gamma)=0$. Standard errors are obtained by a nonparametric bootstrap that jointly resamples the time-series observations and recomputes the mean market return relative to the risk-free return, $\widehat{c}_m$, $\widehat{\tilde{\sigma}}_m$ and $\widehat{\gamma}^{\,m}$ in each replication. 

\subsubsection{Additional Results}

\begin{table}[H]
\centering
\caption{Ambiguity CCAPM: Structural Parameters and
Out-of-Sample Pricing Performance}
\label{tab:oos_pricing_performance}

\begin{threeparttable}
\small
\renewcommand{\arraystretch}{1.05}
\setlength{\tabcolsep}{5pt}

\begin{tabular*}{\textwidth}{@{\extracolsep{\fill}}lcccc}
\toprule
& \multicolumn{4}{c}{Model specification} \\
\cmidrule(lr){2-5}
& \textbf{Main}
& No Ambiguity
& Std. CCAPM
& Rare Disaster \\
& \textbf{(1)} & (2) & (3) & (4) \\
\midrule

\multicolumn{5}{l}{\textit{Panel A: Model specification}} \\
Identification
& \textbf{Robust}
& Robust
& Market
& Market \\

Ambiguity parameter $\epsilon$
& \textbf{3.20\%}
& 0
& 0
& 0.43\% \\

\addlinespace[2pt]

\multicolumn{5}{l}{\textit{Panel B: Structural parameter}} \\
$\gamma$
& \textbf{9.00}
& 181.45
& 210.69
& 7.32 \\

\addlinespace[2pt]

\multicolumn{5}{l}{
  \textit{Panel C: Out-of-sample pricing performance}
} \\

RMSE, test portfolios
& \textbf{0.31\%}
& 0.43\%
& 0.15\%
& 0.77\% \\

RMSE, market portfolio
& \textbf{0.28\%}
& 0.28\%
& 0.71\%
& 0.70\% \\

RMSE, stocks
& \textbf{1.20\%}
& 2.67\%
& 3.06\%
& 1.47\% \\

\bottomrule
\end{tabular*}

\begin{tablenotes}[flushleft]
\footnotesize
\item[] \textit{Notes:}
This table compares the out-of-sample pricing performance of four alternative specifications of the consumption-based asset-pricing model. All structural parameters and portfolio weights are estimated or calibrated using the in-sample observations and are held fixed during the out-of-sample evaluation, with the corresponding in-sample estimates reported in Table~\ref{main_results_CCAPM_table}. The in-sample estimation period runs from 1948:Q2 through 1999:Q2, whereas the non-overlapping out-of-sample evaluation period runs from 1999:Q3 through 2024:Q3. We classify an observation as out of sample when its date falls within this evaluation window and it was not used in parameter estimation, model calibration, model selection, or test-portfolio weight construction. Thus, the exercise employs a fixed holdout sample without rolling or recursive re-estimation. Only returns, the risk-free rate, and consumption growth observed during the held-out period are used to construct the reported prediction errors. The asset universe is restricted to securities observed in both the estimation and evaluation samples. The pre-estimated test-portfolio and market-portfolio weights are restricted to this common asset universe and renormalized to sum to one; they are not re-estimated out of sample. Pricing errors are expressed in quarterly percentage points.

\end{tablenotes}

\end{threeparttable}
\end{table}

\begin{table}[H]
\centering
\caption{Ambiguity CCAPM: Out-of-Sample Structural Estimates}
\label{tab:oos_structural_estimates}

\begin{threeparttable}
\small
\renewcommand{\arraystretch}{1.02}
\setlength{\tabcolsep}{12pt}

\begin{tabular*}{\textwidth}{@{\extracolsep{\fill}}lcc}
\toprule
& \multicolumn{2}{c}{Out-of-sample specification} \\
\cmidrule(lr){2-3}
& Fixed $\epsilon$ & Covariance-implied $\epsilon$ \\
& (1) & (2) \\
\midrule

\multicolumn{3}{l}{\textit{Panel A: Model specification}} \\
Identification
& Robust & Robust \\
Ambiguity parameter $\epsilon$
& 3.21\% & 4.99\% \\
\addlinespace[2pt]

\multicolumn{3}{l}{\textit{Panel B: Structural estimates}} \\
$\gamma$
& 9.60 & 10.90 \\
& (14.72) & (17.36) \\[-2pt]

$\kappa$
& 21.69\% & 32.27\% \\
& (15.34) & (27.04) \\[-2pt]

$\mathrm{E}_{c}[g^{C}]$
& $-14.39\%$ & $-14.10\%$ \\
& (28.94) & (28.13) \\[-2pt]

$\tilde{\sigma}_c$
& 8.80\% & 5.30\% \\
& (10.72) & (6.42) \\[-2pt]

\addlinespace[2pt]

\bottomrule
\end{tabular*}

\begin{tablenotes}[flushleft]
\scriptsize
\item[] \textit{Notes:}
This table reports structural estimates obtained from the held-out
out-of-sample observations. The test-portfolio weights are estimated using the
in-sample data and are held fixed throughout the out-of-sample estimation and
inference.  Consequently, the reported standard errors condition on the
estimated weights and do not incorporate weight-estimation uncertainty.  The in-sample estimation period runs from 1948:Q2 through 1999:Q2, whereas the non-overlapping out-of-sample evaluation period runs from  1999:Q3 through 2024:Q3.  Column (1) fixes the quarterly ambiguity probability at
$\epsilon=0.0321$, same as the baseline estimates in  Table \ref{main_results_CCAPM_table}. Column (2) re-estimate $\varepsilon$ in the out-of-sample observations.

The parameter $\gamma$ is the coefficient of relative risk aversion, and
$\varepsilon$ is the quarterly weight assigned to the comonotone
ambiguity state. The variable $g^C$ denotes  consumption growth;
 $\mathbb{E}_C[g^C]$ denote its mean under the comonotone measure $P^C$, respectively, and
$\widetilde{\sigma}_c$ denote its standard deviation under $P^C$.
The parameter $\kappa$ is the effective stochastic-discount-factor weight
assigned to the comonotone component,
$$
\kappa
=
\frac{
\varepsilon\,\mathbb{E}_C\!\left[R_c^{-\gamma}\right]
}{
(1-\varepsilon)\mathbb{E}_0\!\left[R_c^{-\gamma}\right]
+
\varepsilon\mathbb{E}_C\!\left[R_c^{-\gamma}\right]
}.
$$

The robust portfolios are the candidate portfolios whose comonotone return
distributions are not rejected as belonging to the lognormal
location-scale family (see Appendix \ref{app_CCAPM_prelim} for robust and market portfolio construction details).  Numbers in parentheses are standard errors. 
\end{tablenotes}

\end{threeparttable}
\end{table}

\subsection{Brumadinho Barrage rupture}  \label{app_brumadinho_empirics}

\subsubsection{Data} \label{brumadinho_data}

Our data source is the publicly available version of the employer-employee matched data RAIS from 2017 to 2021. A standardized version is available to download  \href{https://basedosdados.org/dataset/3e7c4d58-96ba-448e-b053-d385a829ef00?table=dabe5ea8-3bb5-4a3e-9d5a-3c7003cd4a60}{here}. The  construction of the empirical quantile function of the average monthly wages for private sector workers in each municipality $\times$ year proceeds as follows:

\begin{enumerate}
    \item We exclude entries with 0 average monthly wage (column $\textsf{valor\_remuneracao\_media}$ equals 0).
    \item We exclude entries where  the employee is hired as a public servant (column $\textsf{tipo\_vinculo}$ equals 2, 30, 31 or 35).
    \item  We exclude entries where  the employer sector is either public administration, defense, social security, or international organizations (first two digits of column $\textsf{cnae\_2}$ equal 84 or 99).
\end{enumerate}

\subsubsection{Additional Results} \label{brumadinho_add_results}

In this Appendix, we visually present the dilution of the estimated weights, in both the unit-radius and optimally-weighted ridgeless estimator.

\begin{figure}[H]

    \centering
     
	\begin{subfigure}[H]{0.45\textwidth}	
		\centering
		\includegraphics[width=\textwidth]{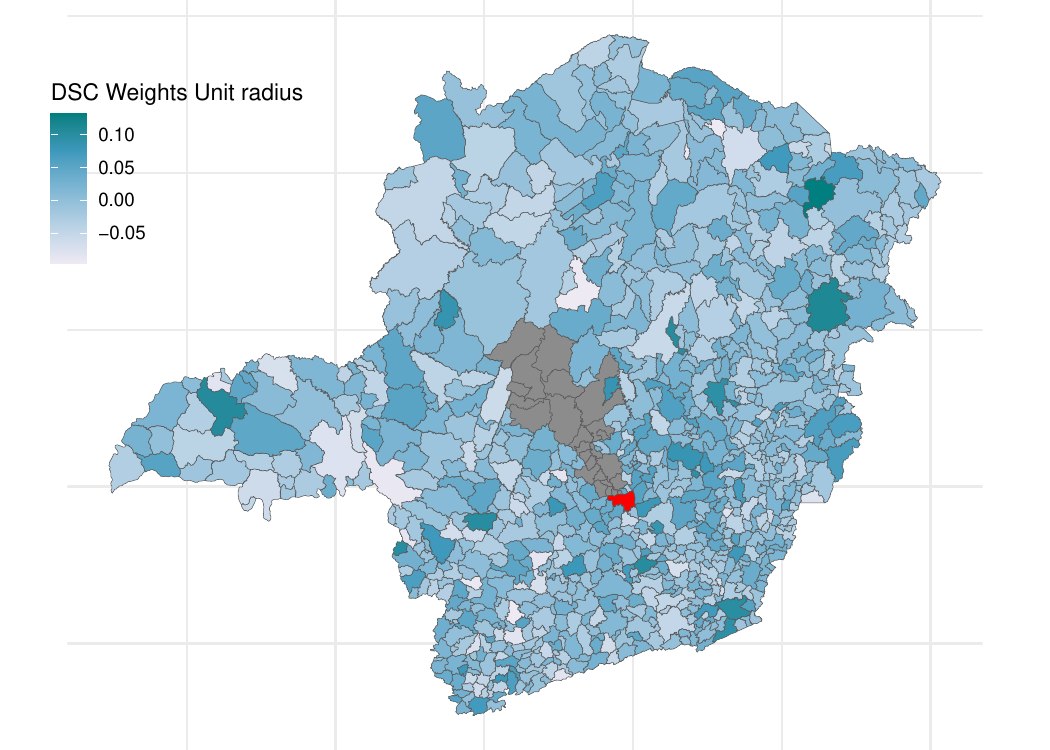} 
		\caption{Unit radius estimator}
	\end{subfigure}
    \begin{subfigure}[H]{0.45\textwidth}	
		\centering
		\includegraphics[width=\textwidth]{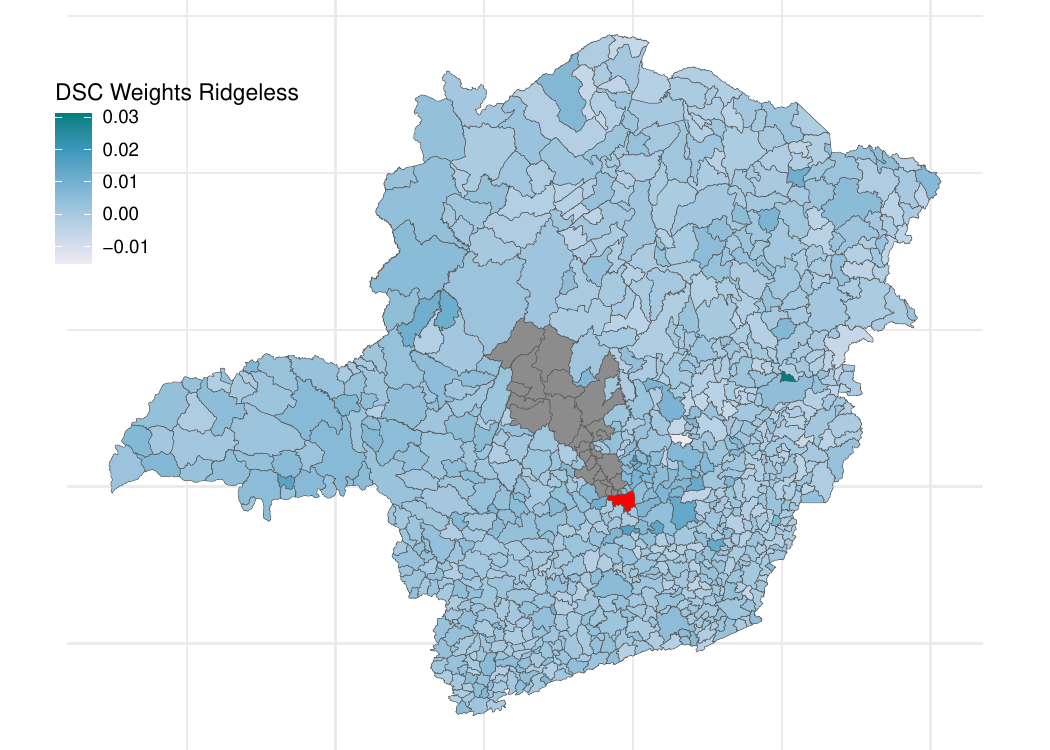} 
		\caption{Ridgeless estimator}
	\end{subfigure}
        \caption{Donor units' weights}
    \label{fig:brumadinho_weights_app}
    \begin{center}
    \footnotesize 
\justifying
\singlespacing
    \noindent\textit{Note:} This figure displays the estimated distributional synthetic control (DSC) weights across municipalities in Minas Gerais, for different estimation methods. The donor units are defined in Section~\ref{sec:brumadinho_strategy} as all municipalities not directly affected by the Brumadinho dam rupture. Each unit’s shading reflects its estimated contribution to the synthetic control for Brumadinho, based on the procedure that matches the municipality’s 2018 empirical wage distribution. Darker shades correspond to higher DSC weights, indicating greater influence in reproducing Brumadinho’s pre-treatment distribution. The treated municipality of Brumadinho is shown in red, and directly affected neighboring municipalities are highlighted in gray. 
  \end{center}
\end{figure}

{\singlespacing
\bibliography{bibliography2025}
\addcontentsline{toc}{section}{References}
\bibliographystyle{chicago}
}